Center for Technology & Statecraft

# A US-China Net Assessment in AI Compute

*Quantifying the global distribution of compute and how policy can strengthen America’s lead*

Konstantin F. Pilz and Saif M. Khan

December 3, 2026 | techstatecraft.org/compute

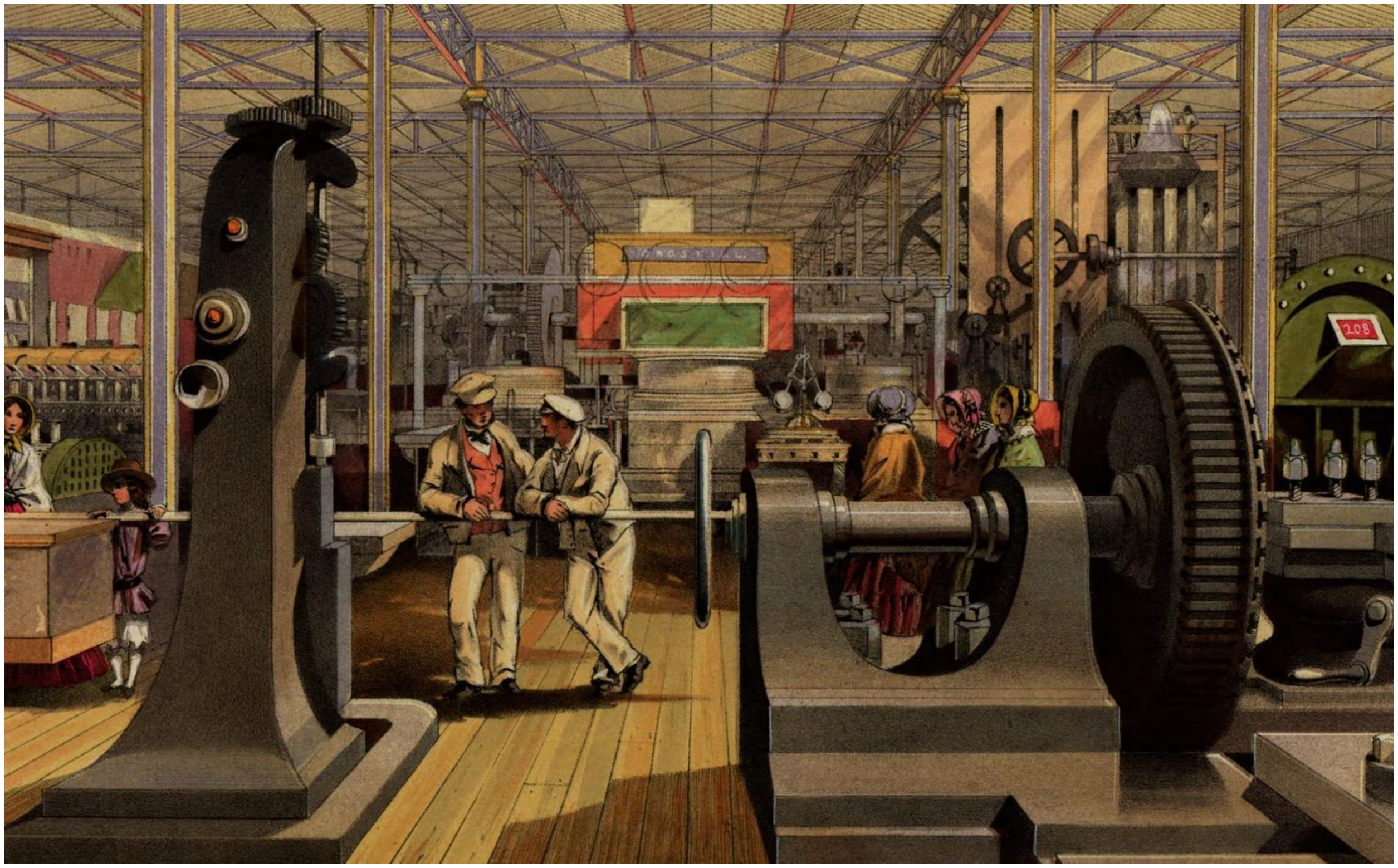

The machinery hall of the Great Exhibition, London, 1851. Lithograph after Louis Haghe, 1854 (Smithsonian Libraries, public domain).

# Executive Summary

**Export controls have given America a substantial lead over China in AI compute. That lead could narrow without further updates, or it could significantly expand with strengthened controls.** America accesses 8× more compute than China today, which has translated to a lead of less than a year in AI model capabilities.[1] The US lead is even larger in terms of where AI chips are installed (11×) and who produces them (73×). At each of those points in the supply chain, stronger export controls could dramatically extend the US lead, giving American companies access to 71× more compute than their Chinese competitors by 2030. Without new controls, that advantage could fall to 6× (Figure 1).

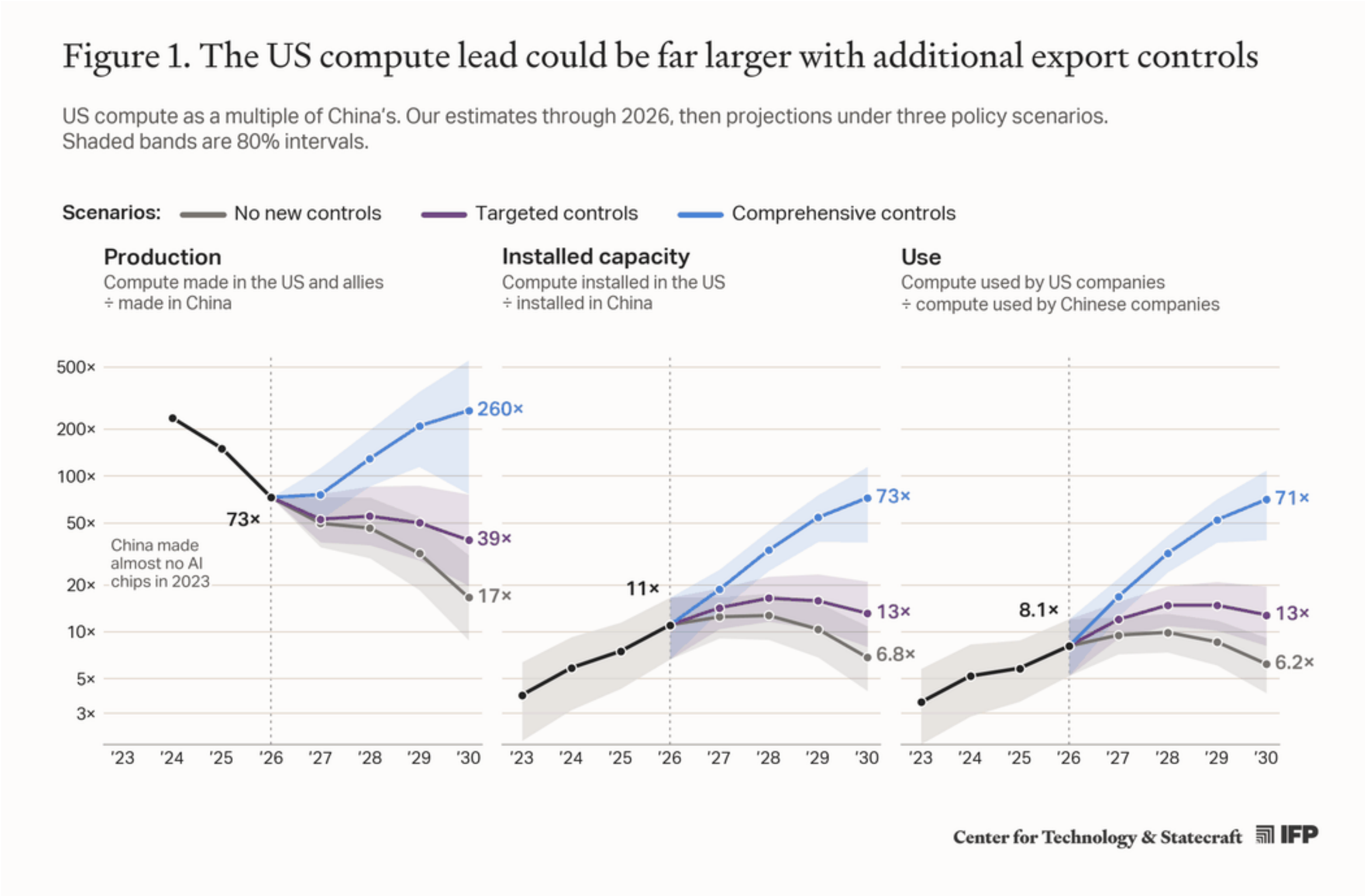

*Figure 1. US compute advantage over China at three layers: AI chip production, installed capacity, and use. Log scale.*[2]

[1] Future CTS work will map how access to compute and other inputs affect AI capabilities in more detail.

[2] Until 2026, we show our estimates of current and past compute production, global distribution, and use. After 2026, we show three scenarios: “No new controls,” where US export controls stay as they were in November 2026 and the US advantage slowly erodes; “Targeted controls,” where the US introduces a set of high-priority controls necessary to sustain the current US lead; and “Comprehensive controls,” where the US expands current controls to substantially strengthen the US compute lead.[1] Sources: Production and Installed Capacity: TrendForce and Appendix A. Use: Appendix E. All post-2026 scenarios: Appendix G.

**Although export controls have successfully reduced China’s AI compute, the lead would have been far larger if not for export control gaps across compute production, installed capacity, and use.**

- **Production.** Export controls on semiconductor manufacturing equipment (SME), access to foundries outside China, and high-bandwidth memory (HBM) have severely constrained AI chip production in China. Consequently, China will make only 1.4% of the 21 million B300 equivalents (B300e)[3] installed by end-2026 (Section 3). Almost 99% of chips will be made by the US and its allies—giving them a 73× production advantage (Figure 2).[4] However, continued SME imports have allowed China to begin increasing its domestic AI chip output in recent years.
- **Installed capacity.** Export controls on AI chips have made it harder for Chinese companies to buy chips made by the US and its allies, giving the US an 11× advantage (13× with its allies) over China in total compute installed in each country (Figure 2, Section 4). However, gaps in chip controls have enabled substantial legal imports and large-scale smuggling of US AI chips into China. As a result, the US installed base 11× advantage is far smaller than its 73× production advantage.
- **Use.** US companies will use 8× as much compute as Chinese companies in total at end-2026 (Figure 2). Despite new rules, Chinese firms can still remotely access AI chips on a large scale to compensate for their limited installed capacity (Section 5),[5] explaining why the 8× use advantage is lower than the 11× installed capacity advantage.[6]

---

[3] We use B300e to compare compute across countries and companies. One B300e equals the 8-bit performance of one NVIDIA B300 GPU (5,000 TFLOP/s), the most common AI chip shipped in 2026, and is roughly 2.5 H100 equivalents (H100e). By 8-bit performance we mean FP8, or INT8 for chips without FP8 (FP16 if a chip supports neither). Our main unit, B300e (8-bit), divides a given chip’s 8-bit performance by the 5,000 TFLOP/s FP8 performance of the B300. B300e can be interpreted as a unit of training performance, since frontier training workloads are often limited by FLOP/s. We also report figures in bandwidth B300e, by dividing a given chip’s memory bandwidth by the 8 TB/s of the B300. Inference decoding (generating tokens) is often limited by memory bandwidth, so bandwidth B300e is a proxy for inference performance, as well as workloads that involve substantial inference, such as reinforcement learning. B300e is a simplified and imperfect unit. Some of its limitations include: a) It assumes a large number of low-performance chips are as useful for AI as a small number of high-performance chips, even if the low-performance chips lack the connectivity to effectively use them together. b) It forces us to decide which numerical precisions to include and exclude in our definition (e.g., we include INT8 formats even though no frontier training on INT8 has been demonstrated). And c) it ignores differences in software maturity that substantially determine how useful a given chip is, especially for training. For our full definition, see Appendix A.

[4] Most production steps for chips made by US designers happen outside the US, e.g., in Korea and Taiwan.

[5] The November 2026 rule restricts compute rentals from data centers in third countries, but Chinese companies can still legally own and rent compute within the US.

[6] Due to China’s large-scale imports of HBM and memory-heavy AI chips like the H20, America’s compute lead is smaller when measured by memory bandwidth (in bandwidth B300e), which determines how fast chips can output AI tokens. Measured this way, the lead is 44× in production, 6× in installed capacity, and 5× in use.

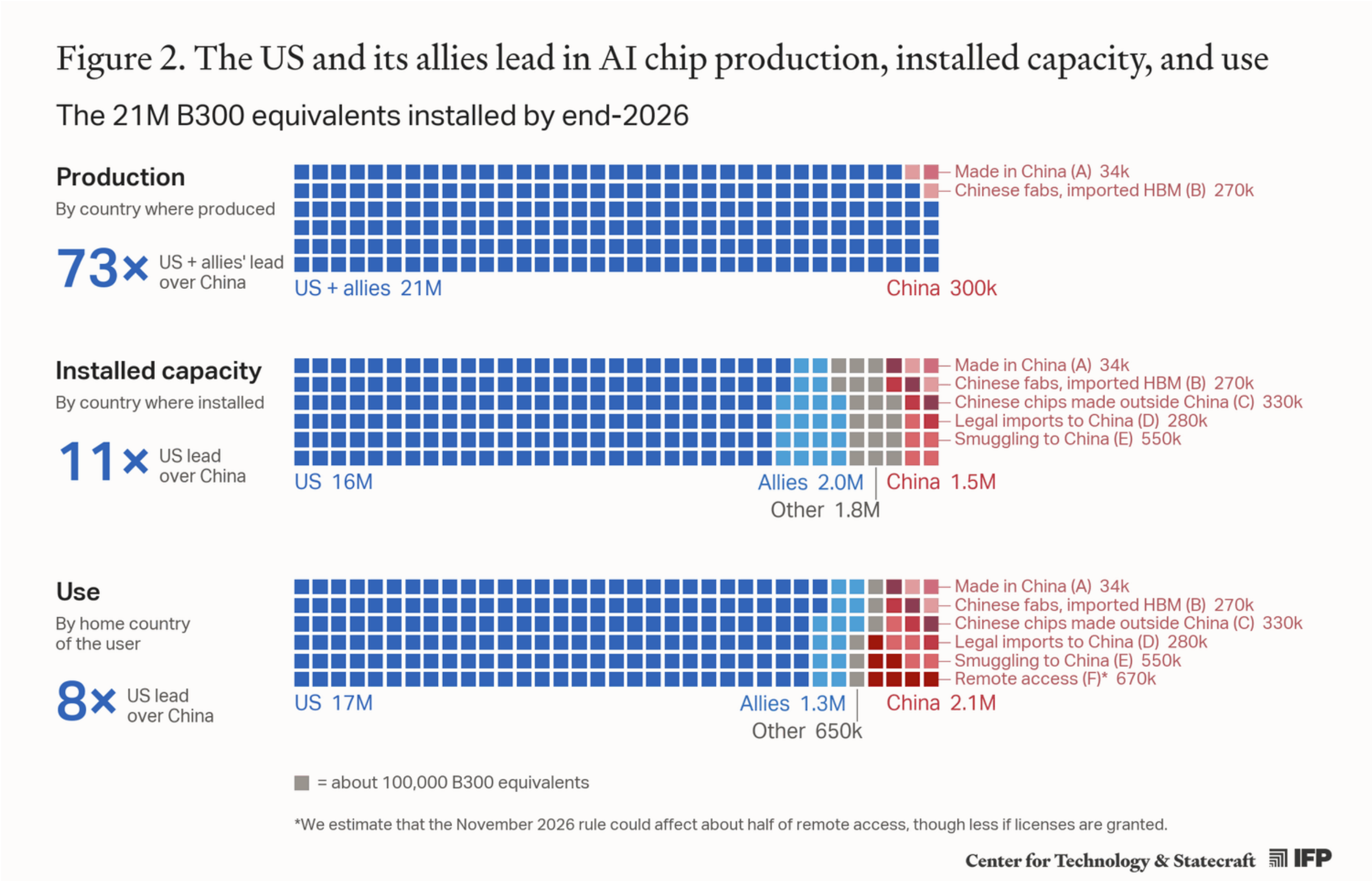

*Figure 2. Global compute distribution across three layers: Production (by country where logic dies were made); Installed capacity (by location of data center where chips are installed); and Use (by location of headquarters for the company using the chips).*[7]

**The top five US AI developers on average have access to 10× more compute than the top five Chinese AI developers** (Section 5). This gap would be far larger if Chinese AI developers did not have large-scale access to US AI chips through legal sales, smuggling, and remote access. Legal and illegal imports of US AI chips into China will account for about 57% of all Chinese installed capacity by end-2026. Additionally, Chinese AI developers rent leading US AI chips from data centers outside China. For some companies, such as ByteDance, rentals outside China likely account for more than half of their total compute. Because US rules do not currently restrict remote access to compute within the US, Chinese companies could quickly ramp up their total compute access simply by renting more compute from US data centers.

[7] Sources: Production: TrendForce, Appendix A, Appendix B. Installed capacity: Appendix A. Use: Appendix E. Pathways: see Figure 4.

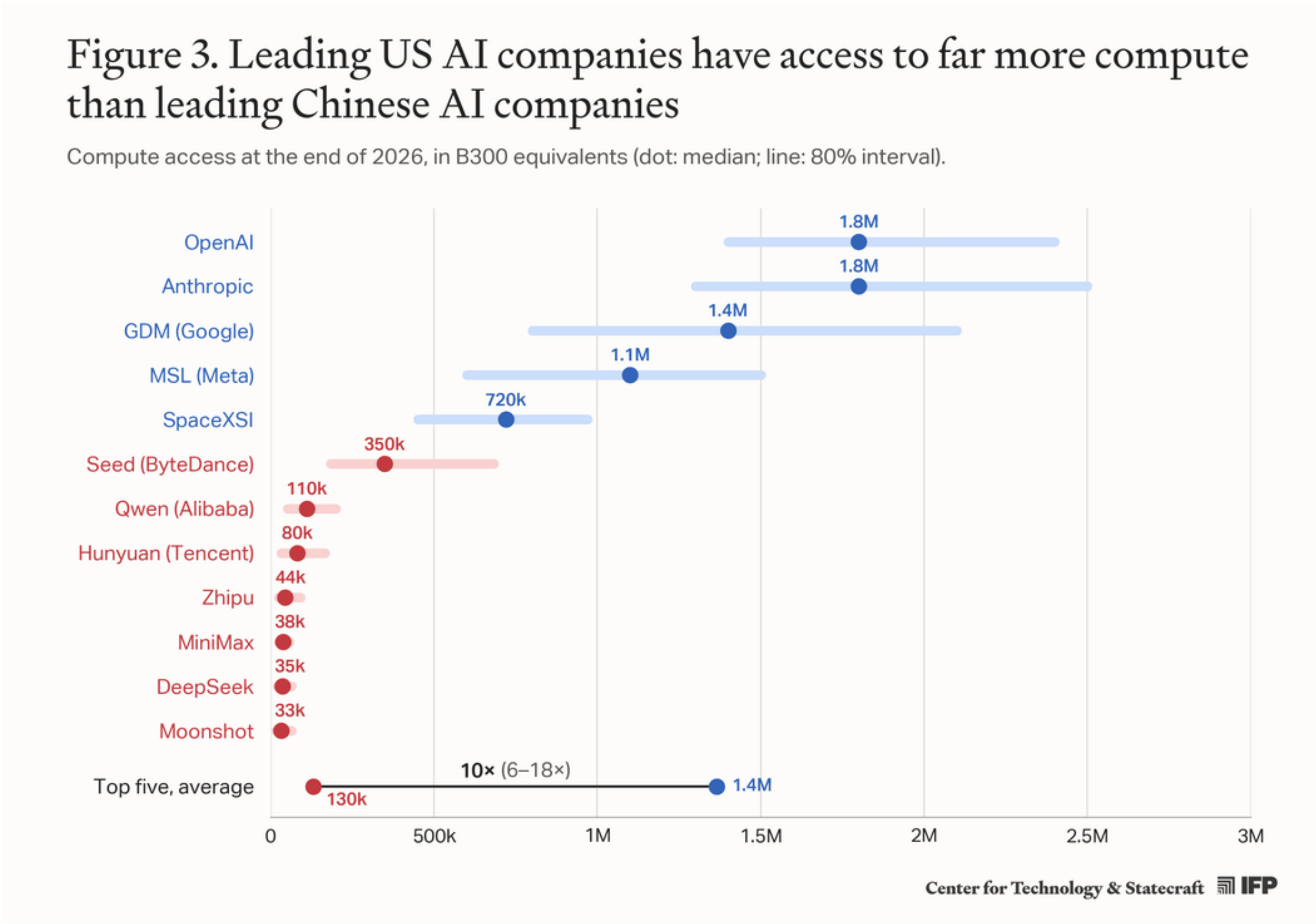

*Figure 3. Compute access of leading US and Chinese AI companies at end-2026, in 8-bit B300e; dots are medians and lines 80% intervals.*[8]

**Targeted new export controls could sustain the US lead, and comprehensive controls could substantially strengthen it.** Table 1 describes two packages of export controls—7 targeted controls and 17 comprehensive controls—and quantifies how each would affect China's total compute by 2030. However, we do not provide a full cost-benefit analysis. Policymakers should also weigh the economic consequences of these actions, as well as their effect on the US-China bilateral relationship. The packages target each of the six pathways China uses to access AI compute: A) fully Chinese chips; B) partially Chinese chips (Chinese processor, imported memory); C) Chinese-designed chips fully manufactured abroad; D) legally imported US chips; E) smuggled US chips; and F) remotely accessed US chips.

[8] Sources: our access estimates for US companies (Appendix D) and Chinese companies (Appendix C).

## Table 1: Targeted and comprehensive controls on China’s pathways to AI compute and their estimated results by 2030

| Pathway | Targeted controls | Comprehensive controls<br>all targeted controls, plus: | China’s total compute at end-2030 from this pathway, by new controls (B300e) | | |
|---|---|---|---|---|---|
| | | | **None** | **Targeted** | **Comprehensive** |
| **A. Fully Chinese chips (logic and memory)** | 1. Ban all exports of DUV immersion lithography (DUVi), and ban DUVi spare parts and irreplaceable servicing at advanced fabs | 2. Control all allied tools and servicing at advanced fabs to match US tools<br>3. Restrict additional SME chokepoints China-wide | **22M** | **10M** | **1.6M** |
| **B. Partially Chinese chips (Chinese logic, imported HBM)** | 4. Only sell HBM to approved buyers to prevent smuggling | 5. Control devices containing HBM | | | |
| **C. Chinese-designed chips manufactured abroad** | 6. Restrict approved designers from working with Chinese entities | 7. Tighten thresholds for foundry due diligence | **590k** | **480k** | **410k** |
| **D. Legal sales of US chips** | 8. Bar exports of all data center AI chips (e.g., H20s and H200s) | 9. Tighten controls on non-data-center chips | **4.3M** | **4.2M** | **410k** |
| **E. Smuggling of US chips** | 10. Prevent Chinese entities from obtaining AI chips in the US<br>11. Require location verification of AI chips | 12. Reward whistleblowers<br>13. Verify buyer capacity<br>14. Empower auditors<br>15. Require export licenses or notification globally | **10M** | **5.4M** | **1.3M** |
| **F. Remote access to US chips** | 16. Restrict remote access to compute in the US and for all customers in China, not just China-HQ entities | 17. Close gaps in remote access for managed services and recommender systems | **7.8M** | **2.6M** | **450k** |
| **A–B. China’s compute production** | | | **22M** | **10M** | **1.6M** |
| **A–E. China’s installed compute capacity** | | | **37M** | **20M** | **3.7M** |
| **A–F. China’s compute use** | | | **45M** | **23M** | **4.2M** |

*Numbers refer to the options in Section 6. Source: Appendix G.*

# Contents

# 1. Compute is central to AI

**Compute scaling has been a major driver of AI progress.** Since the beginning of the deep learning era in 2012, AI developers have massively increased the scale of AI development and deployment thanks to a steady exponential increase in compute available to them.[9]

As of 2026, AI developers benefit from compute in five distinct ways.[3] More compute allows companies to:

1. **run more experiments** before training a new AI model to improve their algorithms.[10]
2. **scale up pre-training**, the part of training where a model learns general facts and relationships about the world based on large amounts of unstructured data, such as internet text.[11]
3. **scale up reinforcement learning (RL)** and other post-training enhancements, which teach models how to perform better on specialized tasks. SemiAnalysis estimated in September 2026 that RL and other post-training now account for the majority of compute used at leading AI companies.[12][11]
4. **let their AI models “think longer”** before acting, i.e., generate additional reasoning tokens before responding, which improves models’ performance on more difficult tasks.[13][3]
5. **deploy their AI models to a larger number of users**, thus generating more revenue and allowing AI to diffuse more widely.[14]

---

[9] By compute we mean the computational resources used in AI training and deployment, typically large clusters of specialized AI chips. For more, see Sastry et al., 2024.[2]

[10] Algorithmic advances have halved the compute needed to reach a given level of performance every eight months.[4] These advances often rest on empirical rather than theoretical progress, so developers need compute to discover and verify them. Epoch estimates that OpenAI spent 90% of its 2024 R&D compute on experiments and unreleased training runs.[5] As AI agents play an increasing role in AI progress, more compute also allows companies to run a larger number of research agents.[6]

[11] Researchers have repeatedly found an empirical relationship between pre-training compute and loss, a measure of a model’s performance.[7][8][9] On the Epoch Capabilities Index (ECI), which combines capabilities across dozens of benchmarks, the overall score strongly correlates with the total training compute (which includes both pre-training and post-training).[10]

[12] In RL, a model attempts a task many times, sometimes hundreds of times per question, and is then trained on its successful attempts, which takes a lot of compute.[12] OpenAI reported in 2024 that the performance of its o1 model improved consistently with more RL.[13] Since then, SemiAnalysis estimates that RL and other post-training grew from 5% of Anthropic’s and OpenAI’s combined compute in the second quarter of 2024 to 36% at end-2025 and 53% in the third quarter of 2026.[11]

[13] A model that “thinks” generates reasoning tokens before it answers, which takes more compute per answer. OpenAI reported in 2024 that the performance of its o1 model improved consistently with more time spent thinking, and Villalobos and Atkinson (2023) estimate that, depending on the technique, more inference compute can substitute for one to four orders of magnitude of training compute.[13][14]

[14] Every user request uses compute as the model generates its answer, so, as Heim and Lin (2025) argue, the compute a company has available sets a limit on how many users it can serve and thus how much revenue it can earn.[3] Anthropic’s S-1 filing from October 2026 says the company has “historically operated in a compute-constrained environment in which demand for compute has exceeded the supply available to us.”[15]

**Relative to other inputs to AI progress, like algorithms or data, compute has several features that allow effective policy intervention.**[2] AI chips are expensive physical goods, made by only a small number of companies in a concentrated supply chain, and installed in large, detectable data center sites. The US and its allies control key chokepoints in that supply chain, allowing them to restrict AI chip access to geopolitical competitors like China.[15]

[15] For a discussion of the strategic reasons for limiting China’s AI compute access see, e.g., Lin and Heim, 2025, Fist, Adamson, and Pilz, 2026, or Khan et al., 2025.[16][17][18]

# 2. China has six routes to access AI compute

China accesses compute in six ways across different points in the AI chip supply chain (Figure 4).

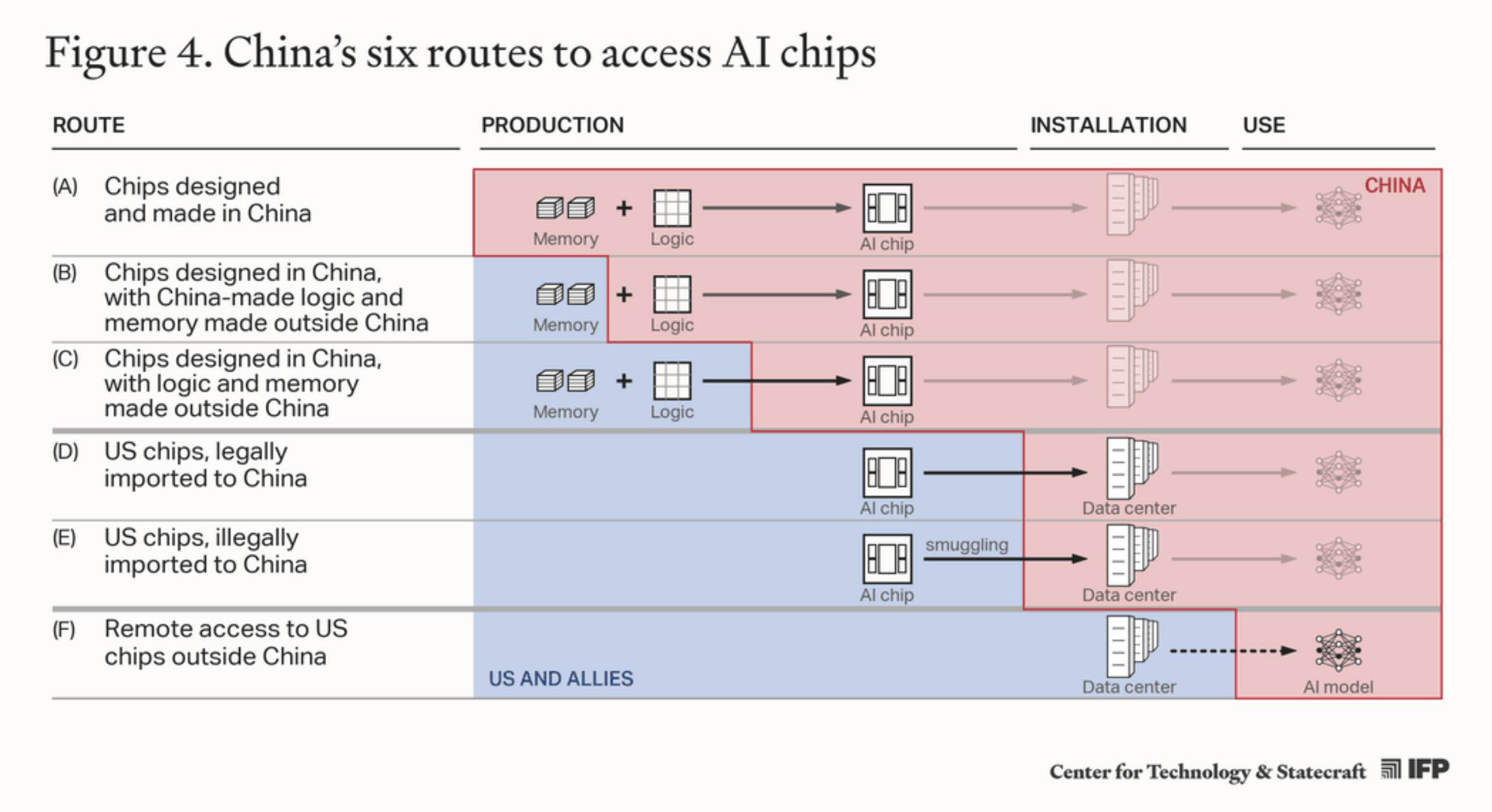

*Figure 4. Schematic of six routes through which China can access AI chips. Red parts take place in China; blue parts take place in the US and its allies. Arrows crossing from blue to red indicate components and AI chips being transferred to China or remotely accessed via the internet.*

AI chips have two major components: logic dies, which perform the calculations, and memory chips, typically in the form of high-bandwidth memory (HBM), which rapidly supply the logic dies with data.[19] Logic and memory are combined in a complex process known as advanced packaging.

## Chinese-designed chips

China makes only a limited number of logic dies and memory chips domestically, so Chinese AI chip designers heavily rely on imports. Hence, there are three possible paths for Chinese AI chip designers to make chips:

1. **Make AI chips in China**, producing both the logic dies and the memory. Export controls on US and allied SME have substantially reduced China’s domestic output, but gaps have allowed China to achieve a small amount of domestic production. (See Section 3, Pathway A for more detail.)
2. **Pair Chinese-made logic dies with memory imported to China.** This memory is either HBM, which is the most performant memory for AI chips but is restricted for export to China, or DDR memory, which is less performant but widely available and not export controlled as of 2026. (See Section 3 for more detail.)

3. **Make chips with both memory and logic produced outside China.** Chinese AI chip designers like Huawei can pay foreign foundries like TSMC and Samsung to produce logic dies for their AI chips. Chinese designers then typically pair the imported logic dies with imported HBM and package them either in China or at the foundry that made the logic. Updated export controls will likely reduce this pathway going forward. (See Section 3, Pathway A and Section 6, Pathway C for more detail.)

### US chip imports

Chinese companies also import AI chips designed and produced elsewhere. They can:

1. **Legally import AI chips produced outside China,** such as NVIDIA’s RTX chips. (See Section 4, Pathway D for more detail.)
2. **Illegally import (smuggle) export-controlled AI chips into China**, usually through third countries. (See Section 4, Pathway E for more detail.)

### Remote access to US chips

Finally, Chinese companies can also:

1. **Rent AI chips in data centers outside China via remote access**, legally or illegally.[16] (See Section 5 for more detail.)

Effective policy requires clarity on every pathway through which China accesses compute. Sections 3 to 5 quantify the distribution of global compute across AI chip production, installed capacity, and use and assess China’s share at each layer. Section 6 presents policy options that could expand the US compute advantage and estimates how much each option would increase the US lead across compute production, installed capacity, and use.

---

[16] On November 19, 2026, BIS issued a rule that requires a license for remote access above a threshold of about 200–300 B300e, depending on the chip.[1] The rule is effective immediately for new exports and new remote access; data centers that already provided such access on November 19 have until February 17, 2027, to obtain BIS authorization, BIS clarified on December 1, 2026.[20] More on this rule in Section 6, Pathway F.

# 3. Production: America and its allies make far more AI chips than China

**In 2026, US companies will sell about 39× more AI chips than Chinese companies, measured in 8-bit B300e (Figure 5).**[17] This is up from about 28× in 2025, and the gap is projected to remain roughly constant, at about 42× in 2027, assuming current export controls.[18] The US lead is larger when only considering Chinese AI chips with a logic die produced in China, about 56× in 2026, because some of the chips sold by Chinese AI chip designers were made at foundries outside China, like TSMC. In memory bandwidth B300e, the US lead is smaller, about 19× by designer and 29× by where Chinese-designed logic dies are made in 2026 (Figure 5). 2026 will be the first year in which most Chinese-designed compute uses logic dies made in China. In 2024 and 2025, about four-fifths of it used logic dies made abroad, mainly at TSMC, and nearly all of it used imported memory.

[17] Figures in this section count the AI chips produced in each year, including chips sold but not yet installed. Other sections and the executive summary only count chips already installed, so the numbers differ slightly.

[18] See Section 6 for a discussion of how export controls could reduce production of Chinese-designed chips relative to this baseline.

## Figure 5. The US and its allies make many times more AI chips than China

Annual AI chip sales (log scale). Top: B300 equivalents. Bottom: bandwidth B300 equivalents (memory bandwidth relative to one NVIDIA B300).

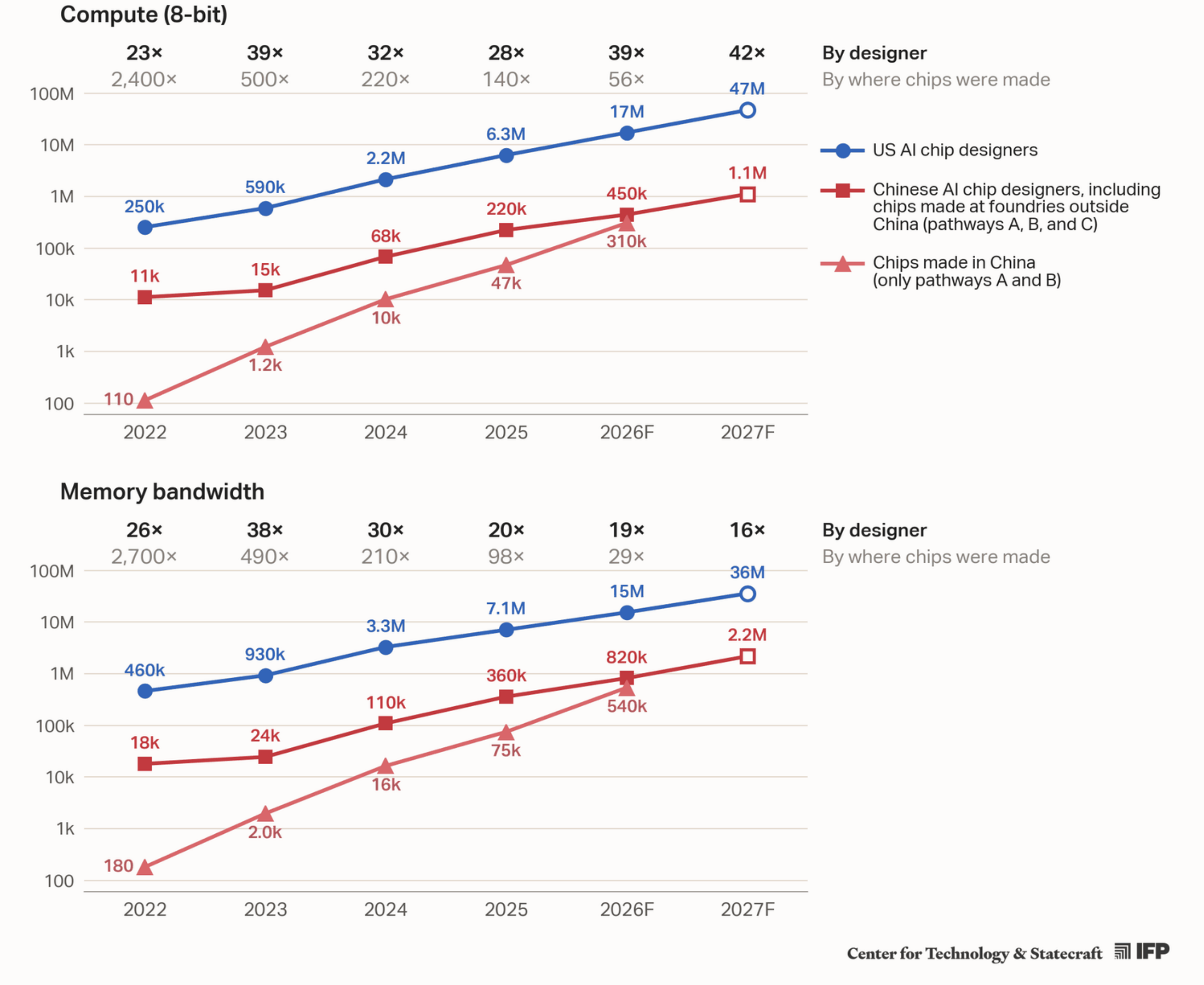

*Figure 5. Annual AI chip sales by US and Chinese chip designers from 2022 to 2027; 2026 and 2027 are forecasts. Shows 8-bit B300e; the web version can also show memory bandwidth B300e. The top line shows AI chips sold by US chip designers. The middle line shows AI chips sold by Chinese chip designers, even when logic dies were produced by the US and its allies (pathways A, B, and C). The bottom line shows chips sold by Chinese companies only counting chips where logic dies were made in China (pathways A and B). Source: TrendForce, scaled for additional chips not modeled in TrendForce’s data and broken down by chip origin (Appendix A, Tables A28 and A38; memory estimates come from Appendix B).*

## China’s low production is a consequence of SME controls (Pathway A)

**The US has successfully leveraged control of SME chokepoints to limit China’s AI chip production.**[21] Beginning with the first Trump administration in 2018, the US has used a series of export controls to cut China off from EUV lithography[19] and other advanced SME.[20][22] As a result, Chinese semiconductor fabs have substantially lower chip yields, meaning chips have a much higher rate of defects.[21] In effect, Chinese logic production is several generations behind the industry leader, TSMC.[22] With access to EUV lithography and other US and allied tools, Chinese chipmakers such as SMIC would likely make AI chips competitive with those made outside China. Instead, we estimate that Chinese fabs will make logic dies for only about 310,000 8-bit B300e of AI chips in 2026, about 2% of what US companies will sell (Figure 6).

**China’s domestic production has started to grow in 2026, substantially enabled by large imports of DUVi lithography machines (see Section 6, Pathways A and B for more).** Between 2025 and 2026, Chinese logic output for AI chips will grow from 47,000 8-bit B300e to about 310,000. Unless the US extends SME export controls, China will likely be able to further increase its domestic production (Pathway A) in 2027.

---

[19] China is unlikely to make its own EUV machines before the second half of the 2030s.

[20] In 2018, the first Trump administration began pressing the Dutch government to block ASML’s sale of an EUV machine to SMIC, China’s leading foundry, and in 2019 the Dutch government decided not to renew the export license, meaning China was never able to import an EUV machine.[22] Cut off from EUV tools, SMIC had to make 7nm chips on older deep ultraviolet immersion (DUVi) machines.[23] In October 2022, the Biden administration established China-wide license requirements for several US deposition tools and license requirements for exporting any items to Chinese fabs making logic dies at 16/14nm or below, DRAM at 18nm half-pitch or below, or NAND flash with 128 or more layers, and barred US persons from supporting these fabs.[24] The rule did not reach most DUVi machines, which are made in the Netherlands and Japan. In 2023, the US, Japan, and the Netherlands added controls for DUVi machines; the most advanced of these machines are banned to all of China, while many licenses for less advanced versions are approved for export.[25] Across 2023 and 2024, the countries restricted a wider range of tools China-wide, and the US continued adding more Chinese fabs to the Entity List and also restricted HBM exports to China. For more details on the evolution of SME controls, see the House Select Committee on China’s report.[26]

[21] Without EUV, chipmakers have to print the finest features by exposing a layer two or four times on DUVi machines (double or quadruple patterning).[27] SMIC makes its 7nm-class chips this way, with over 60 lithography layers.[27][28] Given the complexity involved, yields are often poor, especially for making large chips such as Huawei’s Ascend.[29] As of February 2025, only about 40% of Ascend 910C chips Huawei made worked, a third lower than TSMC’s yield of 60% for NVIDIA’s H100s.[30]

[22] SMIC’s best node only matches the density of TSMC’s N6, which is several generations old.[31]

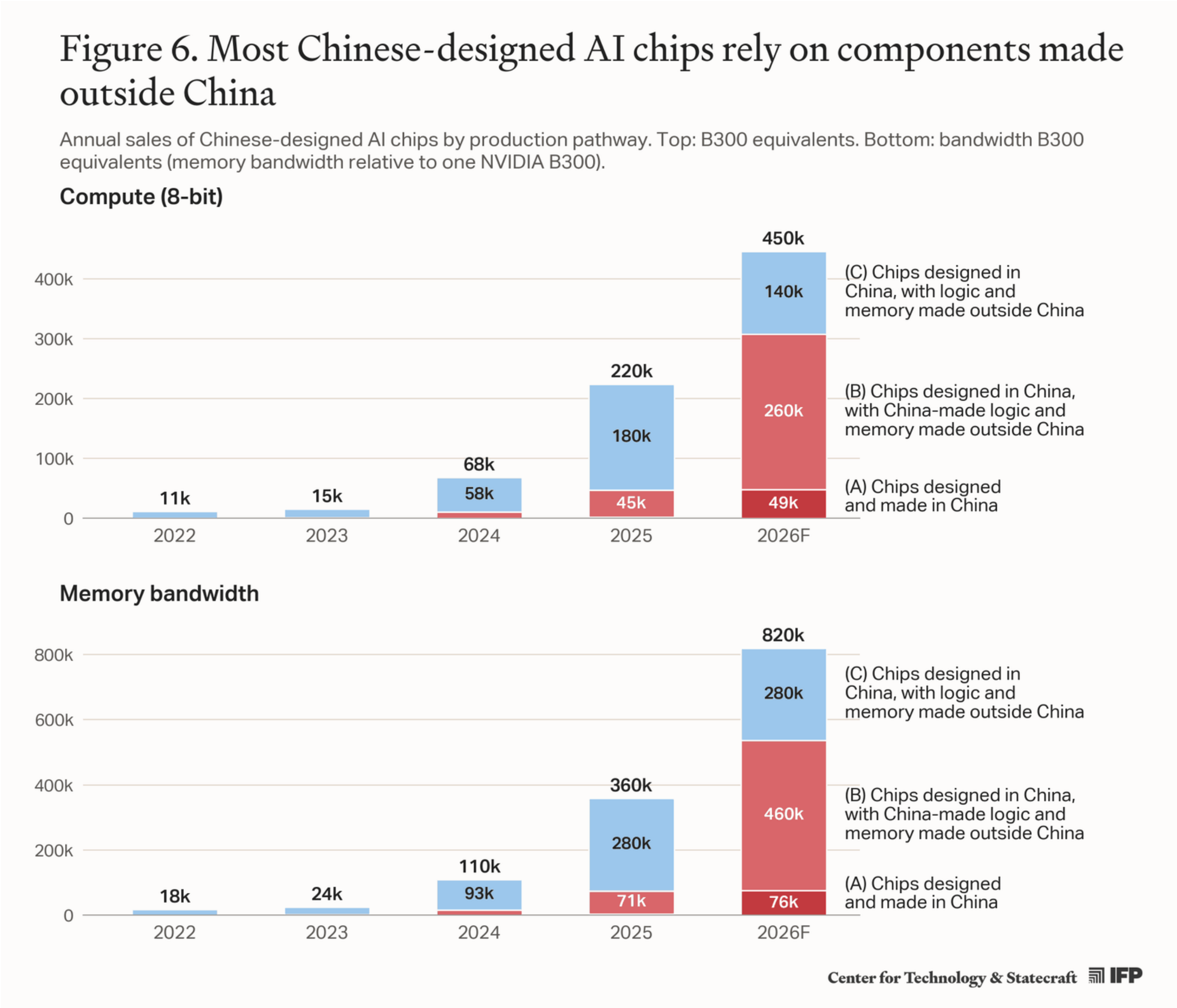

*Figure 6. Annual sales of Chinese-designed AI chips from 2022 to 2026 by production pathway (A to C). Shows 8-bit B300e; the web version can also show memory bandwidth B300e. Source: TrendForce shipment data, scaled up for Chinese designers TrendForce does not cover (Appendix A); the split by pathway is our estimate.*

## Low production has forced Chinese designers to import logic and HBM on a large scale (Pathways B and C)

**Given the low volume and quality of Chinese advanced logic production, Chinese AI chip designers have ordered large quantities of logic dies from foundries outside China, such as TSMC and Samsung.**[32][33] Imported logic dies—in particular one large diversion of 2.9 million Ascend 910B logic dies illegally ordered from TSMC through a Chinese intermediary in 2023 and 2024[23]—have allowed Chinese companies to make a large number of AI chips.[34] Updated US rules in 2025 and 2026 will likely substantially reduce this pathway, although some gaps remain (see Section 6, Pathway C for more).

**Besides limiting China’s logic production, SME controls have also constrained China’s production of HBM.** We estimate China will make only about 1.7 million (1.0–2.7 million) HBM stacks in 2026 compared to more than 100 million in the rest of the world (Appendix B).[24] To compensate for this gap, China has been importing large volumes of HBM. This was most notably the case in fall 2024, when Chinese companies stockpiled about 7 million stacks of HBM after it became clear the US was about to restrict HBM exports to China.[25][29] However, not all HBM we estimate will be installed on Chinese chips by end-2026 can be explained by reported stockpiles, raising the possibility of large-scale illicit HBM imports (for more on potential smuggling and remaining loopholes in HBM exports, see Section 6, Pathways A and B).

Because Chinese chips pair relatively weak logic with large amounts of HBM, much of it stockpiled or possibly diverted, in 2026 the US will have a smaller AI compute production advantage in memory bandwidth than in logic (about 19× rather than 39×; Figure 5).

---

[23] Huawei was able to order these dies despite previous US rules: In 2020, the US cut Huawei off from foundries that use US tools.[35] In October 2022, it required a license for such foundries to make AI chips above a performance threshold for any Chinese customer, and in October 2023 it tightened the threshold.[24][36]

[24] China: about 1.7 million 16 GB stacks made by CXMT and XMC in 2026 (80% interval: 1.0–2.7 million; Appendix B). Rest of the world: US-designed AI chips sold in 2026 will have about 15 million bandwidth B300 equivalents of memory bandwidth (Figure 5). One NVIDIA B300 has eight stacks of HBM3E, so this bandwidth equals that of about 120 million B300-class HBM3E stacks. Most of these stacks also hold more memory (24–36 GB) than China-made 16 GB stacks.

[25] SemiAnalysis estimated in September 2025 that about 13 million foreign HBM stacks had been shipped into China since 2023, about 11 million of them by Samsung before the December 2024 controls took effect, including about 7 million in the month between the controls’ announcement and their enforcement (Appendix B).[29]

# 4. Installed capacity: America and its allies control most of the world’s compute

**America and its allies not only produce but also install the majority of all global compute.**[26] By end-2026, we estimate that 75% of global AI compute (measured in 8-bit B300e, 80% interval: 67–80%) will be in the US, 2.5% in the remaining Five Eyes countries, 5.5% in Europe, and 1.5% in Japan, Korea, and Taiwan. When combining these regions, the US and its allies will have installed a total of about 18 million B300e, which is 85% of the world’s capacity. Meanwhile, China will have installed only about 1.5 million B300e, 6.9% of the world total. However, when considering memory bandwidth rather than compute performance, China will account for 12.7% of global compute capacity—about twice its capacity measured in 8-bit compute (Figure 7). This is due to substantial volumes of HBM imported to China and legal imports of AI chips with low performance but high memory bandwidth, such as NVIDIA’s H20.

[26] To estimate installed compute capacity by region, we allocate total production based on added AI data center capacity between 2023 and 2026 (Appendix A). Our method has three steps. First, for each year we estimate what fraction of global AI chip production went to China, from Chinese domestic production, legal imports, and smuggling. Second, for each of eight regions outside China (the US, Five Eyes countries other than the US, Europe, the Middle East, India, Southeast Asia, Japan/Korea/Taiwan, and Latin America), we estimate the data center IT capacity added each year and the share of it used for AI chips. For Europe in 2024, for example, we estimate 850 MW added (80% interval: 680–1,180 MW), of which about 18% went to AI (80% interval: 7–44%). Third, we take global AI compute production from TrendForce (Appendix A), subtract what went to China, and allocate the rest across the eight regions and an “other” region covering all remaining countries. We use a Monte Carlo model with 1,000,000 draws to propagate the uncertainty in each input through to the results.

## Figure 7. The US and its allies host the large majority of the world’s AI compute

Share of world installed AI compute by region, end of 2026 (projected). Left: B300 equivalents. Right: bandwidth B300 equivalents (memory bandwidth relative to one NVIDIA B300).

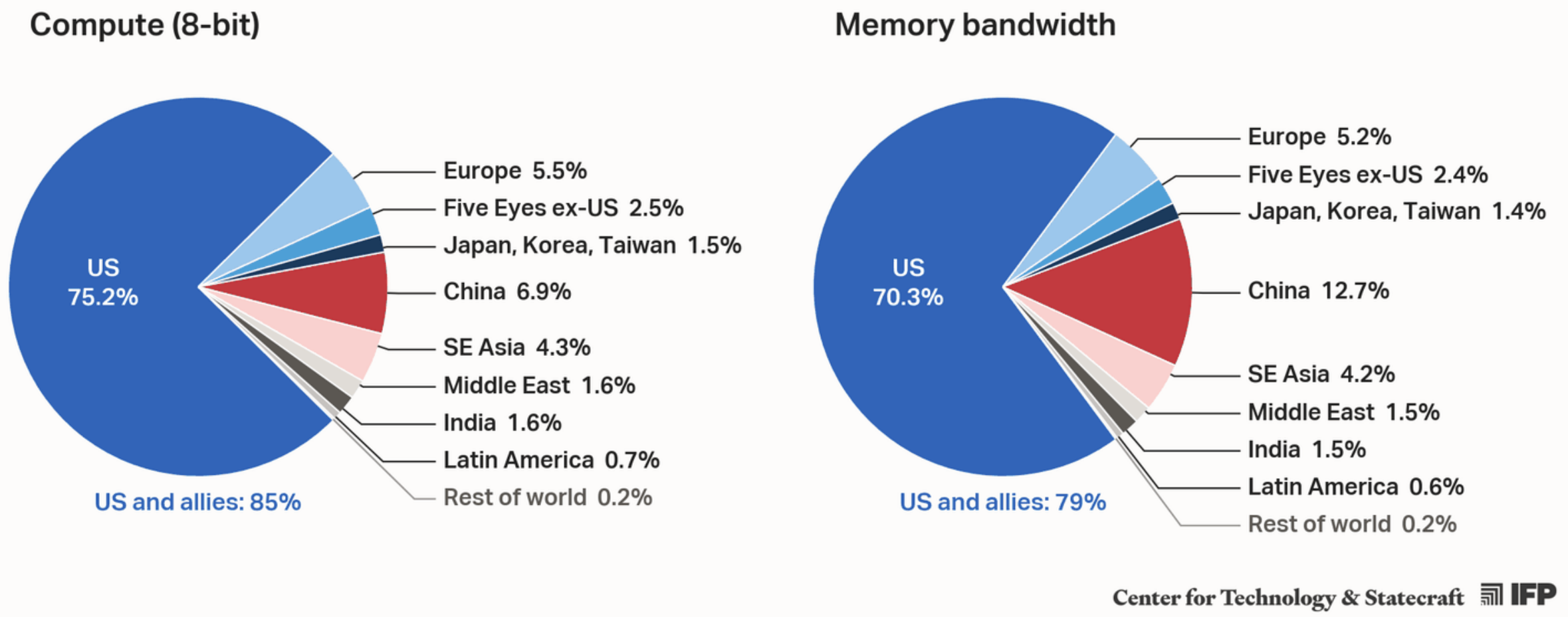

*Figure 7. Shares of the world’s installed AI compute by region at end-2026. Shows 8-bit B300e; the web version can also show memory bandwidth B300e. We group countries into 10 regions. A region is part of US allies if the majority of its AI compute is in NATO members or major non-NATO allies. See Figure 10 for trend over time. Source: our model of installed AI compute (Appendix A).*

**America’s lead in installed capacity is substantially smaller than its lead in production.** Of all AI chips installed by end-2026, the US and its allies will have made about 73× more compute than China, counting chips by where their logic dies were made (Pathways A–B).[27] And counted by designer instead, so that Chinese-designed chips with logic dies made at TSMC or Samsung count for China, the lead is still about 33× (Pathways A–C). Yet the US will have only about 11× (7–17×) more installed AI compute than China.[28] Measured in memory bandwidth, the gap shrinks from about 44× in production to about 5.6× (3.6–8.3×) in installed capacity.[29] The lead is smaller because China imports US AI chips in two ways: legal purchases (Pathway D) and smuggling (Pathway E).

[27] Counting only chips made entirely in China, with Chinese logic and Chinese memory (Pathway A), the lead of the US and its allies is about 610×, or about 410× in memory bandwidth (Appendix A).

[28] Including its allies, the US has about 13× (8–19×) more installed AI compute than China. Ratios are medians of the ratio across model draws, so they differ slightly from the ratio of the medians. Part of the smaller lead also reflects US-designed chips installed outside the US rather than in China: by end-2026, about 3.8 million B300e of AI chips will be installed in countries other than the US and China, more than half of them in US allies (Figure 12).

[29] Including its allies, the gap in memory bandwidth is about 6.4× (4.1–9.3×).

## China has legally imported a large number of US AI chips (Pathway D)

**Because Chinese AI chips lag in both quality and production quantity,**[30] **Chinese AI companies have continually sought to import large quantities of US AI chips.** The US has attempted to limit Chinese companies’ access to advanced AI chips since October 2022, but companies like NVIDIA and AMD have repeatedly designed chips just below control thresholds, allowing China to import large numbers of chips.[31][24] In addition, the US government loosened its licensing policy in 2026 after heavy industry lobbying, allowing some H200 sales to China in exchange for a 25% duty.[37][38][39][40] Due to these gaps, we estimate that by end-2026 Chinese companies will have legally bought:

- 115,000 (97,000–170,000) H800s,
- 1.4 million (0.9–1.9 million) H20s,
- 1.3 million (0.6–2.6 million) RTX chips (which are below export control thresholds[32]), and
- 80,000 (40,000–150,000) licensed H200s.

China also imported smaller quantities of other unrestricted chips. Of these chips, about 280,000 B300e will be installed in China by end-2026, 19% of all compute in the country (Figure 8); chips bought late in 2026 will be installed in 2027. These legal sales occurred despite major AI chip demand from US AI companies.[53]

---

[30] Section 3 documents China’s total compute output, which incorporates both the total number of chips (quantity) and performance per chip (quality). However, Chinese chips lag in quality more than their performance and bandwidth specs imply, because of a less mature software ecosystem.[41]

[31] In October 2022, BIS introduced its first rule controlling AI chip exports to China (after informing NVIDIA and AMD of a license requirement in August 2022), but NVIDIA quickly designed the H800, a chip just below the threshold yet almost equal in performance to its then-flagship H100: the rule controlled a chip only if it exceeded both a compute threshold and a chip-to-chip interconnect bandwidth of 600 GB/s, and the H800 cut only the bandwidth. In October 2023, BIS updated the controls to capture the H800, dropping the bandwidth parameter.[36] NVIDIA then designed the H20, a chip with lower performance but leading memory bandwidth (4 TB/s), making it a top chip for the decode step of AI inference (including commercial inference and inference performed during RL).[42][43] AMD sold a similar chip called the MI308, a cut-down version of its MI300X.[44] Chinese companies bought more than one million H20s in 2024 and 2025: only about 85,000 B300e measured in 8-bit compute, but about 740,000 bandwidth B300e.[45] We estimate that they also bought about 150,000 MI308s (Appendix A). In April 2025, BIS told NVIDIA and AMD that they need a license to sell the H20, the MI308, and other chips with a memory bandwidth above a reported 1.4 TB/s to China.[46][47][48]

[32] RTX chips are NVIDIA graphics cards designed for gaming PCs and workstations; they fall just below the thresholds. However, these chips have previously been reassembled into data center servers and are experiencing major demand from Chinese compute providers, indicating they will likely be installed in data centers to run large-scale AI workloads.[49][50][51] Chinese companies will buy more than 1 million RTX cards in 2026, worth about 95,000 B300e when sold (about two-thirds of them will be installed by end-2026), and have ordered more than 10 million RTX Pro 5500s; NVIDIA plans to make 6 million over the next one to two years.[52][51]

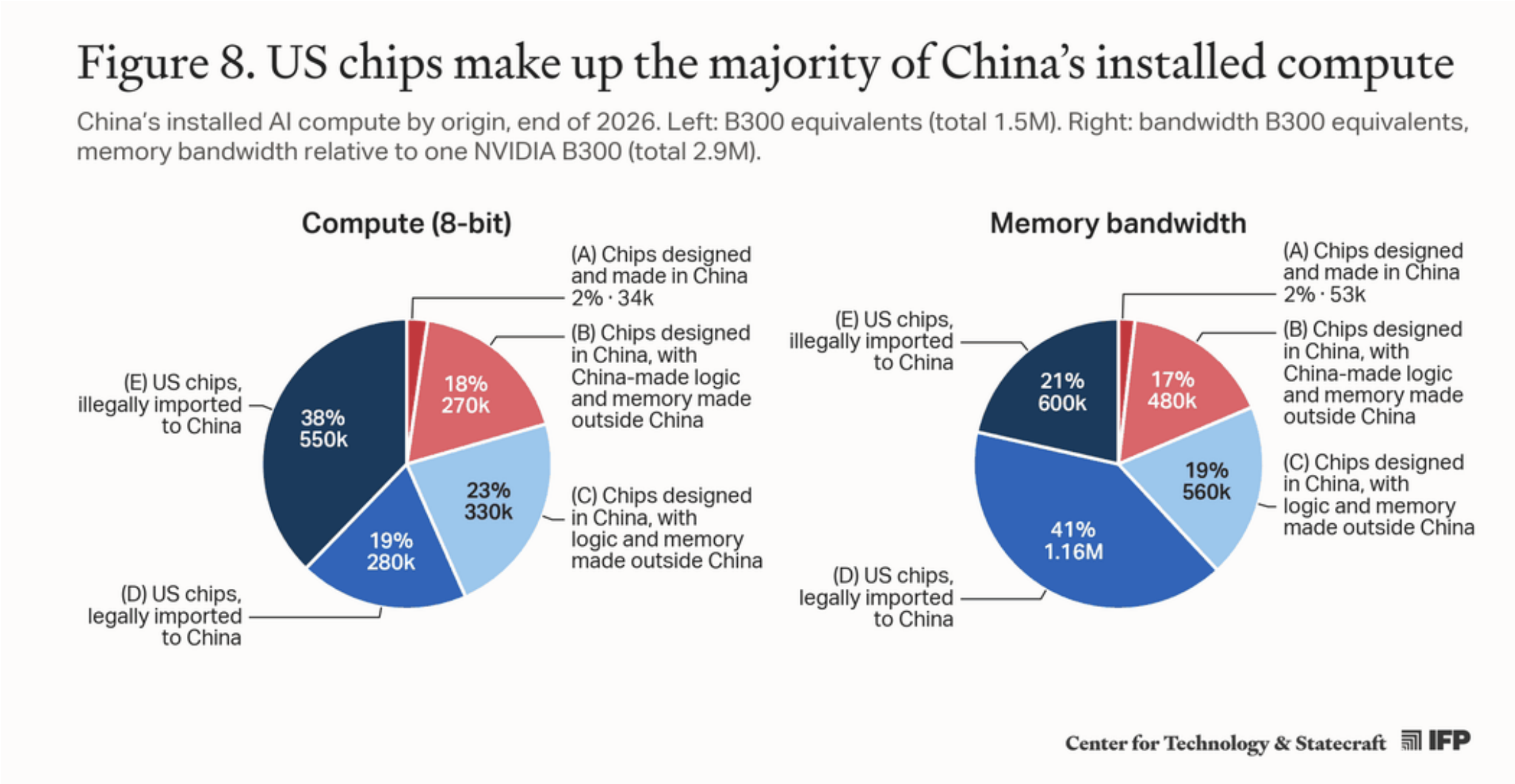

*Figure 8. China’s installed AI compute at end-2026 by pathway (A to E). Shows 8-bit B300e; the web version can also show memory bandwidth B300e. Medians are scaled so the pathways add to China’s total. Source: our model of installed AI compute (Appendix A). The split between Pathways A and B follows Appendix B.*

**China’s large-scale H20 imports have allowed it to reduce the US lead in memory bandwidth.** Because controls in 2023 were based only on a chip’s computational performance and not its memory bandwidth, China was able to massively increase its aggregate memory bandwidth in the years since. As a result, the US lead in installed capacity at end-2026 will be much smaller when measured in memory bandwidth, about 6× against about 11× in compute (Figure 7).

**Although China has imported large numbers of US AI chips legally, its share of global AI chip purchases has declined.** In 2023, legal Chinese imports accounted for about 9% of the AI compute sold worldwide that year. Despite continued imports of substantial volumes, this share will drop to under 1% in 2026 (and in memory bandwidth from 8% to under 2%, after peaking at about 15% in 2024 with H20 sales).[33] This indicates US export controls have effectively reduced China’s legal access to US AI chips, despite loopholes.

## Chinese companies have also smuggled US AI chips at massive scale (Pathway E)

**As US export controls have tightened access to leading AI chips, Chinese companies have increasingly resorted to smuggling them.** We estimate that smuggled chips added about 15,000 B300e to China’s installed compute in 2023 and about 170,000 in 2025, and will add about 240,000 in

[33] Legal sales to China (Table A26 in Appendix A) divided by world AI chip sales in the same year (Table A38 in Appendix A): about 57,000 of about 610,000 B300e (9.4%) in 2023 and about 126,000 of about 18 million B300e (0.7%) in 2026.

2026 (Figure 9), although our estimate for 2026 has a wide 80% interval, from 110,000 to 510,000 B300e.[34] Smuggling has also overtaken legal imports. In 2023, legal imports added more than twice as much compute to China’s installed capacity as smuggled chips (about 41,000 against 15,000 B300e). In 2026, smuggled chips will add about two and a half times as much as legal imports (240,000 against 90,000 B300e). Measured in memory bandwidth, the gap will be smaller. Smuggling will add about 250,000 bandwidth B300e in 2026 against 180,000 from legal imports, because legally sold chips such as NVIDIA’s RTX GPUs have more memory bandwidth per unit of compute.

---

[34] We take the number of data center chips smuggled in 2024 and 2025 from Epoch’s smuggling estimate (about 160,000 and 480,000 H100e, or 63,000 and 190,000 B300e), scale 2024 back to 2023 by H100 supply, and estimate 2026 as twice the first-half arrivals of controlled NVIDIA chips in Epoch’s chip imports data, plus gray-market RTX 5090s.[54][55] On this basis about as many chips arrived in 2026 as in 2025 (about 220,000 B300e), after tripling from 2024 to 2025, because several countries increased scrutiny and NVIDIA drastically reduced its list of approved buyers in Asia.[56] The figures in the text are chips installed in each year, which lag arrivals by about a quarter. As a cross-check, SemiAnalysis has tracked more than 1.5 GW of restricted NVIDIA chips in China, against about 1.2 GW in our central estimate.[57] See Appendix A (Smuggling of US AI chips) for details.

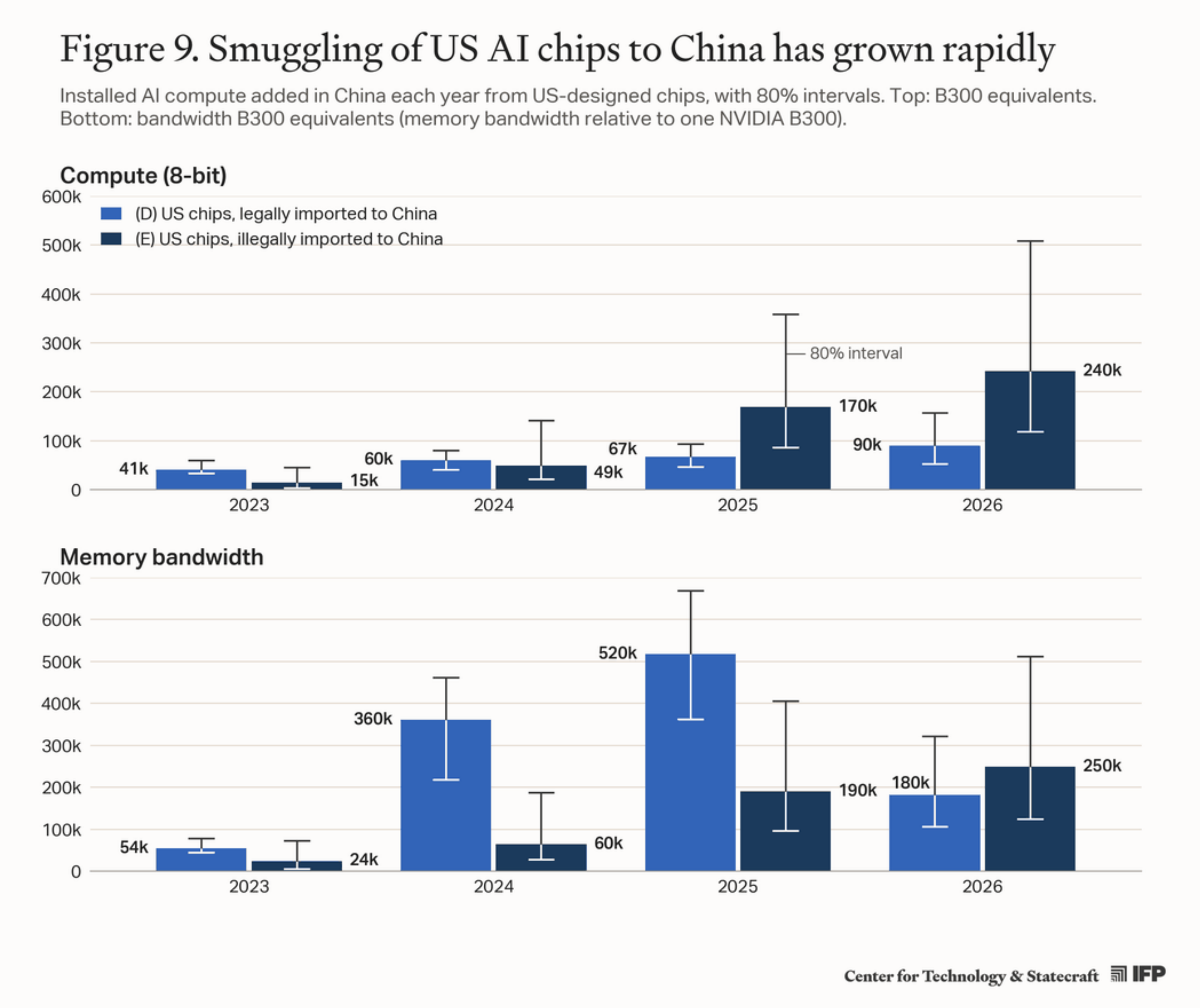

*Figure 9. AI compute added in China each year from 2023 to 2026 from US-designed chips imported legally (pathway D) and illegally (pathway E). Shows 8-bit B300e; the web version can also show memory bandwidth B300e. Bars are medians and whiskers 80% intervals. Source: our model of installed AI compute (Appendix A).*

**Consequently, smuggled chips will make up the largest share of China’s AI compute at end-2026, about 550,000 B300e (230,000–1.06 million), or about 38% of all AI compute installed in China.** About a fifth will be legal imports, and only about 20% will be Chinese-designed chips with Chinese logic (Pathways A and B). Only about 2% of all chips installed in China will use both Chinese logic and Chinese memory (Pathway A) (Figure 8).

## Despite continued legal sales and smuggling, export controls have counterfactually reduced China’s installed capacity

**We estimate China’s share of the world’s AI compute will fall from 16% at end-2023 to about 7% at end-2026 (Figure 10).** Meanwhile, America will increase its share, from 63% at end-2023 to 75% at end-2026 (67%–80%).[35] China’s decrease in global compute share is smaller when considering memory bandwidth. Given large-scale HBM and inference chip imports, China’s share of global compute measured by bandwidth rose from 15% in 2023 to about 19% in 2024 and 18% in 2025, as China imported H20s, and will fall to about 13% in 2026.

**Pre-2022 Chinese AI chip purchases and continued demand indicate China’s share would be far higher without AI chip controls.** To estimate China’s share of global AI compute in a hypothetical world without chip export controls, we can consider what share of global AI chip production Chinese companies bought before the first export controls in October 2022. In 2023, NVIDIA’s CFO said China’s demand for NVIDIA’s AI data center chips had been “within the historical range of 20% to 25% of our data center revenue.” This implies Chinese companies bought roughly one fifth of global AI chip production before export controls.[36] Continued attempts to import US chips to China, including license applications for about 3.4 million H200s and MI325Xs for Chinese companies in 2025 and 2026, indicate that China would likely have sustained a similar share of global AI chip demand, but export controls substantially curtailed its access.[58] China’s 7% share of global compute by end-2026 (13% measured in bandwidth) is a substantial decrease from the roughly 20% share China had before export controls.[37]

[35] Including its allies, the US share will rise from about 75% at end-2023 (64%–82%) to about 85% at end-2026 (79%–88%) (Figure 10).

[36] NVIDIA’s chief financial officer, Colette Kress, gave the 20% to 25% range on the company’s earnings call of August 23, 2023 (NVIDIA, earnings call for the second quarter of fiscal 2024).[59] For comparison, customers billed in China (including Hong Kong) accounted for 24% of NVIDIA’s total revenue in fiscal year 2019 ($2.8 billion of $11.7 billion), 25% in fiscal 2020 ($2.7 billion of $10.9 billion), and 23% in fiscal 2021 ($3.9 billion of $16.7 billion) (all three: NVIDIA, 10-K for fiscal 2021), and 26% in fiscal 2022 ($7.1 billion of $26.9 billion) (NVIDIA, 10-K for fiscal 2023).[60][61] NVIDIA’s fiscal years end in late January of the named year. NVIDIA reports revenue by the customer’s billing address, which does not always match where chips are installed, and these figures include gaming chips. NVIDIA first reported China’s share of its data center revenue for fiscal 2023 (February 2022 to January 2023), at 19%, which fell to 14% in fiscal 2024 after the October 2022 and October 2023 controls (NVIDIA, 10-K for fiscal 2024).[62] NVIDIA held 80.6% of global revenue from AI processors for cloud and data centers in 2020 (Omdia).[63]

[37] In 2022, NVIDIA, AMD and Intel made about 71% of the world’s new AI compute and Chinese designers about 4% (our estimates from TrendForce company-level shipments; Appendix A). We count all chips by Chinese designers as going to China and assume China took 22.5% of the rest, the midpoint of the 20–25% of data center revenue NVIDIA reported from China.[59] This gives $4\% + 22.5\% \times 71\% \approx 20\%$. Other chips, mainly Google’s TPUs, stayed outside China.

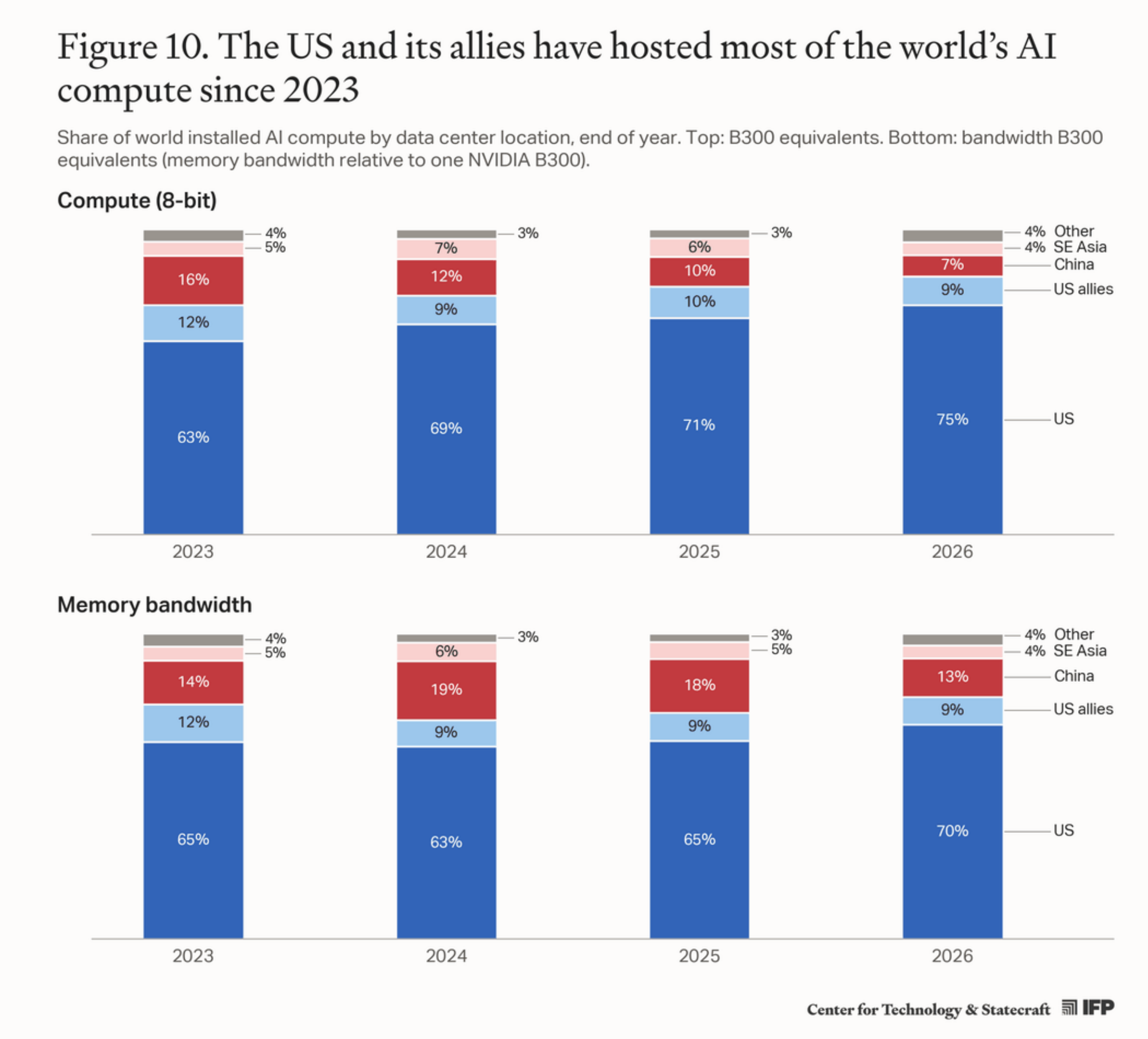

*Figure 10. Share of the world’s installed AI compute by region at the end of each year from 2023 to 2026. Shows 8-bit B300e; the web version can also show memory bandwidth B300e. Source: our model of installed AI compute (Appendix A).*

**Southeast Asia has become a major region for global AI compute, likely because Chinese companies are running AI workloads in the region.** When US export controls started in October 2022, Southeast Asia’s data center market was small and concentrated in Singapore,[38] but the region experienced a boom in 2023 and has maintained a substantial share of global AI compute since. By end-2026, we estimate Southeast Asia will likely have more than 4 GW of data center capacity and host about 4.3% of global compute, in both 8-bit performance and memory bandwidth. Singapore alone had about 0.9 GW at end-2022, and we estimate the region added about 3.2 GW in 2023–2026 (Appendix A). Much of the region’s capacity has served Chinese companies through remote access, though new remote access controls in November 2026 reduce some of that access, as we discuss in the next section.

---

[38] Cushman & Wakefield put Singapore’s operational data center capacity at about 917 MW in mid-2023; the market grew slowly in 2023, so it had about 0.9 GW at end-2022.[64]

# 5. Use: American AI companies access far more compute than their Chinese counterparts

America leads in total compute access, both on the national level and when comparing leading US companies to leading Chinese companies.

## Leading US companies have access to far more compute than their Chinese competitors

**US AI developers enjoy a wide compute lead over their Chinese competitors.** By end-2026, we estimate OpenAI and Anthropic will each have access to about 1.8 million B300e of compute. Meanwhile, ByteDance’s Seed team, China’s best-resourced AI developer, will likely have access to about a fifth as much compute, about 350,000 B300e (80% interval: 180,000–690,000).[39] Smaller Chinese developers like DeepSeek and Moonshot will have access to less than 50,000 B300e of compute each. On average, the five leading US AI companies will have about 10× (80% interval: 6–18×) more compute than the five leading Chinese AI teams (Figure 11). This lead will be less substantial in memory bandwidth, where US AI developers will lead by only about 6.2× (80% interval: 3.6–10.5×) in 2026.

[39] We estimate the compute owned or rented by each of the seven leading Chinese AI developers (ByteDance, Alibaba, Tencent, DeepSeek, Moonshot, Zhipu, and MiniMax), in China or abroad, at end-2026. For chips they own in China, we assign each developer a share of China’s national chip stocks from our installed capacity model (Appendix A), based on order and delivery reports. For rented compute, we derive estimates from reported spending, cloud contracts, and data center capacity outside China. For ByteDance, Alibaba, and Tencent, we also estimate the share of compute their frontier AI teams use (see Appendix C). Estimates for US companies are in Appendix D.

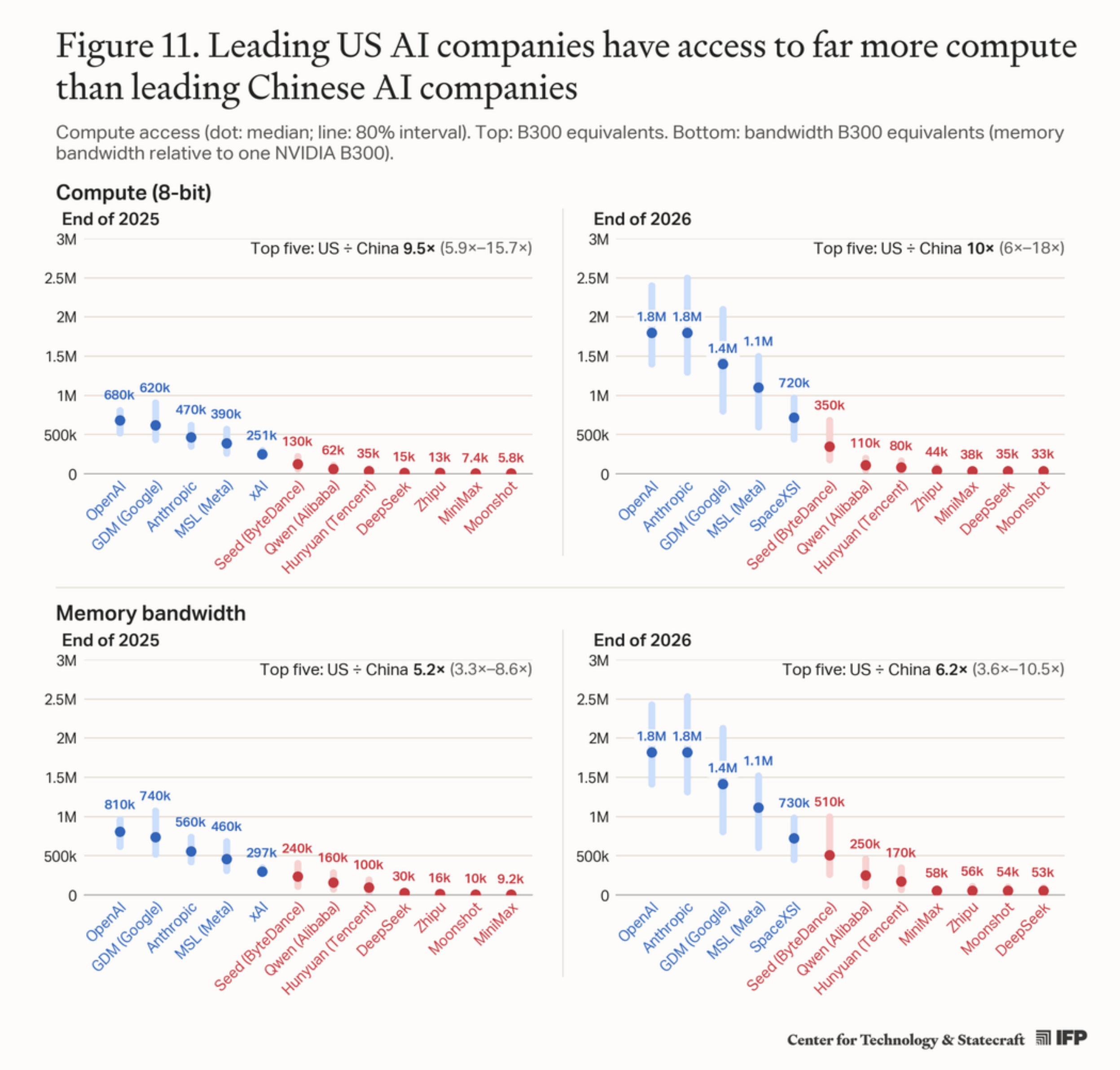

*Figure 11. Compute access of the leading US and Chinese AI companies at end-2026 with 80% intervals (end-2025 values are in the data table). Shows 8-bit B300e; the web version can also show memory bandwidth B300e. Note: Comparisons between US companies in memory bandwidth B300e are not meaningful, because the memory bandwidth estimates are simple conversions from 8-bit B300e using the same factor for all chips, when in fact average chip bandwidth may differ substantially across US companies. Source: our estimates of company compute access (Appendix D, Appendix C).*

## Chinese AI companies would have far less compute without large-scale remote access to US AI chips

**Chinese AI companies substantially rely on remote access to US AI chips to compensate for the low quantity and quality of China’s installed AI chips.** As discussed in Section 4, China’s total

installed compute will be only about 1.5 million B300e—less than the compute of either of the two leading US AI companies, OpenAI and Anthropic (about 1.8 million B300e each). In addition, chips installed in China are much less performant than chips installed in countries with unrestricted access to US AI chips. About 44% of China’s installed AI compute will come from lower-performance chips with less than a quarter of an NVIDIA B300’s compute, compared with about 4% in the rest of the world.[40] Chinese AI companies have struggled to train large models on these lower-performance chips and have often relied on NVIDIA chips for their largest training runs, using domestic chips mainly for inference.[65][66][67][68] Quantity and quality issues reinforce each other, leading Chinese companies to seek access to large amounts of advanced AI chips outside China. In 2026, we estimate Chinese companies will access a total of about 670,000 B300e (80% interval: 340,000–1.04 million) outside China, about a third of China’s total compute.[41]

**Some Chinese companies will rent more than half of their total compute outside China.** We estimate that ByteDance will rent about 400,000 B300e (170,000–940,000) outside China, primarily in Southeast Asia. That will be more than half of ByteDance’s total compute access of about 640,000 B300e. Other Chinese companies have also substantially increased the amount of compute rented outside China (Appendix C), and forensic analysis suggests that DeepSeek, Moonshot, and MiniMax each trained models in 2026 on NVIDIA’s Blackwell chips, which are banned for export to China.[42][67]

**BIS’s November 2026 rule on remote access will only partially restrict Chinese remote access.** In November 2026, BIS issued a new rule that, among other changes, requires a license for data centers outside the US that provide more than 12 million TPP of compute to Chinese companies (about 200–300 B300e, depending on the chip).[43][1] The rule is in effect immediately for new exports and new remote access, and gives data centers that already served Chinese companies on November 19 until February 17, 2027, to obtain BIS authorization (Appendix F). We estimate the rule will put only about half of current Chinese remote access at risk, about 330,000 B300e (150,000–540,000; Appendix F). We think only some of China’s rentals are at risk because a substantial share of affected data centers, accounting for about 35% of the compute Chinese companies rent outside China, is owned by China-linked operators and is unlikely to comply with US rules. Additionally, we estimate about 13% of Chinese remote access will be in US data centers, which are not covered by the new rule (Section 6, Pathway F). Chinese companies may also keep a substantial share of their remotely accessed capacity because the US government may grant licenses to some large providers.

---

[40] Shares are from our model of installed AI compute, split by each chip’s compute (Appendix A). A B300e spread across many weaker chips is less useful than the same compute on a few leading chips, because more chips have to be connected for each training or inference job. For example, SemiAnalysis estimated in April 2025 that Huawei’s CloudMatrix 384 system uses about five times as many chips as NVIDIA’s GB200 NVL72, 384 Ascend 910Cs against 72 GPUs, and needs about four times the power and 6,912 optical transceivers to connect them.[34] Chinese chips also have a less mature software ecosystem.[41]

[41] To estimate China’s total remote access, we estimate what share of the compute installed in each of the 10 regions modeled in our installed compute model (Appendix A) is accessed by Chinese companies. We base each share on the reported tenants, rentals, and data center projects in the region: Chinese companies use about 60% of Southeast Asia’s compute (30–75%), where ByteDance and Alibaba are the largest data center clients; about 5% of the compute in Japan, Korea, and Taiwan; and between 0.1% and 3% in the other regions outside China. We estimate the shares of US, allied, and other companies in the same way, so that the shares add up to 100% in each region. This gives about 670,000 B300e accessed by Chinese companies outside China at end-2026, up from about 270,000 (130,000–440,000) at end-2025. Named deals account for about 160,000 of the roughly 520,000 B300e Chinese companies use in Southeast Asia, mainly ByteDance’s rentals from Oracle in Singapore, Johor, and Batam (about 100,000) and from Aolani in Malaysia (about 25,000), and GPUs Alibaba rents from Megaspeed in Malaysia (about 19,000).[17][69][70] Meanwhile, there are only limited reports of non-Chinese companies using substantial capacity in Southeast Asia. We thus estimate substantially more Chinese rental activity than the named deals alone. The full methodology is in Appendix E.

[42] DePue’s analysis provides evidence that some parts of training likely used Blackwell chips.[67] The Blackwells could have either been legally rented abroad or smuggled into China.

[43] The rule sets its threshold in total processing performance (TPP): a chip’s operations per second multiplied by the bit length of the number format, in the format that gives the highest value. B300e instead count a chip’s 8-bit performance:

## Because of remote access, America’s lead in total compute access is smaller than its lead in installed capacity

**Because of gaps in export controls, America loses parts of its compute advantage at every layer, from production to installed capacity to compute use.** In 2026 the US and its allies will produce 73× more AI compute than China[44], but the US will install only 11× more than China. America’s lead will shrink again at the use layer, where we estimate all US entities will use only about 8× more compute than all Chinese entities. Current export control gaps could let China narrow the US lead further. Because US data centers are not covered by remote access restrictions as of December 2026, Chinese companies could rapidly increase the amount of compute they rent from US-based data centers.[45] The next section analyzes options to preserve the US compute advantage across AI chip production, installed capacity, and use.

---

FP8, or INT8 if the chip does not support FP8 (FP16 if it supports neither). NVIDIA’s B300 is three times as fast in 4-bit formats as in 8-bit (15,000 against 5,000 TFLOP/s), so its TPP is set by 4-bit: 15,000 × 4 = 60,000, and 12 million TPP corresponds to 200 B300e. Most other chips are at most twice as fast in 4-bit as in 8-bit or do not support 4-bit formats, so their TPP is their 8-bit performance times 8: 40,000 per B300e, and 12 million TPP corresponds to 300 B300e.

[44] Counting chips installed by end-2026 to make comparison to installed capacity accurate. Chips count as produced in the country where their logic dies were made.

[45] This may already be feasible for large companies like ByteDance, Tencent, and Alibaba. However, smaller companies like DeepSeek, MiniMax, Moonshot, and Zhipu may lack the funding to substantially increase their remote access.[71]

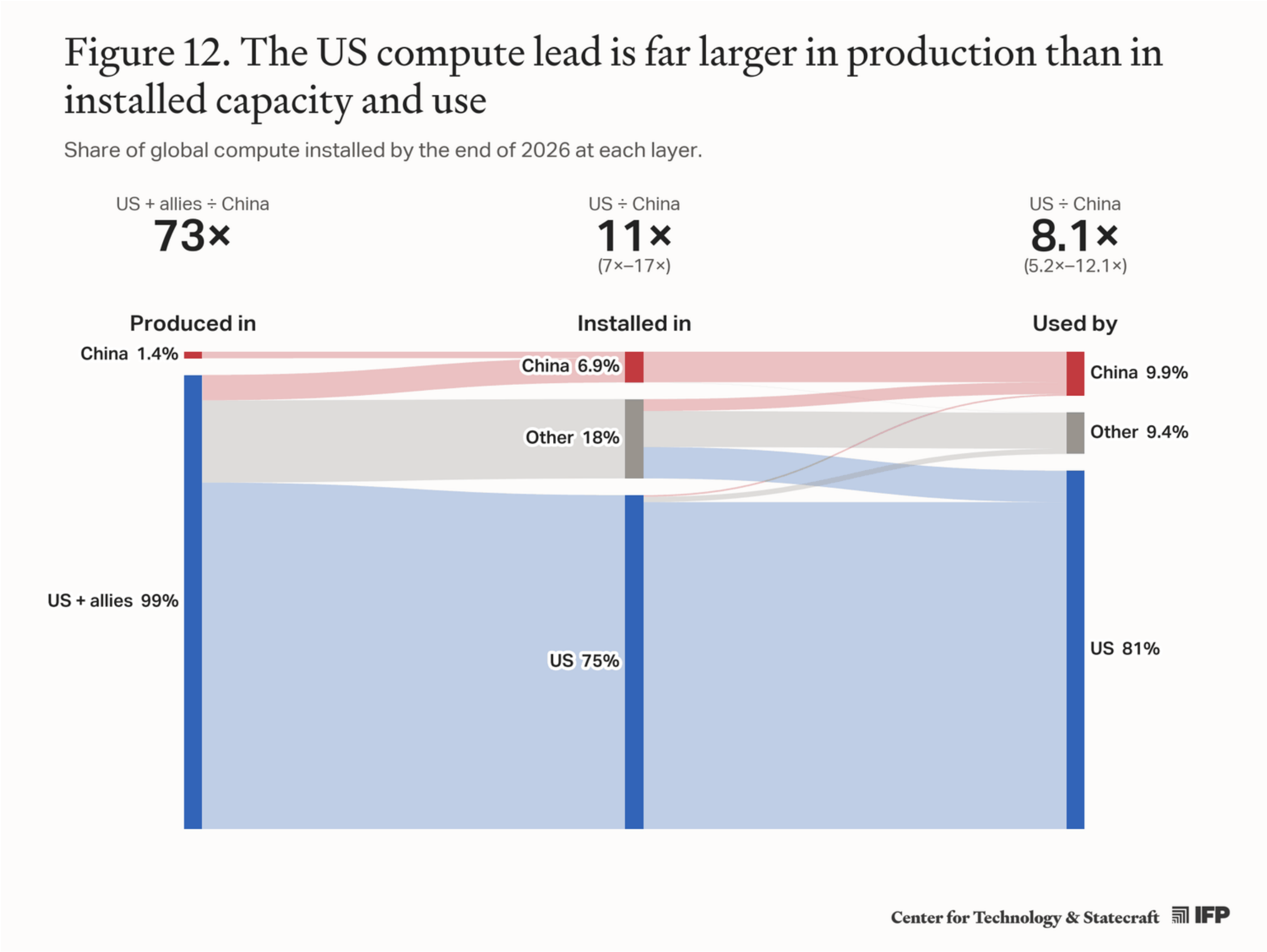

*Figure 12. Global compute distribution across three layers: Production (by country where logic dies were made, i.e., only Pathways A–B); Installed capacity (by data center location); and Use (by location of company headquarters for the company using the chips). Source: our model of installed AI compute (Appendix A, Table A36; Appendix B) and our estimates of compute use by region (Appendix E).*

# 6. Policy options to strengthen the US AI compute advantage

**This section outlines US policy actions to further strengthen the US compute lead—**in chip production, installed capacity, and use**—**by reducing China’s[46] access across the six pathways discussed in Sections 2–5 (Figure 4). In Figure 13 and Table 2, we project how the US lead will change by 2030 across three scenarios (see Appendix G for the methodology):

- **No new controls**, where the US pursues no additional export controls beyond the November 2026 remote access rule.[1] This approach would cause all advantages to erode over time, substantially reducing the production advantage from 73× at end-2026 to 17× at end-2030, with drops in installed and used compute as well.
- **Targeted controls**, where the US pursues a set of high-priority actions that would help maintain a strong production advantage while moderately strengthening installed compute and use advantages into 2030. These policy actions would principally close loopholes, rather than dramatically expand the control regime. They are a subset of the options in this section, as identified in Table 2.
- **Comprehensive controls**, which include all of the targeted controls, plus significant expansions of the control regime and several supplementary actions to close control gaps. By 2030, these controls would dramatically expand the US production advantage to 260×, the installation advantage to 73×, and the use advantage to 71×. These controls cover all of the options in this section, as identified in Table 2.

[46] In this section, all mentions of existing or proposed controls for exports to China should be interpreted as applicable to Country Group D:5 and Macau, thus collectively covering 22 arms-embargoed countries. BIS applies the same semiconductor export control policy to these 22 countries and Macau.

## Figure 13. Comprehensive controls would widen every US lead over China by 2030; with no new controls the leads level off or narrow

US compute as a multiple of China's at year-end. Lines are medians; shaded bands are 80% intervals. Log scale.

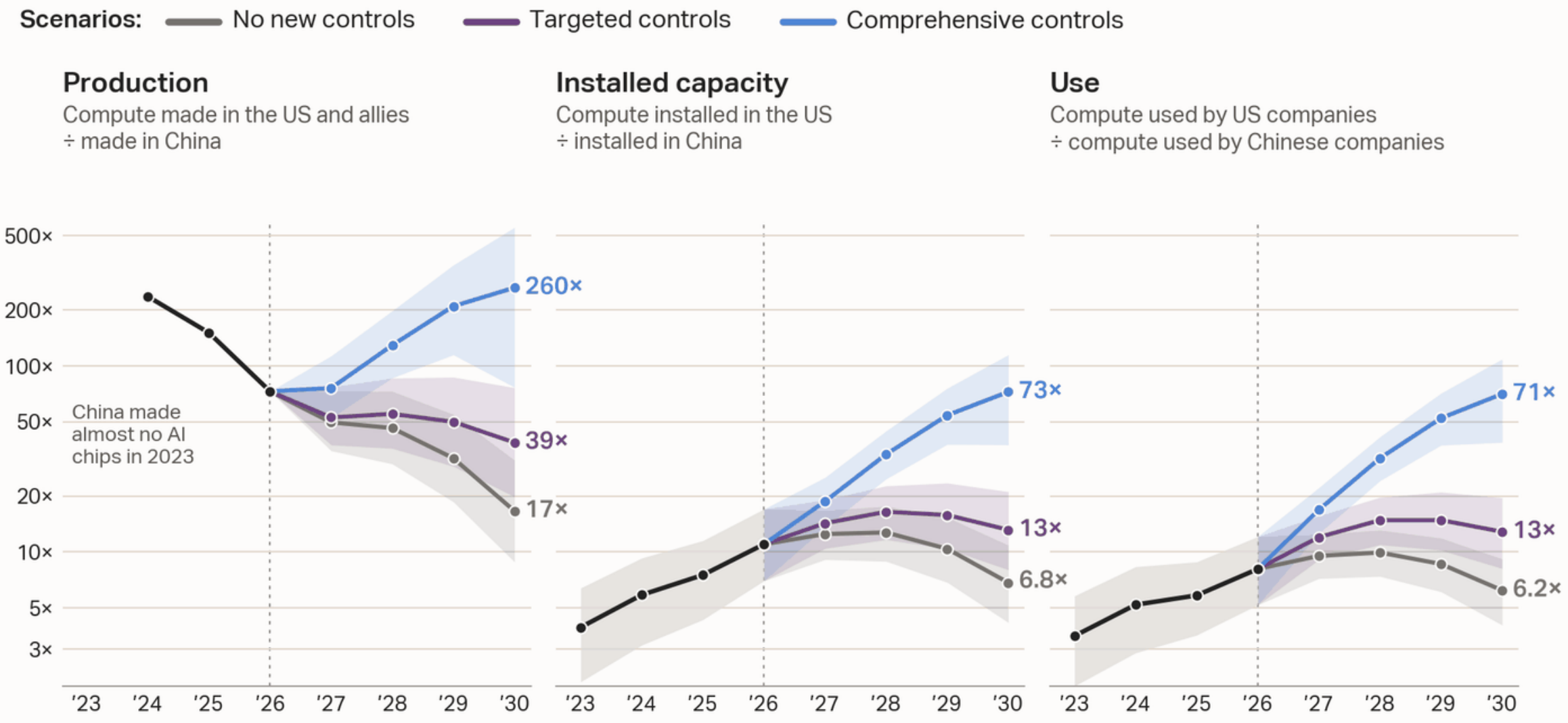

Estimates up to 2026: CTS estimates of AI compute by where chips are made, by where they are installed, and by who uses them (end-2026 is itself a projection). Projections: central estimates of the scenario model in Appendix G. Production counts chips installed by each year-end; Chinese-designed chips made at foreign foundries count outside China, and the estimates up to 2026 have no interval. Installed capacity counts the US alone; with its allies the end-2026 lead is 13×.

Center for Technology & Statecraft IFP

## Table 2: Controls on China’s six pathways to AI compute and their impact by 2030

| Pathway | Current controls | Options<br>* included in targeted controls | End-2026: 8-bit B300e (MemBW B300e) | End-2030, by implementation of new controls: 8-bit B300e (MemBW B300e) | | |
|---|---|---|---|---|---|---|
| | | | | **None** | **Targeted** | **Comprehensive** |
| **A. Domestic chipmaking of logic and memory** | • About 40 chokepoints restricted China-wide by US and allies, including EUV and most advanced DUVi, but other advanced DUVi still licensed to some fabs in China<br>• All US tools and servicing banned to advanced fabs, but more limited allied advanced fab controls | 1. Ban all DUVi exports China-wide; ban DUVi spare parts and irreplaceable servicing at advanced fabs*<br>2. Add controls on all allied tools and servicing at advanced fabs as with US tools<br>3. Restrict additional chokepoints China-wide | **34k**<br>(53k) | **22M**<br>(29M) | **10M**<br>(12M) | **1.6M**<br>(2.3M) |
| **B. Chinese fabs, imported HBM** | • HBM banned to China<br>• HBM smuggling continues | 4. Only sell HBM to approved buyers*<br>5. Control devices containing HBM | **270k**<br>(480k) | | | |
| **C. Foreign foundry for logic and memory** | • All ≤16/14nm chips require license for Chinese designers<br>• Unapproved designers capped at 30bn transistors (rises to 40bn by 2029 if no HBM) | 6. Require designers to certify no Chinese backing*<br>7. Cut unapproved cap to 5bn transistors; phone-chip safe harbor | **330k**<br>(560k) | **590k**<br>(1.2M) | **480k**<br>(900k) | **410k**<br>(740k) |
| **D. Legal sales of US chips** | • Top AI chips (e.g., Blackwell data center GPUs) banned<br>• NVIDIA H20 and H200 licensed<br>• Moderately powerful gaming and workstation GPUs uncontrolled | 8. Do not license, and fully control, data center AI chips (e.g., H20s and H200s)*<br>9. Tighten controls on non-data-center chips | **280k**<br>(1.16M) | **4.3M**<br>(7M) | **4.2M**<br>(7M) | **410k**<br>(1.4M) |
| **E. Smuggling of US chips** | • Controls only apply to 50 countries, including arms-embargoed countries and diversion hubs in the Middle East, Central Asia, Southeast Asia, and Brazil<br>• Exports outside these countries do not require license or notification, except to China-HQ entities | 10. Prevent Chinese entities from obtaining AI chips in the US*<br>11. Require location verification*<br>12. Reward whistleblowers<br>13. Verify buyer capacity<br>14. Empower auditors<br>15. Require export licenses or notification globally | **550k**<br>(600k) | **10M**<br>(8M) | **5.4M**<br>(4.8M) | **1.3M**<br>(1.3M) |
| **F. Remote access to US chips** | • Data centers abroad need a license to give China-HQ entities more than 200–300 B300e of compute<br>• Compute in the US, and non-China-HQ entities in China not covered | 16. Cover compute in the US, H20s, and all customers in China*<br>17. Close gaps in managed services and recommenders | **670k**<br>(690k) | **7.8M**<br>(6.5M) | **2.6M**<br>(2.2M) | **450k**<br>(460k) |
| **A–F. China, compute use (Pathways A–F)** | | | **2.1M**<br>(3.5M) | **45M**<br>(52M) | **23M**<br>(27M) | **4.2M**<br>(6.2M) |
| **A–B. US advantage, production: chips made outside China ÷ chips made in China (Pathways A–B)** | | | **73×**<br>(44×) | **17×**<br>(10×) | **39×**<br>(25×) | **260×**<br>(130×) |
| **A–E: US advantage, installed: US ÷ China (Pathways A–E)** | | | **11×**<br>(5.6×) | **6.8×**<br>(4.3×) | **13×**<br>(8.4×) | **73×**<br>(36×) |
| **A–F: US advantage, use: US ÷ Chinese companies (Pathways A–F)** | | | **8.1×**<br>(4.9×) | **6.2×**<br>(4.1×) | **13×**<br>(8.4×) | **71×**<br>(37×) |

**While controls across the entire stack are necessary to sustain and extend the US AI compute use advantage, controls on upstream layers of the stack are a precondition for effective controls at downstream layers.** That is, the effectiveness of controls on chip sales (Pathways D–E) will be limited if Chinese chipmaking (Pathways A–C) is not restricted. Similarly, controls on remote access (Pathway F) will be ineffective if China can still manufacture AI chips domestically, import US AI chips legally, or smuggle in US AI chips (Pathways A–E).

**Extending America’s compute advantage will increase its lead in AI model capabilities over China.** Because of large-scale adversarial distillation and long-standing trends in compute efficiency, Chinese companies have improved their AI capabilities at a similar pace as US companies, just with a delay of roughly seven months on average since 2024.[72][73][74][17] A larger gap in AI compute access could substantially increase the delay between American AI companies first achieving a given capability and Chinese AI companies achieving the same capability level. The capability lead would be strongest if new controls were paired with protections against adversarial distillation and IP theft.[17][75] Future CTS research will cover how differing access to compute and other inputs affect US and Chinese AI capabilities.

**Policymakers should also weigh the impacts of the following export control options on US-China stability.** It is beyond the scope of this paper to do a full cost-benefit analysis of every option presented. Downsides could include a deterioration of the US-China diplomatic and trade relationship. Upsides could include strengthening US diplomatic leverage and deterrence.

## Pathways A and B: Limit Chinese access to chipmaking equipment and foreign high-bandwidth memory

### Status quo

**Existing controls.** The United States, together with the Netherlands and Japan, has implemented a set of SME and HBM controls, some China-wide, and stricter controls specific to fabs of concern.

- **China-wide SME controls.** The three countries restrict, to all of China, exports of about 40 categories of SME and related chipmaking items.[47] These controls include EUV tools and some of the DUVi tools needed for the most advanced AI chips. EUV tools are needed to make AI chips at the 5nm node and better (such as the NVIDIA Rubins and Blackwells) in volume and at competitive cost, while DUVi tools are needed for 14–7nm. Huawei’s Ascend AI chips are made on the 7nm node.
- **End-user SME controls.** The United States also restricts all US items and US-person support (including tool servicing) for advanced Chinese fabs. Some controls on allied SME apply to these advanced fabs.

[47] These are listed in ECCN paragraphs 3B001.a.4, c, d, f.1, f.5, f.6, k to n, p.2, p.4, r, 3B002.c, 3D992, or 3E992.[76]

- **China-wide HBM controls.** The United States has also restricted exports of HBM2—the generation of HBM launched in 2016—and more advanced HBM to China since December 2024.[48][77] The US, by applying the foreign-produced direct product rule (FDPR), applies the HBM controls to allied producers as well. DDR memory, which is less performant but widely available, is not export controlled.

**Gaps.**

- **Gaps in China-wide SME controls:** First, some advanced DUVi tools are still permitted for export to at least some end-users in China, despite being capable of producing China’s most advanced AI chips.[49]
- **Gaps in end-user SME controls:** Second, rules on US items and support to advanced fabs are far more restrictive than comparable rules applicable to allied items and support.[50] Third, China-wide controls on additional chokepoints could further slow China’s chipmaking.
- **HBM diversion.** Chinese firms stockpiled HBM before the controls took effect.[79] Despite a push to manufacture HBM domestically, Chinese firms will make only 1% as much HBM as US and allied HBM manufacturers in 2026.[80] Given limited domestic capacity, Chinese firms potentially continue to rely on smuggled HBM (see Appendix B). Chinese companies can also still legally import devices that contain HBM as long as they do not fall under other thresholds, potentially allowing diversion schemes where HBM is installed on cheap chips and removed once in China.

### Option 1: Ban all exports of DUVi to China, and ban spare parts and irreplaceable servicing support of DUVi tools at advanced Chinese fabs

**Controls:** As recommended in CTS’s DUVi report, the United States could negotiate with allies or exercise its executive branch authorities, such as the FDPR, to bar new exports of DUVi tools still permitted to China—especially the ASML NXT:1980i—and bar spare parts replacement and irreplaceable servicing support of DUVi tools at advanced Chinese fabs.[51] The MATCH Act, a bipartisan, bicameral bill being considered in Congress, would mandate implementation of a DUVi export ban, either through diplomacy or US authorities.[81]

**Rationale**: Controls on new exports of all DUVi tools would be the single most effective new SME export control for constraining China’s AI chipmaking in the long term, potentially limiting China’s AI chip lithography capacity by more than 70% in 2035, relative to the counterfactual.[52] Stronger controls on spare parts (and any irreplaceable servicing) could also have an impact in the near term by degrading existing capacity or lowering yields.

---

[48] HBM1 is uncontrolled but no longer produced.

[49] As of December 2026, Huawei’s Ascend chips are China’s most advanced AI chips. The DUVi tools permitted for export are capable of producing these chips.

[50] For more details on existing DUVi controls and the controls described below in Option 1, see CTS’s report on DUVi lithography. For more details on existing controls and controls described below in Options 1–3, see the House Select Committee on China’s report on SME exports to China.[78]

[51] Irreplaceable technical support would involve new transfers of technical knowledge that are not already known by local engineers, including those that could be rehired by Chinese fabs from US and allied suppliers.

All Chinese AI chip production—including production of 7nm logic dies and HBM2—requires and relies on DUVi tools from the Netherlands and Japan, while older, uncontrolled “dry” DUV tools can support China’s legacy production. China is unlikely to make commercially useful DUVi tools at scale before the mid-2030s, making DUVi the most durable SME chokepoint after EUV.

## Option 2: Restrict exports of all allied tools and servicing at advanced fabs, consistent with how controls apply to US tools and servicing

**Controls:** The United States could negotiate with allies or exercise its executive branch authorities to restrict exports of all allied tools and servicing at advanced Chinese fabs, consistent with how US controls already apply to US tools and servicing.[53][78] The MATCH Act would mandate implementation of these controls, either through diplomacy or US authorities.[81]

**Rationale:** China’s advanced fabs rely on allied tools, parts, and servicing well beyond DUVi, e.g., for etch, deposition, and metrology, as there are few tools made exclusively by US suppliers.[83] Without servicing and replacement parts, existing tools could degrade, reducing yields and throughput, though the magnitude of the effect is uncertain.

## Option 3: Restrict additional chokepoint tools China-wide

**Controls:** The United States could negotiate with allies or exercise its own legal authorities to restrict additional chokepoint tools to all of China beyond DUVi and the roughly 40 that are restricted China-wide. These can include:

[52] The near-term impacts of additional DUVi tool export restrictions are more limited because China can scale up some production with installed lithography capacity: China’s AI chipmaking by end-2026—which will be able to produce about 310,000 8-bit B300e a year—will fall short of installed lithography capacity, which could support 1.6–2.0 million 8-bit B300e a year. The latter value is derived from Table 45 of CTS’s DUVi report, which finds that if China moved its installed DUVi tools to AI chips in the same proportion as the US ecosystem allocates its own, they would support about 5 million H100 equivalents (H100e) in 2026 (2–8 million). The report counts each chip as an Ascend 910C which is 0.76 H100e, i.e., 6.6 million Ascends. This paper’s 8-bit convention rates an Ascend 910C the same way, which makes it 0.30 B300e, for a total of 2.0 million B300e. Chips with the Ascend 950’s compute per $mm^2$ on dies of the 910C’s size would be 0.25 B300e each, or 1.6 million B300e in total. Appendix G converts the DUVi report’s bounds for 2028–2030 in the same way, at 0.35, 0.49, and 0.95 B300e per chip. The 70% figure for 2035 follows from Table 45 of the same report: at the baseline allocation, China’s lithography supports about 107 million H100e of AI chips with imports continuing at the “robust” pace vs. about 31 million with imports banned from 2027.

[53] Unlike the United States, the Netherlands and Japan do not control specific end-users: their controls are nationwide with case-by-case licensing, and cover only a subset of the tools that US controls restrict at advanced fabs. They also restrict servicing more narrowly. Dutch controls exempt the minimum support needed to keep a legally exported tool running, and Japanese controls leave nearly all hands-on maintenance uncontrolled (see Section 4 of CTS’s DUVi report). If allies do not act, the United States can apply its foreign direct product rule to allied tools, by removing the carve-out it now gives the Netherlands and Japan, and require licenses for spare parts and servicing technology subject to US jurisdiction; and use General Prohibition 10 to bar spare parts and servicing (see Section 8 of CTS’s DUVi report).[82]

1. **HBM production tools**. They include packaging tools, such as thermocompression bonding (TCB) tools and hybrid bonders, which export controls do not restrict today.[54][84] They also include high-aspect ratio (HAR) etch tools, which are critical for the production of HBM dies.[55] Some, but not all, HAR etch tools are already covered in ECCN 3B993 described below and therefore restricted to advanced Chinese fabs.
2. **Consumables, such as DUVi photoresist, which must be continually replenished to keep fabs online.**[56] Controlling consumables China-wide would disrupt all Chinese fabs that use DUVi, including advanced (14nm) and legacy (28nm) nodes. Controlling them only to advanced fabs would be less effective, since consumables are easy to divert across fabs. (By contrast, controlling all DUVi exports to China would not significantly impact 28nm fabs, since China could turn to uncontrolled dry DUV tools to expand 28nm capacity.) Such consumables are currently uncontrolled for export to China, although Japanese photoresist supply bottlenecks are already constraining China’s advanced-node capacity expansion.[97]
3. **Tools in ECCN 3B993, which are restricted only to advanced Chinese fabs**. The House Select Committee on China recommends restricting them China-wide.[57][78] ECCN 3B993 includes a wide range of SME, including deposition, etch, inspection, cleaning, and other tools. While tools in 3B993 are chokepoints China cannot make, they are not restricted China-wide because they are needed for both advanced and legacy production, so controlling them would have collateral impacts beyond advanced-node chip production.[58] The MATCH Act, as introduced in April 2026, mandated China-wide bans on 3B993 SME, but the provision was later stripped out.[103]

---

[54] TCB tools stack the memory dies in HBM. In 2025, Korea’s Hanmi Semiconductor held about 90% of the market for the TCB tools used for HBM3E.[85] In the overall TCB tool market for HBM, Hanmi had a 71% market share in 2025, with SEMES holding 13% and ASMPT and Yamaha Robotics holding 6% each.[86] Hanwha Semitech is another Korean supplier. Hybrid bonding will likely be critical for future generations of HBM.[87] In hybrid bonders, the Dutch firm Besi holds about 70% of the market.[88] ASMPT, Germany’s SUSS MicroTec, Japan’s Shibaura Mechatronics, Austria’s EV Group, and Japan’s Tokyo Electron also supply hybrid bonders.[89][90] Hanmi, Hanwha Semitech, SEMES, and LG Electronics are developing them for HBM.[91] Chinese firms are attempting to enter both markets: PrecisioNext’s TCB tool was reportedly unproven in mass production in May 2025, while Piotech reportedly earned RMB 136 million from hybrid bonders in 2025 and Naura had reportedly completed customer verification of one by March 2026.[85][88][92] However, they have not reached the capability of foreign equivalents.

[55] Lam Research dominates HAR dielectric etch, and in 2024 it was the only maker of the HAR etch tools for the memory channel holes of 3D NAND.[93][94] Tokyo Electron also competes in HAR etch tools.[95] China’s AMEC has a HAR etcher for 3D NAND and DRAM, but it is still under customer evaluation.[96]

[56] Five Japanese firms—JSR, Shin-Etsu Chemical, Tokyo Ohka Kogyo, Sumitomo Chemical, and Fujifilm—and Qnity, the US firm that DuPont spun off in November 2025, lead the advanced photoresist market.[98][99][100] Korea’s Dongjin Semichem began producing ArF immersion photoresist around 2020.[101] Estimates suggest that Japanese firms hold over 70% or about 90% of the overall photoresist market.[102][83] As of 2024, Chinese suppliers meet less than 1% of China’s demand for ArF dry photoresist, the generation before ArF immersion photoresist.[100]

[57] These entries list tools that the US government has identified as chokepoints but that are also used to make less advanced chips: ion implanters, etchers, deposition tools, annealing tools, cleaning tools, process control tools, and lithography tools, including older DUVi tools. See Recommendation II of the Select Committee’s report.

[58] This is unlike with DUVi and the roughly 40 existing China-wide-restricted SME which are relevant only for advanced chip production.

**Rationale:**

1. HBM remains the key bottleneck for the memory bandwidth of China’s AI chips (see Section 3).[84] When designers cannot acquire HBM dies, they ship AI chips with lower-bandwidth memory, as Huawei does with the PR versions of its Ascend 950 and 960. Restricting HBM packaging tools and HAR etch tools would slow Chinese HBM makers such as CXMT, leaving more of China’s chips without HBM.
2. DUVi photoresist controls could stall advanced production at 14nm and below after a short period of time. However, the dramatic impacts to both advanced (14nm and below) and legacy (28nm) production make this among the more extreme options. Heavy diversion campaigns are likely after such a control went into effect, so strict enforcement would be necessary for the control to remain effective beyond a short period of time.
3. Controls that only restrict access to fabs producing 14nm and below are porous because companies can later transfer the tools to advanced fabs[59], while China-wide restrictions make diversion difficult (see Section 6 of CTS’s DUVi report for more details on diversion risks when restrictions are not China-wide).[78] Therefore, China-wide controls on 3B993 items would further slow China’s advanced fab buildout.

## Option 4: Sell HBM only to approved buyers to curb smuggling

**Controls:** The US government could require SK hynix, Samsung, and Micron—the only non-Chinese HBM manufacturers—to sell HBM only to a list of approved buyers, who then package the HBM into a final AI chip, making it difficult for smugglers to remove it.[60] The US government can do this by privately issuing “is-informed letters” to the HBM manufacturers requiring them to seek a license before selling to entities not on BIS’s existing approved integrated circuit designers list or to approved packagers, which together include all of the key HBM consumers.[105][106]

**Rationale:** Selling HBM only to approved buyers would close the smuggling route through front chip-design firms.

## Option 5: Control devices containing HBM, even if not otherwise controlled

**Controls:** BIS could control any packaged chip that contains HBM, even if the device itself falls below the control thresholds for packaged AI chips. Under current export control rules, a smaller export-controlled product loses its identity when packaged with a larger product. Therefore, the larger product (which contains the smaller product) is not export controlled unless it separately meets export control parameters.

[59] In March 2025, CSIS cited industry sources claiming that SiEn, Pensun, and Huawei’s Dongguan fab bought US deposition, etch, and metrology tools after telling suppliers they would make only ≥14nm node chips, but then sold the tools to SMIC’s 7nm fab.[104]

[60] This approach is possible because a small number of companies order the vast majority of HBM, most of them headquartered in the US. They include NVIDIA, AMD, Broadcom, Google, Amazon, and the firms that package these chips, such as TSMC and Amkor.

**Rationale:** This proposed intervention would close the potential loophole where HBM is packaged with low-end processors so the package falls below the control threshold.[107] It is unclear whether it is possible to usefully desolder HBM from a packaged AI chip without a high rate of HBM damage. Nevertheless, this policy is low regret. There are likely no legitimate products currently being sold to China that contain HBM, because HBM is typically only used in AI chips or similar high-performance chips.

## Impacts

With targeted controls, China’s compute from logic dies made in China (Pathways A and B) would be more than half lower by 2030, and with comprehensive controls about 95% lower. The equipment controls (Options 1 to 3) account for all of this cut in FP8 compute; most of the targeted cut comes from the servicing ban in Option 1, without which it would be about a quarter. The HBM controls (Options 4 and 5) mainly affect memory bandwidth, the main limit on inference (including inference used in RL). Chips that lose imported HBM are still made with lower-bandwidth memory and move from Pathway B to Pathway A, so the HBM controls leave FP8 compute unchanged; alone, they would lower the two pathways’ memory bandwidth by 17% with Option 4 and by 21% with Options 4 and 5 (dashed line).[61] With targeted controls, memory bandwidth falls by about 60%, against 43% with the equipment controls alone.

**Figure 14. Pathways A and B: Logic dies made in China**

China’s compute production at year-end, under three scenarios.

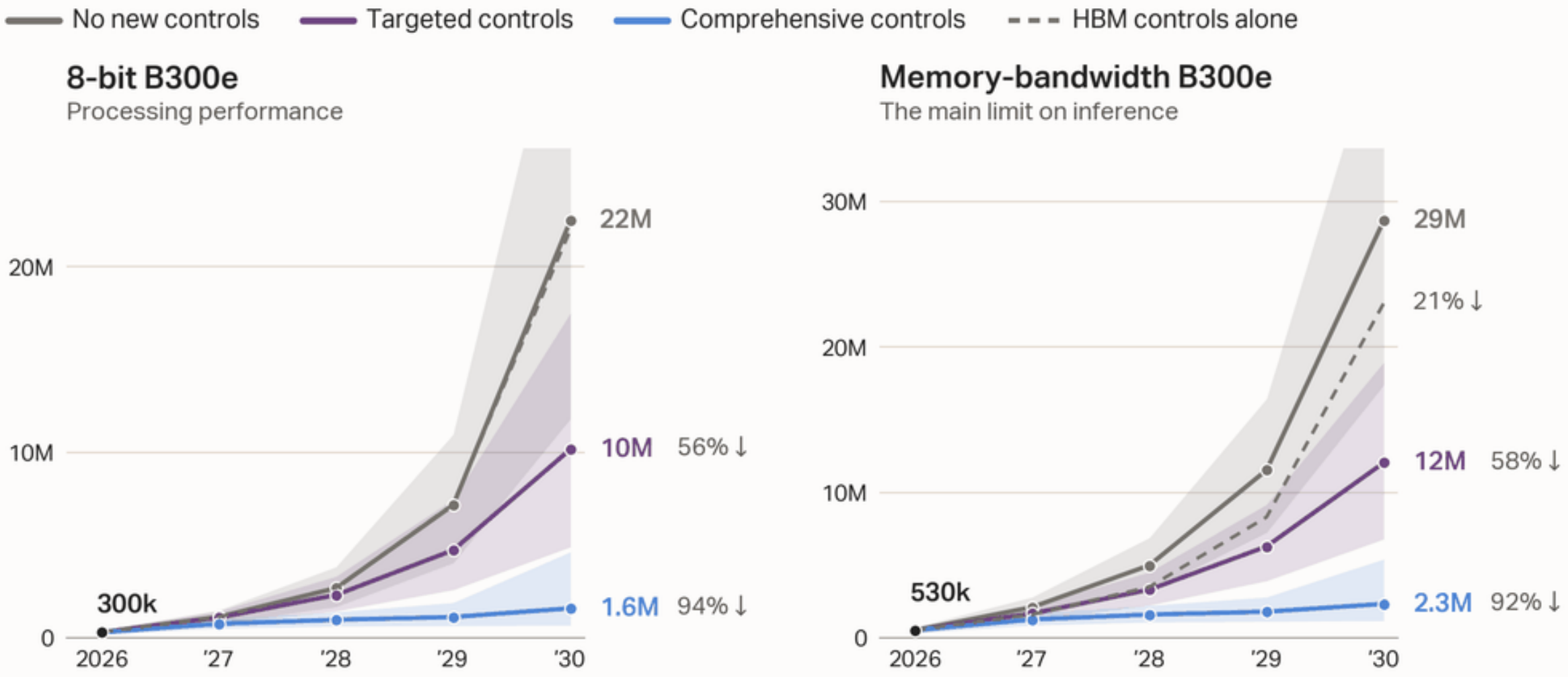

Lines are medians and start from our end-2026 estimate; shaded bands are 80% intervals.

Center for Technology & Statecraft IFP

[61] This would make Chinese AI chips much less useful for some workloads, such as agentic inference and RL.

# Pathway C: Limit China’s foreign foundry access for logic die manufacturing

## Status quo

**Existing controls.** The January 2025 foundry due diligence (FDD) rule, as modified by the November 2026 remote access rule, requires a license for a foreign foundry such as TSMC to ship a 16/14nm or more advanced node die to a chip designer that is neither an approved nor an authorized IC designer and is located in, or has its ultimate parent headquartered in, 50 countries, including China.[62][108][1] For chip designers located outside and not headquartered in these 50 countries, only chip designers on an approved list or in the broader authorized category can make chips with over 30 billion transistors.[63][109] For chips without HBM, the limit rises to 35 billion transistors in 2027 and to 40 billion in 2029.

Non-approved/non-authorized designers can only have a logic die made on a 16/14nm or more advanced node if it is below this limit and is packaged either by the foundry itself outside China and Macau or by an approved packager—thus making it challenging for a Chinese cutout in a third country to gain access to foreign foundries for chips above the limit. Chips with fewer than 30–40 billion transistors are generally lower-performance chips; today’s leading AI chips have over 300 billion transistors.[111] Foundries can easily observe the process node and the transistor count of a chip they are manufacturing, which makes their due diligence straightforward under these rules. By contrast, it is more difficult for a foundry to determine processing power metrics—which are used as export control metrics for finished AI chips—of a chip they are manufacturing.

**Gaps.** In the wake of the November 2026 remote access rule, Chinese designers are mostly cut off from foreign foundries,[64] but some potential gaps remain:[1]

---

[62] Country Groups D:1, D:4, and D:5, plus Indonesia, Malaysia, Singapore, Thailand, and Brazil.

[63] The January 2025 list named 33, including NVIDIA, AMD, Alphabet, and Amazon. Others can apply for that status. Authorized IC designers are a broader, interim category: any designer headquartered in Taiwan or a close US partner country, with no location or parent company in China or another arms-embargoed country, that lets its foundry report its identity, customer-vetting information, and chip volumes to BIS each quarter. The authorized IC designer program will begin sunsetting on December 31, 2026, after which it will cover only designers that have applied for approved status, and will lapse 180 days after they apply.[110]

[64] Before the remote access rule, partial non-enforcement in FDD created a loophole for Chinese entities to manufacture leading-edge chips at TSMC. The FDD rule established a global license requirement for foundries or packagers to ship 16/14nm and below node chips to entities that are not approved or authorized designers. In May 2025, BIS announced it would not enforce the AI diffusion rule, which created ambiguity over whether two license requirements established separately from the AI diffusion rule still applied: 1) a license requirement to ship AI chips to entities headquartered in China and located outside 45 countries subject to country-wide chip controls since October 2023, and 2) the FDD license requirement described above.[112] In May 2026, BIS later confirmed that licenses are still needed for Chinese-headquartered companies, but, as Senator Elizabeth Warren and Representative John Moolenaar pointed out, BIS did not confirm that it was enforcing the FDD license requirement except when chips were destined to the 45 countries or to Chinese-headquartered entities.[113][114][115] This meant foundries could make leading-edge AI chips for non-approved/non-authorized customers outside the 45 countries, such as a Southeast Asian-headquartered entity that may be a Chinese front company unbeknownst to foundries.

1. Chinese companies may attempt to order through approved designers, thus avoiding the due diligence process.
2. Chinese cutouts in third countries, outside the controlled 50, could attempt to obtain less powerful AI chips below the transistor threshold.

## Option 6: Require approved designers to certify that no Chinese company commissioned, owns, or paid for their chips

**Controls:** BIS could mandate that designers cannot allow an entity headquartered in China to commission, own, or pay for a design if it is 16/14nm and below (and therefore would have triggered the FDD requirements if Chinese companies ordered directly from foreign foundries). Fabs could add these questions to the customer vetting form they already use under the FDD rule.

**Rationale:** This would close the route through which approved designers can provision AI chips for Chinese firms. Many approved designers, such as Broadcom, Marvell, and MediaTek, build custom chips as a service for many clients. A Chinese company could hire an approved firm as the official designer of its AI chip and have it made with no transistor limit. And the approved designer would run into the same problem that the FDD rule aimed to solve: that the current export control parameters depend on chip performance, which is difficult to determine; therefore, the designer might inadvertently engage in an export control violation when transferring the chip to the Chinese company. Meanwhile, the foundry—doing business with an approved designer—would not have engaged in due diligence itself on the chip design file.

## Option 7: Lower the transistor threshold to about 5 billion, with a safe harbor for phone chips

**Controls:** To fully stop Chinese cutouts in third countries from ordering advanced AI logic dies from foreign foundries, BIS could lower the foundry due diligence rule’s transistor threshold, which is 30 billion today and rises to 40 billion by 2029 for chips without HBM, to a lower value, such as 5 billion. Any chip above 5 billion transistors from a non-approved/non-authorized designer on a 16/14nm or below process node would then be presumed an AI chip and need a license. Since this license requirement would apply to any designer globally, to avoid blocking orders for smartphone dies or other small chips, BIS could create a safe harbor for chips with limited features that make them of little use for AI (for full criteria see the footnote).[65] The foundry can observe each of these features in a customer’s design file during the due diligence process before manufacturing a chip for the customer.

---

[65] To qualify for the safe harbor, the logic die must 1) be no larger than 180 $mm^2$, 2) lack interfaces for stacking or joining to other dies, 3) have no more than 128 MB of SRAM, 4) have PHYs supporting only low-bandwidth memory (e.g., LPDDR, but not HBM or GDDR), 5) have no more than eight fast chip-to-chip lanes at up to 32 Gb/s each, similar to a single PCIe 5.0 x8 connection, and 6) have a total memory bus of at most 128 bits, which limits bandwidth to about 0.17–0.23 TB/s with LPDDR6. As an example, the XRING O3 uses a 96-bit LPDDR6 memory bus with about 114 GB/s of bandwidth and is a 133 $mm^2$ chip on TSMC’s 3nm process.[116][117] At about 215 million transistors per $mm^2$, it comes to about 29 billion transistors under the rule’s method. The H100 SXM has 3.35 TB/s of HBM3 bandwidth (NVIDIA).[118] Without these features, a chip is not useful for AI.

**Rationale:** The current threshold lets some AI chips through.[66] Under 5 billion transistors, a single die can reach the control threshold only on the most advanced dies released in late 2026.[67] The vast majority of designers outside of the 50 controlled countries are already approved or authorized, so this approach would have minimal commercial impact.[68] It would add a burden for the remaining unapproved designers: any of them making a chip above about 5 billion transistors at 16nm or below would need approved status or a license.

## Impacts

Option 6 alone (targeted controls) could cut China’s compute from foreign foundries by nearly a fifth by 2030; Options 6 and 7 together (comprehensive controls), by about a quarter. No new controls includes the November 2026 rule, which we estimate already cuts it by about a fifth.

Figure 15. Pathway C: Foreign foundry for logic and memory

China’s compute installed capacity at year-end, under three scenarios.

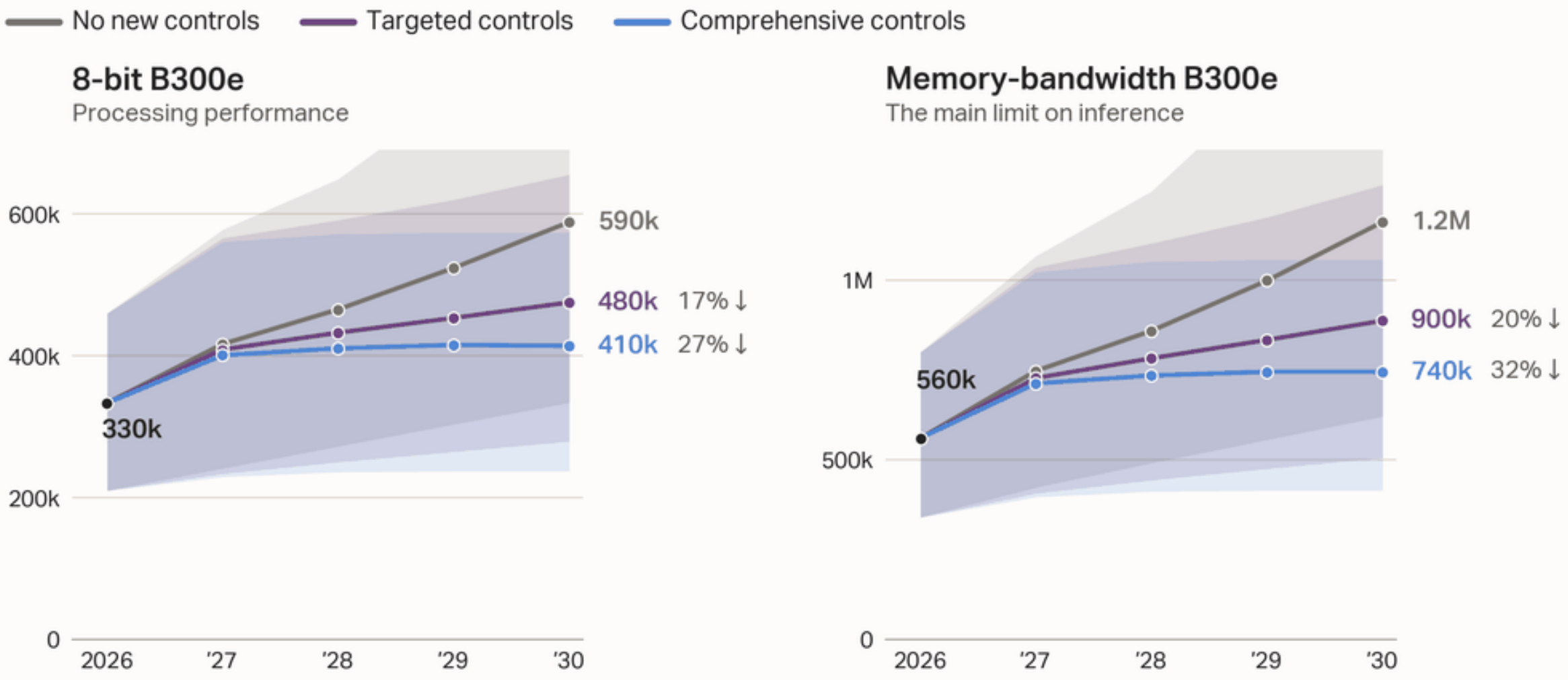

Lines are medians and start from our end-2026 estimate; shaded bands are 80% intervals.

Center for Technology & Statecraft IFP

[66] The foundry due diligence rule exempts chips under 30 billion transistors, or, for chips without HBM, under 35 billion for chips exported in 2027 and 40 billion from 2029. However, some AI chips fall below this threshold and thus would not be caught by the rule. For instance, Groq’s first chip (2020) is a 725 $mm^2$ die made on GlobalFoundries’ 14nm process with about 27 billion transistors.[119][120] It delivers up to 750 trillion 8-bit integer operations per second, a “total processing performance” (TPP) of 6,000, above the 4,800 control threshold. Further, on TSMC’s current 3nm process, a die of about 135 $mm^2$ would stay under 30 billion transistors and so pass the foundry rule’s test, even though at the compute density of NVIDIA’s B200 it would be powerful enough to count as a controlled AI chip. The 2025 rule has not cut off Chinese AI logic die orders completely: TSMC resumed supplying Iluvatar CoreX’s 7nm chips in February 2025 after an approved packaging firm certified that they had fewer than 30 billion transistors.[121] Iluvatar’s prospectus calls the foundry “Supplier F”, founded in 1987 and listed in Taipei and New York, which matches TSMC.

[67] At 3nm, 5 billion transistors correspond to about 23 $mm^2$ of silicon. Reaching 1,600 TPP on that area would require about three times the compute density of NVIDIA’s B200. Only NVIDIA’s Rubin, shipping from the second half of 2026, exceeds that density; Huawei’s Ascend 950 has about a third of the B200’s.

[68] In theory some non-AI chips ineligible for the phone exemption would have above 5 billion transistors, such as server CPUs, network switches, and chips for self-driving cars; however, virtually all these chips are today made by approved or authorized designers.

# Pathway D: Stop legal sales of US AI chips to China

## Status quo

**Existing controls.** The US has license requirements in place for AI chips that exceed thresholds for processing performance and “performance density” (via regulation) or for memory or interconnect bandwidth (via private letters to key US suppliers such as NVIDIA and AMD that are not codified in regulation and therefore do not apply to all exporters).[69][36][46] Controls apply, for example, to NVIDIA’s flagship data center chips since the Ampere generation (the A100) released in 2020, and successive generations: the NVIDIA Hopper (e.g., H200 and H20), Blackwell (e.g., B300), and Rubin (e.g., R100). Similar rules apply for non-data-center chips, but at higher performance thresholds.[70]

**Gaps.** Although the US bans exports of top AI chips (e.g., NVIDIA’s Blackwell data center GPUs and better) to China, it has licensed NVIDIA’s H20 since August 2025 and its H200 under a January 2026 rule, with licenses since February 2026.[71][37][123][124] Additionally, China can also import some advanced workstation GPUs without a license.[122] Chinese companies will buy more than 1 million such gaming and workstation GPUs in 2026, such as the RTX PRO 5000 and RTX 5090D,[72] and have ordered more than 10 million RTX PRO 5500s, and are likely planning to package many of them into servers for data center use.[73][51] These chips are useful for AI workloads.[125] Finally, current US controls apply based on the performance of the chip as it is exported. However, some China-specific chips that were originally

---

[69] The regulations control a data center chip with a total processing performance (TPP) of 4,800 or more, a TPP of 2,400 or more and a performance density of 1.6 or more, or a TPP of 1,600 or more and a performance density of 3.2 or more.[122] TPP is a chip’s dense performance in TFLOP/s multiplied by the bit length of the number format that gives the highest value, and performance density is TPP divided by the area of the chip’s logic dies in $mm^2$. The April 2025 letters cover the H20 and any chip “achieving the H20’s memory bandwidth, interconnect bandwidth, or combination thereof”.[46] The thresholds are reportedly 1,400 GB/s of memory bandwidth, 1,100 GB/s of interconnect bandwidth, or 1,700 GB/s for the two combined.[48]

[70] A chip not designed or marketed for use in datacenters is controlled only at a TPP of 4,800 or more, whatever its performance density.

[71] Since August 2025, the US has licensed NVIDIA’s H20 and similar AMD MI308 in exchange for a 15% revenue share.[123] Since a January 2026 rule, the US licenses the H200 and the MI325X, but only up to 50% of the number installed in the US.[37] Beijing has blocked most H20 shipments and held H200 deliveries to ByteDance and Tencent to about 10,000 each by mid-August 2026, but the US has licensed about 10 Chinese firms to buy up to 75,000 each.[124][126][127] About 600,000 H200s approved by the US and warehoused in Hong Kong are awaiting Chinese approval.[128] As of May 2026, US licenses cover 879,868 H200s and MI325Xs, which is about the limit China could purchase under the 50% rule; therefore, the 600,000 H200s likely account for most of the remaining H200 shipments.[58][129]

[72] More than 1 million RTX cards were reportedly sold to China in 2026.[52] They are mostly the RTX PRO 6000D, RTX PRO 5000, and RTX 5090D. (The RTX 5090D is a China-specific chip with cut-down capabilities to avoid a license requirement.)[130] We estimate that the legal cards sold in 2026 are worth about 95,000 B300e, of which about 61,000 B300e will be installed by end-2026 and the rest in 2027 (Appendix A).

[73] ByteDance, Alibaba, Tencent, and other Chinese firms placed the order, worth about $70 billion for the first 6 million cards, but expect only about 1% of the cards within four months.[131] Each card is about 0.12 B300e. At least one buyer plans to install them in servers, as Chinese firms did with RTX 4090 cards in 2023 and 2024.[50][132][133]

above the control threshold are modified after production, such as deactivating specific parts of the chip. This makes it easier to quickly repurpose existing chips to get around controls.

## Option 8: Stop licensing controlled data center AI chips such as the H20 and H200, codify the H20 letter bandwidth parameters, and prevent workarounds

**Controls:** The US could take three steps to close remaining loopholes on data center chips.

1. The US could stop licensing controlled AI chips, such as the H200, to China.
2. BIS could also write the H20 bandwidth thresholds into a published Federal Register rule that applies to every exporter. Currently, there may be server manufacturers who can sell boards with H20s into China if they have not received a letter from BIS.
3. BIS could measure a chip’s processing performance as it was when the die was originally fabricated, before modifications—like fusing off sections of a patterned die—reduce performance to get around controls. The same goes for performance density: BIS could only consider patterned die area, and not unpatterned area, since considering the unpatterned area artificially decreases performance density. These new ways of measuring performance would make it more difficult for chipmakers to work around controls by adding non-functional portions to a chip or disabling portions of it.[74] This third change could also apply to controls on non-data-center chips (discussed in Option 9 below).[75]

**Rationale:** First, US AI chipmakers are supply-constrained, so every chip sold to China reduces supply for US and allied buyers.[53] Second, Chinese chipmakers cannot meet domestic demand, so H200 sales add to China’s compute rather than replacing Chinese chips.[18] Third, the sales would do little to hold back Chinese chipmakers, because Beijing already steers companies toward domestic chips, for example by restricting US chip imports for critical infrastructure.[80]

## Option 9: Tighten controls on non-data-center chips, including chips repurposed for AI data centers (e.g., gaming and workstation) and chips used for robotics

**Controls:** BIS could remove the “designed or marketed for use in datacenters” carve-out, so the stricter data center AI chip thresholds apply to non-data-center chips.[76] This would capture all of the RTX variants currently being sold in bulk to Chinese data center companies such as ByteDance, Alibaba, and Tencent.[134] It would also capture robotics AI chips used today, such as NVIDIA’s Jetson AGX Thor, which are currently uncontrolled.[77][135] To avoid unintended impacts, BIS could exempt final consumer devices, such as smartphones and laptops, from the controls, even if they contain chips meeting the control thresholds.

---

[74] Chipmakers have repeatedly designed chips just below new thresholds, such as the H800 after the October 2022 controls and the H20 after the October 2023 controls.[24][36]

[75] For example, the RTX 5090D sold in China uses the same chip as the RTX 5090, with 680 tensor cores, but NVIDIA disables some of them in the RTX 5090D to reduce its TPP to 4,750, just under the 4,800 threshold for non-data-center chips.[130]

[76] The data center thresholds are a TPP of 4,800 or more, a TPP of 2,400 or more with a performance density of 1.6 or more, or a TPP of 1,600 or more with a performance density of 3.2 or more.

**Rationale:** Chinese companies are not buying gaming and workstation chips only for the small-scale consumer use for which they were designed. Even though RTX chips have a lower performance than leading data center chips, given the sheer volume of Chinese demand, we estimate legally sold RTX GPUs will make up about 5% of China’s installed AI compute, in B300e, by end-2026 and likely a far higher share in 2027.[51] Controlling robotics AI chips could slow China’s advanced AI-enabled robotics industry; this could be useful both because of the dual-use potential of AI-enabled robotics and drones, as well as the risk that China becomes a dominant producer of AI-enabled robotics, thus creating US and allied dependency on robotics imports from China.[78] BIS can exempt, or approve on a case-by-case basis, AI chips used in automobiles, such as for self-driving cars.[79]

## Impacts

Option 8 alone (targeted controls) could cut China’s compute from legal US chip sales by about 4% by 2030; Options 8 and 9 together (comprehensive controls), by about 90%. Option 8 cuts little because we assume that, after the H200s now waiting in Hong Kong, no more are sold even with no new controls; most later sales are workstation cards, which Option 9 covers. The estimate for comprehensive controls assumes that chipmakers do not design new chips just below the thresholds, which none of these options can prevent.

[77] NVIDIA’s top robotics chip, the Jetson T5000 used in the Jetson AGX Thor, achieves 4,100 TPP, and the smaller Jetson T4000 achieves 2,400, both below the 4,800 non-data-center threshold.[136] However, they both meet the current data center chip thresholds. The previous generation, Jetson AGX Orin, has a TPP below 1,600 and would stay uncontrolled.[137] Chinese humanoid makers, including Galbot and Unitree, use Thor as their AI/perception chip.[138][139] Most Chinese humanoid start-ups still use Orin, and Chinese chipmakers offer alternatives such as D-Robotics’ S600, so the control would mainly slow China’s most powerful robots.[140]

[78] For more discussion on the usefulness of a control on robotics AI chips, see a recent report by GovAI.[141]

[79] For example, Chinese automakers use NVIDIA’s DRIVE AGX Thor, which has a TPP of about 4,000, above the 2,400 threshold for data center chips.[142][143] Xiaomi’s YU7 car uses a version of Thor with 2,800 TPP.[144]

Figure 16. Pathway D: Legal US chip sales

China's compute installed capacity at year-end, under three scenarios.

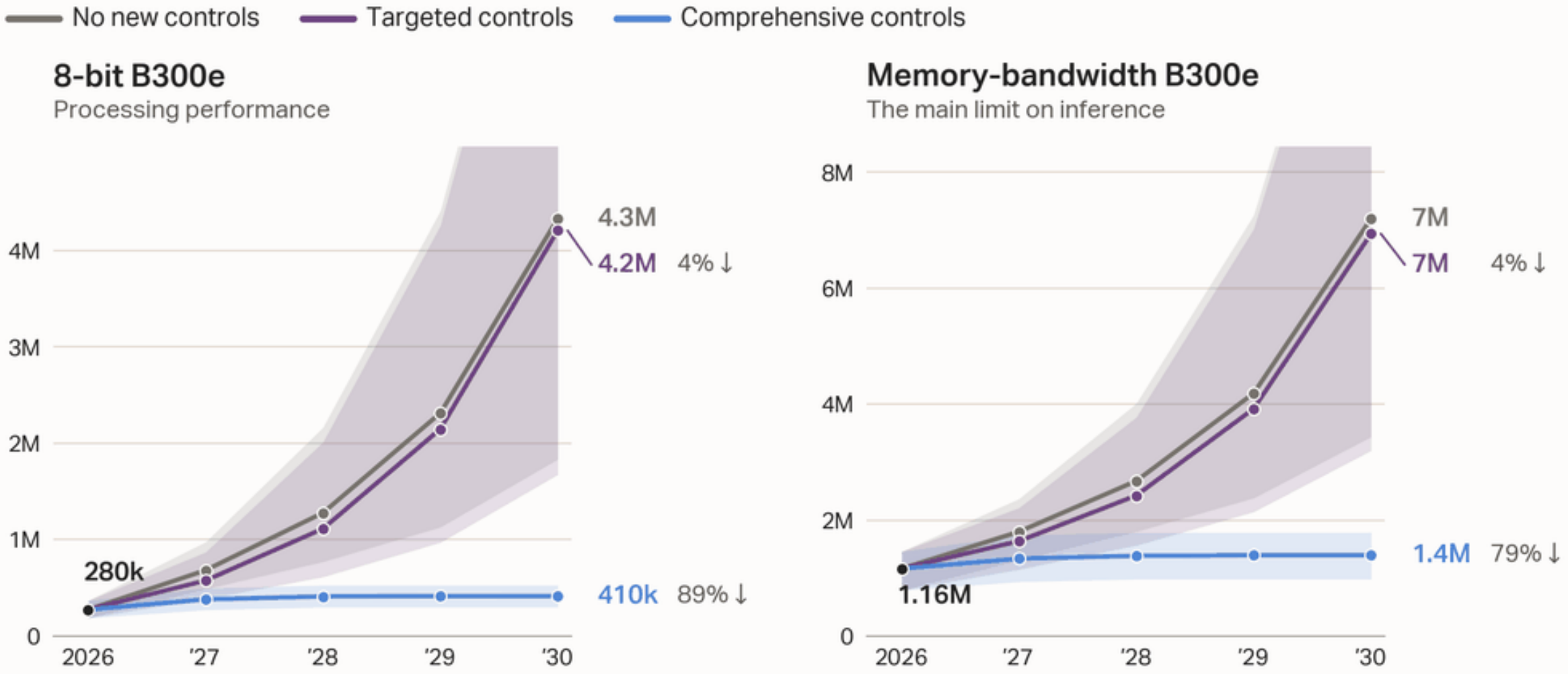

Lines are medians and start from our end-2026 estimate; shaded bands are 80% intervals.

Center for Technology & Statecraft IFP

## Pathway E: Curb AI chip diversion and smuggling with licenses, location verification, and stronger enforcement

### Status quo

**Existing controls.** Country-wide license requirements on AI chips apply to only 50 countries, including China.[145] This includes 22 arms-embargoed countries and Macau, mostly with presumption of denial policies, as well as diversion hubs with less restrictive policies, including the Middle East, Central Asia, Southeast Asia, and Brazil. The November 2026 remote access rule added Indonesia, Malaysia, Singapore, Thailand, and Brazil to the list, with an exception for buyers headquartered in the US when the shipments are reported to BIS.[80][1]

**Gaps.** However, China can still smuggle chips through 1) the United States, which is the only country where a Chinese-headquartered entity can acquire AI chips without a license, 2) a wide range of additional countries where there are no license requirements, except when destined to entities headquartered in China or other arms-embargoed countries, and 3) controlled countries, after they have been legally exported there, such as if a US company imports chips to Malaysia and later diverts them. This is because there is no process for ongoing monitoring for diversion once a chip has been exported.

[80] BIS states these are “countries which present a higher-than-normal risk of diversion.” Several of them have recently been involved in major diversion cases. Malaysia: US indictments name its freight forwarders as transit points; ByteDance reportedly planned to access about 36,000 B200s there through Aolani Cloud, which was legal remote access at the time.[146][147] Thailand: a firm reported to be OBON allegedly passed at least $510 million of servers on to China; Moonshot reportedly accessed GB300s there.[148][149][150] Indonesia: a ring smuggled 50 B300 servers to China through it; Indosat hosts 2,304 Blackwell chips for Shanghai’s INF Tech.[151][152] Singapore charged executives of cloud firm Aperia over about $390 million in servers; Megaspeed is under criminal investigation in Singapore and in the US, and BIS added it and six related firms to the Entity List in November 2026.[153][154][155]

## Option 10: Prevent Chinese entities from obtaining AI chips in the United States

**Controls:** The President could issue an executive order that lets the Commerce Department restrict who can buy controlled AI chips inside the US. The order would widen the national emergency, under the International Emergency Economic Powers Act (IEEPA), to expand Commerce’s information and communications technology and services (ICTS) program, which today covers only technology that foreign adversaries supply, not technology that they buy.[81] Under an expanded ICTS program, Commerce could require a license for selling, leasing, or otherwise transferring AI chips to an entity owned, controlled, or headquartered in China or another country of concern.[82]

Alternatively, even without an executive order, Commerce could use the existing ICTS rules to bar companies controlled from foreign adversary countries from selling AI compute in or from the United States. This intervention takes inspiration from a 2025 rule that does the same for Chinese-controlled carmakers that sell vehicles with built-in wireless connectivity.[160]

**Rationale:** The US is the only place where a Chinese-headquartered company or its subsidiary can buy controlled AI chips without an export license: BIS confirmed in May 2026 that its license requirement for such companies applies to “all destinations outside the United States”.[113] Therefore, if a Chinese-controlled company purchases the chips inside the US, it can export them to countries that do not require a license or can provide remote access to other Chinese entities (which is still legal; see Option 16). This gap is already used. Aivres, the California subsidiary of the entity-listed Chinese server maker Inspur, exported at least $5.6 billion of technology to Southeast Asia from April 2024 to February 2026, including more than $3 billion of servers with NVIDIA Blackwell chips, to firms that serve Alibaba and ByteDance.[83][161]

---

[81] The 2019 ICTS executive order enables Commerce to prohibit a transaction only if it involves technology “designed, developed, manufactured, or supplied” by persons “owned by, controlled by, or subject to the jurisdiction or direction of a foreign adversary.”[156] Chips sold to a Chinese-owned, US-based buyer do not meet that test.

[82] IEEPA applies if a foreign country or national has “any interest” in the property, and covers entities incorporated in the United States.[157] ICTS rules already cover any organization, “wherever organized or doing business”, that an adversary-linked company owns or controls, including through a “dominant minority” stake.[158] Commerce applied ICTS in 2024 to Kaspersky Lab, Inc., a Massachusetts corporation whose parent is headquartered in Moscow.[159]

[83] We estimate $3 billion would buy roughly 70,000 Blackwells.

### Option 11: Make location verification a requirement for AI chip exports

**Controls:** BIS could make delay-based location verification—where a chip reveals where it is by measuring how long signals take to reach trusted servers at known locations—a condition for exporting AI chips.[84][162] BIS could rely on location verification as a first layer and further investigate any verification failures.[85] Congress can pass the Chip Security Act, which would require chipmakers to institute location verification methods, with delay-based methods as one option.[163]

**Rationale:** Delay-based location verification would deter smugglers, as this technique would make it much more likely that they are caught. For example, unique IDs of chips verified to be in China could be traced back to smugglers. Additionally, smugglers have repeatedly manipulated inspections, such as by staging dummy servers in “phantom data centers,” which are dismantled once inspectors leave.[149][167] This smuggling approach would be much harder once chips had location verification.

### Option 12: Pay rewards to whistleblowers who report export violations

**Controls:** Congress could create a reward program for whistleblowers who report AI chip smuggling. The Senate-passed Stop Stealing Our Chips Act would award whistleblowers 10–30% of collected penalties resulting from their reports and protect them from retaliation.[86][168][169]

**Rationale:** Insiders can often see falsified leases and relabeled servers. In one case, an insider’s anonymous tip resulted in Singaporean authorities arresting people involved in smuggling $390 million worth of AI compute.[174] Financial incentives could turn more of those insiders into whistleblowers.

### Option 13: Require exporters to verify that buyers can host what they order

**Controls:** BIS could require sellers to check that any buyer has sufficient capacity to host the chips ordered.[87]

**Rationale:** US server makers have previously sold to Southeast Asian companies whose data centers could not plausibly hold the order.[88] NVIDIA’s 2026 voluntary site visits and end-user interviews reportedly excluded more than half of its previous Asian customers, but in some cases enforcement was insufficient to catch smugglers.[177][178]

---

[84] This could be done with conditions on licenses or license exceptions for all global exports.

[85] IAPS estimates the approach would cost less than $1 million for a firmware update plus $2.5–12.5 million a year to run 100 to 500 trusted servers.[164] CSET further found that, under certain assumptions, location verification would be far more cost-effective than physical inspections, and NVIDIA reportedly already built opt-in location verification software for its Blackwells.[162][165] In November 2026, NVIDIA said it will require this tool, Fleet Intelligence, for neocloud providers outside the US; it covered about 100,000 data center GPUs.[166]

[86] The SEC’s whistleblower program has paid out more than $2.2 billion since 2011.[170] IAPS first proposed an export-control version, and CNAS and the US-China Economic and Security Review Commission have since recommended it.[171][172][173]

[87] IAPS, CNAS, and FDD have proposed the idea.[175][172][176]

[88] US prosecutors allege that a Southeast Asian firm, reportedly Bangkok-based OBON, passed at least $510 million of Super Micro servers on to China in 2025.[149] OBON lacked the physical capacity for these servers, which would have needed more than 100 MW of data center space in a country with only a few hundred megawatts in operation.[179]

## Option 14: Let BIS-accredited auditors inspect buyers and let insurers vet buyers

**Controls:** As proposed by IAPS, BIS could qualify chip buyers who hire a BIS-accredited auditor, such as one of the large accounting firms (Deloitte, PwC, EY, or KPMG), for a license exception (e.g., the license exceptions described in Option 15).[180] The auditor would make random, short-notice visits to count installed AI chips and report to BIS. As a complement, BIS could also require buyers to obtain a surety bond from an approved insurer before the buyers get chips.[181] If chips were diverted, the buyer would owe the penalty and the insurer would pay it if the buyer did not, which gives insurers a financial reason to vet buyers.

**Rationale:** First, auditors could inspect more sites than BIS can. Second, insurers would screen risky buyers before exports. Third, with a license exception, this policy would let BIS extend license requirements (Option 15) without reviewing each sale. IAPS estimates the inspections would cost about $2.5 million a year per million chips, and that BIS could likely set the program up under its existing authorities.[180][181]

## Option 15: Expand AI chip license requirements globally, with a mix of exceptions for verified or small users and notification requirements for exceptions

**Controls:** To fully solve diversion, BIS could issue a full replacement of the AI diffusion rule, with a global license requirement.[182] This could include a mix of license exceptions: for close allies, for US and allied entities the US government determines are unlikely to engage in diversion, and for small buyers. Where there are license exceptions, BIS can require all exporters, reexporters, and transferors to notify BIS about the shipments. At a minimum, even if BIS does not pursue an expanded list of countries subject to a license requirement, it could still apply global notification requirements.

**Rationale:** Even with a license requirement for high-risk countries, smugglers could still route chips through allied and partner countries, as has already happened in Japan and Taiwan.[183][149] License requirements would enable BIS to proactively vet buyers. Alternatively, notification requirements would show BIS where large clusters are being built and help it spot diversion early, without the burden of a full license review.

### Impacts

No new controls includes the November 2026 rule’s license requirements for five additional countries, which we assume move smuggling to other routes without reducing it;[89] Options 10 and 11 (targeted controls) could cut China’s compute from smuggled US chips by nearly half by 2030, and Options 10 to 15 together, with licenses for all countries not on a trusted list (comprehensive controls) could cut it by about 85%.

Figure 17. Pathway E: Smuggling of US chips

China’s compute installed capacity at year-end, under three scenarios.

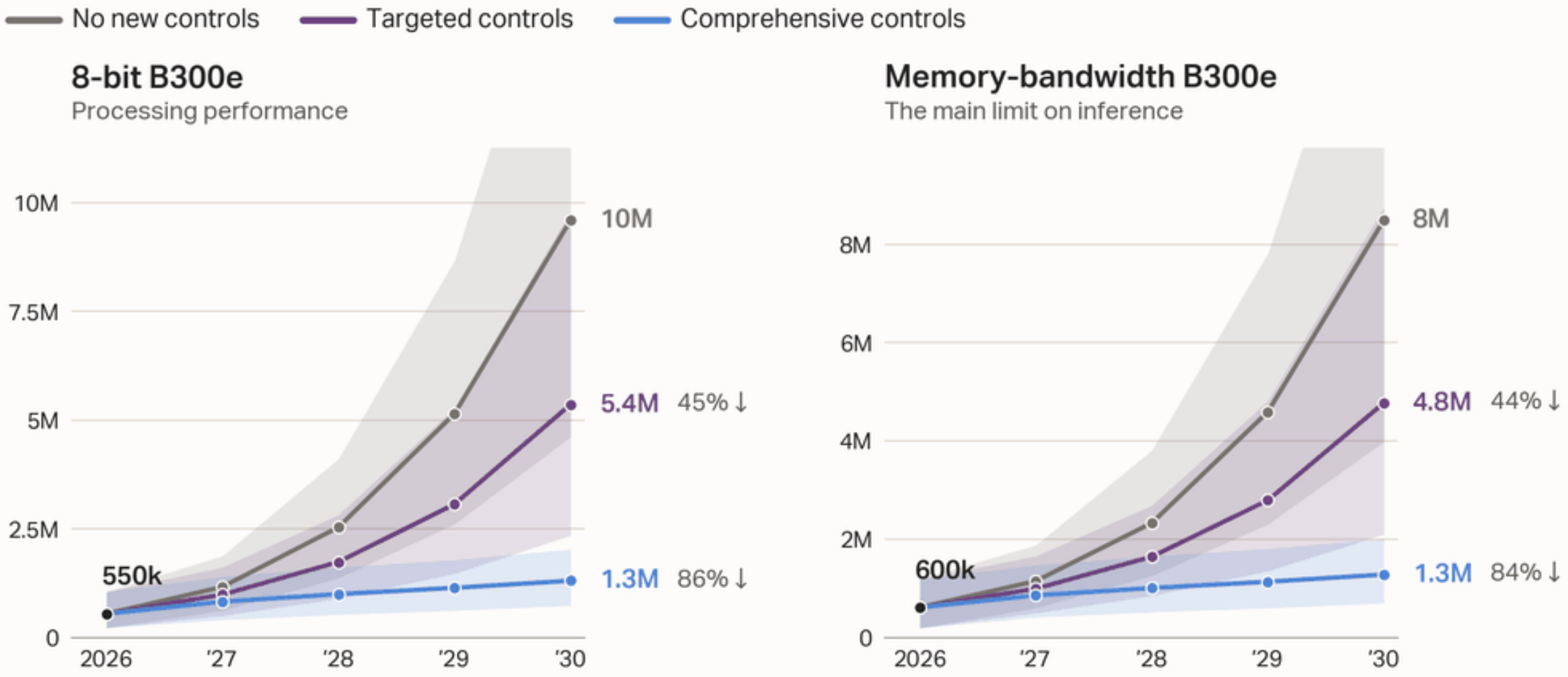

Lines are medians and start from our end-2026 estimate; shaded bands are 80% intervals.

Center for Technology & Statecraft IFP

## Pathway F: Bar Chinese companies from accessing AI chips remotely

### Status quo

**Existing controls.** The November 2026 remote access rule established broad controls on China’s ability to remotely access cloud compute with two mechanisms:[1]

1. BIS requires a license to export, reexport, or transfer advanced AI chips to any data center located outside the US that gives Chinese-headquartered companies access to more than 12 million TPP of compute, including across linked data centers. 12 million TPP of compute is approximately 200–300 B300e, depending on the chip. The control also applies to already-installed chips; in other words, a cloud provider continuing to serve Chinese customers above this threshold must obtain BIS authorization by February 17, 2027. This control exempts remote access for the purposes of serving commercial recommender systems if the provider reports the customer and its compute to BIS. The licensing policy is case-by-case.

[89] After Malaysia began requiring a permit to export or transship high-performance US AI chips in July 2025, China’s imports of Malaysian-origin servers fell from about $250 million to about $50 million a month, according to Epoch.[184] We estimate that total smuggling will be about as large in 2026 as in 2025 because routes shifted (Section 4, Pathway E).

2. BIS clarified that the October 2023 control on chips for Chinese-headquartered companies has always covered cases such as a Chinese company remotely accessing more than half of a data center’s compute.[36] Cloud providers that violated this control only by serving commercial recommender systems have until February 17, 2027 to obtain BIS authorization; BIS asked those that violated it in any other way to voluntarily self-disclose, with no grace period.[90][20]

**Gaps.** While the remote access rule could substantially reduce Chinese rentals of AI chips if strictly enforced (described in Section 5), it also has loopholes through which Chinese companies could replace much of the compute capacity to which they are losing access:

1. **US compute:** The rule does not cover US-based compute, despite the fact that 75% of the world’s compute (see Figure 7) is located in the US. This is likely because the legal authorities the rule used cannot apply to US-based compute. In the near term, Chinese companies may face difficulty obtaining US compute, as it is already used by other customers. However, US cloud providers could shift non-Chinese customers to their foreign compute, thus accommodating Chinese customers immediately. And in the longer term, US installed compute will increase exponentially; therefore, virtually all US compute in 2030 will be installed later this decade. Chinese companies could rent some of that new capacity as it comes online.
2. **Recommenders:** The recommender exception from the first mechanism, without strong enforcement, could create a pathway for circumvention, e.g., with Chinese companies claiming they are running recommender systems but actually training or running inference on the most advanced AI models.
3. **Customers located in China but not headquartered in China**: The rule does not require a license for remote access to entities in China if they are not headquartered in China (or another arms-embargoed country). For the purposes of the rule, Hong Kong is treated as part of China.
4. **Less advanced chips**: The rule does not apply remote access controls to chips that are currently controlled only via private letters, such as the H20, rather than regulation.[91] NVIDIA designed the H20 as a China-specific chip; therefore, the vast majority are in China (see Section 4, Pathway D).
5. **Business model:** The rule does not state which business models the controls cover: infrastructure-as-a-service (IaaS), platform-as-a-service (PaaS), and/or software-as-a-service (SaaS). If the rules are interpreted to cover only IaaS, cloud providers could circumvent the rule by providing managed services (as in PaaS) instead of bare-metal rentals.

---

[90] The January 2025 AI diffusion rule would have barred approved data center operators abroad from training frontier models for companies headquartered outside close US allies, but BIS announced in May 2025 that it would not enforce the rule, which the November 2026 remote access rule then formally rescinded.[185][112] The remote access rule now re-establishes remote access controls, but with broader scope than only frontier model training.

[91] See Pathway D for more discussion on chips controlled under regulation vs. private letters.

## Option 16: Close loopholes in remote access controls: access to US-located compute and H20s and restrictions on all customers located in China

**Controls:** First, to limit China’s access to AI chips installed in the US and allied countries, BIS could use US-person controls to require a license, with a presumption of denial, before US persons provide controlled AI compute above the remote access rule’s threshold, wherever the data center is located, including when a US company provides it through a foreign subsidiary.[92][186] The Remote Access Security Act, if it passes, would provide an alternative, tailored legal authority to restrict remote access to US-based cloud compute.[187] Second, the control could be extended to chips now controlled only by private letters, such as the H20 (Option 8); this would happen automatically if the bandwidth parameters supporting the H20 controls are added to the regulations.[93] Third, both the control on US-based cloud compute and the remote access rule’s controls on foreign compute could also cover entities located in China, not only those headquartered there. The exemption for non-Chinese entities in China likely exists to enable US and allied companies to continue operating in China. However, BIS can grant these companies licenses or grandfather them by providing a license exception if they existed before the issuance of a new rule.

**Rationale:** First, the US holds most of the world’s AI compute. Second, applying remote access controls to the H20s, which are useful for inference, would prevent a workaround for China to access large amounts of inference capacity. Third, Chinese companies could otherwise circumvent controls by moving their headquarters abroad while keeping their staff and operations in China.

## Option 17: Close gaps in managed services and recommenders

**Controls:** First, the control could be clarified to apply equally to rented hardware and managed platforms (including PaaS and SaaS platforms that mimic IaaS functionality).[94][190] Second, BIS could eliminate the remote access rule’s exception for recommender systems.

---

[92] US-person controls allow BIS to require a license for US persons, wherever located, to support specific end uses, such as military-intelligence work or weapons of mass destruction (WMD) uses in China. BIS is already using this authority to require a license for US companies and persons to support advanced fabs in China.[24] BIS also asserted in May 2025 that training AI models for parties headquartered in China can support military-intelligence end uses.[188] However, that statement requires a license only when there is “knowledge” that a model will be used for a WMD or military-intelligence end use or end user, and the statute limits US-person controls to activities relating to specific weapons programs and foreign military, security, or intelligence services (50 U.S.C. § 4812).[189] Restricting all Chinese access to US cloud compute would therefore likely require a new BIS rule tying such access to these end uses, or new legislation.

[93] Specifically, to ECCN 3A090, which the remote access rule already covers (except 3A090.c).

[94] For cloud compute, IaaS involves the customer renting GPU servers and running its own software on them. PaaS involves the provider running the hardware and the customer training or serving its own models on a managed platform. SaaS could involve a Chinese lab licensing a model to a cloud provider to serve it. If controls only cover IaaS, providers could shift to managed services rather than bare-metal GPU rentals. One way to test whether a PaaS or SaaS platform is providing IaaS-like access is if the customer gives the provider large model weights, or receives them, above a large parameter count (e.g., 400 billion).

**Rationale:** First, clarifying that the controls apply to managed services would prevent workarounds employing PaaS and SaaS platforms. Second, compute could not be rented ostensibly for recommenders then illicitly repurposed toward frontier AI.

## Impacts

Option 16 alone (targeted controls) could cut China’s compute from remote access by about two-thirds by 2030; Options 16 and 17 together (comprehensive controls) could cut it by about 95%. Under targeted controls, most of China’s access is for recommender systems, which Option 17 prohibits. No new controls includes the November 2026 remote access rule, which we assume cuts it by only about a fifth, because Chinese companies replace most of what they lose, mainly in US data centers.

Figure 18. Pathway F: Remote access of US chips

China’s compute use at year-end, under three scenarios.

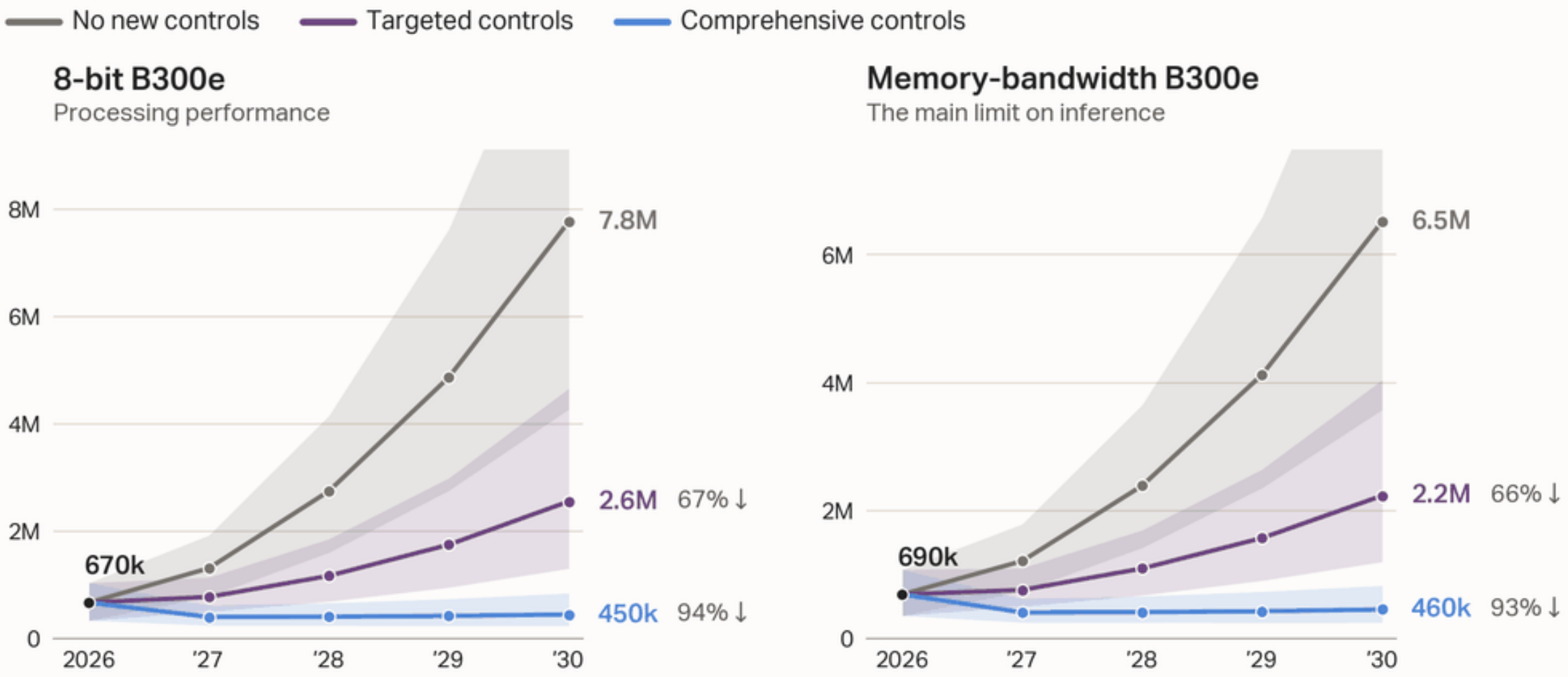

Lines are medians and start from our end-2026 estimate; shaded bands are 80% intervals.

Center for Technology & Statecraft IFP

# Appendix A: Installed compute capacity across ten regions

## Overview

### We allocate global AI chip production based on AI data center additions per region

We estimate that the United States will hold about 75% of the world’s 21.1 million B300 equivalents (B300e) of installed AI compute by end-2026, and China about 6.9%. Europe will hold 5.5%, Southeast Asia 4.3%, and Five Eyes countries[95] 2.5%; every other region will hold under 2%. These regional medians, like other parts of a total in this appendix, are scaled so that they add up to the world total (see the Monte Carlo section). See the Appendix A spreadsheet for the model and results, and the limitations section at the end of this appendix for the main caveats.

We report all shares in B300e, the number of NVIDIA B300 GPUs at 8-bit precision (5,000 TFLOP/s of FP8) that correspond to the same performance. One B300e corresponds to about 2.5 H100e. We also report FP4 and memory bandwidth B300e; see the B300e conventions below.

[95] Excluding the US, so Australia, Canada, New Zealand, UK. New Zealand’s share is negligible.

This model allocates chips based on the installed location, regardless of whether compute is owned by a company that is headquartered elsewhere. For example, Google’s AI data centers abroad count toward the region they are in, not the United States.

### Table A1: Summary of installed AI compute by region at end-2026 (B300e). See end of appendix for other years.

| Region | B300e, median | Range (p10–p90) | Share of world, median | Range (p10–p90) |
| --- | --- | --- | --- | --- |
| **United States** | 16,000,000 | 11,000,000–21,000,000 | 75% | 67–80% |
| **China** | 1,500,000 | 1,000,000–2,100,000 | 6.9% | 4.6–10.5% |
| **Europe** | 1,200,000 | 500,000–2,000,000 | 5.5% | 2.9–8.9% |
| **Southeast Asia** | 900,000 | 500,000–1,500,000 | 4.3% | 2.7–6.6% |
| **Five Eyes (excluding US)** | 520,000 | 250,000–910,000 | 2.5% | 1.3–4.1% |
| **India** | 350,000 | 110,000–680,000 | 1.6% | 0.6–3.1% |
| **Middle East** | 340,000 | 100,000–660,000 | 1.6% | 0.5–3.0% |
| **Japan, Korea, and Taiwan** | 320,000 | 120,000–600,000 | 1.5% | 0.6–2.7% |
| **Latin America** | 140,000 | 40,000–300,000 | 0.7% | 0.2–1.4% |
| **Other** | 37,000 | 11,000–94,000 | 0.17% | 0.06–0.44% |
| **World total** | 21,000,000 | 15,000,000–27,000,000 | 100% | – |
| **United States and US allies** | 18,000,000 | 13,000,000–23,000,000 | 84.7% | 79.1–88.1% |

The estimate runs in two phases:

- First, we estimate what fraction of global AI compute is physically in China, based on reports of legal sales, estimated smuggling, and chips sold by Chinese designers.
- Second, we estimate how much AI data center capacity each of the remaining regions added (in megawatts, MW). World AI chip production comes from data we purchased from TrendForce, last updated in October 2026 (with small adjustments for chips TrendForce does not cover; see the section on world AI chip production). World installed AI compute will reach about 21.1 million B300e by end-2026. We allocate the production not installed in China to the other nine regions in proportion to the AI data center capacity each added that year.

## We measure compute in three kinds of B300 equivalents

We report aggregate compute in B300 equivalents (B300e), a metric that normalizes a chip’s performance to one NVIDIA Blackwell Ultra (B300) GPU as installed in a GB300 NVL72 rack. B300 GPUs were the most commonly installed chips in 2026. We report three metrics and primarily use the first one; plain “B300e” in this document means the first.

**1) B300e, a proxy for training compute**: a chip’s dense (non-sparse) 8-bit throughput (FP8 or INT8) relative to the B300’s 5,000 FP8 TFLOP/s:

$$\text{B300e}_{\text{8-bit}} = N \times \max(P_{\text{FP8}}, P_{\text{INT8}}, P_{\text{FP16}}) \div 5{,}000$$

Here $N$ is the number of chips and $P_{\text{FP8}}$ is the chip’s 8-bit performance in TFLOP/s: the higher of its FP8 and INT8 rates, or its FP16 rate if that is higher (see the per-chip formulas below). We expect that most frontier training happens on FP8 precision in 2026, which has been established in several papers and by SemiAnalysis.[96][191][192][193]

Chips that do not support FP8 precision (such as NVIDIA’s A100 or Huawei’s 910C) cannot train in FP8, so companies train on them in 16-bit formats or run 8-bit work in INT8.

As of December 2026, it is unclear if frontier training runs have used INT8.[97] However, training in FP8 is only about 1.3–1.5× faster than in BF16 in practice (SemiAnalysis; NVIDIA), well short of the 2× in peak FLOP/s.[194][195] So to avoid applying a large penalty to chips that do not support FP8, we treat INT8 performance as equal to FP8 performance: Each chip counts at the highest of its FP8, INT8, and FP16/BF16 performance. Google’s TPU v5e, v5p, and v6e, NVIDIA’s A100, and Huawei’s Ascend 910C therefore count at their INT8 rate; the 910C is 0.30 B300e (1,504 ÷ 5,000). Our rule matches Epoch’s, which also counts 8-bit formats, INT8 included.[196]

**2) FP4 B300e, a proxy for inference prefill**[98] compute, relative to the B300’s 15,000 FP4 TFLOP/s:

$$\text{B300e}_{\text{FP4}} = N \times P_{\text{FP4}} \div 15{,}000$$

Prefill is compute-bound, and advanced inference stacks run prefill in FP4 (SemiAnalysis 2026). For chips that do not support FP4 precision, we use whichever of their FP8, INT8, or FP16/BF16 performance is highest.[201] There are various reports about INT8 being used for AI inference. We do not count INT4 performance as equal to FP4, since, as of October 2026, there are no reports about it being widely used for inference.[99]

---

[96] For consumer graphics cards we use the INT8 rate, which equals the FP8 rate with FP16 accumulation; NVIDIA’s GeForce cards run FP8 with FP32 accumulation at half that rate.

[97] The closest is a Google test that trained a 16-billion-parameter model in INT8 on 355 billion tokens, using 4,096 TPU v5e.[197] Google also ran MLPerf GPT-3 benchmarks in INT8 on v5e, v5p, and v6e, but these do not train to convergence.[198][199] The research papers on INT8 training that we found go up to about 8 billion parameters, and one notes that “INT8 training is not yet as mature as FP8.”[200]

[98] Prefill is the first phase of inference. The hardware processes all input tokens in parallel and stores their KV cache. Processing many tokens at once makes prefill compute-bound.

[99] “INT4” models such as Kimi K2 Thinking store INT4 weights and multiply in 16-bit.[202] This could change in the future.

**3) Bandwidth B300e, a proxy for inference decode**[100], relative to the B300’s 8 TB/s of memory bandwidth, since decode is often limited by memory bandwidth:

$$\text{B300e}_{\text{BW}} = N \times B \div 8$$

While these metrics are good proxies for total compute, a chip’s usefulness also depends on other factors, including memory capacity, interconnect bandwidth, and software ecosystem.

Chip specs come from our AI Hardware Database, compiled based on official vendor specifications. We apply these conversions to every chip in TrendForce’s shipment data (see the section on world AI chip production). For TrendForce’s Huawei and Cambricon totals (Table A28; see the section on Chinese designers), we convert B300e to FP4 and bandwidth B300e with fixed factors: 1/3 and 1.375 for 2022–2025, and 0.38 and 1.58 for 2026. The FP4 factor of 1/3 is what the formulas below give for chips without FP4 that count at their INT8 rate, such as Huawei’s Ascend 910B and 910C and Cambricon’s Siyuan 590 in the AI Hardware Database; the 2026 factors reflect the 2026 chip mix.

Formulas per chip, including fallbacks for chips without FP8 or FP4 support:

$$\text{B300e}_{\text{8-bit}} = \max(\text{P}_{\text{FP8}}, \text{P}_{\text{INT8}}, \text{P}_{\text{FP16}}) \div 5{,}000$$

$$\text{B300e}_{\text{FP4}} = \max(\text{P}_{\text{FP4}}, \text{P}_{\text{FP8}}, \text{P}_{\text{INT8}}, \text{P}_{\text{FP16}}) \div 15{,}000$$

$$\text{B300e}_{\text{BW}} = \text{B} \div 8$$

Here $P_x$ is a chip’s peak performance at precision $x$, in TFLOP/s (TOP/s for INT8). $P_{\text{FP16}}$ is the higher of its FP16 and BF16 values. $B$ is its memory bandwidth in TB/s. INT4 is not counted.

## TrendForce’s shipment data give world AI chip production

World AI chip production comes from TrendForce’s data on AI accelerator shipments, which we purchased (October 2026 edition). TrendForce reports shipments by chip model for the large designers worldwide; among Chinese designers it covers only Huawei and Cambricon. We convert each chip’s shipments to B300e with its specs from our AI Hardware Database and the formulas above, and sum them by year of sale. On this basis, world AI chip sales grew from about 0.6 million B300e in 2023 to about 18 million in 2026.

We add two groups of chips that TrendForce does not cover:

[100] Decode is the second phase of inference. The hardware generates output tokens one at a time. Each token requires reading the model weights and KV cache from memory but little computation, so decode is typically limited by memory bandwidth.

- Other Chinese designers, such as T-Head, Kunlunxin, Hygon, Moore Threads, MetaX, Enflame, and Iluvatar CoreX. We scale Huawei and Cambricon’s compute up by 1.35× (80% interval 1.15–1.7) for them; see the section on Chinese designers.
- NVIDIA RTX workstation and gaming GPUs bought for AI servers in China, which TrendForce’s accelerator data exclude: the legal RTX GPUs (see the section on legal imports) and gray-market RTX 5090s (see the section on smuggling). Together they come to about 130,000 B300e by end-2026, about 0.6% of world compute.

A year’s sales become installed compute with the timing described in the section on installation lag: 65% count at that year’s end and 35% the next year. We count all H20s sold in 2025 and the MI308Xs sold in its first quarter at end-2025, since a US license requirement halted nearly all of those sales in April 2025 and the chips were running by year-end.

## We convert B300e to bandwidth B300e with fixed factors per chip family

We convert each group of chips from B300e to bandwidth B300e (memory bandwidth ÷ 8 TB/s; see the B300e conventions) with a fixed factor per chip family, from the chip specs in our AI Hardware Database:

- Chips installed outside China: every chip in TrendForce’s data at its own bandwidth. The mix gives about 1.1 bandwidth B300e per 8-bit B300e for chips sold in 2025 and about 0.9 for 2026, as newer chips replace Hopper chips, which carry 1.1 to 1.5.
- Legal imports into China, per family: H20 about 8.5 (4.0 TB/s on 296 TFLOP/s of FP8; about 10 for the H20E sold from April 2025), AMD MI308X about 7.1, A800 about 2.0, H200 about 1.5, H800 about 1.1, and RTX GPUs about 2.1 (the GPU mix of Table 3c in the Appendix A spreadsheet). Because H20s carry so much bandwidth for little compute, legal imports make up about 41% of China’s bandwidth stock at end-2026, against 19% of its B300e.
- Smuggled chips: the mix assumed for each year (see the section on smuggling), about 1.6 in 2023, 1.3 in 2024, 1.1 in 2025, and 0.9 in 2026; about 1.3 for gray-market RTX 5090s.
- Chinese-designed chips: 1.375 for Huawei and Cambricon and 2.25 for the other Chinese designers in 2022–2025, and 1.58 and 2.58 in 2026, reflecting the 2026 chip mix. Huawei’s most common chips, the Ascend 910B and 910C (the majority of its 2024 and 2025 shipments, SemiAnalysis), carry about 1.3 (910B, 910C), Cambricon’s Siyuan 590 about 2.4 (keynote, via Epoch), and Huawei’s Ascend 950PR, sold from 2026, about 1.2 (Huawei; whitepaper).[29][203][204] The other designers’ most common chip, T-Head’s Zhenwu 810E, carries about 7 (Alibaba Cloud; leaked spec sheet; tender), and Kunlunxin’s P800 (Recode China AI), Hygon’s K100-AI (MirrorFrog), and MetaX’s C500 (flopper.io; Epoch) about 1.5 to 2; weighted by IDC’s chip counts (via Reuters: 2025, first half of 2026), the group averages about 3 in 2025 and about 2 in the first half of 2026.[205][206][207][208][209][210][211][212][213] Appendix B estimates how much HBM China can obtain and from where; the bandwidth of a chip depends on its memory type, not on where its HBM was made, so we do not split Chinese chips by HBM source.

The factors are single values. Drawing them in each model draw would widen the bandwidth ranges only slightly; their level matters more.

## We divide the world into ten regions

1. China, including Hong Kong and Macao
2. United States
3. Five Eyes (excluding US): Australia, Canada, New Zealand, UK
4. Europe: EU, Turkey, Norway, Switzerland, Ukraine, Iceland, Greenland, Western Balkans
   a. We exclude sanctioned countries (Russia, Belarus, Iran, and Afghanistan) from every region, since US export controls and sanctions leave them little AI data center capacity.
   b. Note the UK is part of Five Eyes, not Europe.
5. Japan, Korea, and Taiwan (sometimes referred to as East Asia ex-China)
6. India
7. SE Asia: Singapore, Malaysia, Indonesia, Thailand, Vietnam, Philippines, Cambodia, Laos, Myanmar, Brunei, Papua New Guinea
8. Middle East: Saudi Arabia, UAE, Qatar, Kuwait, Bahrain, Oman, Israel, West Bank and Gaza, Jordan, Lebanon, Iraq, Syria, Yemen
9. Latin America: Mexico, Brazil, Chile, Colombia, Argentina, Peru, and other Central and South America and the Caribbean
10. Other: Includes primarily Africa and Central Asia

We model the world by regions rather than countries because public data are thin for many individual countries. We group countries from a US policy perspective; for example, the UK is in the Five Eyes group rather than with Europe. For simplicity, we count a region as a US ally when the majority of its AI compute at end-2026 is in NATO members or major non-NATO allies (see Definition of US allies).

## AI chips take about one quarter from sale to operation

We assume AI chips take about one quarter (three months) from sale to operating in a data center, consistent with the lag Epoch uses in its AI Chip Owners analysis.[214] This means only AI chips sold until the end of September will be installed by the end of the year (on average).

Because AI chip production increases throughout the year (in both number and performance per chip), January–September sales hold less than three-quarters of a year’s compute: 59%, 62%, and 68% in 2023–2025 in Epoch’s quarterly chip-sales data.[215] We therefore count 65% of each year’s shipments at that year-end and the remaining 35% at the next. (We make an exception for China’s 2025 H20s and MI308Xs sold in the first quarter of 2025, which all count at end-2025 (see the section on world AI chip production).)

## We run a Monte Carlo simulation to propagate uncertainty

Most inputs have a median and an 80% interval (10th to 90th percentile). We sample all inputs 1,000,000 times and report the median and 80% interval of each result. TrendForce only publishes point estimates. We think it is 80% likely the TrendForce yearly totals for the world and for Huawei and Cambricon are within 25% of actual sales. We model the scaling factor for TrendForce as correlated across all years for both the world and for Huawei and Cambricon (Appendix A spreadsheet, Compute allocation tab, row 96, and China build-up tab, row 16). In our result tables, we scale medians so that parts add to the total (because readers may otherwise be confused). The tables still label these scaled values “median”, but strictly they are adjusted central estimates, not medians of the draws. At end-2026, this raises regional medians by 1% (United States) to 11% (Other) above the medians of their own draws; China’s rises by 5%, from 1.39 million to 1.46 million B300e. Parts with long upper tails rise more: the median of smuggled chips at end-2026 rises by about 15%, from 480,000 to the 550,000 B300e in Table A23. We calculate multiples, such as the US-to-China ratio, draw by draw, so the scaling does not affect them. This Appendix A Colab gives the full method, with code and parameters.[216]

## We round estimates following the Particle Data Group’s convention

*This rule applies throughout the paper.*

Every result gives the median MC output (for parts of a total, the scaled median described above), followed by p10 and p90. Following the Particle Data Group’s convention, we determine the decimal place for all three numbers from the smaller of the two distances from the median to the ends of the range, or from their average if the two differ by less than 10%.[217] If the first three digits of that distance are 100–354, we keep two significant figures; if they are 355–949, we keep one; if they are 950–999, we round the distance up to 1,000 and keep two. We round the median to the nearest value, the low end down, and the high end up.

For example, say our end-2026 estimate for China is 1,460,554 B300e (1,046,202–2,003,421) before rounding. The smaller distance of extremes to median is 414,352. To ensure our rounding can represent the difference between median and CI, we keep one significant figure of it (400,000) and round to hundred-thousands: 1,500,000 (1,000,000–2,100,000).

Shares and multiples, such as the ratio of US to Chinese compute, differ from counts in one way: we round all three numbers to the nearest value, so the low end can round up and the high end down. For multiples, we find the decimal place as we do for counts. For example, say a ratio is 11.075 (6.692–16.646) before rounding. The two distances, 4.383 and 5.571, differ by more than 10%, so we use the smaller, 4.383, keep one significant figure of it, and round to whole numbers: 11× (7–17×). For shares, we choose the number of decimals so that the median shows at least two significant figures if it is 1% or more and every number shows at least one. All three numbers get the same number of decimals, and we add decimals if two of them would otherwise be identical. For example, a share of 6.920% (4.612–10.540%) becomes 6.9% (4.6–10.5%), and a share of 75.22% (66.70–80.33%) becomes 75% (67–80%).

We round numbers without a range to about two significant figures. We give figures from sources and model inputs as reported.

# China estimate

We estimate AI compute available in China from three sources:

1. Chips from Chinese designers (e.g., Huawei, Alibaba, Cambricon)
2. Chips legally imported (e.g., NVIDIA H800, H20)
3. Smuggled chips

## TrendForce data and a multiplier give chips from Chinese designers (Table A28)

We use commercial data from TrendForce as of October 2026 for Chinese AI chip production. TrendForce only covers designers that sell more than 200,000 units a year. To include the other Chinese designers, we multiply TrendForce’s Huawei and Cambricon compute by 1.35× (80% interval 1.15–1.7; Table A28). We base the multiplier mainly on IDC market data on the other designers’ shipments (via Reuters).[212] We weight each designer’s shipments by its chips’ throughput and correct them with Enflame’s prospectus and MetaX’s annual report.[218][219] We round TrendForce’s yearly Huawei and Cambricon total to the nearest 100 B300e. We convert that total to FP4 B300e with fixed factors of 1/3 (2022–2025) and 0.38 (2026), and to bandwidth B300e with 1.375 and 1.58; the other Chinese designers get the same FP4 factors and 2.25 and 2.58 for bandwidth.

For each year in Table A28 we estimate the share of Chinese-designed AI chips made abroad, mostly at TSMC. Huawei and Cambricon were added to the US Entity List in 2019 and 2022, but Huawei still obtained millions of TSMC-made dies through shell companies in 2023 and 2024.[220][221][222] We estimate that about 92% of Chinese-designed compute had logic dies made abroad in 2023, 85% in 2024, and 79% in 2025. Teardowns of Ascend 910Bs and 910Cs found TSMC dies (Reuters, Bloomberg, SemiAnalysis).[223][224][34] Officials told CSIS that TSMC made more than 2 million 910B dies.[225] We assume the remaining AI logic dies (including from Huawei, Cambricon, and other designers) were made by SMIC in China. There are no reports of further diversion of TSMC capacity for Huawei after 2024.[223] **However, many Chinese AI chips sold in 2026 still contain logic dies made by TSMC**, because Huawei likely ordered far more logic dies than it could package and was thus still using its 2024 stockpiles in 2026. SemiAnalysis estimates that TSMC made more than 2.9 million Ascend dies for Huawei; we estimate that a fifth to two-fifths of them remained at the start of 2026.[29] Epoch expects the stockpile to run out in 2026.[41] Stockpiled dies should make up about 28% of the Huawei and Cambricon compute sold in 2026. Across all Chinese designers, this implies about 31% of the compute sold in 2026 will have logic dies made abroad. As a result, about 47% of China’s stock of Chinese-designed chips at end-2026 will have been made in China and 53% abroad.

Table A2 converts annual sales into year-end stocks: 65% of each year’s sales count at that year-end and 35% at the next (see the installation lag section). We calculate Table A2 with every input at its central value, while the figure below shows the model’s medians and 80% intervals.

## Table A2: Chinese-designed chip stock at year-end, point estimate (B300e)

| Year-end | 8-bit B300e | FP4 B300e | Bandwidth B300e | What the stock includes |
|---|---|---|---|---|
| **End-2023** | 13,838 | 4,613 | 22,166 | 35% of 2022 sales (Q4) + 65% of 2023 sales (Table A28). |
| **End-2024** | 63,491 | 21,164 | 101,702 | Prior year-end + 35% of 2023 + 65% of 2024 sales. |
| **End-2025** | 232,929 | 77,643 | 373,118 | Prior year-end + 35% of 2024 + 65% of 2025 sales. |
| **End-2026E** | 601,243 | 213,944 | 1,031,932 | Prior year-end + 35% of 2025 + 65% of 2026 sales. |

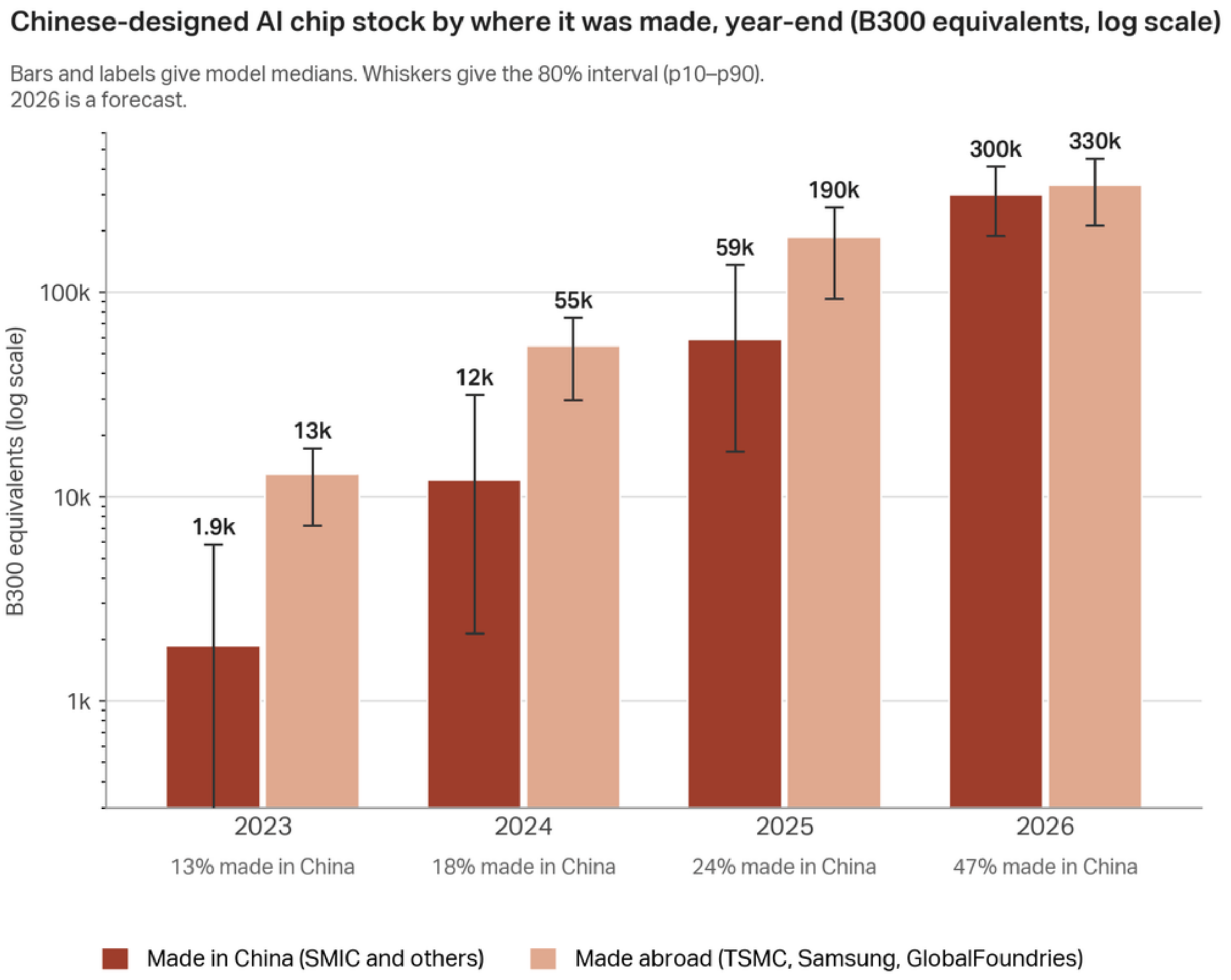

*Figure 19. Chinese-designed AI chips installed at each year-end, 2023–2026, by where their logic dies were made (in China or abroad), in B300e on a log scale. Bars are medians and whiskers 80% intervals.*

## Chinese companies legally bought millions of US-designed AI chips (Table A26)

Between October 2022 and end-2026, Chinese companies will have legally bought about 1.9 million AI chips designed to stay below export control thresholds: about 120,000 A800s, 115,000 H800s, 1.4 million H20s, 150,000 AMD MI308Xs, and about 80,000 licensed H200s in 2026. In 2025 and 2026 they also buy NVIDIA RTX workstation and China-edition gaming GPUs for AI servers (RTX Pro 6000D, RTX Pro 5000, and RTX 5090D): about 150,000 in 2025 and 1.1 million in 2026. NVIDIA unit counts for A800s, H800s, and H20s come from Epoch’s chip-sales data, although some H20s were installed outside of China.[215][226] We estimate AMD’s China sales by converting AMD’s China revenue at Epoch’s price of about $12,300 per chip.[227] We base H200 sales on NVIDIA’s quarterly filings and on reporting by the FT and Reuters, and count only H200s that reach a data center in mainland China or Hong Kong, not those stored in Hong Kong.[228][126][229]

Table A3 converts legal imports into year-end stocks with the 65/35 timing rule described in the installation lag section, except that all H20s sold in 2025 and the 57,000 MI308Xs sold in the first quarter of 2025 count at end-2025, because a US license requirement halted nearly all of those sales in April 2025.

### Table A3: Cumulative legal Western chip imports by year (B300e)

| Year-end | 8-bit B300e p10 | 8-bit B300e central | 8-bit B300e p90 | FP4 B300e central | Bandwidth B300e central | Contains |
| --- | --- | --- | --- | --- | --- | --- |
| **End-2023** | 34,100 | 40,800 | 59,400 | 13,600 | 54,000 | Q4 2022 A800s + 65% of 2023 sales. |
| **End-2024** | 74,600 | 101,100 | 140,000 | 33,700 | 415,000 | Q4 2022 A800s + all 2023 sales + 65% of 2024 sales. |
| **End-2025** | 114,700 | 166,000 | 244,000 | 58,200 | 928,000 | Q4 2022 A800s + all 2023–2024 sales + all 2025 H20s and Q1 MI308Xs + 65% of other 2025 sales. |
| **End-2026E** | 186,000 | 254,000 | 376,000 | 109,300 | 1,105,000 | Q4 2022 A800s + all 2023–2025 sales + 65% of 2026 sales. |

## Chinese companies smuggle large numbers of US AI chips

Since the first export controls in fall 2022, Chinese companies have smuggled in large numbers of US AI chips. We estimate each year’s smuggling flow; like other chips, 65% of a year’s arrivals count as installed at that year-end and 35% the next year. For 2024, we use the median of Epoch’s earlier smuggling model, about 160,000 H100e (63,000 B300e), and Epoch’s chip imports data for the high case.[54][55] For 2025, we use the median of Epoch’s smuggling analysis, about 190,000 B300e.[54] We add gray-market RTX 5090 gaming GPUs, which exceed the export threshold and which Epoch does not model, counted like the legal GPUs at 65% for each year’s purchases (roughly the share bought by September, which is installed by year-end): about 13,000 B300e in 2025 and 40,000 in 2026. For 2023, we scale the 2024 flow by H100 supply growth (650,000 H100s shipped in 2023 versus a forecast of about 1.75 million for 2024, per Epoch), which gives about 23,000 B300e.[230]

For 2026, we estimate a smuggling volume of about 180,000 B300e of data center chips, twice the first-half imports in Epoch’s chip imports data.[55] This breaks the trend of earlier years: from 2024 to 2025, smuggling grew about 3×, from about 63,000 to 190,000 B300e a year. We estimate a lower 2026 volume because we have some evidence that chip smuggling decreased in 2026 as a share of global compute:

- China’s server imports from Malaysia and Singapore fell about 80% year on year in the first half of 2026, after Malaysia required export permits (IFP, using Epoch’s data).[17][55]
- Prices for NVIDIA Blackwell chips more than doubled in the first half of 2026.[231]
- NVIDIA reduced its list of approved buyers in East and Southeast Asia by half, after they failed additional vetting.[177]
- The Supermicro case, in which US prosecutors charged the company’s cofounder and two others in March 2026 with diverting servers to China from about $2.5 billion of purchases, caused others to tighten checks on end customers.[179]

However, there is also evidence that smuggling likely continued, e.g., through Europe and the Middle East.[179] In October 2026, Malaysian customs seized 30 AI servers believed to be linked to a syndicate behind five attempted smuggling operations, including a June seizure of 72 servers (AP).[232] We thus estimate that smuggling continued throughout 2026, for a median of 180,000 B300e of data center chips.

Given uncertainty in both the overall volume of smuggling and the potential increase or decrease, our 2026 estimate is particularly wide. Our low case of 70,000 B300e assumes smuggling mostly stopped after June, and part of Epoch’s customs-based estimate is legal RTX sales.[55] For the high case we assume smuggling may have increased from 2025 to 2026, as it did in previous years, for 450,000 B300e. Including gray-market RTX 5090s, our median for all smuggled chips arriving in 2026 (by year of arrival, before the installation lag) is about 220,000 B300e.

Table A27 gives the full smuggling estimate: central values of 23,000 B300e in 2023, 63,000 in 2024, 203,000 in 2025, and 220,000 in 2026 (model 10th and 90th percentiles for 2026: 110,000–530,000).

In our Monte Carlo simulation, we model smuggling as correlated across years, given the years share similar uncertainty. This means if the model draws a low value for 2023, it will also draw a low value for 2026.

As one check of our estimate, we compare it with SemiAnalysis’s November 2026 estimate that 1.5 GW of restricted NVIDIA chips have ended up in China.[57] To do so we convert our estimate as follows:

- 2023 and 2024, entirely H100s at 1.45 kW each
- 2025, a 50/50 split of H100s and B300s (at 2.1 kW each)
- 2026, entirely B300s

At our median, this corresponds to 1.2 GW of IT power. SemiAnalysis is thus slightly above our estimate, but within our 80% interval.[57] If the SemiAnalysis figure refers to facility rather than IT power, it would match our median almost exactly.

### China’s installed AI chips come from three sources

The figure below shows our estimated breakdown of China’s AI chips by source.

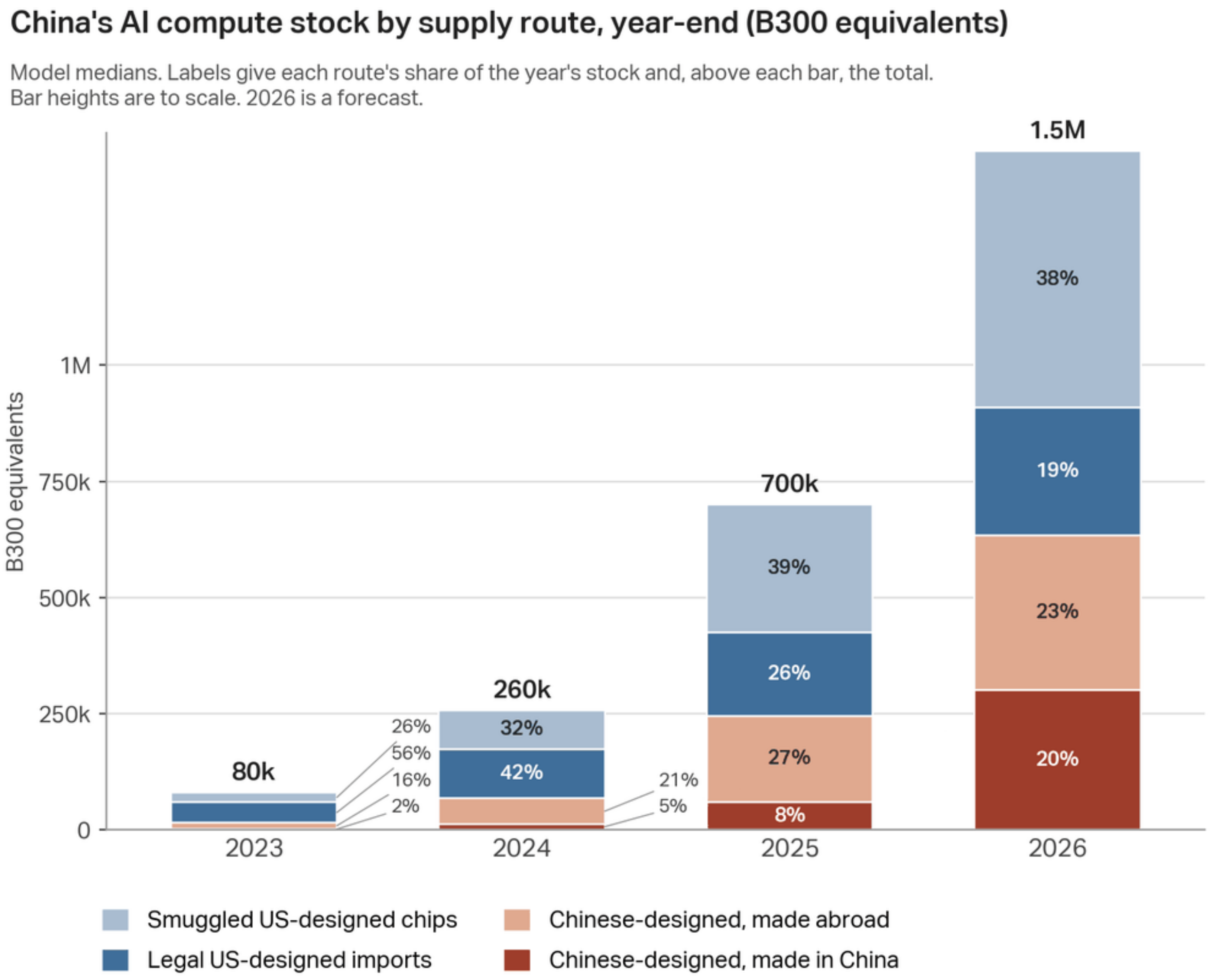

*Figure 20. China’s installed AI compute at each year-end, 2023–2026, by supply route: smuggled and legal US-designed chips, and Chinese-designed chips made abroad or in China, in B300e; medians.*

## Estimate for remaining regions

We allocate the share of global compute that did not go to China to the remaining regions, about 84% of the stock at end-2023 and 93% at end-2026. We give each region the same share of a year’s chips as it had of the AI data center IT capacity (MW) added that year. For instance, if in a given year the world added 10 GW of AI data center capacity, and Europe added 500 MW, then we allocate 5% of new chip production installed that year to Europe.[101]

All regions outside China combined added about 30 GW of AI IT capacity from 2023 to 2026, rising from 1.5 GW in 2023 to 15.5 GW in 2026. The United States alone accounts for 25 GW, or 81%.

All MW and AI-share inputs come from public sources; TrendForce’s shipment totals serve as a ceiling and cross-check.

We estimate each region’s AI MW for each year as the product of two inputs.

- First, total data center IT capacity added, in MW of critical IT load counted once operational; where a source reports facility power, we divide by a cited power usage effectiveness (PUE) to get IT power.
- Second, the share of those additions that will most likely host AI chips. Where a source reports the AI share for a region and year, we use it. Otherwise, we estimate the share from the installations we know of and from Epoch’s chip imports data.[55]

Each input has a median, 10th, and 90th percentile. All inputs and their reasoning are in the Appendix A spreadsheet; the sections below summarize each region.

## US

We base the US estimate mainly on FERC and SemiAnalysis data. For total data center additions, we use FERC’s data center capacity for 2023 and 2024, converted from facility power to IT power, and SemiAnalysis’s estimates for 2025 and 2026.[233][234] For the AI share, we mainly use SemiAnalysis: its March 2024 projections of US AI capacity for 2025 and 2026, about 80% of additions, and for 2023 the US part of its estimate of AI capacity added outside China.[235][236] For 2024, SemiAnalysis’s projections imply that non-AI additions fall by more than half, which is unrealistic, so we reduce the AI share accordingly.

## Europe

We use two main data sources for total data center buildout: EUDCA’s country tables (for 2024–2026), and Knight Frank’s forecasts (for 2025 and 2026).[237][238] We lack a comprehensive data source for 2023, so we scale up the additions of four countries with good data.

We estimate the AI share separately for the three segments in EUDCA’s data, because AI clusters concentrate in large sites: retail and wholesale colocation (one segment), scale colocation (very large sites, mostly for cloud and AI customers), and hyperscaler-owned capacity.[237] We use CBRE as one of few sources to state an AI share directly.[239]

[101] We think this is a reasonable proxy, though it may miss capacity installed in existing data centers. See the limitations section for discussion of this effect.

## Southeast Asia

Malaysia, mainly the state of Johor, accounts for most of Southeast Asia’s new capacity. For total data center additions, we combine counts and forecasts from Cushman & Wakefield, SemiAnalysis, and JLL (via The Edge) for Malaysia, and broker surveys for Singapore, Jakarta, Bangkok, and Manila.[240][236][241] For 2023 and 2024, we base the AI share on the AI chips the region imported, per Epoch’s chip imports data.[55] For 2025, we estimate roughly half of additions were AI capacity, based on SemiAnalysis’s Malaysia estimate; for 2026, about 40%, based on the region’s AI chip imports in the first half of the year.[236]

## Five Eyes (excluding US)

For data center capacity additions, we use association and broker reports, such as EUDCA for the UK and Data Centres Australia for Australia, and adjust for areas they do not cover.[237][242] For the AI share, we count major known projects, such as Google’s Waltham Cross, CoreWeave’s site in Cambridge, Ontario, and Firmus’s Melbourne building.[243][244][245] Given limited data, we start from our Europe AI share estimate, except in Australia and New Zealand, where we assume a lower share.

## India

For total data center additions, we use SemiAnalysis’s January 2025 forecast and several colocation surveys (adjusted by 14% for non-colocation data centers).[236][246] For 2023–2025, we base the AI share on Wood Mackenzie’s estimate of India’s AI-dedicated capacity by 2025, assuming the capacity doubled each year.[247] For 2026, we use the AI chips that arrived in the first half of the year, per Epoch’s chip imports data, doubled for the full year.[55]

## Middle East

We add up several data center capacity sources for 2023 and 2024 and use Knight Frank’s regional forecasts for 2025 and 2026.[238] Knight Frank made its 2026 forecast before the Iran war, so we cut the forecast by about 45% for war-related delays. For 2023–2025, we base the AI share on Epoch’s chip imports data; for 2026, we add up named AI projects, mainly 150 MW of the 200 MW first phase of Stargate UAE, which Reuters reports remains on track, and HUMAIN in Saudi Arabia.[55][248][249][250]

## Japan, Korea, and Taiwan

For annual data center additions, we use city-level estimates, such as DC Byte’s for Tokyo and Osaka, and scale them up to national totals.[251] For Taiwan, we additionally use forecasts by the Ministry of Economic Affairs (MOEA).[252] For the AI share, we add up named AI clusters, such as KDDI’s Osaka Sakai AI data center, and add an estimate for hyperscalers’ GPUs, whose number is unknown; for 2024 and 2025, we combine the total with Epoch’s chip imports data for Japan.[253][55]

### Latin America

Data on Latin America are scarce. For total data center additions, we combine SemiAnalysis’s January 2025 forecast for Brazil with CBRE’s colocation counts for Querétaro (Mexico), Santiago (Chile), and Bogotá (Colombia).[236][254]

Overall AI activity is low in Latin America. We base our AI share on a small number of known projects, with wide ranges: the hyperscale and AI installations that drove Querétaro’s growth, Oracle’s GPU cloud in Brazil, and, in 2026, Microsoft’s new AI data centers near Campinas.[254][255][256]

### Other

Other covers mainly Africa and Central Asia. For total data center additions, we use Xalam Analytics’ estimates for Africa in 2023 and 2024, named projects in 2025, and Knight Frank’s forecast for 2026, plus a small adjustment for Central Asia and other markets.[257][238] We found few AI installations of known size, so we use small AI shares with wide ranges, based on Teraco’s new JB5 building in Johannesburg and, in 2026, Firebird’s AI factory in Armenia.[258][259]

## Definition of US allies

We count a region as a US ally when the majority of its AI compute at end-2026 is located in NATO members or major non-NATO allies (MNNAs).[260] This includes:

- Five Eyes (all NATO or MNNAs)
- Europe (about 90% of AI compute is in NATO members; most of the remainder is in Ireland and Switzerland)
- Japan, Korea, and Taiwan (all MNNAs[102])

We do not count regions where the majority of AI compute is located outside NATO members and MNNAs. This includes:

- China
- India
- Southeast Asia (Thailand and the Philippines are MNNAs but host only about a tenth of the region’s AI compute; most is in Malaysia and Singapore)
- Latin America (Brazil, Argentina, and Colombia are MNNAs, but most of the region’s AI compute is in Mexico, which is not an MNNA)
- Middle East (Saudi Arabia[103], Israel, Qatar, Kuwait, Bahrain, and Jordan are MNNAs, but most of the region’s AI compute is in the UAE)
- Other

[102] Taiwan is treated as an MNNA by law (P.L. 107-228) without formal designation.[261]

[103] Saudi Arabia was designated an MNNA in January 2026, after the President announced the designation in November 2025.[262]

# Accuracy and limitations

## Our capacity estimates fall somewhat below what TrendForce’s chips imply

As a check on our capacity estimates, we convert TrendForce’s AI chip production each year into the GW of IT capacity those chips would need and compare it with the AI data center GW we estimate was added outside China (Table A4).

### Table A4: AI IT capacity added outside China each year, our estimate vs. TrendForce

| Year | Our AI capacity added (GW) | Implied by TrendForce chips, accounting for installation lag (GW) | Our estimate as % of TrendForce |
|---|---|---|---|
| **2023** | 1.5 | 2.2 | 66% |
| **2024** | 4.4 | 5.9 | 74% |
| **2025** | 8.7 | 11.8 | 74% |
| **2026** | 15.5 | 22.9 | 68% |

We expect our totals to fall somewhat below TrendForce, because some fraction of AI chips gets installed in existing, rather than new, data center capacity. However, being consistently below TrendForce implies that our installation lag may be too short.

In every year, our estimate is about two-thirds to three-quarters of the GW that TrendForce’s chips imply (66–74%).

## Our estimates have seven main limitations

1. AI share of data center capacity is difficult to estimate. Outside the United States few operators disclose AI capacity, so we estimate most shares by scaling up known installations.
2. The 2026 shares are sensitive to the US AI data center buildout and our main sources disagree significantly. Our median relies on SemiAnalysis’s forecast of 18 GW of IT additions.[234] Knight Frank estimates only about 8.3 GW added in North America in 2026, but likely misses much behind-the-meter capacity.[238]
3. We only count new AI capacity. This includes bitcoin-mining sites converted to AI, such as IREN’s sites in Canada, because SemiAnalysis’s US data center model, which is the basis of our US estimate, counts US conversions too.[263][234] Some share of AI chips is installed in previously existing data centers, but since our estimates entirely rely on added MW, we have no principled way of accounting for this. As a result, we likely under-credit regions that already had a large stock of pre-2023 data center capacity relative to post-2022 buildout, such as Europe and Five Eyes. We think fully accounting for AI chips installed in existing facilities could change region shares in a given year by up to 5 percentage points but does not meaningfully change our end-2026 estimate.

4. We may underestimate the United States because we assume that each MW of new AI capacity in a given year holds the same chip mix in every region. Large US hyperscalers may install the most performant chips earlier, such as GB300s in 2026, because they have more capital and get the earliest allocations of new chips, while foreign installations may take longer. For the same reason, we likely overestimate Southeast Asia, where Chinese companies use part of the new capacity for lower-performance chips. ByteDance, for example, leased capacity in Malaysia for CPUs and for GPUs that export controls allow, such as NVIDIA’s H20 (SemiAnalysis, January 2025), which is worth about 0.06 B300e.[236]
5. For many AI data center projects, time to power mainly determines the first installation date. However, some data centers built for AI, especially abroad, may also receive power before they receive the chips, for example projects started to meet government targets before tenants have signed. We still allocate chips to them in the year they are completed, so we may overstate regions with many such projects. This may have been the case in the Middle East between 2023 and 2025.
6. We do not model chip retirements. Chip production and performance grow fast each year, so older chips are a small share of the world total.
7. We leave out chips installed before late 2022. We allocate chips to data center capacity added from 2023 on, so our stock starts with the last 35% of 2022 sales. This leaves out about 170,000 B300e sold earlier in 2022 and roughly 100,000–150,000 B300e of older chips, mostly NVIDIA A100s and V100s and Google TPUs (a rough estimate). Together, about 250,000–350,000 B300e, before retirements, are missing: more than half of our end-2023 world total of 490,000 B300e, but under 2% of the end-2026 total. If China held 10–25% of these chips (NVIDIA’s chief financial officer said in August 2023 that China had historically been 20–25% of its data center revenue), its end-2023 share would be about 14–20% instead of 16%, and its end-2026 share would rise by at most 0.3 percentage points.[59] Our end-2023 and end-2024 results therefore describe chips sold since late 2022, not the full installed stock.[104]

## Our US share is somewhat higher than Epoch’s

We use Epoch’s smuggling estimates for 2024 and 2025, and its chip imports data to check regional AI shares, and to estimate 2026 smuggling into China.[54][55] Epoch uses declared chip arrivals in various types of customs data, while we allocate TrendForce’s world chip supply by global AI data center capacity buildout.

Our US share at end-2026 (75%) is somewhat higher than Epoch’s 72% of arrivals from 2022 through June 2026.[55] Two factors likely explain the gap (like Epoch, we count chips without native FP8, such as NVIDIA’s A800 and Huawei’s Ascend 910B and 910C, at their INT8 rate):

[104] AI chips sold in 2023 add up to about 610,000 B300e, against about 21 million installed at end-2026 and about 48 million expected to be sold in 2027 alone. Even if 10% of the chips installed by end-2023 retired by end-2026, the end-2026 stock would fall by only about 0.2%.

- Epoch’s data end in June 2026, and the United States took 78% of first-half 2026 arrivals; if this share continues, Epoch’s end-2026 number will be closer to ours.
- Epoch undercounts AI chip production relative to TrendForce by about 25%. Many of those chips likely went into US data centers.

Detailed results and inputs (Tables A5 to A41): see Data tables at the end of the report.

# Appendix B: Chinese memory production and imports

**This appendix estimates shares of Chinese AI chip production that relied on Chinese-made (domestic) vs. non-Chinese (foreign) memory and HBM vs. DDR.** In Appendix A we estimated Chinese designers’ total chip sales and what fraction of their logic dies was manufactured at Chinese vs. foreign foundries. It found that by end-2026, China will sell and install[105] 330k B300e of AI chips based on logic dies from foreign foundries and 300k B300e of AI chips based on logic dies made in China. These totals are in 8-bit B300e, which counts each chip at the highest of its FP8, INT8, and FP16 performance. This appendix estimates what share of Chinese chips that use China-made logic dies rely on Chinese-made vs. imported memory. We lack evidence for cases of non-Chinese logic paired with Chinese-made memory and so do not include rows for those cases.[106]

### Table B1: Chinese-made and non-Chinese memory used in Chinese-designed AI chips

| End-2026 installed base, B300e | Compute (8-bit) | | | Memory bandwidth | | |
| --- | --- | --- | --- | --- | --- | --- |
| | **p10** | **p50** | **p90** | **p10** | **p50** | **p90** |
| **Logic made outside China** | 210k | 330k | 460k | 340k | 560k | 800k |
| ***HBM from outside China*** | *207k* | *324k* | *448k* | *330k* | *543k* | *770k* |
| ***DDR from outside China*** | *3.2k* | *6.2k* | *12k* | *9.5k* | *17k* | *30k* |
| **Logic made in China** | 190k | 300k | 420k | 320k | 530k | 770k |
| **Memory from outside China** | 157k | 265k | 385k | 265k | 472k | 711k |
| ***HBM from outside China*** | *150k* | *257k* | *373k* | *251k* | *454k* | *684k* |
| ***DDR from outside China*** | *3.0k* | *7.1k* | *16k* | *9.3k* | *18k* | *32k* |
| **Memory made in China** | 25k | 34k | 44k | 38k | 53k | 78k |
| ***HBM made in China*** | *3.2k* | *7.5k* | *17k* | *7.9k* | *19k* | *42k* |
| ***DDR made in China*** | *18k* | *27k* | *30k* | *24k* | *34k* | *43k* |

**We estimate that China has produced enough HBM domestically to support 7.5k (3.2–17k) 8-bit B300e for its end-of-2026 installed base of Chinese-designed chips.**

- **Production.** In September 2026, Epoch estimated that CXMT and XMC will supply enough HBM for about 210k 950DTs (96 GB) in 2026, about 1.3M 16 GB stacks (80% interval: 0.7–2.1M), with

[105] We estimate it takes about 3 months between AI chip sale and installation, so not all chips made in 2026 are installed by the end of the year.

[106] To generate all HBM and DDR estimates in Table B1, we perform a 1-million-draw Monte Carlo. Medians add up across rows to within about 1%, but P10s and P90s do not.

XMC's HBM capacity at 10% of CXMT's.[107][41] A September 2025 SemiAnalysis estimate (quantified in more detail by IFP) suggested that CXMT would make about 2.2M HBM stacks in 2026.[29][80] The adjusted Epoch estimate is consistent with an April 2026 report that CXMT delayed its HBM3 mass production so that it was "unlikely in 2026" and an October 2026 report that CXMT's HBM3E would reach limited production only around year-end, at 20–30% yields.[264][265] We therefore use Epoch's estimate. Since Epoch only models Huawei’s demand (75% of CXMT's output plus all of XMC's), we scale the estimate to 100% of CXMT’s capacity and rerun Epoch’s model.[266] This results in about 1.7M stacks sold of HBM by end-2026 (80% interval: 1.05–2.7M).[108]

- **Packaging yield loss:** We assume 75% (80% interval: 60–90%) of the 1.7M CXMT and XMC stacks, about 1.3M, end up in working chips. Industry sources told CSIS in March 2025 that ~75% of Ascend 910Cs survive advanced packaging; SemiAnalysis assumes 70% and Epoch 80% (90% interval: 70–90%).[225][29]
- **Lag:** Per Appendix A, we assume that AI chips are installed three months after sale, so that only 65% of a typical year’s production is installed by the end of that year. HBM adds a further lag: We estimate it is sold ~4 months (3–6 months) before the sale of the AI chip that uses it. For NVIDIA, the gap is ~3 months: it buys HBM itself and holds ~3 months of inventory, and NVIDIA began selling H200s about three months after Micron started volume production of their HBM3E.[267][268][269] We add a month for Huawei because Chinese packaging is slower; SJSemi, which does about 85% of mainland China's 2.5D packaging, reports a production cycle of one to three months and CXMT's HBM is new.[270] Therefore, a 2026 stack counts only if it was sold by about the end of May 2026: 12 months, minus 4 from HBM sale to AI chip sale, minus 3 from AI chip sale to installation. SemiAnalysis expects CXMT's HBM capacity to grow sixfold during 2026.[271] Growing exponentially, January to May then produce about 22% (11–29%) of the year's output. We count that share, plus all of 2025's ~50k Chinese-made HBM stacks.[109]
- **Conversion to memory bandwidth and 8-bit B300e:** We assume each 16 GB of domestic HBM provides ~0.45 TB/s of bandwidth (0.30–0.80), i.e., about what HBM2E delivers, and the stacks we count were sold before CXMT commercially produced any HBM3. Huawei's HiZQ 2.0 delivers 0.44–0.67 TB/s per 16 GB.[41] The resulting ~0.32M working stacks (0.16–0.58M) therefore provide about 150,000 TB/s. Divided by the B300's 8 TB/s, that is about 18.5k memory bandwidth B300e (7.9–42k), or 3.6% (1.4–9.2%) of the 530k memory bandwidth B300e of all domestic-made Chinese chips (Table B1). We convert this to 8-bit B300e at the ratio of the Ascend 950DT, the Huawei chip that uses domestic HBM. The 950DT has 1,000 TFLOP/s at FP8 (0.2 B300e) and 4 TB/s of memory bandwidth (0.5 memory bandwidth B300e), or 0.4 8-bit B300e per memory bandwidth B300e.[272] That gives about 7.5k 8-bit B300e (3.2–17k).

---

[107] This is the median we obtain when running Epoch's code; its headline figure of 240k 950DTs (1.4M stacks) sets every input at its median.

[108] Epoch counts HBM in their estimates if it is five months past wafer start. For example, that means only HBM with wafer starts up to the end of July will count in the FY2026 estimate. We treat this as generally corresponding to HBM being sold in FY2026, since sale generally occurs about five months after wafer start.

[109] China did not produce HBM before 2025.

- **Allocation to Chinese AI chips.** We assume all domestic-made HBM is paired with domestic-made logic. Huawei’s own HBM for the domestic-made 950DT, HiZQ 2.0, is a custom design built with CXMT dies.[271] For foreign logic, we set Chinese-made HBM to zero, and leave it out of the table, because we found no report or teardown where imported logic dies were combined with domestic memory. Every 910C teardown found Samsung or SK hynix HBM2E.[224]

**We estimate that 6.2k (3.2–12k) 8-bit B300e of Chinese-designed, foreign-made logic dies and 33k (30–38k) of Chinese-designed, domestic-made logic dies use domestic or foreign-made DDR instead of HBM, and that 27k (18–30k) of the domestic-made ones use Chinese DDR.**

- **Huawei and Cambricon.** Per TrendForce's chip production estimates, the two firms' DDR chips add about 29k 8-bit B300e, nearly all on domestic-made logic. Most is Huawei's domestic-made 950PR. Reuters' sources say the 950PR "uses traditional DDR memory" and Epoch says it "likely uses a non-HBM DRAM solution with characteristics closer to LPDDR."[273][41] Huawei and SemiAnalysis call its HiBL 1.0 memory HBM, but SemiAnalysis's breakdown of its bandwidth (8 stacks × 256 bits × 6.4 Gbps) implies an LPDDR-class interface.[274] The rest is Cambricon's low-end domestic-made cards and its TSMC-made MLU370s from 2022–2023, which use LPDDR5.
- **Other designers.** TrendForce covers only Huawei and Cambricon, and per Appendix A other Chinese designers add 35% (15–70%) on top of those two firms' compute. We assume other Chinese designers' chips use DDR for the same share of their compute as Huawei's and Cambricon's. Therefore, we multiply the two firms' DDR chips by the same 1.35 (1.15–1.70), adding ~10k 8-bit B300e (4.4–20k). We split this DDR between foreign and domestic-made logic in proportion to the two totals.
- **Who made the DDR.** For foreign logic, all DDR is foreign. The Cambricon MLU370s shipped before China's first LPDDR5 (CXMT, November 2023), and only Samsung, SK hynix, and Micron make GDDR6 in volume (TechInsights found Samsung GDDR6 on Moore Threads' S80).[275][276] For domestic-made logic, we count most of the 950PR's DDR as Chinese, because Epoch argues that the 950PR’s DDR appears to be custom designed and sourced from CXMT, whose LPDDR5 runs at 6.4 Gbps per pin, the speed SemiAnalysis gives for HiBL.[41] Additionally, the 950PR’s HiBL stacks need bare DRAM dies, which are harder to buy through intermediaries than the packaged Korean DRAM found in Huawei phones, and Samsung, SK hynix, and Micron have been barred from selling to Huawei since 2020.[277] For Cambricon's low-end cards (DRAM maker unknown) and other designers' DDR chips (many are GDDR6 cards), we count a minority as Chinese.[110] Therefore, of the ~33k 8-bit B300e on domestic-made logic, about 27k (18–30k) use Chinese DDR and 7.1k (3–16k) foreign DDR.

[110] This share mixes two groups, weighted by their compute on TrendForce's volumes. Cambricon's low-end domestic-made cards use LPDDR5, which CXMT makes in volume, and since December 2022 Cambricon has been under the foreign direct product rule, so Samsung, SK hynix, and Micron need a US license to sell to it.[278] But packaged LPDDR5 can be bought through intermediaries, as SK hynix chips in Huawei phones showed, so we count some of it as Chinese.[277] Other designers' DDR chips are mostly GDDR6 cards, such as Moore Threads' S4000, and only Samsung, SK hynix, and Micron make GDDR6 in volume: CXMT makes DDR5 and LPDDR5/5X and has begun LPDDR6, but not GDDR.[279][280] We count a smaller share of them as Chinese, for the few that use LPDDR. Combined, that is a minority.

**By process of elimination, all other logic dies pair with foreign HBM: 324k (207–448k) 8-bit B300e foreign logic dies and 257k (150–373k) domestic-made logic dies.** We subtract DDR chips from the foreign-logic total of 330k (210–460k); the remaining chips are mostly 910Bs and 910Cs made from stockpiled TSMC dies, with Korean HBM2E. We subtract domestic HBM and both DDR rows from the domestic-logic total of 300k (190–420k); the remaining chips are domestic-made Huawei and Cambricon chips, which depend on "high-bandwidth memory still sourced from SK Hynix and Samsung."[281] We repeat these steps for calculating memory bandwidth B300e, using each chip's own memory bandwidth where known.

**We find that China obtained about 6–10M HBM stacks beyond domestic production and documented legal Samsung shipments before the December 2024 controls, through smuggling or undocumented stockpiling.** Based on our estimate of Chinese chip sales, Chinese-designed chips installed by end-2026 hold about 14–15M HBM stacks (16 GB-equivalent). SemiAnalysis claims 13.2M foreign stacks shipped into China from 2023 to mid-2025: 11.4M from Samsung before the December 2024 HBM controls, and 1.8M in the first half of 2025 shipped by CoAsia and Faraday, purportedly packaged in non-functional chips to get around the controls.[111][29] Epoch's estimates imply about 0.75M more stacks were smuggled in March–May 2026, and domestic production adds about 0.4M stacks (0.32M after packaging losses).[41] Based on our estimate, at a packaging yield of 70–80%, another 3–7M stacks must have been smuggled or stockpiled, on top of the 1.8M and 0.75M above. SemiAnalysis counts only Samsung's direct shipments and the CoAsia and Faraday route, so some or all of this residual could be SK hynix HBM acquired before the controls: teardowns have found SK hynix HBM2E in 910Cs, but no source quantifies its shipments to China. One smuggling scheme reportedly involved packaging HBM with low-end processors, so that export controls would not apply to the packaged device; then, in China, technicians melted the solder to remove the HBM, with high failure rates.[282][283] Neither report gives volumes. Table B2 summarizes these numbers.

## Table B2: HBM stacks in Chinese-designed chips installed by end-2026

| HBM stacks (millions of 16 GB-equivalents) | | Source |
| --- | --- | --- |
| **In working chips installed by end-2026** | 14–15 | CTS estimate (TrendForce volumes, 1.35 multiplier) |
| **Needed, before 20–30% packaging losses** | 17.5–21.5 | CTS estimate |
| ***Samsung, shipped before the December 2024 controls*** | *11.4* | *SemiAnalysis (Sept 2025)* |
| ***CoAsia and Faraday, first half of 2025*** | *1.8* | *SemiAnalysis (Sept 2025)* |
| ***Smuggled, March–May 2026*** | *0.75* | *Epoch (Sept 2026)* |
| ***Made in China (CXMT and XMC)*** | *0.4* | *CTS estimate* |
| ***Residual: smuggled, or acquired before the controls from uncounted sources such as SK hynix*** | *3–7* | *Needed minus the four rows above* |
| **Total beyond Samsung's pre-control shipments and domestic production** | 6–10 | CoAsia and Faraday, Epoch, and residual rows |

[111] Under current export controls, packaged chips that include HBM can be shipped to China as long as they are below certain performance thresholds, even if the raw HBM is restricted for export into China.

# Appendix C: Chinese companies’ compute access

## Overview

We estimate the total compute access at end-2025 and at end-2026 for each of seven Chinese AI developers: ByteDance’s Seed team, Alibaba’s Qwen team, Tencent’s Hunyuan team, DeepSeek, Moonshot, Zhipu (Z.ai), and MiniMax. We combine two kinds of estimates: bottom-up estimates based on reported AI chip purchases and rentals, and top-down estimates based on what a company spends on compute. Our inputs substantially build on our estimate of installed capacity by location (Appendix A).

All inputs and reasoning are detailed in the Appendix C spreadsheet.

Below, we briefly explain the methods used for each company. For each company, we estimate end-2025 first and build end-2026 on it: what the company had at end-2025 plus what it added during 2026. Each company section follows that order.

### Table C1: Compute available to Chinese AI developers at end-2026 and end-2025, in B300 equivalents (B300e), bandwidth B300 equivalents, and FP4 B300 equivalents, median (80% interval)

| Developer | End-2026, B300 equivalents (B300e) | End-2026, bandwidth B300 equivalents | End-2026, FP4 B300 equivalents | End-2025, B300 equivalents (B300e) | End-2025, bandwidth B300 equivalents | End-2025, FP4 B300 equivalents |
| --- | --- | --- | --- | --- | --- | --- |
| **ByteDance** | 640k (400k–1.23M) | 930k (580k–1.78M) | 340k (210k–660k) | 260k (160k–420k) | 480k (290k–760k) | 100k (60k–170k) |
| **Seed team** | 350k (180k–690k) | 510k (260k–1.00M) | 190k (90k–370k) | 130k (60k–230k) | 240k (110k–410k) | 51k (24k–89k) |
| **Alibaba** | 240k (150k–410k) | 550k (350k–940k) | 120k (70k–200k) | 130k (90k–220k) | 350k (230k–580k) | 53k (35k–87k) |
| **Qwen team** | 110k (50k–200k) | 250k (110k–470k) | 53k (24k–97k) | 62k (29k–109k) | 160k (70k–290k) | 24k (11k–43k) |
| **Tencent** | 210k (130k–400k) | 450k (280k–840k) | 91k (57k–172k) | 107k (75k–187k) | 310k (210k–540k) | 42k (29k–74k) |
| **Hunyuan team** | 80k (30k–170k) | 170k (60k–350k) | 35k (14k–72k) | 35k (14k–69k) | 100k (40k–200k) | 14k (5k–27k) |
| **DeepSeek** | 35k (20k–64k) | 53k (31k–96k) | 22k (12k–39k) | 15k (6k–24k) | 30k (12k–48k) | 6k (2k–10k) |
| **Moonshot** | 33k (16k–65k) | 54k (27k–106k) | 14k (7k–28k) | 5.8k (2.5k–12.7k) | 10k (4k–22k) | 1.9k (800–4.3k) |
| **Zhipu** | 44k (23k–91k) | 56k (29k–115k) | 16k (8k–33k) | 13k (8k–21k) | 16k (10k–26k) | 4.4k (2.7k–7.0k) |
| **MiniMax** | 38k (24k–58k) | 58k (37k–88k) | 16k (10k–24k) | 7.4k (4.8k–11.9k) | 9.2k (6.0k–14.8k) | 2.5k (1.6k–4.0k) |
| **Top five Chinese AI teams, average** | 130k (80k–220k) | 220k (140k–360k) | 65k (41k–108k) | 52k (32k–79k) | 110k (70k–170k) | 20k (12k–31k) |
| **US ÷ China (top-five averages)** | 10× (6–18×) | 6.2× (3.6–10.5×) | 13× (8–22×) | 9.5× (5.9–15.7×) | 5.2× (3.3–8.6×) | 13× (8–22×) |
| **Growth in 2026, top five Chinese teams** | 2.5× (2.1–3.3×) | 1.98× (1.68–2.51×) | 3.2× (2.7–4.3×) | | | |

Source: Appendix C spreadsheet, Summary tab and the tab with other chip metrics, read December 2, 2026. Company rows are owned plus rented compute; team rows are the part each model team uses. Bandwidth B300e counts a chip’s memory bandwidth ÷ 8 TB/s, the memory bandwidth of one B300 in a GB300 NVL72 system. FP4 B300e counts its FP4 throughput ÷ 15,000 TFLOP/s; a chip without native FP4 counts at its best 8-bit rate, or else FP16. We convert each company’s B300e with one factor per unit and year-end: the average bandwidth (or FP4) B300e per B300e of its chip types (AI Hardware Database), weighted by the median B300e of each chip type on its tab. We multiply the low, median, and high B300e by the factor, so the bandwidth and FP4 ranges scale with the B300e ranges. The Seed, Qwen, and Hunyuan teams use their company’s factors, which are in the next table. The top five are Seed, Qwen, and Hunyuan in every column; in B300e and bandwidth B300e, Zhipu and MiniMax join them at end-2026 and DeepSeek and Zhipu at end-2025; in the third column for each year, DeepSeek and Zhipu at both dates. We simulate the averages, the multiple, and the growth in each simulation run. The US average is in Appendix D; its FP4 values use the FP4 B300e per B300e of all compute outside China (0.54 at end-2025, 0.63 at end-2026), since we have no FP4 data by US company, which may make them too low for labs that use mostly NVIDIA Blackwells and too high for labs that use mostly TPUs or Trainium.

## Table C2: Main inputs to each developer’s estimate, and bandwidth and FP4 B300 equivalents per B300e at end-2026 / end-2025

| Developer | Main inputs | Bandwidth B300 equivalents per B300e, end-2026 / end-2025 | FP4 B300 equivalents per B300e, end-2026 / end-2025 |
|---|---|---|---|
| **ByteDance** | Shares of China’s chips; compute rented abroad, estimated from spending on rent and from reported deals (Oracle, Aolani, leased data centers, US rentals) at equal weight; rentals in China | 1.5 / 1.8 | 0.53 / 0.40 |
| **Seed team** | Shares of ByteDance’s compute used for training and research and for serving | | |
| **Alibaba** | Shares of China’s chips; T-Head chips; Megaspeed and other rentals | 2.3 / 2.6 | 0.48 / 0.39 |
| **Qwen team** | Shares of Alibaba’s compute by use | | |
| **Tencent** | Shares of China’s chips; Enflame chips; rentals in China and abroad | 2.1 / 2.8 | 0.43 / 0.39 |
| **Hunyuan team** | Shares of Tencent’s compute by use | | |
| **DeepSeek** | Shares of China’s chips; leased Blackwells; 2026 spending | 1.5 / 2.0 | 0.61 / 0.41 |
| **Moonshot** | Revenue and training budget; Alibaba cluster | 1.6 / 1.7 | 0.44 / 0.33 |
| **Zhipu** | Reported spending and chips; September financing | 1.3 / 1.2 | 0.36 / 0.33 |
| **MiniMax** | Reported cloud spending; July financing; revenue | 1.5 / 1.2 | 0.42 / 0.33 |

Source: Appendix C spreadsheet, the tab with other chip metrics, read December 2, 2026. Team rows use their company’s factors. Each factor uses that year-end’s chip mix.

## Allocating China’s AI chips

In Appendix A, we estimated China’s installed compute, based on legally imported, smuggled, and domestically produced AI chips. In the Shared pools tab we allocate each modeled chip type across Chinese companies. We first allocate the chips installed at end-2025; a company’s chips at end-2026 are those plus its share of the chips China installed during 2026. Totals include A100s and other GPUs bought before October 2022, which China’s stock in Appendix A leaves out.

The Appendix A spreadsheet gives China’s stock of each chip type at both dates, and the chips installed during 2026 are the difference: about 240k B300e of smuggled NVIDIA chips (80% interval: 110k–510k), about 270k B300e of Huawei and Cambricon chips (200k–350k), about 66k B300e of legal RTX GPUs (31k–131k), and about 52k licensed H200s. The chips installed during 2026 include 35% of 2025’s sales, because the model counts 65% of a year’s sales as installed by December 31. Evidence on 2026 is mostly about that year’s purchases, so we estimate each company’s share of these additions, not of the end-2026 stock.

- **H800s:** China likely imported about 115k H800s (46k B300e; 80% interval: 97k–170k chips). They were sold only in 2023, so the stock is the same at both dates. We estimate ByteDance bought about 22% of all H800s imported, based on a report by LatePost, and we assume Tencent bought as many, given the LatePost article says it was the first to adopt the H800.[284] We estimate Alibaba bought somewhat less than those two, about 15k, because the FT reports it bought “thousands”.[285] We estimate DeepSeek bought about 10k, based on SemiAnalysis.[193] We estimate the remaining 35% of H800s went to other Chinese buyers, such as smaller cloud providers.

- **H20s and MI308s:** Chinese companies likely bought about 1.4M H20s and about 150k of AMD’s China-compliant MI308s, which we count together with the H20s. Together they came to about 98k B300e (80% interval: 62k–125k) at end-2025. MI308s sold late in 2025 added about 1k B300e during 2026, which we split by the same shares. We estimate ByteDance and Tencent each bought about a quarter, based on Omdia (via FT), and Alibaba about 16%, as it also sharply increased its H20 orders in early 2025 (Reuters).[286][287] DeepSeek likely bought about 30k H20s, and we estimate the remaining 32% went to other Chinese buyers, such as smaller cloud providers.[193]
- **Smuggled NVIDIA chips:** In the Appendix A spreadsheet we estimated that about 230k B300e (80% interval: 110k–550k) were installed in China at end-2025 and that about 240k more (110k–510k) were installed during 2026, for about 480k (230k–1.06M) at end-2026. These are medians of the model’s draws; Appendix A’s Table A23 shows 280k and 550k, because it scales the parts of China’s total so they add up to the total’s median. We estimate Alibaba owned between 2% and 30% of the end-2025 chips (median 12%), based on a Bloomberg report naming it as one of several end customers of servers smuggled through Thailand.[148] We estimate DeepSeek owned about 1%, most of the roughly 10k H100s that SemiAnalysis counted in January 2025; smuggled Blackwells it leased, which we count as owned, come on top.[193] We estimate ByteDance and Tencent each owned between zero and 30% (median 5%): no smuggling report names them (Bloomberg), but a former Alibaba employee told short seller Culper Research that both buy new NVIDIA chips resold as secondhand, which may have been smuggled.[179][288] No report separates the three companies’ 2026 purchases, so each gets the same share of the chips installed during 2026. DeepSeek’s share of those is about 7%, mostly Blackwells it bought or leased during 2026. We estimate the bulk of smuggled chips, about 75% at end-2025 and about 70% of those installed during 2026, are held by smaller Chinese firms, which the FT reports are the main buyers.[289] However, we are uncertain about who owns the chips smuggled into China, so our uncertainty interval for each large company allows for it owning a substantial share of them.
- **Huawei and Cambricon:** Our numbers for Huawei and Cambricon come from TrendForce. The two companies’ chips came to about 173k B300e at end-2025, and about 273k more were installed during 2026, for about 445k at end-2026. At end-2025, we estimate ByteDance owned about 16% (7–30%): it ordered more than 100k Ascend 910Bs in 2024 (Reuters) and was Cambricon’s largest customer that year (TechNews).[68][290] We estimate Tencent owned about 5% and Alibaba about 6%, based on a Chinese industry survey of 2025 Ascend allocations, and DeepSeek about 1%.[291] Of the chips installed during 2026, we estimate ByteDance will own about 20% (10–45%), based on its planned US$5.9 billion (RMB 40 billion) of Ascend purchases in 2026 (TechNode) and on reports that it placed more than half of Cambricon’s orders (Bloomberg).[292][293] We assume about 65% of its 2026 Huawei orders will be delivered within the year, because Huawei delivered its 2024 orders late (Reuters) and memory shortages limit

Huawei’s 2026 output (Bloomberg).[68][294] We estimate Tencent will own about 9%, as it said in May 2026 that more China-designed chips would become available to it month by month in the second half of 2026 (earnings call), and Alibaba about 7%, based on DeepSeek founder Liang Wenfeng’s remark in a leaked May 2026 investor-meeting transcript that big internet firms may each get over 100k Huawei chips.[295][296] DeepSeek will own under 1%. We estimate the remaining 72% of the end-2025 chips and about 64% of those installed during 2026 will belong to Huawei Cloud, telecom carriers, state computing centers, and other firms.

- **Licensed H200s:** All of these chips were installed in 2026. China will likely install about 52k licensed H200s (21k B300e; 80% interval: 26k–98k chips) by end-2026. We estimate ByteDance and Tencent will each own about 12k H200s at end-2026, about 23% of those installed in China, based on the FT reporting that each received about 10k by mid-August 2026.[126] Note in summary tables medians are scaled to add up to totals, which inflates some medians.

We estimate Alibaba will get about 8k and DeepSeek none: Reuters names Alibaba among the roughly ten buyers the United States cleared in May 2026 and reported in November 2026 that several major Chinese internet companies had each obtained about 10k, and DeepSeek is not among the four it names.[127][229] We estimate the remaining 38% will go to other cleared buyers, such as JD.com.[127]

- **Legal RTX GPUs:** Chinese firms had installed about 8k B300e of legal RTX GPUs at end-2025 (80% interval: under 1k–31k) and will likely install about 66k more during 2026 (31k–131k), for about 900k GPUs (74k B300e) at end-2026. We estimate ByteDance will own about 15% of the legal NVIDIA RTX GPUs in China, and Tencent and Alibaba about 8% each. These shares are small because Beijing barred big tech firms from buying the RTX Pro 6000D (The Information).[50] ByteDance’s share is larger because it is weighing an order of about 1M RTX Pro 5500s, a newer GPU released in September 2026 (The Information, September 2026).[50] No report splits 2025’s purchases by company, so we use the same shares at end-2025. We estimate the remaining 69% will go to smaller companies, which can still buy the RTX Pro 6000D, and to rental firms.

## ByteDance

*Total compute at end-2025: 260k (160k–420k) B300e*

*Total compute at end-2026: 640k (400k–1.23M) B300e*

To estimate the compute that ByteDance’s Seed team will have access to, we first estimate ByteDance’s total compute, including both owned and rented AI chips. We then estimate what fraction of ByteDance’s compute is available to the Seed team (ByteDance also uses a large part of its AI compute for other purposes, such as TikTok’s recommendation systems and its cloud customers). We estimate end-2025 first and build end-2026 on it.

**Owned compute at end-2025:** We estimate ByteDance owned about 110k B300e (70k–190k) at end-2025, about 100k of it in China. These were legally imported A100-class chips, H800s and H20s (about 42k B300e), Huawei and Cambricon chips (about 31k B300e), and possibly smuggled NVIDIA chips. We are unsure if ByteDance owns any smuggled chips, but given that ByteDance is the largest AI chip buyer in China (SemiAnalysis), it plausibly does.[297] We thus model a wide uncertainty interval for smuggled chips, from zero to 30% of the smuggled NVIDIA chips in China.

Abroad, ByteDance owned about 13k B300e of chips (4k–33k): H20s, plus H100s and H800s that it bought before US export rules began requiring a license for them in October 2023. These chips are installed in the data centers ByteDance leases in Southeast Asia (SemiAnalysis) and in TikTok’s European data centers.[236] The H20s among them, about 100k chips, are part of the quarter of all H20s that ByteDance bought, so we count them abroad and not in China. There is a small chance that ByteDance used a loophole between May 2025 and May 2026 that may have let it own restricted chips outside China, but our median estimate assumes it owns only chips it could buy legally, such as the H20.[298]

**Rented compute at end-2025:** We estimate ByteDance rented about 140k B300e (50k–270k) abroad at end-2025, mostly H100s and H200s, plus about 3k B300e from providers in China. We estimate the compute rented abroad in two ways and give each a weight of 50%.

In the first approach, we start from ByteDance’s spending. No source reports what ByteDance pays in rent abroad, but it planned to spend up to $7 billion in 2025 to access NVIDIA chips outside China (The Information; ByteDance disputed the figure).[299] If interpreted as annualized rent as of December 2025 ($3.5–10 billion a year), at a price of $38k per B300e for a mix of H100s and H200s, this implies about 180k B300e (80k–290k). In the second approach, we add up reported deals: about 13k B300e at Oracle, whose Johor data centers very likely started billing only in 2026 (DayOne F-1), H100s leased from Aolani in Malaysia (WSJ), the GPUs in the data centers ByteDance leases, and a cluster at Nscale in Norway (FT), about 27k B300e in all.[300][147][301] We raise the sum by about 80% (20–200%) to cover compute that has not been reported, and add about 35k B300e (10k–90k) rented in the United States, which we do not raise. Several reports say ByteDance rents a lot of compute in the United States (SemiAnalysis; The Information, via Engadget), but none gives a number of GPUs; the estimate includes TikTok’s US data centers, which ByteDance still controlled (CNBC).[302][303][304][305] Together this gives about 90k B300e (40k–210k).

**Owned compute at end-2026:** ByteDance keeps the chips it owned at end-2025, and we add its share of the chips installed in China during 2026: about 20% of the Huawei and Cambricon chips (10–45%), about 12k licensed H200s, about 15% of the legal RTX GPUs, and, as before, zero to 30% of the smuggled NVIDIA chips. That gives about 230k B300e (130k–390k) owned at end-2026, about 210k of it in China, including about 100k B300e of Huawei and Cambricon chips. Abroad it could add few chips legally, so its owned chips stay at about 13k B300e (4k–44k).

**Rented compute at end-2026:** We estimate ByteDance will rent about 400k B300e (170k–940k) abroad at end-2026, mostly Blackwell GPUs, plus about 13k B300e from providers in China. We use the same two approaches at equal weight. In the spending approach, we assume the rent will grow about 2.8 times by December 2026 (1.2–4.0 times), in step with ByteDance’s total capital spending: about $25 billion in 2025 and as much as $70 billion under discussion for 2026 (Bloomberg).[306] The low end is the growth in its planned spending on NVIDIA chips, about 1.2 times (SCMP, via Reuters).[307][308] That gives rent of about $16 billion a year ($6–33 billion). The capacity rented in December 2025 keeps its 2025 price, and we convert the increase at about $25,000 per B300e a year ($20,000–40,000), the price of three-year Blackwell contracts in 2026 (SemiAnalysis).[309] Together, ByteDance will rent about 530k B300e (170k–1.19M) on this approach.

In the reported-deals approach, we count the deals again, because most of them are new in 2026. About 100k B300e is capacity at Oracle’s data centers in Singapore, Johor, and Batam, where ByteDance is the largest GPU customer (SemiAnalysis; IFP).[302][17] Aolani agreed to supply ByteDance with about 36k B200s in Malaysia (WSJ).[147] We assume about 7k of them do not arrive in 2026, because banks froze a $480 million loan for chips at this data center in November 2026 (Bloomberg, via W.Media).[310][311] We add the GPUs in the data centers that ByteDance leases in Johor and Thailand (DayOne F-1) and about 6.5k B300e reported elsewhere outside the United States, mostly the GPUs that ByteDance’s Singapore unit rents from Nscale in Norway and, we assume, about as many in Iceland (Bloomberg).[300][312] We then raise the sum by about 50% (15–120%) to cover compute abroad that has not been reported. For the United States, we assume the 35k B300e rented at end-2025 will about double (1–3 times), to about 60k B300e (10k–200k): world AI chip production will grow about 2.7 times in 2026 (TrendForce), but we found no report of a new US rental, so we assume less. Together this gives about 300k B300e (170k–530k) of rented compute. In total, ByteDance’s compute grew about 2.4 times during 2026, mostly from Blackwells rented abroad and Huawei and Cambricon chips.

**ByteDance Seed share:** We estimate what fraction of ByteDance’s compute the Seed team has access to at each date. ByteDance’s main business is TikTok and Douyin ads and recommendation systems, which is similar to Meta’s business model. SemiAnalysis estimated that about half of Meta’s AI compute went to its model team in 2025 and most of the rest, about 45%, to recommendation, ads, and its other AI products.[313] We divide ByteDance’s compute into four uses, at end-2025 and then at end-2026:

- Seed’s training and research, about 33% and then 36%: mostly the compute rented abroad, where most of the Blackwells added in 2026 are installed, which Seed shares with ByteDance’s AI customers around the world (WSJ) and, we assume, with TikTok, which trains its recommendation models on large GPU clusters (TikTok job listing);[147][314]

- Seed’s AI model serving, about 17% and then 18%: about half of the training share, in line with the 180 trillion tokens a day Doubao handled in June 2026;[315]
- Recommendation, ads, and other internal uses, about 40% at both dates: together with the cloud customers below, close to Meta’s 45%; and
- Volcano Engine’s cloud customers, about 10% and then 6%, because its GPU rental grows more slowly than ByteDance’s compute.

We are overall quite uncertain about ByteDance’s allocation, but we estimate the Seed team used about 49% of ByteDance’s compute at end-2025 (29–67%), corresponding to 130k B300e (60k–230k), and will use about 54% at end-2026 (37–71%), corresponding to 350k B300e (180k–690k).

## Alibaba

*Total compute at end-2025: 130k (90k–220k) B300e*

*Total compute at end-2026: 240k (150k–410k) B300e*

To estimate the compute that Alibaba’s Qwen team (Tongyi Lab, the lab that builds the Qwen models) has access to, we first estimate Alibaba’s total compute at end-2025, owned and rented, and then add the chips it installed during 2026 and adjust its rentals. We then estimate what fraction of Alibaba’s compute is available to the Qwen team (Alibaba also uses AI compute for other purposes, such as renting it to cloud customers and running recommendation and search for Taobao, Alibaba’s online shopping platform).

**Owned compute at end-2025:** We estimate Alibaba owned about 100k B300e (50k–170k), all of it in China. About 33k B300e were legally imported NVIDIA and AMD chips (older A100s and A800s, H800s, H20s, and MI308s), and about 11k B300e were Huawei and Cambricon chips (about 6% of China’s pool). Alibaba also ran about 270k Zhenwu chips designed by its chip unit, T-Head, about 13k B300e. T-Head had shipped 470k chips by February 2026 (DCD), and we estimate about half of them were installed in Alibaba’s cloud: Alibaba uses about two-fifths itself (DCD), and outside customers use some of the rest “via Alibaba Cloud services” (Alibaba).[316][317] The largest and most uncertain part of Alibaba’s owned compute is its smuggled NVIDIA chips. Bloomberg named Alibaba as an end customer of servers smuggled through Thailand in 2025, which Alibaba denies.[148] We estimate Alibaba held about 12% (2–30%) of the roughly 230k B300e of NVIDIA chips smuggled into China by end-2025, about 28k B300e, because it likely took about a third of that shipment, about 17k B300e, and a buyer caught once has likely bought more undetected; we do not scale it to the whole stock, because big firms mostly stay away for compliance reasons (FT).[289]

**Rented compute at end-2025:** We estimate Alibaba used about 35k B300e (17k–59k) abroad, nearly all of it rented, plus about 2.8k B300e rented from providers in China. Most of the compute abroad was at Megaspeed in Southeast Asia, which had about 75k GPUs running; few of them were Blackwells, because most of Megaspeed’s Blackwells still sat in warehouses (Bloomberg).[70] We estimate Alibaba rented about 80% of those GPUs, about 52k at the simulated median (24k–82k): it is Megaspeed’s largest client, and Megaspeed’s Malaysian unit pledged its whole business to an Alibaba subsidiary for a 2024 loan (FT).[318] The rest, about 7.5k B300e, is rentals that have not been reported and older GPUs in Alibaba Cloud’s own regions abroad.

**Chips bought in 2026:** We start with Alibaba’s 2025 and add new purchases. The largest addition is again smuggled NVIDIA chips: we give Alibaba the same 12% (2–30%) of the roughly 240k B300e installed in 2026, about 29k B300e. Alibaba also added about 19k B300e of Huawei and Cambricon chips, about 7% of those installed in 2026, since it is among the planned buyers of Huawei’s Ascend 950 (Reuters), and about 8k licensed H200s.[319] The T-Head chips in its cloud rose to about 500k, about 28k B300e: T-Head had shipped more than 560k chips by May 2026 (Alibaba), which points to about 800k by December.[320] In total, we estimate Alibaba’s owned compute at 180k B300e (100k–320k).

**Rented compute at end-2026:** We estimate Alibaba uses about 48k B300e (18k–106k) abroad, plus about 9k B300e rented from providers in China (Jiemian).[321] Megaspeed lost its largest data center site in February 2026 (Bloomberg) but kept serving Alibaba, its main customer (New York Times), so we estimate Alibaba rents about four-fifths as many Megaspeed GPUs as a year earlier (0.25–1.7 times), about 36k at the simulated median (10k–99k).[322][323] A US rule of November 2026 gives data centers abroad that already serve Chinese companies 90 days to obtain a license (Federal Register), but this grace period does not cover data centers whose main user is a Chinese company, except for commercial recommender systems (BIS).[1][20] We still assume Megaspeed serves Alibaba on December 31, because we class Chinese-linked providers like Megaspeed as unlikely to comply (Appendix F). BIS’s Entity Listing of Megaspeed in November 2026 (Federal Register) blocks new export licenses but does not affect the use of chips it already runs.[155] We estimate about 20% of these GPUs are Blackwells, because most of Megaspeed’s Blackwells still wait for a data center that was only partly built in October 2026 (New York Times).[323] Other compute abroad, about 18k B300e, is mostly unreported rentals, which we include because ByteDance and Alibaba remain the biggest clients of data centers in Southeast Asia (FT).[324]

**Alibaba Qwen share:** We estimate what fraction of Alibaba’s compute the Qwen team has access to. Alibaba’s main businesses are online shopping and its cloud, and no source reports how it divides its compute, so we divide Alibaba’s compute into four uses with wide ranges, as for ByteDance. We use the same shares at end-2025 and end-2026, because no source dates a change:

- Cloud customers, about 25% (10–45%): companies that Alibaba has invested in, including Moonshot, MiniMax, and Zhipu, bought about $1.3 billion of Alibaba Cloud services in the year to March 2026 (20-F), which we estimate rents about 11% of Alibaba’s compute, because part of that money buys services other than chips.[325] No source gives other customers’ rentals, which we estimate at about 14%.

- Recommendation, search, and ads, about 14% (3–30%). Our estimate is well below ByteDance’s share (about 40%), because Alibaba rents a much larger part of its compute to cloud customers than ByteDance does: about 25% against about 7% in our estimates. Alibaba is China’s largest AI cloud provider, while ByteDance’s cloud arm has only about 3% of China’s cloud market (FT).[326]
- Other developers’ models served on Alibaba’s cloud, and Taobao’s own models, about 13% (3–30%): Alibaba’s model platform, Bailian, serves models such as DeepSeek and Moonshot’s Kimi, and Taobao trains its own models. We estimate a higher share than Tencent’s 10%, because Alibaba expects model access to become its main cloud product (August 2026 earnings call).[327]
- Qwen’s training and serving, about 48% (20–75%): Tongyi Lab (which Qwen is part of) trains all of Alibaba’s frontier models. There are no sources that directly state Tongyi’s or Qwen’s compute or compute share. We estimate about 48%, the compute left after the other three uses, but we think it could be anywhere from 20 to 75%.

Overall, we estimate the Qwen team used about 46% of Alibaba’s compute at both dates: about 62k B300e (29k–109k) at end-2025 and about 110k B300e (50k–200k) at end-2026. This is a little below the 48% in the last bullet, because the ranges of the other three uses have more room above their medians than below, so scaling the four shares to 100% lowers the Qwen team’s share more often than it raises it. During 2026, Alibaba’s compute grew about 1.8 times.

## Tencent

*Total compute at end-2025: 107k (75k–187k) B300e*

*Total compute at end-2026: 210k (130k–400k) B300e*

To estimate the compute that Tencent’s Hunyuan team will have access to, we first estimate Tencent’s total compute, including both owned and rented AI chips. We then estimate what fraction of Tencent’s compute is available to the Hunyuan team (Tencent also uses AI compute for ads, recommendation, and games, and rents some to its cloud customers). We estimate end-2025 first and build end-2026 on it.

**Owned compute:** We estimate Tencent owned about 88k B300e (56k–158k) at end-2025, almost all in China (Tencent Cloud).[328] About 46k B300e were legally imported NVIDIA and AMD chips: older A100s and A800s, about 30k H800s, and about 390k H20s and MI308s. Tencent also owned Huawei and Cambricon chips equivalent to about 10k B300e, about 5% of those installed in China, and about 7.4k B300e of chips from Enflame, a Chinese AI chip designer, sized from what Tencent paid Enflame through 2025 (prospectus).[329] No smuggling report names Tencent, but a former Alibaba employee told short seller Culper Research that Tencent and ByteDance buy new NVIDIA chips resold as secondhand, which may have been smuggled, so we model a wide range for smuggled NVIDIA chips, from zero to 30% of those in China, with a median of about 5%.[288] The range reaches far above the median, so the median of the model’s draws is about 15k B300e at end-2025 (0–91k), above the roughly 12k that 5% of the roughly 230k B300e in China would give. We count about 24k here, because we scale Tencent’s parts so they add up to its total median.

During 2026, Tencent keeps these chips and adds a share of the chips installed in China that year: about 12k licensed H200s (8k–25k), about 9% (5–25%) of the Huawei and Cambricon chips, the same 5% (0–30%) of the smuggled NVIDIA chips, and about 8% of the legal NVIDIA RTX GPUs. It also puts about 18k B300e (8k–25k) of Enflame chips into service: 90% of what Enflame sells in 2026, since Tencent is Enflame’s main customer, accounting for 84% of its 2025 revenue, up from about a third in 2023 and 2024 (prospectus).[329] In total, we estimate Tencent will own about 180k B300e (100k–330k) at end-2026, of which smuggled NVIDIA chips are about 50k (0–190k).

**Rented compute:** We estimate Tencent rented about 8k B300e (2k–23k) from providers in China at end-2025: Litong Electronics, a Chinese compute rental firm, rents about 80% of its capacity to Tencent under a multi-year deal (Securities Times).[330] Abroad it rented about 12k B300e (7k–19k), nearly all of it GPUs that a partner of Japan’s Datasection supplies to a customer that the FT identifies as Tencent (FT, December 2025).[331] Datasection billed about $30 million a month for them in October–December 2025, about $26 million before a price rise it backdated (Datasection), and we convert that fee into GPUs at 2025 rental prices.[332] Datasection has not named the GPU model, so we give Blackwells a 55% chance and H100- or H200-class GPUs the rest.

For end-2026, we estimate Tencent will rent about 21k B300e (4k–95k) in China, as Litong adds servers and Tencent’s contracted commitments for infrastructure rose about fivefold in the first half of 2026 (interim report).[333] Abroad, Datasection’s billing for the service was 11% higher in January–March 2026 (Datasection), but Datasection left the service in August 2026 and Tencent said in November 2026 that it is exiting contracts it had prepaid (third-quarter 2026 call), so we give the service a 40% chance of still running on December 31.[334][335] Tencent was also reportedly the customer of Datasection’s two planned B300 clusters in Japan and Australia (FT).[331] Datasection lost its Sydney site in 2026 (Datasection), and its November 2026 forecast counts no revenue from either cluster before April 2027, so we count neither.[336][337] Oracle reportedly canceled Tencent’s lease of about 100k chips in Southeast Asia in November 2026 after US officials raised concerns, so we count none of it (FT).[338] With a small amount for rentals that no source reports, we estimate Tencent will rent about 10k B300e (0–22k) abroad at end-2026, slightly less than a year earlier.

**Tencent Hunyuan share:** We estimate what fraction of Tencent’s compute the Hunyuan team has access to at each date. Tencent’s main businesses are Weixin (WeChat), games, ads, and its cloud, and no source reports how it divides its compute, so we divide Tencent’s compute into four uses with wide ranges, as for ByteDance. Each share is given for end-2025 and then for end-2026.

- Cloud customers, about 6% (2–15%), then 5% (3–15%): Omdia estimated that Tencent Cloud had 7% of China’s AI cloud market in the first half of 2025 (36Kr), which we estimate at roughly 6k B300e of rented-out GPUs at end-2025.[339] We assume that nearly doubles by December 2026, about in step with Tencent’s compute.
- Ads, recommendation, games, and video, about 56% (20–65%), then 45% (20–65%): most of Tencent’s chips are H20s and Huawei, Cambricon, and Enflame chips, which are better suited to running models than to training them, and Tencent first used its new GPUs for ad technology in early 2025 (fourth-quarter 2024 earnings call).[340] This is what remains after the other three uses; at end-2026 it is about the share Meta uses for recommendation, ads, and its other AI products (SemiAnalysis).[313]
- Hunyuan’s training and serving, about 30% (12–50%), then 40% (15–60%): no source gives the share in 2025, and we assume it was lower than in 2026 because Tencent reorganized its large-model R&D only in December 2025 (TMTPost, Jiemian).[341][342] For 2026, management put “training bigger and better Hunyuan models” as the first priority for new compute (second-quarter 2026 earnings call) and merged all model work into one department (SemiAnalysis), so we assume Hunyuan gets a little over half of Tencent’s chips suited to training, about 32% of Tencent’s compute, plus about 8% for serving a little under half of the tokens that run on Tencent’s compute: its WorkBuddy assistant alone used over 100 trillion tokens a day by November 2026 (third-quarter 2026 call), on top of the 25 trillion tokens a day on Tencent Cloud’s model platform (Tencent, via Sohu).[343][297][335][344]
- Other developers’ models served on Tencent’s platforms, about 8% (3–20%), then 10% (3–25%): DeepSeek, Moonshot’s Kimi, and Zhipu’s GLM (SemiAnalysis), which account for the rest of those tokens.[297]

Overall, we estimate the Hunyuan team used about 32% of Tencent’s compute at end-2025, about 35k B300e (14k–69k), and will use about 39% at end-2026, about 80k B300e (30k–170k).

## DeepSeek

*Total compute at end-2025: 15k (6k–24k) B300e*

*Total compute at end-2026: 35k (20k–64k) B300e*

As of November 2026, DeepSeek has not yet filed for an IPO, so we have less information than for MiniMax and Zhipu. However, since DeepSeek trains on its own clusters (FT), we assume it owns or leases all of its compute and estimate its total compute from its chips, purchases, and leases.[345] At end-2025, DeepSeek (and its parent company High-Flyer) owned about 11k B300e: 10k A100s (Fire-Flyer paper), 10k H800s, and 30k H20s, roughly 10k smuggled H100s that SemiAnalysis counted in January 2025, and a few Huawei chips it kept for inference.[346][193] We estimate these from DeepSeek’s shares of the chips in China at end-2025. DeepSeek also developed its next model on several thousand smuggled Blackwells that it reached through Chinese data center companies (The Information,

December 2025).[167] We estimate it leased about 4k of them (300–8k) by December 2025. We do not know who owns these servers; we count them as DeepSeek’s compute either way. A senior US official’s statement to Reuters in February 2026 that DeepSeek trained a model on Blackwells, likely at its Inner Mongolia data center, supports this, as does a November 2026 analysis of DeepSeek’s published V4 weights, which found that the model was started on Blackwell chips (Unemployment Labs).[347][67] In a leaked May 2026 investor-meeting transcript, however, founder Liang Wenfeng put DeepSeek’s compute at about 20k H100-class GPUs, most of which had arrived in the months before.[296] We cannot reconcile the two accounts, so we use Liang’s description for our low estimates. In total, we estimate DeepSeek had about 15k B300e (6k–24k) at end-2025.

For end-2026, we assume DeepSeek keeps everything it had at end-2025 and add what its 2026 spending pays for. DeepSeek reportedly spent about $1.6 billion on AI infrastructure in January–July 2026, nine times its 2025 total (The Information).[348] We assume DeepSeek will spend about $3.1 billion in 2026, not counting Huawei chips: in August–December about 0.9 times its January–July outlay (0.3–2.0 times), because its first funding round closed only at the end of June (Caijing).[349] We estimate about 20% of that (5–40%) adds no compute by December 31: spending on its own campus in Ulanqab, due online at end-2027 at the earliest (Bloomberg), deposits for Huawei chips, and chips not yet installed.[350] Of the rest, we estimate it spends about 30% (15–50%) on smuggled NVIDIA chips at black-market prices of about $160,000 per B200-equivalent ($100,000–250,000; FT), about 4k B300e.[231] After construction and networking costs, it pays one year of rent on the Blackwells it leased in 2025 and spends the rest on new leases of smuggled Blackwells from data center companies in China (The Information).[167] We charge only one year of rent on the 2025 leases because DeepSeek’s 2025 infrastructure spending, about $170 million, was too small to pay further ahead. No source gives the terms of the new leases, so we assume DeepSeek pays one to five years ahead (median two). Together with the Blackwells kept from 2025, this gives about 19k B300e of leased Blackwells (6k–45k), over half of its compute. DeepSeek plans to install at least 160k Huawei Ascend 950s at its Inner Mongolia data center (Bloomberg), but we estimate only about 500 B300e will be online by December because Huawei said in September 2026 that large-scale supply of the 950DT would start only at end-2026 or early 2027 (Huawei).[294][351] During 2026, DeepSeek’s compute grows about 2.4 times, mostly through more leased Blackwells.

## Moonshot

*Total compute at end-2025: 5.8k (2.5k–12.7k) B300e*

*Total compute at end-2026: 33k (16k–65k) B300e*

Like DeepSeek, Moonshot has not released any public filings as of November 2026.

End-2025: Moonshot spent about $600 million from its founding in 2023 to end-2025 (Sina), of which we put about $320 million in 2025 ($200–500 million) and about 65% of that on compute, a little above

the share at its peers (Epoch).[352][353] We assume about 80% of the compute money went to H800-class chips, the chips Kimi K2 was trained on (K2 report), and the rest to H20s.[354] At 2025 rental prices, that pays for about 13k H800-class chips and about 8k H20s in December 2025, or about 5.8k B300e (2.5k–12.7k), nearly all rented.

End-2026: We assume Moonshot keeps its end-2025 chips, because it has not had enough chips to serve its users (The Information), and combine two approaches.[355] The main one (70% weight) uses reported revenue and spending. According to a Bloomberg report from September 2026, Moonshot targets revenue of $2 billion a year by December 2026; we estimate it will reach about $1.5 billion, halfway between the target and the $1 billion that Bloomberg reported in October 2026.[356][357] We assume about 80% of revenue (45–100%) is spent on renting chips for serving, based on SemiAnalysis’s measurements of how fast chips serve Kimi K3 and its estimate of Moonshot’s token prices: on H800-class chips, serving K3 costs about 70% of what Moonshot charges per token, and on H20s about 130%.[309] We assume Kimi is served on these two chip types, with three-quarters of new serving spending on H800-class chips, because H20s cost more per token and none were sold after 2025. We add a training compute bill of about $0.66 billion a year ($0.3–1.5 billion): from reports of its clusters, we estimate that training and research use most of about 6k Blackwells (2.5k–15k) and a little over half of about 25k Hopper chips in December 2026. Two checks match this estimate: MiniMax and Zhipu each spend about $0.6 billion a year on research and development (MiniMax; Zhipu, via Sina) while Moonshot trains a larger model, and final training runs take only about 10–23% of research and development compute at other labs (Epoch).[358][359][360][361] The serving and training bills first pay the rent on the end-2025 chips, and we convert the rest into new chips at 2026 rental prices.

The second approach (30% weight) scales up the roughly 20k-chip Alibaba Cloud cluster Moonshot reportedly used in July 2026 (Bloomberg), which we assume was about half of its compute at the time.[362] The cluster is likely outside China: The Information reported in November 2026 that the vast majority of Moonshot’s access to NVIDIA chips is through data centers abroad. We assume Moonshot’s compute grows by about 50% from July to December 2026. Together, the two approaches give about 33k B300e (16k–65k) at end-2026, about 5.6 times the end-2025 level.

## Zhipu (Z.ai)

*Total compute at end-2025: 13k (8k–21k) B300e*

*Total compute at end-2026: 44k (23k–91k) B300e*

Zhipu (Z.ai) is listed in Hong Kong and reports what it spends on compute (prospectus; 2026 interim results).[363][359] We estimate end-2025 from its reported spending and build end-2026 on it.

End-2025: Zhipu spent about $190 million on compute in the second half of 2025 ($155–215 million; prospectus; 2025 annual results).[363][364] We estimate that about 70% of that spending (40–90%) paid for NVIDIA H800-class chips rented in China. Zhipu calls GLM-Image, released in January 2026, its first major model trained entirely on Huawei chips (Zhipu).[365] At 2025 rental prices, and raised by about 15% for December 31 because Zhipu’s spending was growing, that share rents about 20k H800-class chips; the rest rents Chinese chips. We add about 800 B300e for servers Zhipu bought or leased in 2023 and 2024.

End-2026: Zhipu keeps those servers. H800s are no longer made and Zhipu cannot buy licensed NVIDIA chips, so we assume its H800-class rentals grew only about 10% during 2026 (between a 40% fall and a doubling), to about 22k chips. Nearly all of Zhipu’s growth is Chinese chips, which we estimate for December 2026 with two approaches.

In the first approach (40% weight), we project Zhipu’s spending forward. Zhipu spent about $330 million on compute in the first half of 2026. We expect its spending in December 2026 to be about 3.3 times its average monthly spending in the first half, as revenue grows and Zhipu trains a larger model (Yicai).[366] After paying for the H800-class chips, the rest rents Chinese chips at 2026 rental prices in China, which Zhipu calls its primary inference compute (2026 interim report).[367]

In the second approach (60% weight), we count Zhipu’s chips. Zhipu reported more than 100k Chinese chips in August 2026 (2026 interim results).[359] In September 2026 it raised about $5 billion and said $4.4 billion would buy nearly 100k chips (Wallstreetcn); we assume about 40% of them are running by December 31, which gives about 140k Chinese chips.[368] We convert them at about 0.17 B300e per chip, between chips like Huawei’s Ascend 910B (about 0.14) and the 910C (0.30). We then add the H800-class chips.

In both approaches we add about 2k Blackwell GPUs (100–12k; the table below shows about 2.8k, because it scales Zhipu’s parts so they add up to its total median) that Zhipu may rent abroad or in China, although no report links it to Blackwells. Zhipu’s compute grew about 3.4 times during 2026.

### MiniMax

*Total compute at end-2025: 7.4k (4.8k–11.9k) B300e*

*Total compute at end-2026: 38k (24k–58k) B300e*

MiniMax is also listed in Hong Kong and reports its cloud spending. It rents nearly all its compute from cloud providers, including Alibaba Cloud, Tencent Cloud, and ByteDance’s Volcano Engine (prospectus; 36Kr).[369][370] We estimate its end-2025 compute from its cloud spending in late 2025. For end-2026 we assume it keeps those chips and add the chips its 2026 spending pays for.

End-2025: We estimate MiniMax had about 7.4k B300e (4.8k–11.9k) at end-2025, all of it rented. Its cloud spending in October–December 2025 was about $65 million: its full-year spending on training

and serving (2025 annual results) minus the first nine months (prospectus).[371][369] At late-2025 rental prices, that pays for about 16k H800s and a few thousand H20s on average over the quarter; we raise both by about 10% for December 31, because spending was growing.

End-2026: We assume MiniMax keeps renting all 2025 chips. To estimate additional rentals, we derive its monthly cloud spending in October–December 2026 in three parts: training at its first-half 2026 level, about $240 million in six months (August 2026 Hong Kong filing); serving, estimated from revenue of more than $800 million a year in August 2026 (Zhitong); and about $90 million a month from the roughly $2 billion raised in July 2026, 80% of which MiniMax plans to spend on AI infrastructure and model R&D by end-2027 (shareholder circular).[372][373][374] We estimate that about a fifth (8–50%) of MiniMax’s new spending goes to NVIDIA Blackwells rented abroad or in China. MiniMax said the new money would help it “seek access to the latest generation of AI accelerators” (July 2026 announcement).[375] But The Information reported in November 2026 that MiniMax rents only “thousands” of Blackwells, remotely in Australia, and that its NVIDIA clusters sit mostly in China (The Information). About a tenth of the rest goes to Chinese chips, and 80% (50–95%) of what remains goes to H800-class chips (we expect MiniMax prefers H800s over H20s for inference, based on tokens it can generate per dollar on each).

MiniMax began buying its own servers in 2026: it paid about $188 million for property, plant, and equipment in the first half of 2026 (interim report).[376] We estimate that about three-quarters of that amount paid for AI servers that will be running by December 2026, about 1.8k B300e in total. We assume most of them use Huawei Ascend chips, because MiniMax’s M2.7 model ran on Ascend chips from its release day (Sina).[377]

During 2026, MiniMax’s compute grew about 5.0 times (2.9–8.6 times), as it raised about $2 billion and began renting Blackwells.

## Monte Carlo model

For each input, we derive a distribution from its low (10th percentile), median, and high (90th percentile) values. In each run of the model, we draw a random number between 0 and 100 for each input and take that percentile of its distribution: if the number is 17, we take the 17th percentile. We repeat this 5,000 times and report the median and the 10th–90th percentile range of each company’s 5,000 totals. We model most shares as normal distributions and most chip counts and prices as lognormal distributions, both of which can be wider on one side of the median than on the other. Some groups of inputs depend on the same unknown and move together, e.g., DeepSeek’s shares of China’s H800s and H20s, which we base on the same SemiAnalysis count; we use the same random number for the inputs in a group. The model is calculated in hidden tabs of the Appendix C spreadsheet (tab names start with “MC”).

- In each run, we also draw China’s stock of H800s, H20 and MI308 chips, smuggled NVIDIA chips, and legal RTX GPUs from its range in the installed compute model, and use the same stock for ByteDance, Alibaba, and Tencent. For smuggled NVIDIA chips, we use the 10th, 50th, and 90th percentiles of the installed compute model’s runs; the model’s own summary shows a higher median, because it scales each origin’s median so that the origins add up to China’s total median. The draws for 2025 and 2026 are correlated in our model. For Huawei and Cambricon chips, which come from TrendForce’s data, each run draws one accuracy factor for TrendForce’s totals, as the installed compute model does, and applies it to every company’s holdings of these chips at both dates.

- For Moonshot, Zhipu, and ByteDance’s compute rented abroad, which each combine two approaches, each run uses one of the two, chosen at random with its weight as the probability.
- For ByteDance, Alibaba, and Tencent, we scale the four shares of use in each run so that they add up to 100%.
- Each run of end-2026 results directly builds on end-2025 results. This ensures consistency between the two years (e.g., if Alibaba’s Qwen had a higher share of total Alibaba compute in 2025, our model also gives it a higher share in 2026.)

## Limitations

- For ByteDance, Alibaba, and Tencent, we use a bottom-up estimate based on known chip purchases and likely rentals; only ByteDance’s compute rented abroad also draws on spending, with half the weight. To check whether these estimates are consistent with the companies’ spending, each company’s tab in the Appendix C spreadsheet contains a spending estimate.
  - For ByteDance, we estimate that the chips ByteDance buys in 2026 in our model cost about $15 billion ($7–28 billion), including servers and networking. ByteDance reportedly planned to spend more than $23 billion on AI procurement in 2026 (Reuters), and SemiAnalysis estimated its 2026 AI budget at more than $30 billion, about half of it for chips.[378][297] Rent abroad is an operating cost outside that budget (FT); we estimate it separately, at about $16 billion a year by December 2026 ($6–33 billion).[379] The chips we model cost less than the reported budget, mainly because we model far fewer NVIDIA chips than the plan expected: Beijing allowed ByteDance only about 12k licensed H200s. The budget also pays for data centers, which our figure leaves out.
  - For Alibaba, we model about 80k B300e (40k–150k) of chips added in 2026. Its capital spending, about $30 billion in 2026 (May, August, and November 2026 results), would buy about 60k B300e (28k–111k) if Alibaba spent about a fifth of it on AI chips.[380][317][381] The two ranges overlap widely, and the medians would match if that share were about 26%. The check therefore gives no sign that Alibaba will buy more chips than we model.
  - For Tencent, the chips it puts into service in 2026 in our model cost about 11% (7–20%) of its 2026 capital spending, which we put at about $36 billion: about $12 billion in the first half (second-quarter results), about $12 billion in the third quarter (third-quarter 2026 call), and, we assume, as much in the fourth.[382][335] If Tencent spent about a fifth of its capital spending on AI chips, as we estimate Alibaba did in 2024–2025, it would buy nearly twice as many chips as we model. Two things can explain part of the gap. Server

memory cost over seven times as much in March 2026 as a year earlier (SemiAnalysis), so we estimate that the memory, CPUs, and networking in an AI server now cost at least two-thirds as much as the chips.[383] Tencent also pays in advance: its contracted but undelivered capital purchases rose from about $0.5 billion to $11 billion in the first half of 2026 (interim report).[333] Chinese chip supply also limits what Tencent can buy: all the Huawei and Cambricon chips installed in China in 2026 cost about $19 billion. Still, we see the gap as evidence that Tencent may buy more chips in 2026 than we model; at a fifth of its capital spending, its end-2026 compute would be about a fifth higher.

- Our estimates of compute rented abroad rely on a small number of reports, which we scale up to cover rentals that have not been reported. For ByteDance, half the weight instead rests on its spending plans, and no source reports its actual rent. Alibaba and Tencent, whose estimates do not rely on spending, could therefore rent far more AI chips abroad than we model. However, our estimates are consistent with these companies’ likely compute needs and with outside sources, so we think it is unlikely that they rent much more.
- Our end-2026 estimates are for December 31, 2026. A US rule published on November 19, 2026 gives data centers abroad that already provide significant compute to Chinese companies 90 days to obtain a license (Federal Register).[1] BIS clarified on December 1 that this grace period does not cover remote access that starts after November 19 or data centers whose main user is a Chinese company, except for commercial recommender systems (BIS).[20] We assume the capacity installed before the rule keeps running through December and that no further chips reach these data centers in 2026.
- Our estimates rely substantially on the installed compute model (Appendix A), so they are sensitive to its uncertain inputs, such as the number of chips smuggled into China. Our range for China’s stock of Huawei and Cambricon chips reflects only how far TrendForce’s totals may be off, as in the installed compute model.
- In the Monte Carlo model, for simplicity, most inputs are drawn independently, so the ranges may be too narrow where inputs move together, for example one company’s shares of several chip stocks, or China’s stocks of different chip types.
- Our end-2025 estimates rest on thinner evidence than end-2026 in places: no source gives what ByteDance paid in rent abroad or how many GPUs Oracle ran for it in December 2025, and Moonshot’s 2025 spending comes from one press estimate.
- For end-2025, we count every H20 sold in 2024 and 2025 as installed: H20 sales nearly stopped when the US began requiring a license for them in April 2025, and the installed compute model assumes three months from sale to service. We count the MI308s sold up to the first quarter of 2025 in full and 65% of those AMD sold under license in the fourth quarter, as the installed compute model does for other chips sold in a year.

Compute by chip type at end-2026, by company: see Data tables at the end of the report.

# Appendix D: US companies’ compute access

We estimate the compute that America’s leading five AI companies (OpenAI, Anthropic, Google DeepMind, Meta Superintelligence Labs (MSL), and SpaceXSI) will have access to at end-2026, whether that compute is owned or rented, following the definitions of Epoch’s Data on AI Chip Users.[384] For each lab, we start from Epoch’s end-2025 estimate or the parent company’s chips and add 2026 capacity provider by provider from filings, earnings calls, and press reports. We leave out compute these companies rent to other companies. We estimate a median and an 80% interval for each company. Units are B300 equivalents (B300e), as defined in Appendix A.

## Table D1: Compute available to US frontier labs at year-end, B300e, median (80% interval)

| Lab | Main inputs | End-2025 (via Epoch)[384] | End-2026 |
| --- | --- | --- | --- |
| **OpenAI** | Oracle Abilene; Microsoft; Amazon; CoreWeave | 680k (520k–820k) | 1.8M (1.4M–2.4M) |
| **Anthropic** | SpaceX contract; Google TPUs; Amazon Trainium | 470k (350k–630k) | 1.8M (1.3M–2.5M) |
| **Google DeepMind** | Google’s chips, from TPU shipments; DeepMind’s share | 620k (430k–910k) | 1.4M (800k–2.1M) |
| **Meta (MSL)** | Meta capex; cloud rentals; MSL’s share | 390k (260k–580k) | 1.1M (600k–1.5M) |
| **SpaceXSI** | SpaceX capacity minus capacity rented out | 251k (236k–297k) | 720k (450k–970k) |

Source: end-2025 values from Epoch, Data on AI Chip Users (September 2026), with Epoch’s 90% intervals narrowed to 80% intervals; end-2026 values are our estimates as of November 30, 2026.[384]

**Memory bandwidth.** For each lab, we also convert 8-bit compute to memory bandwidth. For simplicity, we use the same factors for all labs (1.19 for 2025 and 1.01 for 2026)[112]. At end-2025, this gives about 810k bandwidth B300e for OpenAI, 560k for Anthropic, 740k for Google DeepMind, 460k for MSL, and 297k for xAI. At end-2026, it gives about 1.8M each for OpenAI and Anthropic, 1.4M for Google DeepMind, 1.1M for MSL, and 730k for SpaceXSI.

[112] Each factor is the ratio of bandwidth B300e to 8-bit B300e across all AI chips installed outside China at that year-end, from the installed compute model (Appendix A). It is lower in 2026 than in 2025 because the chips added that year have relatively more 8-bit compute relative to their memory bandwidth than older chips.

### Table D2: Compute by metric at year-end, median (80% interval)

| Lab | End-2025: 8-bit B300e | End-2025: bandwidth B300e | End-2025: FP4 B300 equivalents | End-2026: 8-bit B300e | End-2026: bandwidth B300e | End-2026: FP4 B300 equivalents |
|---|---|---|---|---|---|---|
| **OpenAI** | 680k (520k–820k) | 810k (620k–970k) | 370k (280k–450k) | 1.8M (1.4M–2.4M) | 1.8M (1.4M–2.5M) | 1.14M (880k–1.53M) |
| **Anthropic** | 470k (350k–630k) | 560k (420k–740k) | 250k (190k–340k) | 1.8M (1.3M–2.5M) | 1.8M (1.3M–2.6M) | 1.14M (820k–1.59M) |
| **Google DeepMind** | 620k (430k–910k) | 740k (520k–1.08M) | 340k (230k–500k) | 1.4M (800k–2.1M) | 1.4M (800k–2.2M) | 900k (500k–1.4M) |
| **Meta (MSL)** | 390k (260k–580k) | 460k (310k–690k) | 210k (140k–320k) | 1.1M (600k–1.5M) | 1.1M (600k–1.6M) | 700k (380k–960k) |
| **SpaceXSI** | 251k (236k–297k) | 297k (279k–352k) | 136k (128k–161k) | 720k (450k–970k) | 730k (450k–990k) | 460k (280k–620k) |

Source: 8-bit values as in the table above. Bandwidth and FP4 B300 equivalents convert them with the ratios for all AI chips installed outside China in the installed compute model: 1.19 and 0.54 at end-2025, 1.01 and 0.63 at end-2026.

## OpenAI

Epoch estimates that OpenAI had access to about 680k B300e at end-2025.[384] We add six sources of new capacity in 2026:

- **Oracle Abilene, about 300k.** Oracle said in September 2026 that it had handed over six of the eight buildings at its Abilene, Texas campus, with the last two online in the fourth quarter of 2026.[385] Epoch expects the first two buildings were already online by end-2025 (and thus included in Epoch’s 2025 estimate, which is the basis of our estimate).[386] Epoch further estimates the other six buildings hold a combined 620 MW, which corresponds to 300k B300s. Oracle’s other Stargate sites start service in 2027.[387]
- **Microsoft**, about 300k. SemiAnalysis estimates more than 150k GB200 GPUs (about 150k B300e) in the 300 MW GPU building at Microsoft’s Fairwater site in Wisconsin, which it says is “fully dedicated to OpenAI”; Microsoft said the site was fully operational in June 2026.[388][389] Additionally, SemiAnalysis calls Microsoft’s Fairwater site in Atlanta a “sister” facility, also for OpenAI, with two GPU buildings of about 300 MW each that came online from November 2025.[390] We count half of Atlanta, 300 MW or about 150k B300e, as new OpenAI capacity in 2026, since part of it was running at end-2025 and Microsoft also uses it for other customers. Our estimate of added compute via Microsoft is consistent with Microsoft’s revenue from its OpenAI arrangements rising from about $6 billion a quarter in July 2025–June 2026 to $10 billion in July–September 2026.[391]
- **Amazon**, about 220k. Amazon said it is installing “hundreds of thousands” of NVIDIA GB200 and GB300 GPUs for OpenAI under a $38 billion, seven-year contract, all “targeted to be deployed before the end of 2026.”[392] That is about $5.4 billion a year. SemiAnalysis’s August 2025 price survey, which Epoch also uses, puts the market price of a GB300 at about $4 an hour; we assume OpenAI pays about $2.80, 30% less, for a contract this large and long.[393] At that price, $5.4 billion a year pays for about 220k GPUs, each about one B300e. In February 2026, OpenAI and Amazon expanded the contract by $100 billion over eight years, for about 2

GW of Trainium3 and later Trainium4 chips.[394] AWS said in December 2026 that this capacity starts in 2027, so we count none of it at end-2026.[395]

- **CoreWeave**, about 170k. CoreWeave had more than 850 MW of active power at end-2025 and in August 2026 raised its end-2026 target to more than 1.85 GW, which it kept in November 2026 after reaching over 1.7 GW by September, so it adds about 1 GW in 2026.[396][397][398] CoreWeave said its OpenAI contracts totaled $22.4B — almost exactly a third of CoreWeave’s $66.8B end-2025 orders.[399] We assume OpenAI gets a similar share of the new capacity, about 340 MW, or 170k B300e at 500 per MW.
- **AMD**, about 30k. OpenAI agreed to install a first gigawatt of AMD GPUs starting in the second half of 2026.[400] AMD’s Helios racks began shipping in the third quarter, and AMD said in November 2026 that OpenAI is already running some of them.[401] SemiAnalysis expected in February 2026 only low-volume production of AMD’s Helios racks in the second half of 2026, with mass production from the second quarter of 2027, and reported in July 2026 a slow rack production ramp.[201][402]

AMD’s own guidance points the same way. On its November 2026 earnings call, AMD said its data center AI business would for the first time be larger than its server CPU business in the fourth quarter, which implies more than $6 billion of AI revenue that quarter.[403] AMD did not split its third-quarter data center revenue of $8.5 billion between AI chips and server CPUs, but we estimate about $3–4B of AI revenue in Q3, or about $10B in H2. We assume about half of it is for Helios racks. At the $15–20 billion per gigawatt analysts cited on the call, that is about 0.3 GW, or about 80k MI455X GPUs across AMD’s five lead customers. We assume about half go to OpenAI, directly or through Microsoft, which SemiAnalysis expects to rent most of its MI455X racks to OpenAI: about 40k GPUs, or about 160k B300e (about four each, per our AI Hardware Database).[402] That is about a seventh of the first gigawatt at SemiAnalysis’s estimate of about 3.6 kW per GPU, or about $2 billion at the roughly $15 billion per gigawatt it estimates OpenAI pays. Most arrive in the fourth quarter: AMD expects its data center revenue to grow more than twice as much in the fourth quarter as in the third. Following the installed compute model, we use a one-quarter installation lag and count only the roughly 20% of these GPUs that arrive by end-September.

- **Smaller sources**, about 65k together. Each adds 5k–30k: Cerebras, which began delivering to OpenAI in January 2026; OpenAI’s first Broadcom-designed chips, which SemiAnalysis expects to start serving soon; Google Cloud, which OpenAI lists as a provider; and the first data centers at the Stargate sites in Milam County, Texas (due by October 2026) and Abu Dhabi (due in the fourth quarter).[404][405][406][407][408]

Added up we estimate OpenAI will have access to about 1.8M B300e. That fits the roughly $50 billion OpenAI expects to spend on compute in 2026: at about $4 per B300e per hour, a typical all-in rental price, OpenAI’s compute growing from 0.7M to 1.8M B300e over the year costs about $43 billion.[409]

**Low:** 1.4M. Epoch’s low estimate for end-2025 (520k), Wisconsin as Microsoft’s only new OpenAI site (150k instead of 300k), and Amazon charging OpenAI the $4 market price (rather than the discounted $2.80) (150k GPUs instead of 220k).

**High:** 2.4M. Epoch’s high estimate for end-2025 (820k), about 0.9 GW of new Microsoft capacity for OpenAI (450k), Amazon charging about $2 an hour (310k), OpenAI getting half of CoreWeave’s new capacity (250k), all 160k AMD B300e running by December, and about 150k from Amazon’s Trainium3 chips and the smaller sources.

## Anthropic

Epoch estimates that Anthropic had access to about 470k B300e at end-2025.[384] We add five sources of new capacity in 2026:

- **SpaceX**, about 370k. Anthropic’s amended S-1 (November 2026) says it will pay SpaceX about $3.1 billion a month for NVIDIA GPUs once all capacity arrives in December 2026.[410] According to a SpaceX filing, Google pays $920 million a month for about 110,000 NVIDIA GPUs with CPUs, memory, and other components, about $8,400 per GPU.[411] At that price, $3.1 billion a month corresponds to about 370k GPUs, which we count as about 370k B300e.
- **Google TPUs rented through Google Cloud**, about 280k. Anthropic announced in October 2025 it was planning to bring over a GW of TPUs online in 2026.[412] SemiAnalysis estimated this corresponds to about 600k Ironwood TPUs rented through Google Cloud and 400k bought from Broadcom. SemiAnalysis also said in August 2026 that Google Cloud already rents Anthropic “hundreds of thousands of TPUs”, with “many hundreds of thousands more” committed to Anthropic and Meta over the next six quarters.[413] We interpret this to indicate an additional 300k Ironwood TPUs (about 280k B300e at 0.92 each) rented by Anthropic by end-2026, with more in 2027. (Note we do not model continued rentals, since those are already modeled in Epoch’s 2025 figure, which is our starting point.)
- **Google TPUs bought from Broadcom**, about 250k. As mentioned above, SemiAnalysis estimates Anthropic also bought 400k TPUs via Broadcom. These are deployed by Fluidstack. At about 1.1 kW per TPU, based on Google’s figure of nearly 10 MW for a 9,216-chip Ironwood pod, 400k TPUs need about 440 MW.[414] However, Fluidstack likely only brought about 300 MW online: two TeraWulf data centers in Lake Mariner, New York (210 MW), and about 100 MW at Cipher’s Barber Lake campus in Texas.[415][416] That is enough for about 270k of the 400k TPUs, or about 250k B300e at 0.92 each.
- **Amazon Trainium**, about 320k. In April 2026, Anthropic said Amazon would provide them with “nearly” 1 GW of additional Trainium2 and Trainium3 by end-2026. Analyst forecasts compiled by Epoch expect Amazon to stop making Trainium2 in mid-2026 and SemiAnalysis expects Trainium3 to ramp in the second half of 2026.[196][417] We estimate 900 MW total, split equally between the two chips. Trainium2 gives 300 B300e per MW and Trainium3 about 400 B300e per MW, so an equal split corresponds to 350 per MW, meaning our median estimate is 315k B300e of new Trainium for Anthropic in 2026.

- **Microsoft and smaller clouds**, about 95k. Anthropic’s amended S-1 says it will spend at least $44.9 billion with Microsoft between November 2026 and June 2033, about $6.7 billion a year. At about $4 per GPU-hour, the market price for a GB300 in SemiAnalysis’s August 2025 price survey that Epoch also uses, that pays for about 190k B300e.[393] The agreement only starts in November and Microsoft reported delays, so we expect only a small fraction will be online by December 2026, perhaps about 60k B300e.[418] Lambda and CoreWeave combined add another 35k B300e. CoreWeave’s April 2026 deal is a “multibillion-dollar contract” of undisclosed size (Bloomberg, via BGov) that comes online “later this year”; a few billion dollars over about five years pays for roughly 25k–45k GPUs once fully delivered, and we count about 15k by December.[419][420] Anthropic has $41.3 billion of Lambda contracts, paid only as capacity is delivered, but the $34.9 billion August deal would deliver from 2027 and became terminable when Lambda missed a deadline to secure its data center lease, per Anthropic’s second amended S-1.[421][422] An additional $6.4 billion that Anthropic says it signed in May/June over a 5–7 year term likely also only adds a small amount, for another 20k by December.

In total, we estimate Anthropic will have access to about 1.8M B300e.

**Low:** 1.3M. Epoch’s low estimate for end-2025 (350k), SpaceX charging Anthropic about $12,000 a GPU-month for older GPUs, rather than the roughly $8,400 Google pays (260k), only about 90k new Ironwood TPUs rented through Google Cloud, and Trainium3 at only 30% of the Trainium capacity (300k).

**High:** 2.5M. Epoch’s high estimate for end-2025 (630k), SpaceX charging Anthropic, its largest customer, about $6,000 a GPU-month, below Google’s price (520k), Google Cloud delivering 500k new TPUs (460k), Cipher delivering 160 MW at Barber Lake rather than about 100 MW, so the Broadcom TPUs get about 370 MW (310k), the full 1 GW of Trainium at about 370 per MW (370k), and about 165k from Microsoft and smaller clouds.

## Google DeepMind

Epoch estimates Google owned about 2.0M B300e at end-2025, of which about 1.35M were online, and that Google DeepMind used about 620k of them (46%).[384] We estimate how many chips Google has running at end-2026 by adding 2026 additions to Google’s 2025 total and then estimate DeepMind’s share of them:

- **New TPUs**: Google’s TPUs roughly double. We take TrendForce’s October 2026 forecast of TPUs shipped in 2026 and remove those Broadcom sells to Anthropic, which we count under Anthropic. Following the installed compute model, we count TPUs bought by end-September, fewer than the usual 65% because the newest generation ships late in the year. By this method, Google added about 1.5M B300e in TPUs, on top of about 1.5M at end-2025.

- **New NVIDIA GPUs**: Google’s NVIDIA GPUs also roughly double. We assume Google buys about 9% of NVIDIA’s 2026 data center GPUs (based on TrendForce), close to the 8.6% Epoch estimates for 2025.[423] We count only GPUs bought by end-September, fewer than the usual 65% because many are Rubin GPUs that ship late in the year. Google also rents about 110k GPUs from SpaceX, delivered by end-September under a June 2026 agreement.[411] In total, we estimate Google added about 400k B300e in NVIDIA GPUs, on top of about 500k at end-2025.
- **Google’s chips**, about 3.9M. Together, Google has about 3.9M B300e running at end-2026, 2.9× the 1.35M running at end-2025 and about twice the 2.0M it owned then.
- **DeepMind’s share**, about 35%. Following Epoch’s method, we split Google’s chips into those in Google Cloud and those Google uses internally.[393] Google Cloud gets about 55%, up from Epoch’s 50% in 2025, because SemiAnalysis expects “the majority” of Google’s added capacity to be “rented out to customers like Anthropic”.[424] That gives DeepMind about 35% of Google’s chips, or about 1.4M B300e. SemiAnalysis estimated in August 2026 that DeepMind could use 41% of Google’s total AI capacity for training at end-2025, but that will drop to 25% by end-2026.[413] If we apply that relative decline to DeepMind’s 46% share of Google’s online chips at end-2025, we get about 28%, somewhat below our 35%.

Added up we estimate DeepMind will have access to about 1.4M B300e.

**Low:** 800k. DeepMind uses only about 45% of Google’s own chips (0.8M of 1.8M), for training and the Gemini app, and almost none of the AI compute available in Google’s cloud.

**High:** 2.1M. DeepMind uses about three-quarters of Google’s own chips (1.3M), leaving the rest for Search ranking, YouTube and ad recommendations, and, as in 2025, about 35% of the chips in Google Cloud (0.75M).

## Meta Superintelligence Labs

Meta said on its October 2026 earnings call that it will spend $135–145 billion on capital expenditures in 2026.[425] We assume about half of this spending buys AI servers and networking, close to Meta’s 2025 share judging by the chips Epoch estimates Meta added that year.[423] We estimate Meta buys about 17 B300e per $1 million, or about $58,000 per B300e. This assumes about three-quarters of the new compute comes from GB300 NVL72 servers at about $62,000 per B300e and a quarter from cheaper AMD servers at about $26,000 per B300e, with 10% added for networking.[402][426] Following the installed compute model, we count 65% of these purchases as running at year-end, so about 800k B300e of new chips are running, on top of roughly 900k Meta owned at end-2025, including chips bought late in 2025 that are all running by end-2026. We estimate that MSL got about half of all compute, with the other half going to Meta’s recommender systems and ads business, per

SemiAnalysis.[313] 50% corresponds to 850k B300e. Following Epoch, we also give MSL the 270k B300e Meta rents from Google, Oracle, and neoclouds.

This implies MSL will have access to about 1.1M B300e.

**Low:** 600k. Only 40% (rather than half) of Meta’s spending goes to AI servers, so only about 630k new B300e go into service, and MSL uses only about a quarter of Meta’s 1.5M chips (380k), plus the 270k Meta rents.

**High:** 1.5M. AI servers take 60% of Meta’s spending (940k new B300e running) and MSL uses about two-thirds of Meta’s 1.8M chips (1.2M), plus the 270k Meta rents.

## SpaceXSI

SpaceX, which bought xAI in February 2026 and has since renamed it SpaceXSI, reported 1.7 GW of installed GPU capacity at September 30, 2026 (10-Q) and said on its October 2026 earnings call that it expects 2.5–3 GW by year-end.[427][428] SemiAnalysis tracked SpaceX’s sites in November 2026 and expects about 2.7 GW, in line with Elon Musk’s October 31 post that two new data centers with about 420k GB300s will come online in November and December.[429][430] At just under 500 B300e per MW, about the density of the GB200 and GB300 GPUs that make up most of SpaceX’s capacity (as at Abilene above), 2.7 GW is enough for about 1.3M B300e.

We estimate SpaceX rents about 580k of these to customers: about 370k to Anthropic (as above); 110k GPUs to Google under a June 2026 agreement; about 25k to Reflection AI, which pays $150 million a month (between about 18k at Google’s $8,400 a GPU-month and about 29k at the per-megawatt price SemiAnalysis reported for Anthropic’s deal); and about 75k to other customers.[411][431] SpaceX’s CFO expects about $100 billion of annualized revenue in December 2026; after its other businesses and the three named deals, that leaves up to about $15 billion a year of further cloud rental, or up to about 150k B300e, and we take the middle.

That leaves about 720k B300e for SpaceXSI’s Grok and Cursor, about half the total, in line with Musk’s stated aim on the call to keep about half of SpaceX’s compute for its own use.

**Low:** 450k. SpaceX reaches only 2.5 GW total capacity, the bottom of its guidance (about 1.2M B300e), and rents about 750k to customers.

**High:** 970k. SpaceX reaches 3 GW by end-2026, the top of its guidance (about 1.45M B300e), and rents out only about 480k, to Anthropic (370k) and Google (110k).

# Appendix E: Compute use by region

In the Appendix A spreadsheet we split global AI compute by the region where it is installed. Here, we model compute access by where the companies using the compute are headquartered. As elsewhere in this paper, “use” means the peak capacity of the chips a company owns or rents, not the compute it actually performs. For each region from the installed compute model, we now estimate the share of the region’s compute used by four groups: the US, US allies (Europe, the other Five Eyes countries, Japan, South Korea, and Taiwan), China, and Other (India, SE Asia, Latin America, Middle East, and other). All inputs, sources, and reasoning are in this Appendix E spreadsheet.

Note: The four groups are a further simplified version of the ten regions we model, which are motivated in the installed compute model (see Appendix A).

We estimate the shares for end-2025 and for end-2026 separately. Table E1 gives the results for end-2026 and Table E2 for end-2025, each in B300e and two other units. The method and the region-by-region reasoning below describe end-2026; the last section explains what differed at end-2025.

### Table E1: Compute access by group of regions, end-2026: B300e, bandwidth B300e and FP4 B300e, and share of world AI compute, median (80% interval).

| Group | B300 equivalents (B300e) | Bandwidth B300 equivalents | FP4 B300 equivalents |
| --- | --- | --- | --- |
| **US entities** | **17M**<br>(12M–22M) | **17M**<br>(12M–23M) | **10.8M**<br>(7.9M–13.8M) |
| **Allied entities** | **1.3M**<br>(700k–2.1M) | **1.4M**<br>(800k–2.2M) | **820k**<br>(480k–1.30M) |
| **Chinese entities** | **2.1M**<br>(1.4M–2.9M) | **3.5M**<br>(2.6M–4.5M) | **1.07M**<br>(720k–1.54M) |
| **of which outside China** | **670k**<br>(340k–1.04M) | **690k**<br>(360k–1.08M) | **410k**<br>(210k–650k) |
| **Other entities** | **650k**<br>(360k–1.12M) | **660k**<br>(370k–1.12M) | **410k**<br>(230k–720k) |
| **World installed AI compute (median)** | **21M** | 23M | 13M |
| **US ÷ China** | **8.1×**<br>(5.2–12.1×) | **4.9×**<br>(3.3–7.0×) | **10×**<br>(6–16×) |
| **(US and allies) ÷ China** | **8.8×**<br>(5.7–13.0×) | **5.3×**<br>(3.6–7.5×) | **11×**<br>(7–17×) |
| **Share of world: US entities** | **80.7%**<br>(74.3–84.6%) | **75.7%**<br>(68.6–80.2%) | **82.4%**<br>(76.1–86.2%) |
| **Share of world: allied entities** | **6.3%**<br>(4.1–9.2%) | **6.0%**<br>(4.0–8.7%) | **6.3%**<br>(4.1–9.4%) |
| **Share of world: Chinese entities** | **9.9%**<br>(6.9–14.4%) | **15.4%**<br>(11.4–21.1%) | **8.2%**<br>(5.5–12.1%) |
| **Share of world: other entities** | **3.1%**<br>(1.9–4.9%) | **2.9%**<br>(1.8–4.6%) | **3.1%**<br>(1.9–5.1%) |
| **Share of world: US and allied entities** | **87.0%**<br>(81.9–90.1%) | **81.7%**<br>(75.5–85.6%) | **88.7%**<br>(84.0–91.7%) |

Source: Appendix E spreadsheet, tab “2025 and 2026”, read December 2, 2026. Intervals are per year-end and are not intervals for growth. Table E2 has the same source. The bandwidth and FP4 shares of world come from the same draws as the B300e shares (sheet tabs “MC all groups” and “MC all groups 2025”). Of the 670k B300e that Chinese entities will have outside China at end-2026, they will rent about 640k and own the rest (Appendix F). ByteDance’s chips abroad that were sold into China, such as its roughly 100k H20s (about 6k B300e), are also in China’s installed stock in the Appendix A spreadsheet, so Chinese compute may count them twice; that would overstate it by under 1% in B300e and by about 1.5% in bandwidth B300e, because H20s have high memory bandwidth.

Table E2: Compute access by group of regions, end-2025: B300e, bandwidth B300e and FP4 B300e, and share of world AI compute, median (80% interval).

| Group | B300 equivalents (B300e) | Bandwidth B300 equivalents | FP4 B300 equivalents |
| --- | --- | --- | --- |
| **US entities** | **5.5M**<br>(3.9M–7.2M) | **6.6M**<br>(4.5M–8.6M) | **3.0M**<br>(2.1M–3.9M) |
| **Allied entities** | **480k**<br>(260k–750k) | **570k**<br>(320k–900k) | **260k**<br>(140k–410k) |
| **Chinese entities** | **950k**<br>(670k–1.34M) | **2.0M**<br>(1.4M–2.6M) | **420k**<br>(280k–610k) |
| **of which outside China** | **270k**<br>(130k–440k) | **320k**<br>(160k–520k) | **140k**<br>(70k–240k) |
| **Other entities** | **240k**<br>(130k–390k) | **290k**<br>(160k–480k) | **130k**<br>(70k–210k) |
| **World installed AI compute (median)** | 7.2M | 9.4M | 3.8M |
| **US ÷ China** | **5.8×**<br>(3.6–8.8×) | **3.3×**<br>(2.1–4.9×) | **7.2×**<br>(4.4–11.3×) |
| **(US and allies) ÷ China** | **6.4×**<br>(3.9–9.5×) | **3.6×**<br>(2.3–5.4×) | **7.8×**<br>(4.9–12.2×) |
| **Share of world: US entities** | **76.9%**<br>(68.9–81.7%) | **69.9%**<br>(61.0–75.9%) | **79.0%**<br>(71.2–83.7%) |
| **Share of world: allied entities** | **6.6%**<br>(4.2–9.7%) | **6.1%**<br>(3.9–8.9%) | **6.7%**<br>(4.2–10.0%) |
| **Share of world: Chinese entities** | **13.2%**<br>(9.1–19.4%) | **20.9%**<br>(15.2–29.2%) | **11.0%**<br>(7.3–16.4%) |
| **Share of world: other entities** | **3.3%**<br>(2.1–5.1%) | **3.1%**<br>(2.0–4.7%) | **3.3%**<br>(2.1–5.2%) |
| **Share of world: US and allied entities** | **83.5%**<br>(76.6–87.5%) | **76.0%**<br>(67.7–81.5%) | **85.7%**<br>(79.5–89.4%) |

Note: The FP4 B300e and bandwidth B300e columns count the same chips by FP4 throughput and by memory bandwidth instead of 8-bit throughput. We assume each group uses the same share of a region’s compute in FP4 and bandwidth terms as in B300e.

The assumption is reasonable for bandwidth because, within a region, the main users rent or own broadly similar hardware, so memory bandwidth per B300e is similar across users. However, Chinese users’ compute is heavy in H20s, which have about eight times as much memory bandwidth per B300e as an H100 or a Blackwell GPU. Where Chinese users hold a different chip mix from other users in the same region, we likely understate the Chinese share in bandwidth terms.

## Method

For each of the ten regions modeled in the installed compute model, we estimate how much of that region’s compute will be used by entities headquartered in each of four groups (US, allies, China, other). The medians add up to 100% for each region. To clarify what we mean by “access,” here are three examples:

- The Japanese government builds an AI supercomputer for Japanese startups and academics. This counts as access by Japan, a US ally.
- Google runs its own models in an AI data center in Ireland to power Google Search in the EU. This counts as US, since Google is the user (even though the service is provided in the EU).
- Oracle runs AI chips in Malaysia that ByteDance rents to train models. This counts as Chinese access.

Because Chinese firms’ compute in China and abroad likely rise and fall together (both depend on how much the firms spend and on how strictly export controls are enforced), we have them move together in our simulation, with a moderate correlation.

Other published estimates of the compute Chinese companies rent abroad are lower than ours. The Substrate estimated in May 2026 that Chinese companies rent at least 670k H100 equivalents (about 260k B300e), based on reported deals and a reported $7 billion ByteDance rental budget.[432] ChinaTalk’s Monte Carlo simulation put Chinese access to foreign cloud compute at about 1.0 million H100 equivalents (about 410k B300e; range 240k–710k) in April 2026, and IFP projected about 1 million H100 equivalents (about 420k B300e) by end-2026, about three quarters of it in Southeast Asia.[433][17] Our median of 670k B300e used abroad, 640k of it rented, is higher mainly because we assign Chinese firms about 60% of all AI compute installed in Southeast Asia, about 520k B300e, including compute that no report ties to a named user; IFP’s estimate implies about 310k B300e there. The chips Chinese firms own abroad, about 25k B300e, explain little of the gap. Our low case, 340k B300e, is close to these estimates.

## Region by region

**USA** (75.2% of world compute): US 98.0%, Chinese 0.5%, allied 1.3%, other 0.2%. The largest AI users, OpenAI, Anthropic, Google, Meta, SpaceXSI, Microsoft, and Amazon, are all US firms. We estimate these large users take about 80% of US compute and startups and other smaller users about 20%. Companies headquartered outside the US raised a fifth of global 2025 AI startup funding (Crunchbase).[434] However, foreign startups likely use mostly compute outside the US, so we estimate foreign entities use about a tenth of the smaller users’ 20%: US entities therefore use about 80% + 20% × 9/10 ≈ 98%. Chinese firms use only about 0.5%, mostly the roughly 60k B300e that ByteDance rents from US clouds, since, although they use foreign compute on a large scale, most of that is in Southeast Asia.

**Europe** (EU, Norway, Switzerland, and Turkey; 5.5% of world compute): US 44%, Chinese 1.2%, allied 54.4%, other 0.4%. We assume US hyperscalers own or lease about two-thirds of Europe’s compute. In the Appendix A spreadsheet, most of Europe’s new AI data center capacity is owned by hyperscalers or is in large colocation sites, which cloud companies often lease. Most hyperscaler capacity is likely US use—either by the hyperscalers themselves, or rented out to AI companies to deploy their models in Europe. Neoclouds such as Nscale and CoreWeave and government systems make up the remaining third of European compute and primarily serve European users.[435][436] Chinese companies use slightly over 10k B300e, including ByteDance’s 2,304 rented B200s at Nscale in Norway (FT), more from Nscale in Iceland (Bloomberg), and TikTok’s Irish and Norwegian data centers, which run mostly older GPUs (SemiAnalysis).[301][312][297]

**China** (including Hong Kong and Macau; 6.9% of world compute): US 0.2%, Chinese 99.2%, allied 0.4%, other 0.2%. Chinese companies, government centers, and universities use almost all compute in China. US firms run only small workloads there, such as Tesla’s autonomous-driving training (CnEVPost), and US clouds’ China regions offer only older GPUs (AWS China).[437][438] Foreign carmakers such as BMW, which runs on Tencent’s cloud (Automotive News), and Taiwanese banks and other businesses, which count as allied, make up most of the 0.6% of China’s compute that allied and other entities use.[439]

**Southeast Asia** (4.3% of world compute): US 30%, Chinese 60%, allied 2%, other 8%. Chinese firms, led by ByteDance, are the main tenants of the region’s new AI data centers. Every publicly named tenant of the large Johor data centers is Chinese (DayOne, Bridge, AirTrunk), and the FT reported in November 2026 that ByteDance and Alibaba remain the biggest data center clients in the region.[300][440][441][338] Named deals add up to about 160k B300e: ByteDance rents about 100k B300e from Oracle in Singapore, Johor, and Batam (IFP) and about 25k from Aolani in Malaysia (WSJ, via Tom’s Hardware), Alibaba rents about 19k from Megaspeed in Malaysia (Bloomberg), and smaller deals, such as ByteDance’s own GPUs in its leased Johor halls and Moonshot’s GB300s in Thailand (Bloomberg), add the rest.[17][147][69][70][442] Only a few reports name non-Chinese companies using substantial capacity in the region, so we estimate substantially more Chinese renting than these deals. US firms’ compute there is mostly Microsoft, Google, AWS, and Oracle cloud capacity, plus NVIDIA’s rented GB200 capacity at Oracle’s Batam data centers and YTL’s Johor campus (SemiAnalysis).[443] Their largest AI projects (OpenAI via Firmus in Malaysia, Firmus’s 170k-GPU campus in Batam) only start in 2027.[444][445] Local firms and governments run smaller national and telecom clouds (e.g., YTL’s own AI cloud, Siam AI, Singapore’s national AI compute).[446][447][448] The Chinese share ranges from 30% in the low case to 75% in the high case. The low case is close to the other published estimates of Chinese renting abroad cited above, with much of ByteDance’s leased capacity holding CPUs and H20s rather than top-end AI chips; the high case has most of that capacity holding top-end AI chips. The estimates are for December 31, 2026: a US rule published on November 19, 2026 gives data centers abroad that already provide significant compute to Chinese companies 90 days to obtain a license (Federal Register), except data centers whose main user is a Chinese company, other than for commercial recommender systems

(BIS), and we assume Chinese companies keep the capacity installed before the rule through December.[1][20]

**Five Eyes ex-US** (UK, Canada, Australia, and New Zealand; 2.5% of world compute): US 63%, Chinese 1%, allied 34%, other 2%. About a fifth of the region is almost all US use, such as Google’s Waltham Cross TPU site (Epoch) and IREN’s British Columbia sites serving US firms (IREN); we count the hyperscaler and colocation capacity that makes up the rest as a little over half US use.[449][450] Allied users include Cohere, which trains at CoreWeave’s Cambridge, Ontario site (Globe and Mail), and public systems such as Isambard-AI.[244][451] Datasection planned a 10k-B300 cluster in Sydney that the FT reported in December 2025 would mostly serve Tencent, but it lost the site in 2026 (Datasection) and its November 2026 forecast counts no revenue from the cluster before April 2027, so we do not count it.[331][336][337] MiniMax rents “thousands” of NVIDIA Blackwell GPUs remotely in Australia (The Information, November 2026). We assume some unreported Chinese rentals at Australian neoclouds.

**India** (1.6% of world compute): US 32%, Chinese 0.1%, allied 2%, other 65.9%. Indian users likely use most of India’s compute, much of it on Indian GPU clouds such as Yotta and E2E that the IndiaAI Mission subsidizes (IndiaAI, via Inc42).[452] US firms use most of the hyperscalers’ Indian cloud regions for their own services. Chinese use is close to zero: India has banned TikTok since 2020 (Government of India), and Alibaba Cloud closed its Mumbai site in 2024 (The Register).[453][454]

**Middle East** (Gulf and Israel; 1.6% of world compute): US 43%, Chinese 0.5%, allied 1.5%, other 55%. US firms use Stargate UAE (The National), the GB300s that Microsoft was licensed in September 2025 to ship to the UAE (DCD) and NVIDIA’s Israeli research sites.[455][456] Gulf and Israeli users include G42, with its own capacity at Stargate UAE (SemiAnalysis), and Humain, with its AMD and NVIDIA systems (AMD).[457][250] The users we can name account for only about a third of the region’s compute: Gulf and Israeli users about a fifth and US firms about a seventh. The rest is likely in the large 2026 projects: Stargate UAE and Microsoft’s expansion, used mostly by US firms, and G42’s and Humain’s GB300s, used by Gulf firms. We split that unnamed compute between US firms and Gulf and Israeli users in roughly the same proportion as the compute we can name: about 45% to US firms and 55% to Gulf and Israeli users.

**East Asia ex-China** (Japan, Korea, and Taiwan; 1.5% of world compute): US 25.5%, Chinese 5%, allied 67.5%, other 2%. Sovereign and telecom capacity for local users dominates, such as the 260k Blackwell GPUs Korea secured in a multi-year deal (JoongAng Daily) and SoftBank’s GB200 cloud (DCD).[458][459] US hyperscalers hold a little under two-fifths of the region, about two-thirds of it likely used by US firms. Tencent rents GPUs in Japan through Datasection (FT), which took delivery of a 5,080-B300 cluster in Inzai for it (Datasection) but forecasts no revenue from it before April 2027, so we do not count it; Chinese clouds also run their own regions in Japan and Korea (Alibaba Cloud), and we assume some unreported Chinese rentals at Japanese and Korean neoclouds.[331][460][461]

**Latin America** (0.7% of world compute): US 50%, Chinese 1.5%, allied 5%, other 43.5%. Microsoft’s Campinas AI campus, about a third of the region’s compute (Folha), exceeds local Azure demand, so we expect about 70% of it to run Microsoft’s and OpenAI’s models.[462] Other US clouds hold about 45% of the region, about half of it used by Latin American banks, telcos, and state firms. ByteDance’s Pecém campus opens in 2027 at the earliest (Times Brasil).[463]

**Other** (Africa and Central Asia; 0.2% of world compute): US 30%, Chinese 3%, allied 7%, other 60%. We estimate customers within the region, such as small companies and government users, use about 60% of the region’s compute, and US companies, which operate a substantial share of the capacity, about 30%. Chinese companies and allied firms, mainly European, split the other 10%.

## End-2025

We estimate the end-2025 shares in the same way as for end-2026: for each of the ten regions, the share of the compute installed there on December 31, 2025 that each of the four groups used, with separate evidence wherever 2025 differed. Chinese entities used about 13.2% of world AI compute at end-2025 (9.1–19.4%), about 950k B300e (Table E2), of which about 270k (130k–440k), about 28%, was outside China. By end-2026 their share fell to 9.9%, because the regions where they use most compute, China and Southeast Asia, grew more slowly than the United States, while their compute outside China grew to 670k B300e.

Southeast Asia is the most uncertain region. The users we can name account for about 130k B300e of the roughly 430k B300e that the installed compute model places in the region at end-2025, and Chinese firms used about half of that. We therefore use a wide input range (25–68%). About a quarter of Chinese compute outside China, about 65k–70k B300e, is not tied to any company in Appendix C. No source gives a GPU count for ByteDance’s rentals in the United States, which we put at about 35k B300e. Some of the 2025 sources are carried over from our end-2026 research and were not re-opened.

### Table E3: Regions whose shares at end-2025 differ from end-2026: share of each region’s compute used by US / Chinese / allied / other entities.

| Region (share of world compute at end-2025) | End-2025 | End-2026 | What differed at end-2025 |
| --- | --- | --- | --- |
| **United States (71.1%)** | 97.6 / 0.8 / 1.4 / 0.2% | 98.0 / 0.5 / 1.3 / 0.2% | The Chinese share was higher than at end-2026: ByteDance’s rentals, about 35k B300e, were set against a third as much US compute. TikTok’s US service still counted as Chinese until its joint venture formed in January 2026, but it adds little: about 1k B300e. |
| **Europe (5.9%)** | 46 / 1.3 / 52.3 / 0.4% | 44 / 1.2 / 54.4 / 0.4% | Neoclouds’ European sites served mostly US customers, and projects for European users such as Stargate Norway had no GPUs running yet (Nscale).[435] |
| **Southeast Asia (6.0%)** | 33 / 50 / 2 / 15% | 30 / 60 / 2 / 8% | Most of the capacity ByteDance rents from Oracle arrived during 2026, and most of Megaspeed’s Blackwells still sat in warehouses. Local fleets and US clouds’ local customers were a larger part of a smaller region. |
| **Five Eyes ex-US (2.8%)** | 65 / 0.5 / 32.5 / 2% | 63 / 1 / 34 / 2% | Google’s Waltham Cross site was about a quarter of the region, and we found no 2025 report of Chinese rentals at British or Australian providers. |
| **India (1.3%)** | 28 / 0.1 / 2 / 69.9% | 32 / 0.1 / 2 / 65.9% | The capacity US firms rent from Indian GPU clouds was mostly installed in 2026. |
| **Middle East (1.0%)** | 25 / 0.5 / 1.5 / 73% | 43 / 0.5 / 1.5 / 55% | None of the large sites built for US firms, Stargate UAE and Microsoft’s expansion with G42, was running. |
| **East Asia ex-China (1.7%)** | 25 / 2.5 / 71 / 1.5% | 25.5 / 5 / 67.5 / 2% | Tencent’s rentals through Datasection had only begun in September 2025, and Datasection’s own cluster near Tokyo was delivered in 2026 but has not started service. |
| **Latin America (0.5%)** | 40 / 2 / 6 / 52% | 50 / 1.5 / 5 / 43.5% | Microsoft’s Campinas campus, used mostly by US firms, opened only in February 2026. |

Note: China and Other (Africa and Central Asia) use the same shares at both dates. Each region’s reasoning and sources are in the Appendix E spreadsheet, Table 2 of the tab “2025 and 2026”.

### End-2023 and end-2024

For 2023 and 2024 we estimate only three shares of world AI compute: US entities, Chinese entities, and the rest of the world (allied and other entities together). There are fewer sources for 2023 and 2024, so we start from the 2025 estimates and widen confidence intervals appropriately. See numbers in Table E4.

We take each region’s compute from the Appendix A spreadsheet, which counts only chips sold since the fourth quarter of 2022. US entities’ compute is the compute in the USA × 97.5% (94.5–99%), plus Southeast Asia’s compute × about a third (12–55%), plus the compute in other regions outside China × about 41% (24–60%), our end-2025 shares for those regions weighted by compute. We assume the rest of the compute in the USA went to ByteDance’s rentals from Oracle (The Information, via Engadget, 2024) and foreign firms such as Mistral (CoreWeave) and Cohere (The Logic).[464][465][466] Chinese entities’ compute is 99% of the compute in China plus their compute abroad: about 17k B300e (7k–39k) at end-2023 and 52k (25k–110k) at end-2024. In 2024 ByteDance was “Microsoft’s biggest client in Asia for Nvidia chips” (Reuters), and Megaspeed, many of whose chips Alibaba uses (Bloomberg), received about $2 billion of NVIDIA hardware in Malaysia between June 2024 and June 2025 (New York Times).[68][70][467] At end-2023, ByteDance’s leased data centers abroad held mostly CPUs and unrestricted GPUs (SemiAnalysis).[236] The rest of the world is what remains.

Most of the spread comes from the installed compute model’s split of compute across regions, including its uncertainty about the world total and about Huawei’s and Cambricon’s output; the user shares and the compute abroad add less. At end-2023, most of China’s compute was A800s and H800s, which NVIDIA sold to China legally until the export controls of October 2023; in the high case, Chinese firms bought more of them than the model counts. At end-2024, the high case has more chips smuggled into China and larger Chinese rentals abroad.

Across the simulation draws, US entities had about 5.2× (2.9–8.3×) as much compute as Chinese entities at end-2024 and 3.5× (1.9–5.8×) at end-2023 (Table E4), against 5.8× at end-2025 (Table E2).

### Table E4: Share of world AI compute used by US, Chinese, and other entities at end-2024 and end-2023, median (80% interval).

| Group | End-2024 | End-2023 |
| --- | --- | --- |
| **US entities** | **75%**<br>(64–81%) | **70%**<br>(56–78%) |
| **Chinese entities** | **14%**<br>(9–23%) | **20%**<br>(13–31%) |
| **Rest of the world (allied and other entities)** | **11%**<br>(5–20%) | **10%**<br>(2–21%) |
| **US ÷ China** | **5.2×**<br>(2.9–8.3×) | **3.5×**<br>(1.9–5.8×) |

Source: Appendix E spreadsheet, tab “2023 and 2024”, read December 2, 2026. Medians are scaled to add to 100%. US ÷ China is the median of the ratio across simulation draws, so it differs slightly from the ratio of the medians.

# Appendix F: Chinese remote access affected by BIS November 2026 rule

On November 19, 2026, the Bureau of Industry and Security published updated export controls that affect Chinese companies’ remote access to AI chips in two ways:[113][1]

- BIS stated that a 2023 rule (§ 744.23 of the Export Administration Regulations), which requires a license to export advanced AI chips and servers for Chinese companies, also applies if a Chinese company is the remote user of the chips, rather than only if it owns them.[114]

[113] Note the rule also updated export regulations beyond cloud compute.

[114] The 2023 rule is § 744.23(a)(3)(i)(A) of the Export Administration Regulations (Federal Register).[468] It requires a license for advanced AI chips and servers shipped to another country “for an entity” headquartered in China, Macau, or another arms-embargoed country, or whose ultimate parent is. In the November 2026 rule, BIS wrote that this control “is not, and has never been limited only to exports, reexports, and transfers (in-country) destined to such entities of concern as ultimate consignees or end users, but extends to exports, reexports, or transfers (in-country) on behalf of these entities of concern, e.g., if an entity of concern was the purchaser in the transaction (directly or indirectly) or was the exclusive or primary (greater than 50 percent of total compute) remote end user of the data center computing capacity” (Federal Register).[1] The 50% figure is provided as an example, so BIS may also consider lower shares a violation.

- BIS added a rule (§ 744.24) requiring a license to ship advanced AI chips to, or repurpose installed chips in, a data center outside the United States that gives companies headquartered in China access to more than 12 million TPP[115] of compute, roughly 200 NVIDIA B300 GPUs. Compute used only for commercial recommender systems is exempt. Data centers that already served Chinese companies on November 19 have 90 days, until February 17, 2027, to obtain BIS authorization by requesting an advisory opinion; access that starts after November 19 gets no grace period.[116][20]

In this appendix, we estimate how much of the compute Chinese companies rent at end-2026 is at risk under these rules. We split the compute they rent outside China into three parts:

- a) Compute located in the United States. The updated export controls do not apply to compute in the US, so access can continue.
- b) Compute located outside the United States at providers likely to comply with the updated controls, for example US companies or companies that want to keep importing US AI chips. We call this compute “at risk.”
- c) Compute located outside the United States at providers unlikely to comply, for example because Chinese entities control them or because they have little to lose.

“At risk” does not mean Chinese companies will necessarily lose access to this amount of compute. Since the updated export controls put a license requirement on this compute, BIS may still grant licenses for Chinese companies to access some fraction of the at-risk compute. Additionally, companies could seek capacity in the United States instead, which is not covered by these rules. As of writing, the updated controls have been in place for only about two weeks, so their effects are not yet clear.

For this estimate, we count compute affected by either § 744.23 or § 744.24, even though data centers that already served Chinese companies have until February 17, 2027, to obtain a license under § 744.24.

[115] Total processing performance (TPP) is the measure of a chip’s compute in US export controls: its peak number of operations per second, in trillions, times the bit length of the operation (Federal Register).[1] An NVIDIA B300 has a TPP of about 60,000 and an H100 about 16,000.

[116] The new rule is § 744.24 of the Export Administration Regulations (Federal Register).[1] It requires a license to export, reexport, or transfer advanced AI chips and servers with knowledge that they are destined to a data center outside the United States that provides or will provide more than 12 million aggregate TPP, at one data center or across linked data centers, to or for companies headquartered in China, Macau, or another arms-embargoed country, or whose ultimate parent is. The requirement does not apply when the compute is provided only for a “commercial recommender system” and the exporter or operator reports the customer, the compute provided, and its due diligence to BIS. The exemption is narrow: the system must be “exclusively designed and exclusively used to rank, filter, or suggest commercial products, services, or content to users”. Data centers that provided a “significant volume” of compute to Chinese companies before the rule must obtain a license within 90 days “or face future export restrictions”; BIS’s December 1, 2026 FAQ defines this as more than 12 million aggregate TPP on November 19, 2026, says data centers obtain this authorization by requesting an advisory opinion, and limits the grace period for § 744.23 violations to commercial recommender systems; BIS directs other § 744.23 violations to voluntary self-disclosure.[20]

We split the rented compute across five types of provider, assign each provider type to one of the three parts, and run a small Monte Carlo simulation (100,000 draws) that samples the rented total and the five shares (Appendix F Colab).[469] About 330k B300 equivalents (B300e) are at risk: about 50% of the rented compute and about 15% of all Chinese companies’ compute. The simulation only sets the ranges: the median is close to the plain product of about 640k B300e rented and about half at risk.[117]

### Table F1: Compute Chinese companies rent outside China and compute at risk, end-2026

| Measure | B300 equivalents (B300e), median (80% interval) | Bandwidth B300 equivalents | FP4 B300 equivalents |
|---|---|---|---|
| **Compute Chinese companies rent outside China (input)** | 640k (320k–1.02M) B300e | 570k (240k–970k) | 410k (200k–640k) |
| **Of which in the United States, where the rules do not apply (a)** | 80k (20k–180k) B300e | 70k (10k–170k) | 50k (10k–120k) |
| **Of which at risk: outside the United States at providers likely to comply (b)** | **330k (150k–540k) B300e** | 290k (110k–510k) | 210k (90k–340k) |
| **Of which outside the United States at providers unlikely to comply (c)** | 230k (100k–400k) B300e | 210k (70k–380k) | 150k (60k–260k) |
| **At risk, share of the rented compute** | 50% (39–63%) | 50% (39–63%) | 50% (39–63%) |
| **At risk, share of all Chinese companies’ compute** | 15% (8–24%) | 8.1% (3.5–13.9%) | 18% (10–28%) |
| **At risk, share of world AI compute** | 1.5% (0.7–2.6%) | 1.3% (0.5–2.2%) | 1.5% (0.7–2.6%) |

Source: our model (Appendix F Colab), 100,000 draws, run December 2, 2026.[469] The rented total is Chinese companies’ compute outside China (670k B300e, Appendix E) minus about 25k B300e that they own and use themselves. The bandwidth and FP4 columns run the same model on Chinese companies’ compute outside China in those units (totals in the same appendix), minus the chips they own there. We convert those 25k B300e with the factors of the chips in ByteDance’s own data centers abroad, about half of them H20s, so they count for about 120k bandwidth B300e; ByteDance owns about half of the 25k, and we do not know the chip mix of the rest, so this may overstate their bandwidth (factors in the Appendix C spreadsheet, tab with other chip metrics). The share of rented compute at risk is the same in every unit, because the provider shares do not depend on the unit. The shares of all Chinese companies’ compute and of world AI compute differ, because those totals differ by unit.

We expect the same share of rented compute is at risk when compute is counted by memory bandwidth (bandwidth B300e) instead of 8-bit throughput (B300e), since the composition of chips rented from the sources likely does not substantially differ.

## Chinese companies rent nearly all of the compute they use outside China

Chinese companies have about 670k B300e (340k–1.04M) outside China at end-2026 (Appendix E; Appendix E spreadsheet). About 25k of that are chips they own and use themselves, about half of them ByteDance’s H20s and older Hopper GPUs. They rent the rest, about 640k B300e (320k–1.02M).

[117] B300e are defined in Appendix A.

## We split rented compute across five types of provider and location

We split providers into five types:

1. AI chips located in the United States, where remote access controls do not apply.
2. AI chips owned by US companies outside the United States, which are likely to comply with US law.
3. AI chips owned by providers in US-allied countries, which are likely to comply with US law.
4. AI chips owned by providers that are not based in a US-allied country but depend on NVIDIA’s supply, and are thus likely to comply with US law.
5. Chinese-linked providers, who are unlikely to comply because they primarily serve Chinese customers.

In each draw of our Monte Carlo simulation we sample a share of the rented compute for each provider type and scale the five shares to add to 100%, so the resulting shares differ slightly from the inputs. The compute at risk is the rented total times the combined share of the three at-risk types.

### Table F2: Inputs and results by provider type, end-2026

| Provider type | Share of rented compute (input) | Part | Rented compute, B300 equivalents (B300e), and share (result) | Rented compute, bandwidth B300 equivalents (result) | Rented compute, FP4 B300 equivalents (result) |
| --- | --- | --- | --- | --- | --- |
| **Located in the United States, any provider** | 10% (5–30%) | (a) | 80k (20k–180k); 15% | 70k (10k–170k) | 50k (10k–120k) |
| **US companies outside the United States** | 35% (25–50%) | (b) at risk | 220k (90k–370k); 35% | 190k (70k–350k) | 140k (50k–230k) |
| **Providers in US-allied countries** | 5% (2–15%) | (b) at risk | 42k (8k–94k); 5% | 37k (6k–87k) | 27k (5k–60k) |
| **Other local providers that depend on NVIDIA’s supply** | 10% (5–20%) | (b) at risk | 70k (20k–140k); 10% | 60k (10k–130k) | 43k (12k–84k) |
| **Chinese-linked providers that mainly serve Chinese companies** | 40% (25–55%) | (c) | 230k (100k–400k); 35% | 210k (70k–380k) | 150k (60k–260k) |

Note: Inputs are the median with the 10th and 90th percentiles. We round the input shares and the result shares to multiples of 5%. The result shares are the same in all three units.

## About an eighth of rented compute, 80k B300e, is in the United States, where the rules do not apply

Chinese companies use about 0.5% of the compute installed in the United States (Appendix E), which corresponds to about 80k B300e, which is about 13% of all of China’s remotely accessed compute. BIS’s new remote access export controls do not currently apply in the United States, so this compute is not at risk. We estimate this type’s share of Chinese rented compute at about 10% (80% interval 5–30%). The range reaches further above the median than below, so the simulation’s result is higher, about 80k B300e.

## US companies outside the United States account for about 35% of rented compute

**Oracle:** IFP estimates (based on SemiAnalysis) that ByteDance uses about 200 MW of Oracle’s AI capacity around Singapore, Johor, and Batam, which we convert to about 100k B300e, about 16% of China’s total remote access.[17][302] We expect that Oracle also rents compute to other Chinese customers, so we apply a factor of 1.3×, which leads us to 20%.

**Hyperscalers:** ByteDance reportedly rents from all major US cloud providers, but it is unclear how much compute they rent and if other Chinese companies do too.[388] We estimate that hyperscaler compute outside the US makes up a small fraction, about 5%.

Smaller US companies likely rent compute to Chinese companies as well. We estimate about 10%, based on these cases:

- **Zenlayer** took over data center space in Johor that Megaspeed had used.[322]
- **PaleBlueDot** borrowed $255 million for chips that Xiaohongshu will use in Japan.[470]
- **GMI Cloud** also sought a $300 million loan for chips in Thailand that would serve Tencent (Bloomberg).[470]

Overall, we estimate US companies outside the US account for 35% (80% interval 25–50%) of Chinese rentals abroad. US companies are likely to comply with the controls: Oracle reportedly canceled a $7 billion lease to Tencent in November 2026 under US pressure, and NVIDIA told buyers it would not sell to customers renting more than half of their GPUs to Chinese companies.[471] The exemption for commercial recommender systems is narrow and requires a filing, so we count all of ByteDance’s capacity as at risk.

## Providers in US-allied countries account for about 5% of rented compute

Nscale rents 2,304 B200 GPUs in Norway to ByteDance, and Tencent reportedly rents GPUs through an agent of Tokyo-listed Datasection, together about 9k B300e.[301][331] Other deals are not sized: Nscale also supplies ByteDance in Iceland (Bloomberg), and Moonshot sought Blackwell clusters of 8k or more GPUs from European providers in 2026 (CNBC).[312][472]

Overall, we estimate US-allied companies provide 5% of China’s cloud access (80% interval 2–15%).

Allied providers depend on NVIDIA’s supply and US investors, so we count them as likely to comply.

## Other local providers that depend on NVIDIA’s supply account for about 10% of rented compute

Indonesia’s Indosat rents 2,304 GB200 GPUs to Shanghai’s INF Tech (WSJ, via Tom’s Hardware), about 2k B300e.[473][474] We expect there are additional cloud rentals from SE Asian telecom and small data center groups, that are not reported given Chinese clients often keep their names off rental deals (Bloomberg).[475] We estimate that in total 10% (80% interval 5–20%) of all capacity China rents is from non-US providers that are not directly or indirectly controlled by Chinese companies. If these providers want to keep expanding their compute fleet, they need to comply with US law. We thus expect them to comply with the new cloud rule.

## Chinese-linked providers account for about 35% of rented compute and are unlikely to comply

Some firms in SE Asia and elsewhere that rent compute to China are also closely connected to, and often financed by, Chinese companies. Megaspeed, which has been accused of smuggling and was added to the Entity List with six related firms in November 2026, imported at least 136k NVIDIA GPUs and rents mainly to Alibaba (FT).[155][318] Another company, Aolani, agreed to supply ByteDance 36k B200 GPUs.[147] And Inspur’s US subsidiary Aivres shipped more than $3 billion of Blackwell servers to Southeast Asian firms serving Alibaba and ByteDance.[161] Together, the three sources likely account for about 60k–110k B300e, 9–17% of China’s rented compute. We assume these three are only a minority of China-linked capacity, because Chinese companies also reach chips abroad through various shell companies. Therefore, our input puts these gray-zone companies at about 40% (80% interval 25–55%) of China’s total remote access; after the simulation scales the five shares to add to 100%, their share is about 35%.

Providers in this category are built around Chinese customers and often indirectly financed by Chinese companies.[476] They may also be involved in smuggling.[70] Like the providers above, they depend on NVIDIA chips, but they already operate in a legal gray zone and have little chance of getting more chips legally anyway, so they gain little by complying. We expect they would likely not comply with BIS rules, so compute Chinese companies rent from these companies is not at risk (absent substantial improvements in BIS enforcement).

# Appendix G: 2027–2030 US-China projections across three export control scenarios

**This appendix provides a methodology underpinning the results in Table 2 and Figure 13 in Section 6.** Building on our estimates of end-2026 presented in Sections 3–5, we project US and Chinese compute added from 2027–2030 across three policy scenarios:

- **No new controls** maintains the rules as they were after the remote access rule in November 2026,
- **Targeted controls** adds the highest priority controls, which are marked * in Table 2, and
- **Comprehensive controls** adds all controls in Table 2.

**Within each scenario, we project the US compute advantage across three metrics:**

- **Production** compares AI chips with logic dies made outside China vs. those with logic made inside China (Pathways A and B), counting all chips installed by each year-end. Chinese-designed chips made at foreign foundries (Pathway C) count as outside China.
- **Installed** compares US-installed compute with Chinese-installed compute (Pathways A to E).
- **Use** compares the compute that US companies use with the compute that Chinese companies use, including compute Chinese companies rent abroad (Pathways A to F).

Tables G1 to G3, results by scenario and year-end: see Data tables at the end of the report.

The remainder of this section explains assumptions underpinning these results.

## Cross-cutting assumptions

- **Installed chips.** As in Appendix A, we assume that AI chips are installed three months after sale, so 65% of a year's compute sales are installed by the end of that year (see Appendix A). We do not model retirements.
- **End-2026 ranges.** Our model for the scenarios presented in Section 6 starts from the end-2026 estimates presented in Sections 3, 4, and 5. We then compute values for 2027 to 2030 by projecting from these estimates.
- **Interactions between pathways.** In each of the three scenarios (no new, targeted, and comprehensive controls), every pathway's controls apply together.
- **Controls effective date and stockpiling.** We assume that new US controls take effect in April 2027. We assume no stockpiling: Chinese companies do not buy ahead between the announcement of new controls and their start.
- **Monte Carlo**. In our model, each input has a low, central, and high value (p10, p50, and p90; Table G4). To generate the results, we ran a 200,000-draw Monte Carlo and report medians with 80% intervals.
- **Power constraints**. We do not model potential power constraints. The US data center buildout might be capped by GW additions, rather than by compute availability, given the proliferation of data center moratoria across the country.
- **Cost constraints**. We do not model whether China can afford the compute it is projected to buy. With no new controls, Chinese companies add ~2.2M B300e in 2027, which would cost roughly $380 billion at 2026 prices, compared to about $118 billion spent on AI compute in 2026.

## US compute production, installation, and use (2027–2030)

- **Production (all scenarios).** In every scenario, we start from the US-designed AI chip production for 2027–2030 in Table 41 of CTS’s DUV immersion report (Table G4). For 2027, as with the DUVi report, we use TrendForce's chip-level forecast, which gives us 47M 8-bit B300e, with 0.64 FP4 B300e and 0.76 memory-bandwidth B300e per 8-bit B300e. For 2028–2030, where there is no chip-level forecast, we apply the year-on-year growth in Table 41 (62%, 41%, and 35% at the median) to our 2027 8-bit B300e base to get 2028–2030 8-bit B300e. We then generate 2028–2030 FP4 and memory-bandwidth B300e using the 2027 ratios of FP4 B300e and memory-bandwidth B300e to 8-bit B300e described above. In each scenario, we then subtract the US chips not made because Pathways B and C take their inputs (below).
- **Installation (no controls).** As in Appendix A, each year's chips installed outside China are allocated by the AI data center capacity that each region adds. The US share of that capacity was 84% in 2026. We put it at 82% (70–87%) in 2027 and 76% (63–84%) in 2028, based on SemiAnalysis's forecasts, and hold it at 76% to 2030, with a range that widens to 61–86%.[118][477][234]
- **Installation (targeted and comprehensive controls)**. As of 2026, US chip supply is bottlenecked by logic fabrication capacity, HBM manufacturing capacity, and packaging capacity.[53] Given that AI chip demand is projected to keep growing exponentially, we assume constraints will continue, so that each B300e of US chips installed in China (Pathways D–E), other than the H200s already in Hong Kong, results in a reduction of one B300e of US chips installed in the rest of the world. Of that reduction, the US loses a portion equal to its share of non-China capacity that year: 82% in 2027 and 76% from 2028–2030, as discussed above.

Chips made for China by foreign companies can cost the US more than what China gains, because they turn the same scarce inputs into less compute: For chips with Chinese logic and imported HBM (pathway B), an Ascend 960 pairs 288 GB of HBM with 0.4 B300e of compute, while a B300 pairs the same HBM with 1.0 and a Rubin with 3.5 B300e; Chinese dies made at TSMC (Pathway C) also yield less compute per wafer: about 9.6 B300e for the Ascend 910C's 7nm dies, where B300s give about 24 on 4nm-class wafers and Rubins about 85 on 3nm.[119][282][53]

---

[118] In 2026 the US added 18.0 GW of the 24.0 GW of data center IT capacity built outside China; 85% of its US additions were for AI, vs. 46% outside the US; therefore, the US installed 84% of new AI capacity (Appendix A, Table A29). For 2027, 51.2 GW of IT capacity will be added outside China, and 38 GW in the US.[477][234] The US would then add 74% of new capacity vs. 75% in 2026. At 2026's AI shares the US would take 84% of new AI capacity, and 81–82% if the AI share elsewhere rose again by 11 points, as it did from 2025 to 2026 (Table A30 of the same appendix), while the US share stayed at 85–90%. We use 82% (70–87%). For 2028, SemiAnalysis expects building outside the US to "gain a lot of market share in 2028, largely driven by US challenges" and its projected capacity additions implies a US share of 73–78% in 2028; we use 76% (63–84%).[477] No source forecasts the US share for 2029–2030; we hold it at 76%, with ranges of 62–85% and 61–86%. In the November 2026 midterms, voters rejected data center development in nearly all of 41 ballot measures, suggesting headwinds for US data center buildout in the years ahead.

[119] Per 300 mm wafer, with the dies per wafer and yields of CTS's DUVi report (Tables 17 and 18). An Ascend 910C has two 7nm dies of about 650 $mm^2$ each; a wafer holds 80 of them, 80% yield at a leading fab, which makes 32 910Cs, each 0.30 B300e, thus 9.6 B300e. A B300 has two dies of about 800 $mm^2$, like the B100 in the DUVi report (Figure 4); a wafer holds 63, with 77% yield at the same defect density, which makes 24 B300s. A Rubin has two compute dies of about the

We therefore assume that each B300e with imported HBM (Pathway B) costs the US 4 B300e (2.5–9) and each made at TSMC (Pathway C) costs the US 2 (1.3–2.7), which makes US installed compute about 4.9% lower at end-2030 with no new controls, 1.3% with targeted, and 0.4% with comprehensive controls.

Chips made in China with Chinese memory (Pathway A) do not trade off with these inputs.[120]

- **Use (all scenarios).** US companies' use is their share of all compute installed outside China, which was 87% (81–90%) at end-2026, or 17M (12–22M) B300e (Appendix E). We assume it stays close to that level, at 86%, with a range that widens over time: 86% (79–90%) in 2027, 86% (77–91%) in 2028, 86% (75–91%) in 2029, and 86% (73–92%) in 2030. Users in allied countries, the Gulf, and India grow, but US companies use much of the added capacity there. The low end is users in allied countries, the Gulf, and India growing faster than US companies; the high end is US companies using more of the capacity built abroad.

## Chinese compute pathways A and B (Chinese logic chipmaking)

- **2027 (no controls).** We use TrendForce's forecast for Huawei and Cambricon (820k B300e; with a range of 480k–1.08M) and multiply it by 1.35 (1.15–1.70) for other designers (as explained in Appendix A). We assume all of these chips are made in China, given the two companies will likely not be able to order dies under updated FDD rules and will have nearly run out of their die banks by end-2026.[29] We also use the TrendForce forecast's split between chips with and without HBM: 25% (18–38%) of output ships without HBM.[121] Based on Epoch and TrendForce, we find that Chinese-made HBM supplies about 9% of Chinese AI chips in

---

same size, at 3.5 B300e; we do not count its two I/O dies. On the same 4nm wafer as the B300, an H100 die would give about 19 B300e and Ascend 950 die about 9, i.e. 1.3 to 2.7 times less than B300s.

[120] In theory, Chinese fabs may have acquired SME that US and allied fabs would have used, but we expect this effect to be small and do not model it.

[121] In TrendForce's 2027 forecast, chips without HBM are roughly 25% of the B300e that it forecasts for Huawei and Cambricon. We assume the same share for Chinese chips from other suppliers. The range allows for versions with HBM giving way to non-HBM versions if HBM is short.

2027 (Pathway A).[122] The rest, 670k B300e at the median, use 15 million stacks of imported HBM (Pathway B).[123]

- **2028–2030 (no controls).** We derive B300e based on Chinese logic-wafer capacity using the formula: Wafer starts per month at 7nm (111k/mo in 2028, 143k/mo in 2029, 177k/mo in 2030)[124] × 12 × B300e per chip (0.35, 0.49, and 0.95)[125] × the share used for AI chips (24%, 34%, and 38%) × chips per wafer (40) × die yield (45%, 56%, and 65%) × packaging yield (83%, 90%, and 96%).[126] That results in medians of 1.6M (800k–3.0M) B300e in 2028, 5.4M (2.8–9.9M) B300e in 2029, and 19M (9–37M) in 2030 (the central input values multiply to 1.7M, 5.8M, and

---

[122] We estimate 2.5M (1.3–4.6M) 12-high-equivalent stacks of 36 GB in Chinese AI chips sold in 2027. To generate this, we apply Epoch AI’s HBM estimation method with a longer lag.[266] Epoch takes CXMT's HBM capacity at 30k wafer starts a month at end-2026 and 55k at end-2027 (SemiAnalysis's estimates) at 90% utilization and counts HBM five months after its wafer starts, resulting in 322k wafers in 2027. A wafer holds 528 dies of 3 GB; with a front-end yield of 45% and a stacking yield of 60% that is 135M GB, or 3.9M stacks counting XMC. Appendix B reads the five months as the time from HBM wafer start to HBM sale and puts the sale of the AI chip that uses it four months later (3–6). Chips sold in 2027 therefore draw on HBM wafers started from April 2026 to March 2027, i.e. 221k wafers (a third of them at Epoch's 2026 front-end yield of 35%) and 2.5M stacks per Epoch’s method, which is our estimate. The range comes from a Monte Carlo over capacity, yields, lags, utilization, and die size. Morgan Stanley expects 3–4M HBM3E stacks from CXMT in 2027; by Epoch's count Chinese makers sell 3.9M stacks in 2027, and those sold from September reach chips in 2028.[478] Of the 2.5M stacks, 92% (85–98%) go to Chinese AI chips and 77% (70–84%) survive packaging, and a stack in a working chip has 0.057 B300e. That is 100k (50–200k) B300e of chips, about 9% of the 1.1M B300e made in China in 2027.

[123] The HBM imports are what the TrendForce forecast needs beyond Chinese-made HBM. A stack in a chip carries 0.057 B300e in 2027 (the Ascend 960DT has 0.40 B300e on eight stacks, or 0.05 per stack) and 77% (70–84%) of stacks survive packaging, so these chips use 15M (7–26M) 12-high-equivalent stacks of 36 GB, or about 540M GB. TrendForce reported in November 2026 that the Ascend 960DT is "expected to rely heavily on HBM from Samsung Electronics and SK hynix".[282] This volume is about 11 times the rate that Epoch AI infers for March–May 2026 (about 12M GB in three months), when Huawei was still using Samsung HBM bought before the December 2024 controls.[266] That stockpile was likely depleting by sometime in 2026. The volume is also about 2.3× the HBM (in GB), in all Chinese-designed chips installed by end-2026, meaning the scenario assumes more imported HBM in 2027 alone than has been observed so far.

[124] We estimate wafer capacity as the average of three estimates: private discussions with an industry analyst, UBS, and Goldman Sachs.[480][481] Each gives capacity at 7nm and below in wafers per month at the end of each year. The wafer starts in the main text are mid-year figures. The analyst, covering all Chinese fabs, estimates 111k at end-2027, 133k at end-2028, 160k at end-2029, and 192k at end-2030 (assuming a 20% increase per year). UBS and Goldman Sachs cover SMIC; we interpret their values as covering all of China’s production. UBS estimates 26k at end-2025, 98k at end-2028 and 166k in 2030 (which we assume is end-2030). A straight line between UBS's figures gives 74k at end-2027 and 132k at end-2029. Goldman Sachs estimates China will add 30–50k each year from 2026 to 2031; at 40k a year from UBS's end-2025 level, that is 106k, 146k, 186k, and 226k at the end of each year from 2027 to 2030. The three average 97k, 126k, 159k, and 195k at the end of each year from 2027 to 2030. Chips sold in a year come from the capacity in place during that year, not at its end. For each year we therefore use midpoints of the end-of-year averages: 111k for 2028 (between end-2027 and end-2028), 143k for 2029, and 177k for 2030.

[125] We derive B300e per chip based on Huawei's roadmap, which projects the Ascend 960 (2027) at 2,000 TFLOP/s in FP8 (0.40 B300e), the 970 (2028) at 3,600 (0.72) and the 980 (2029) at 7,200 (1.44).[482][483] We assume that each is the main chip made in the year after its launch. If we assume that a chip takes half the share in its first full year (as CFR assumes for the Ascend 950 in 2026; Epoch AI estimates about 70%), then we have all 960s in 2028, half 970s and half 960s in 2029, and half 980s and half 970s in 2030.[484][41] That gives 0.40, 0.56, and 1.08 B300e per chip. If we instead assume 76% of reported values (because the Ascend 950 has 756 TFLOP/s vs. 1,000 on Huawei’s roadmap), we get 0.30, 0.42, and 0.82. We choose the average of these methods: 0.35, 0.49, and 0.95.

[126] These other inputs follow CTS's DUVi report: the share of advanced fabs' capacity used for AI chips rises from 10% in 2026 to 38% in 2030, a wafer holds 80 dies with two per chip, and SMIC's die and packaging yields rise smoothly from 32% and 75% in 2026 to a mature fab's 69% and 98% by 2031.

19M).[127] We do not assume that HBM limits production. Instead, designers put HBM on as many chips as they can get it for and ship the rest with other memory (such as LPDDR, which China can legally import and produce large amounts of), as Huawei already does by splitting its Ascend 950 and 960 lines into DT versions with HBM and PR versions without.[128][479] HBM therefore sets the memory bandwidth and the split between Pathways A and B, not FP8 compute. Pathway B is the chips with imported HBM, which we hold at its 2027 volume.[129] Pathway A is the rest: chips on HBM made in China, which supplies 2.5M stacks in 2027 and 30M in 2030,[130] and chips without HBM, which rise from 25% of output in 2027 to 80% in 2030 as logic capacity grows faster than the HBM supply.

- **2027–2030 (targeted controls: Options 1 and 4).** Option 1 bans new DUVi tools and the servicing of DUVi tools at advanced Chinese fabs, and Option 4 sells HBM only to approved buyers. Chip output in 2027–2028 depends primarily on DUVi tools already installed or currently being installed, so the DUVi tool export ban reduces Chinese production more substantially in later years (2029, 2030), with most of the impact realized into the 2030s. With imports banned from 2027 and scanners allocated as they are, CTS's DUV report finds that China's lithography supports 86% of what its output would be without controls in 2028, 61% in 2029, and 54% in 2030. Reallocating DUVi machines not currently making AI chips could more than close the gap, but would likely happen only partially as Chinese companies also want to continue making other chips, e.g., for smartphones. Assuming moderate reallocation under a DUVi ban, China has enough DUVi tools to keep 93% in 2028, 80% in 2029, and 65% (45–90%) in 2030 relative to the no-controls scenario.[131]

---

[127] Our median projection stays below the ceiling set by China's installed base of DUVi lithography tools. The DUVi report’s ceiling is at 7M, 18M, and 26M H100e in 2028–2030 if imports continue (Table 45, baseline allocation). Because it counts every chip as an Ascend 910C (0.76 H100e, rising 3% a year), that is 8.7M, 22M, and 30M 910Cs. At our B300e per chip, this translates to 3.0M, 11M, and 29M B300e, about 2× our 2028–29 projection and 1.6× our 2030 projection. The ceiling counts both logic and HBM dies for each AI chip, therefore logic capacity is higher if Chinese AI chips use imported HBM or non-HBM memory.

[128] The Ascend 950PR and 950DT share one logic die, and the 960PR and 960DT have the same FP8 performance. The PR versions carry LPDDR-class memory at 1.4 and 2.4 TB/s, against 4.0 and 9.6 TB/s for the DT versions. Table G6 shows the results if HBM limits output instead.

[129] No source forecasts imported HBM. Chinese designers want more HBM than they get in every year, so the volume depends on the smuggling routes, which no control closes in this case: we hold it at about the 2027 volume (15M in 2027 and 14M at the median in 2028–2030), with a range that widens to 4–36M stacks in 2030. Each stack in a working chip carries 0.057 B300e in 2027, rising to 0.11 in 2030. Table G6 shows the results with imports starting at about 1.5 times the rate inferred for early 2026 instead (2.0M stacks in 2027, rising to 3.5M in 2030), which leaves 81% of 2027 output without HBM.

[130] Good 12-high-equivalent stacks of 36 GB from all Chinese makers that reach chips sold in the year: 2.5M (1.3–4.6M) in 2027, 9M (4–15M) in 2028, 19M (10–32M) in 2029, and 30M (17–51M) in 2030. We derive the 2027 figure in the footnote on Chinese-made HBM under “2027 (no controls)” above. For 2028 the same method gives 518k wafers and 8.9M stacks on Epoch AI's path (100k wafer starts a month at end-2028, consistent with SemiAnalysis).[266][271] For 2029–30 no source gives a forecast: we assume capacity reaches 130k and 200k wafer starts a month at the ends of 2029 and 2030, with front-end yields of 65% and 70%, which gives 19M and 30M stacks. Of these stacks, 85–98% go to Chinese AI chips.

[131] CTS's DUVi report (Table 45) bounds China's AI chip output by its lithography. We count the report's chips at our B300e per chip based on Huawei’s roadmap (0.35, 0.49, and 0.95 in 2028–2030). With tools allocated as they are today, the bound is about 2.6M, 6.5M, and 16M B300e in 2028–2030 with imports banned from 2027, vs. 3.0M, 11M, and 29M B300e with imports. If China reorganized its DUVi tools toward AI chips, the fleet installed before the ban would support

We assume that a DUVi advanced fab servicing ban reduces existing logic and HBM capacity to 95% (85–100%) of previous levels in 2027, 85% (60–95%) in 2028, 65% (40–90%) in 2029, and 50% (30–70%) in 2030, as stocks of spare parts run out—though some would likely be diverted from legacy fabs.[132]

If the US requires companies to sell HBM only to approved buyers (Option 4), imported HBM falls by 80% (60–92%) from 2028 onward, and by 60% in 2027, when the rule is in force for nine months.

The tool and servicing bans together leave median output at 93%, 73%, 49%, and 31% of the median with no new controls in 2027–2030. We assume that Chinese HBM production falls by the same proportions, because it relies on the same tools and servicing. As before, a shortage of HBM, whether Chinese-made or imported, does not reduce the number of chips made: chips that cannot get HBM are built with lower-bandwidth memory instead and count under Pathway A. The HBM control therefore lowers the memory bandwidth of China's chips, not their FP8 compute.

- **2027–2030 (comprehensive controls: Options 1–5).** All servicing, spare parts, and consumables, including from allies, are also banned at advanced fabs, and devices containing HBM are banned. Within Option 3, the comprehensive case includes China-wide export bans on HBM bonding tools, high-aspect-ratio etch tools, DUVi photoresist, and the tools in ECCN 3B993. We assume that advanced logic and HBM production winds down during 2027, with 50% (30–67%) of the no-controls output for the year, and stops by end-2027 at the median (0–10%), with the high end corresponding to smuggling due to poor enforcement. The high end rises to 15% in 2029 and 20% in 2030 due to potential indigenization as well. Imported HBM falls by 95% (90–99%) from 2028 onward, and by 71% in 2027. This is a larger drop than under targeted controls (80% and 60%) because Option 5 also controls devices containing HBM.[133]

---

about 7.4M, 18M, and 51M and the no-controls output is 1.6M, 5.4M, and 19M. We assume that, without reallocation, a ban lowers output in proportion to the bound at today's allocation: to 86%, 61% and 54% of the no-controls output in 2028–2030. We further assume that reallocating tools to AI chips recovers about half of that loss in 2028 and 2029 and about a quarter in 2030. The share of advanced fabs' capacity used for AI chips would then be about 26%, 45%, and 46%, vs. 24%, 34%, and 38% with no new controls. Therefore, with a DUVi tool export ban, we project the following percentage of AI chip production relative to the no-controls scenario: 100% in 2027, 93% (80–100%) in 2028, 80% (60–95%) in 2029, and 65% (45–90%) in 2030.

[132] ASML’s DUVi scanners regularly need replacement parts. ASML’s Cymer light source is serviced every seven to eight months in high-volume fabs, or about once a year with its newest chamber.[485][486] Cymer refurbishes used chambers itself.[487] Chinese fabs hold stocks of parts (SMIC reportedly bought more than a year's worth of parts in 2020), which we assume will last into 2028 for most parts.[488] We assume that production falls to about half by 2030, not zero, because advanced fabs hold only about a third of China's DUVi scanners (see Table 24 of CTS's DUVi report) and most spare parts are common across DUVi scanner models, so China can divert parts from DUVi scanners installed in legacy fabs to those in advanced fabs.[489]

[133] The controls take effect in about April 2027. In 2019, Fujian Jinhua halted production about five months after its Entity Listing, but it was a small fab and China’s domestic SME industry was nascent at the time.[490] More recently, YMTC lost US servicing in late 2022 and still held about 12% of world NAND output in 2025.[491] We expect a larger effect from comprehensive controls, because they would, for the first time, restrict all US and allied tools and servicing at advanced fabs and scarce consumables like DUVi photoresists. Table G6 shows the results if advanced fabs degrade without

## Chinese compute pathway C (foreign foundries)

- **2027–2030 (no new controls).** Two routes remain after the November 2026 foundry due diligence updates for Chinese companies ordering AI chips from foreign foundries: 1) co-designing with approved companies to avoid the due diligence process; and 2) using front companies located outside the 50 countries where chip designers need a license[134] to make chips below the rule’s transistor limit, packaged by the foundry outside China or by approved packagers. The limit is 30 billion transistors; for chips without HBM it rises to 35 billion for chips exported in 2027 and to 40 billion from 2029. Under route 1, we assume that half of the chips Chinese designers would otherwise have ordered below the transistor limit are made through approved designers. We further estimate a 5% chance each year of a large diversion, with each diversion causing production of about 245k B300e, like in Huawei’s Sophgo case.[135] This results in a median projection of 11k B300e in 2027, rising to 26k in 2030. Under route 2, we assume that China is still able to illicitly produce the equivalent of about 70k chips in 2027 (9k B300e), rising to 110k in 2030 (16k B300e). We count a chip without HBM as 0.13 B300e at 35 billion transistors and 0.15 at 40 billion, similar to the Groq 27 billion transistor chip, which achieves 750 8-bit TOPS, or 0.15 B300e (see Option 7 in Section 6). With dies already in China (5k B300e in 2027 and 2k in 2028), Pathway C totals 25k (11–80k) B300e in 2027 and 42k (9–220k) in 2030 (Table G4).
- **2027–2030 (targeted controls: Option 6).** Approved designers certify that no Chinese company is behind a chip, cutting off route 1.
- **2027–2030 (comprehensive controls: Options 6–7).** Both routes are cut off, leaving only dies already in China. China may acquire a small flow of inference chips passed off as smartphone chips, but given the minimal strategic importance of these chips, we do not model them.

## Chinese compute pathway D (legal US chip sales)

- **2027–2030 (no new controls).** As of May 2026, US licenses cover 879,868 H200s and MI325Xs, some of which are already likely installed. However, as of November 2026, about 600k were waiting in Hong Kong for Chinese import approval.[229] We estimate that all of these H200s—accounting for 240k B300e—are put to use in Hong Kong or admitted to mainland

---

stopping.

[134] Country groups D:1, D:4, and D:5 and the five countries added in November 2026.

[135] Sophgo's orders for Huawei, which included 2.9M TSMC dies in 2023–24, were one such diversion in five years of foundry controls, or 20% a year.[34] We halve that chance given enhanced TSMC due diligence since 2024 and halve again to account for the lower-probability route of successfully exploiting an approved designer, bringing the rate to 5%. A diversion is 1.0M dies (0.3–3.0M), fewer than Sophgo's because large orders from new customers now draw more scrutiny. A 600–800 $mm^2$ die on a 5nm node carries 0.35 B300e if the diversion starts in 2027 and 0.55 if it starts in 2030. (At the H100's to the B300's compute per $mm^2$, we calculate 0.30–0.48 B300e.) We assume 70% (45–85%) packaging yield and the chips sell over three years (20%, 50%, and 30%). That is about 245k B300e for a diversion that starts in 2027 and 385k for one that starts in 2030. The 5% chance of a diversion does not affect the median projection; it only raises the upper end of the range.

China in 2027.[136] After that, we assume no further approvals, because China has reached its quota under the January 2026 H200 rule and NVIDIA has stated it will no longer ship US-approved AI chips to China.[129][492] China can also still import chips below current thresholds: The RTX PRO 5500 is about 0.12 8-bit B300e (just under the non-data-center chip control line of 4,800 TPP) and 0.175 memory bandwidth B300e (just under the memory bandwidth control line of 1,400 GB/s). By December 2026, Chinese firms had reportedly ordered more than 10 million RTX PRO 5500s, and NVIDIA plans to make 6 million over the next one to two years.[51] We therefore count 240k (80–720k) B300e of RTX cards in 2027 and 480k (160k–1.44M) in 2028, i.e,. 2 million chips and then 4 million, since shipments start around end-2026 at the earliest. The low end of the 2027 range is a previous estimate of 700,000 chips (or 84,000 B300e) by end-2027; the high end is all 6 million in one year.[131] Later years have the same relative range. We then assume volumes double yearly, for 1.0M (300k–2.9M) in 2029 and 1.9M (600k–5.8M) in 2030.

- **2027–2030 (targeted controls: Option 8).** H200 licenses are revoked, so that only 200,000 of the 600,000 H200s in Hong Kong reach Chinese customers in 2027. RTX cards are sold, as in the no new controls scenario.
- **2027–2030 (comprehensive controls: Options 8–9).** As in the targeted controls scenario, 200,000 H200s reach Chinese customers in 2027. Only 40,000 RTX cards are shipped in 2027. If China imports chips below the updated threshold, they would represent a small amount of compute, so we do not model them.

## Chinese compute pathway E (US chip smuggling)

- **2027–2030 (no new controls).** Smuggling was about 170k B300e in 2025 and about 240k in 2026 while US output nearly tripled, so its share of US-designed chips sold fell from about 2.7% to about 1.4% due to stronger industry enforcement in 2026 (our smuggling estimates in Section 4, Pathway E divided by TrendForce's figures for US-designed chips sold). The November 2026 remote access rule added license requirements for exports to Indonesia, Malaysia, Singapore, Thailand, and Brazil, except to buyers headquartered in the US that report to BIS.[1] However, given diversion also occurs in other jurisdictions, we project that new routes will enable smuggling to continue at the 2026 rate of 1.4% of produced chips in 2027, i.e., 650k, with increases of 0.5 percentage points per year (i.e., 1.9%, 2.4% and 2.9% from 2028–2030), resulting in 1.4M, 2.7M, and 4.4M B300e smuggled from 2028–2030.
- **2027–2030 (targeted controls: Options 10–11).** We estimate that these measures cut smuggling by 50% (25–75%): location verification makes exports harder to divert, and Chinese-controlled entities can no longer buy chips inside the US then divert them. This results in 410k, 700k, 1.3M, and 2.2M B300e smuggled from 2027–2030 (the 2027 figure includes the first quarter, before the controls take effect).

[136] China could keep refusing them, in which case they would likely be sold to customers elsewhere. We do not model this as a separate probability because it would not significantly change the results: without these chips, the compute installed in China would be about 5% lower at end-2027 and less than 1% lower at end-2030.

- **2027–2030 (comprehensive controls: Options 10–15).** Most smuggling stops. However, three smaller channels likely continue: small-lot purchases, second-hand servers, and high-end consumer GPUs.[137] This results in 220k, 90k, 120k, and 150k B300e smuggled from 2027–2030 (2027 again includes the first quarter).

## Chinese compute pathway F (remote access of US chips) and Chinese company use

- **2027–2030 remote access and Chinese company use (no controls):**
  - **End-2026 baseline.** Chinese companies use about 2.1M B300e, of which 670k (340k–1.04M) is in data centers outside China (Section 5). We do not include any reductions resulting from the November 2026 remote access rule, as it is unclear whether a significant portion of access will be lost before February 2027 (see Appendix F).[1] The results tables also give the average compute of the top five Chinese AI developers as a side measure. The US advantage in use does not depend on it.[138]
  - **Remote access wanted.** In 2026 Chinese companies added about 400k B300e abroad, i.e., 3.0% of the compute added outside China that year. China's five largest spenders (ByteDance, Alibaba, Tencent, Baidu, and Huawei) spend $121 billion in 2026 and $159 billion in 2027 (which we estimate based on Rhodium Group's compilation of company guidance and the sources in Appendix C), 13% of the capital spending of the ten largest US and Chinese spenders in both years (the US five, Amazon, Microsoft, Alphabet, Meta, and Oracle, spend $810 billion and $1,020 billion, based on company guidance and analysts' forecasts).[493][494] We therefore assume that Chinese companies want to keep renting 3.0% (1.9–4.5%) of the compute added outside China each year, which takes the remote access they want from 670k B300e at end-2026 to 1.7M at end-2027 and 10M at end-2030.[139]

[137] Small lots: we assume that small-lot sales in trusted countries are 2.0% of US output across 2027–2030 (i.e. 75,000 eight-GPU servers in 2027, sold in lots of four servers or fewer), and that 1% (0.2–2%) of them front for Chinese buyers undetected (a third of the roughly 3% of US output that was smuggled in 2024–25, when large shell buyers could still order). This comes to 9k B300e in 2027 and 29k in 2030. Second-hand servers: we assume resold compute rises from 0.35M B300e in 2027 to 2.8M in 2030, and 0.4–4% of it leaks (about 4k B300e in 2027 and 35k in 2030). Consumer GPUs: we estimated about 240k RTX 5090s (40k B300e) count toward China’s installed compute at end-2026 (see Appendix A). Under Option 15 these cards would need a license or an exception everywhere, but small buyers could still buy them at retail, so we assume that the flow stays near that level in 2027, at 38k B300e (12–120k), and is 15%, 30%, and 50% higher in 2028, 2029, and 2030 (44k, 49k, and 57k), as each new generation of cards has more compute. With two smaller channels, theft and chips already abroad without location verification (about 11k B300e in 2027, falling to 3k by 2030), a Monte Carlo over all five gives 80k, 90k, 120k, and 150k B300e a year in 2027–2030.

[138] The top five Chinese AI companies (Figure 11) average 130k B300e and together hold 30% (21–46%) of all the compute Chinese companies use, which we assume rises to 58% (30–72%) by end-2030 (Table G4), and more than a third of what Chinese companies rent abroad. We estimate that the five rent about 250k B300e abroad (37% of the 670k), i.e. 220k for Seed, 22k for Qwen, 3.9k for Hunyuan, 4.0k for MiniMax, and 1.2k for Zhipu. For the first three, this is the AI developer share of its company's compute times what the company rents abroad; for the other two, half of their Blackwell GPUs (Appendix C).

[139] A more sophisticated model, which we do not implement, involves Chinese companies renting whatever they cannot get through the other pathways, so remote access rises when other pathways are cut.

- **Remote access obtained.** About half of compute Chinese companies rent abroad is held by providers likely to comply with the November 2026 rule (Appendix F), who will not add capacity for them above the rule's threshold of about 200–300 B300e (the B300e threshold depends on the chip), except for recommenders. We assume that Chinese companies lose most of that compute in early 2027 but make up most of the shortfall by the end of the year with data centers in the US (which the rule does not cover), some licensed remote access, providers that do not comply, and rentals below the threshold. They end each year with 80% (55–95%) of the remote access they want: 1.3M B300e at end-2027 and 7.8M at end-2030 (Table G4).[140]
- **2027–2030 remote access and Chinese company use (targeted controls: Option 16).** Option 16 extends the controls to data centers in the US, to the H20, and to firms in China that are headquartered elsewhere, which closes the main route for making up the shortfall, but it keeps the exception for commercial recommender systems. What remains is 780k B300e at end-2027 and 2.6M at end-2030, i.e., about a quarter of the 10M that Chinese companies want by then. It is the sum of six channels (end-2030 medians in parentheses): 1) compute at Chinese-linked providers that do not comply, which get no new chips (92k), and compute that complying providers outside the US keep serving under a license (15k); 2) rentals below the threshold (140k); 3) recommender systems using less than 50% of a data center, to avoid the Section 744.23 control as interpreted by the remote access rule (1.5M), and other work claimed as recommender use (360k); 4) shell and front companies (80k); 5) services that the rule does not cover (60k); and 6) chips that Chinese companies own abroad (8.6k). We assume that recommender systems that qualify for the exception are 20% (10–30%) of the remote access Chinese companies want, that Chinese companies obtain 80% (55–95%) of this compute, as with no new controls, and that other work claimed as recommender use adds a quarter (10–60%). These medians sum to about 2.3M; the median of the total is higher, 2.6M.[141] Together with the compute installed in China (Pathways A–E), Chinese companies use 3.8M B300e at end-2027 and 23M at end-2030, and the US advantage in use is 12.0× and 13× (Table G2).

---

[140] 80% means that Chinese companies keep or replace 60% of the half that the rule puts at risk. The low end is a reading of the first reactions to the rule: Tencent's president said that “everyone is actually having less compute”, Oracle canceled a lease to Tencent under US pressure before the rule was published, and banks froze a loan for chips meant for ByteDance.[495][338][310] Most of the growth would have to be in US data centers: about 1% of the compute installed in the US at end-2027 and 2% at end-2030, vs. 0.5% at end-2026. Table G6 gives the results if Chinese companies make up little of the shortfall with US compute.

[141] Central estimates for end-2027 and end-2030, in B300e: Chinese-linked providers that do not comply, 170k and 92k; compute that complying providers outside the US keep serving under a license, 38k and 15k; rentals below the threshold, 60k and 140k; recommender systems, 250k and 1.5M; other work claimed as recommender use, 60k and 360k; shell and front companies, 40k and 80k; services outside the controls' reach, 30k and 60k; chips that Chinese companies own abroad, 24k and 8.6k. The Chinese-linked providers serve 230k at end-2026; we assume that a quarter of it stops in 2027 and that the rest runs off as contracts end and chips age. Recommender systems: recommendation, ads, and other internal uses take about 40% of ByteDance's compute (Appendix C). ByteDance rents about 400k of the 640k B300e that Chinese companies rent abroad, so its recommender work alone is about a quarter of compute rented abroad. We assume 20% (10–30%) for all Chinese companies, because the exception covers only systems designed and used exclusively to rank, filter, or suggest commercial products, services, or content to users, and the provider must report the customer and its compute to BIS (Appendix F).

- **2027–2030 remote access and Chinese company use (comprehensive controls: Options 16–17).** Option 17 covers managed platforms and eliminates the recommender exception. Recommender systems then need a license like any other use, which we assume is not granted, and services that stand in for rentals are covered, which leaves 400k B300e at end-2027 and 450k at end-2030.[142] Together with the compute installed in China (Pathways A–E), which comprehensive controls also cut, Chinese companies use 2.8M B300e at end-2027 and 4.2M at end-2030, and the US advantage in use is 17× and 71× (Table G3).

Table G4, model inputs by year: see Data tables at the end of the report.

### We convert each Chinese pathway's FP8 compute to FP4 compute and memory bandwidth with ratios based on the specific chips China accesses (Table G5).

- **2026.** The ratios come from the paper's installed-compute and company estimates (Sections 3–5 and Appendix B).[143]
- **2027–2030.** For chips sold in 2027 we rate each chip in TrendForce's chip-level forecast: US-designed chips have 0.64 FP4 B300e and 0.76 memory-bandwidth B300e per 8-bit B300e, Chinese chips with HBM have 2.32 memory-bandwidth B300e per 8-bit B300e (and about one-half of an FP4 B300e: two-thirds for the chips that run FP4 and one-third for those that do not), and Chinese chips without HBM have 1.16 FP4 B300e per 8-bit B300e and 0.86 memory-bandwidth B300e per 8-bit B300e. For 2028–2030 there is no chip-level forecast, so we use the ratings of the newest chips. In FP4, Rubin, the MI450 and the Ascend 950 and 960 all have two-thirds of an FP4 B300e per 8-bit B300e, and chips without native FP4, such as the H200, one-third; US-designed chips keep their 2027 mix of 0.64 (0.55–0.75). Huawei's roadmap gives the Ascend 970 and 980 1.30, so chips made in China with HBM rise from 0.67 in 2028 to 1.08 in 2029 and 1.30 in 2030; chips made in China without HBM are 1.30 (1.10–1.40) from 2028, because the Ascend 960PR has twice the 960DT's FP4 performance. In memory bandwidth, Rubins have 0.69–0.79 per 8-bit B300e, vs. 1.0–1.07 for Blackwell, and US-designed chips keep their 2027 mix of 0.76 (0.65–0.90); chips made in China have 2.7 (2.2–3.3) with HBM, made in China or smuggled, and 0.65 (0.45–0.90) without HBM.

[142] The rows that differ from targeted controls, for end-2027 and end-2030: services outside the controls' reach, 15k and 30k; and no recommender systems or other work claimed as recommender use.

[143] FP4: Chinese-designed chips come to 0.36 of an FP4 B300e per 8-bit B300e, because most of those installed by 2026, such as the Ascend 910C, have no FP8 or FP4 and are rated on INT8 (one-third); legal US chips come to 0.43, because H20s and H200s have no native FP4; smuggled chips and chips rented abroad are mixes of Hopper (0.33) and Blackwell (0.67–1.0). Memory bandwidth: legal US chips come to 4.2 per 8-bit B300e (H20s carry 8.5 per 8-bit B300e). The top five Chinese AI companies’ chips carry 0.49 FP4 B300e and 1.7 memory-bandwidth B300e per 8-bit B300e, vs. 0.51 and 1.7 for all the compute Chinese companies can use.

## Table G5: FP4 and memory bandwidth per unit of FP8 compute, by pathway (median, with 80% interval)

| Per 8-bit B300e | FP4 B300e, installed by end-2026 | FP4 B300e, added in 2027–2030 | Memory-bandwidth B300e, installed by end-2026 | Memory-bandwidth B300e, added in 2027–2030 |
| --- | --- | --- | --- | --- |
| **A. Chinese fabs, Chinese memory: chips with HBM** | 0.36 | about 0.5 in 2027; 0.67 (0.60–0.75) in 2028; 1.08 in 2029; 1.30 in 2030 | 1.56 | 2.32 in 2027; 2.7 (2.2–3.3) in 2028–2030 |
| **A. Chinese fabs, Chinese memory: chips without HBM** | — | 1.16 in 2027; 1.3 (1.1–1.4) in 2028–2030 | — | 0.86 in 2027; 0.65 (0.45–0.90) in 2028–2030 |
| **B. Chinese fabs, imported HBM** | 0.36 | about 0.5 in 2027; 0.67 (0.60–0.75) in 2028; 1.08 in 2029; 1.30 in 2030 | 1.78 | 2.32 in 2027; 2.7 (2.2–3.3) in 2028–2030 |
| **C. Foreign foundries** | 0.36 | 0.60 (0.40–0.70) | 1.68 | 2.4 (1.8–3.0) |
| **D. Legal sales** | 0.43 | H200s 0.33; RTX PRO 5500s 0.67 | 4.22 | H200s 1.52; RTX PRO 5500s 1.46 |
| **E. Smuggling** | 0.60 | 0.70 (0.60–0.90) | 1.12 | 0.85 (0.70–1.05) |
| **F. Remote access** | 0.61 | 0.70 (0.60–0.90) | 1.03 | 0.80 (0.70–1.0) |
| **Chips installed in the US** | 0.64 | 0.64 (0.55–0.75) | 1.00 | 0.76 (0.65–0.90) |

**Robustness of results to modified assumptions.** Table G6 presents how scenarios change with individual assumptions to test the robustness of our model.

## Table G6: End-2030 medians with one assumption changed (US advantage in production / installed / use, 8-bit B300e)

| One assumption changed | No new controls | Targeted controls | Comprehensive controls |
| --- | --- | --- | --- |
| **None (central estimates, as in Table G1 to Table G3)** | 17× / 6.8× / 6.2× | 39× / 13× / 13× | 260× / 73× / 71× |
| **HBM limits Chinese fab output in 2028–2030: chips without HBM stay at 250k, 400k, and 550k B300e a year** | 44× / 11× / 9.0× | 94× / 19× / 18× | 320× / 82× / 79× |
| **Imported HBM starts at about 1.5× the rate inferred for early 2026 (2.0M stacks in 2027, rising to 3.5M in 2030), so that 81% of 2027 output ships without HBM; in memory bandwidth the installed advantage is 5.0×, 8.9× and 38× in the three scenarios, instead of 4.3×, 8.4× and 36×** | 17× / 7.1× / 6.4× | 39× / 13× / 13× | 260× / 73× / 71× |
| **China admits every prior-generation chip that US rules would allow (2.3M B300e in 2028, 2.7M in 2029, and 6.7M in 2030)** | 17× / 5.7× / 5.3× | 39× / 13× / 13× | 260× / 73× / 71× |
| **Smuggling's share of US-designed chips sold keeps falling, from 0.7% in 2027 to 0.5% in 2030, as more chips ship in rack-scale systems and the November 2026 rule's licenses take effect** | 17× / 9× / 7.5× | 39× / 16× / 15× | 260× / 70× / 72× |
| **Targeted controls without the servicing ban: only new DUVi tools are banned** | 17× / 6.8× / 6.2× | 23× / 10× / 10× | 260× / 73× / 71× |
| **Comprehensive controls degrade advanced Chinese fabs without stopping them: they keep 69%, 41%, 32%, and 26% of their output in 2027–2030** | 17× / 6.8× / 6.2× | 39× / 13× / 13× | 56× / 31× / 33× |
| **No new controls: the November 2026 rule holds remote access to what it leaves, with little made up elsewhere, i.e., what targeted controls leave plus what Option 16 would stop, chiefly Chinese companies' end-2026 share (0.5%) of the compute installed in the US (1.1M B300e at end-2027 and 4.0M at end-2030)** | 17× / 6.8× / 6.8× | 39× / 13× / 13× | 260× / 73× / 71× |
| **No new controls: the share of the compute added outside China that Chinese companies want to rent falls from 3.0% in 2027 to 1.8% in 2030, as their spending levels off and their own chips substitute** | 17× / 6.8× / 6.5× | 39× / 13× / 13× | 260× / 73× / 71× |
| **No new controls and targeted controls: Chinese designers order chips below the transistor threshold through companies in third countries as far as wafers allow (0.3–1.4M B300e a year)** | 17× / 6.3× / 5.8× | 39× / 12× / 11× | 260× / 73× / 71× |
| **US production grows as in the September 2026 version of the DUV report (93M, 123M, and 167M B300e in 2028–2030)** | 19× / 7.4× / 6.7× | 43× / 14× / 14× | 290× / 80× / 80× |
| **Chips installed by end-2025 retire by end-2030** | 16× / 6.8× / 6.2× | 38× / 13× / 13× | 270× / 90× / 80× |

# Data tables

This section collects the data behind each figure after the Executive Summary and the longer appendix tables. Each entry names the figure or appendix it belongs to.

## Figure 5: The US and its allies make many times more AI chips than China

Data for Figure 5.

| Year | Compute (8-bit), B300e: Designed in US | Compute (8-bit), B300e: Designed in China (A–C) | Compute (8-bit), B300e: Made in China (A, B) | Compute (8-bit), B300e: US ÷ China, by designer | Compute (8-bit), B300e: US ÷ China, by where made |
| --- | --- | --- | --- | --- | --- |
| **2022** | 250k | 11k | 110 | 23× | 2,400× |
| **2023** | 590k | 15k | 1.2k | 39× | 500× |
| **2024** | 2.2M | 68k | 10k | 32× | 220× |
| **2025** | 6.3M | 220k | 47k | 28× | 140× |
| **2026F** | 17M | 450k | 310k | 39× | 56× |
| **2027F** | 47M | 1.1M | – | 42× | – |

| Year | Memory bandwidth, bandwidth B300e: Designed in US | Memory bandwidth, bandwidth B300e: Designed in China (A–C) | Memory bandwidth, bandwidth B300e: Made in China (A, B) | Memory bandwidth, bandwidth B300e: US ÷ China, by designer | Memory bandwidth, bandwidth B300e: US ÷ China, by where made |
| --- | --- | --- | --- | --- | --- |
| **2022** | 460k | 18k | 180 | 26× | 2,700× |
| **2023** | 930k | 24k | 2.0k | 38× | 490× |
| **2024** | 3.3M | 110k | 16k | 30× | 210× |
| **2025** | 7.1M | 360k | 75k | 20× | 98× |
| **2026F** | 15M | 820k | 540k | 19× | 29× |
| **2027F** | 36M | 2.2M | – | 16× | – |

Annual AI chip sales by designers' home country and by where chips are made, 2022 to 2027 (forecast). Compute in B300e, memory bandwidth in bandwidth B300e; annual sales. B300e = B300 equivalents (8-bit compute (FP8, or INT8 for chips without FP8) relative to one NVIDIA B300 GPU in a GB300 NVL72 system); bandwidth B300e = memory bandwidth relative to one NVIDIA B300. TrendForce-based point values rounded to two significant figures, without ranges. 2026F and 2027F are forecasts (2027F: TrendForce's forecast under current export controls). Designed in China (A–C): all Chinese-designed chips, pathways (A) made in China, (B) logic made in China with memory made outside China and (C) logic and memory made outside China. Made in China (A, B): Chinese-designed chips with logic made in China (with memory made in or outside China). By designer: US-designed ÷ all Chinese-designed. By where chips were made: US-designed plus Chinese-designed chips made at foundries outside China (mainly TSMC) ÷ chips made in China. – = not available: TrendForce's 2027 forecast is not split by where chips are made.

Source: Appendix A, chips by designer

# Figure 6: Most Chinese-designed AI chips rely on components made outside China

Data for Figure 6.

| Pathway | 2022 | 2023 | 2024 | 2025 | 2026F | Source |
| --- | --- | --- | --- | --- | --- | --- |
| **Compute (8-bit), B300e** | | | | | | |
| **(A) Chips designed and made in China** | – | 28 | 220 | 1.9k | 49k | Appendix A, Tables A28 and A37 |
| **(B) Chips designed in China, with China-made logic and memory made outside China** | 110 | 1.2k | 10k | 45k | 260k | |
| **(C) Chips designed in China, with logic and memory made outside China** | 11k | 14k | 58k | 180k | 140k | Appendix A, inputs for China |
| **Total** | 11k | 15k | 68k | 220k | 450k | |
| **Memory bandwidth, bandwidth B300e** | | | | | | |
| **(A) Chips designed and made in China** | – | 34 | 270 | 3.6k | 76k | Appendix A, Tables A28, A37, and A38 |
| **(B) Chips designed in China, with China-made logic and memory made outside China** | 180 | 1.9k | 16k | 71k | 460k | Appendix A, Tables A28, A37, and A38; 2026F = total minus (A) and (C) |
| **(C) Chips designed in China, with logic and memory made outside China** | 18k | 22k | 93k | 280k | 280k | Appendix A, inputs for China |
| **Total** | 18k | 24k | 110k | 360k | 820k | Appendix A, chips by designer |

Annual sales of Chinese-designed AI chips by production pathway, 2022 to 2026 (2026F = forecast). Point values rounded to two significant figures, without ranges (TrendForce-based). **–** = no sales: pathway (A) had no sales before 2023. (A) is the model's median annual sales; (B) = made in China minus (A). Memory bandwidth: the split between (B) and (C) assumes equal memory bandwidth per unit of compute. The Source column names the appendix section that holds each number.

# Figure 7: The US and its allies host the large majority of the world’s AI compute

Data for Figure 7.

| Region | Compute (8-bit): share of world | Compute (8-bit), B300e | Memory bandwidth: share of world | Memory bandwidth, bandwidth B300e | Source |
|---|---|---|---|---|---|
| **US** | 75.2% (66.7%–80.3%) | 16M (11M–21M) | 70.3% (61.8%–75.8%) | 16M (11M–21M) | Appendix A, installed compute by region |
| **Europe** | 5.5% (2.9%–8.9%) | 1.2M (500k–2.0M) | 5.2% (2.9%–8.3%) | 1.2M (500k–2.0M) | |
| **Five Eyes ex-US** | 2.5% (1.3%–4.1%) | 520k (250k–910k) | 2.4% (1.3%–3.8%) | 530k (260k–920k) | |
| **Japan, Korea, Taiwan** | 1.5% (0.6%–2.7%) | 320k (120k–600k) | 1.4% (0.7%–2.6%) | 330k (130k–610k) | |
| **SE Asia** | 4.3% (2.7%–6.6%) | 900k (500k–1.5M) | 4.2% (2.6%–6.4%) | 1.0M (500k–1.6M) | |
| **Middle East** | 1.6% (0.5%–3.0%) | 340k (100k–660k) | 1.5% (0.5%–2.7%) | 340k (110k–650k) | |
| **India** | 1.6% (0.6%–3.1%) | 350k (110k–680k) | 1.5% (0.6%–2.8%) | 350k (120k–670k) | |
| **Latin America** | 0.7% (0.2%–1.4%) | 140k (40k–300k) | 0.6% (0.2%–1.2%) | 140k (50k–290k) | |
| **Rest of world** | 0.2% (0.1%–0.4%) | 37k (11k–94k) | 0.2% (0.1%–0.4%) | 36k (11k–91k) | |
| **China** | 6.9% (4.6%–10.5%) | 1.5M (1.0M–2.1M) | 12.7% (8.9%–17.9%) | 2.9M (2.1M–3.7M) | |
| **US and allies** | 85% (79%–88%) | 18M (13M–23M) | 79% (73%–84%) | 18M (12M–24M) | |
| **World total** | 100% | 21M | 100% | 23M | |
| **US ÷ China** | | 11× (7×–17×) | | 5.6× (3.6×–8.3×) | Appendix A, US, US allies and China |

Share of world installed AI compute by region, end of 2026 (projected). Medians with 80% intervals in parentheses. B300e = B300 equivalents (8-bit compute (FP8, or INT8 for chips without FP8) relative to one NVIDIA B300); bandwidth B300e = memory bandwidth relative to one NVIDIA B300. Shares' medians are scaled to add to 100%. World totals are point values (they rest mostly on TrendForce shipment counts). US allies = Europe, Five Eyes ex-US and Japan, Korea, Taiwan. US ÷ China is a multiple (×), the per-draw ratio of installed compute. The Source column names the appendix section that holds each number.

## Figure 8: US chips make up the majority of China’s installed compute

Data for Figure 8.

| Pathway | Compute (8-bit): share of China's total | Compute (8-bit), B300e | Memory bandwidth: share of China's total | Memory bandwidth, bandwidth B300e | Source |
| --- | --- | --- | --- | --- | --- |
| **(A) Chips designed and made in China** | 2% | 34k (25k–44k) | 2% | 53k (38k–78k) | Appendix B |
| **(B) Chips designed in China, with China-made logic and memory made outside China** | 18% | 270k (150k–390k) | 17% | 480k (260k–720k) | |
| **(C) Chips designed in China, with logic and memory made outside China** | 23% | 330k (210k–460k) | 19% | 560k (340k–800k) | Appendix A, China by pathway |
| **(D) US chips, legally imported to China** | 19% | 280k (190k–370k) | 41% | 1.16M (790k–1.46M) | |
| **(E) US chips, illegally imported to China** | 38% | 550k (230k–1.06M) | 21% | 600k (200k–1.2M) | |
| **From US companies (D, E)** | 57% | | 62% | | |
| **Total** | 100% | 1.5M (1.0M–2.1M) | 100% | 2.9M (2.1M–3.7M) | |

China's installed AI compute by origin, end of 2026. Medians with 80% intervals. Medians are scaled to add to China's total; ranges are not scaled. The Source column names the appendix section that holds each number.

## Figure 9: Smuggling of US AI chips to China has grown rapidly

Data for Figure 9.

| Year | Compute (8-bit), B300e: (D) US chips, legally imported to China | Compute (8-bit), B300e: (E) US chips, illegally imported to China | Memory bandwidth, bandwidth B300e: (D) US chips, legally imported to China | Memory bandwidth, bandwidth B300e: (E) US chips, illegally imported to China |
| --- | --- | --- | --- | --- |
| **2023** | 41k (34k–60k) | 15k (3k–46k) | 54k (45k–79k) | 24k (5k–73k) |
| **2024** | 60k (40k–81k) | 49k (21k–142k) | 360k (210k–470k) | 60k (20k–190k) |
| **2025** | 67k (46k–94k) | 170k (80k–360k) | 520k (360k–670k) | 190k (90k–410k) |
| **2026** | 90k (50k–160k) | 240k (110k–510k) | 180k (100k–330k) | 250k (120k–520k) |

Installed AI compute added in China each year from US-designed chips: the increase in China's installed compute over the year (chips count when they go live; no retirements). Medians with 80% intervals.

Source: Appendix A, China by pathway

# Figure 10: The US and its allies have hosted most of the world’s AI compute since 2023

Data for Figure 10.

| Year | Compute (8-bit): US | Compute (8-bit): US allies | Compute (8-bit): SE Asia | Compute (8-bit): Other | Compute (8-bit): China | Compute (8-bit): US ÷ China |
| --- | --- | --- | --- | --- | --- | --- |
| **2023** | 63% (45%–74%) | 12% (5%–23%) | 5% (2%–9%) | 4% (2%–8%) | 16% (11%–25%) | 3.9× (2.0×–6.4×) |
| **2024** | 69% (54%–77%) | 9% (5%–16%) | 7% (3%–12%) | 3% (2%–5%) | 12% (8%–19%) | 5.9× (3.2×–9.3×) |
| **2025** | 71% (61%–77%) | 10% (6%–15%) | 6% (4%–9%) | 3% (2%–5%) | 10% (6%–15%) | 7.5× (4.3×–11.5×) |
| **2026** | 75% (67%–80%) | 9% (6%–14%) | 4% (3%–7%) | 4% (2%–7%) | 7% (5%–11%) | 11× (7×–17×) |

| Year | Memory bandwidth: US | Memory bandwidth: US allies | Memory bandwidth: SE Asia | Memory bandwidth: Other | Memory bandwidth: China |
| --- | --- | --- | --- | --- | --- |
| **2023** | 65% (46%–75%) | 12% (5%–24%) | 5% (2%–9%) | 4% (2%–8%) | 14% (9%–23%) |
| **2024** | 63% (49%–72%) | 9% (5%–15%) | 6% (3%–11%) | 3% (1%–5%) | 19% (13%–28%) |
| **2025** | 65% (54%–71%) | 9% (6%–14%) | 5% (3%–9%) | 3% (2%–4%) | 18% (12%–26%) |
| **2026** | 70% (62%–76%) | 9% (6%–13%) | 4% (3%–6%) | 4% (2%–6%) | 13% (9%–18%) |

Share of world installed AI compute by data center location, end of year. Medians as the figure's labels, with 80% intervals in parentheses, rounded to the nearest whole percent. Shares are rounded, so they may not add to 100%.

Source: Appendix A, US, US allies and China

# Figure 11: Leading US AI companies have access to far more compute than leading Chinese AI companies

Data for Figure 11.

| AI team (company) | Compute, end of 2025 | Compute, end of 2026 | Bandwidth, end of 2025 | Bandwidth, end of 2026 | Source |
| --- | --- | --- | --- | --- | --- |
| **OpenAI** | 680k (520k–820k) | 1.8M (1.4M–2.4M) | 810k (620k–970k) | 1.8M (1.4M–2.5M) | Appendix D |
| **Anthropic** | 470k (350k–630k) | 1.8M (1.3M–2.5M) | 560k (420k–740k) | 1.8M (1.3M–2.6M) | |
| **GDM (Google)** | 620k (430k–910k) | 1.4M (800k–2.1M) | 740k (520k–1.08M) | 1.4M (800k–2.2M) | |
| **MSL (Meta)** | 390k (260k–580k) | 1.1M (600k–1.5M) | 460k (310k–690k) | 1.1M (600k–1.6M) | |
| **SpaceXSI** | 251k (236k–297k) | 720k (450k–970k) | 297k (279k–352k) | 730k (450k–990k) | |
| **Seed (ByteDance)** | 130k (60k–230k) | 350k (180k–690k) | 240k (110k–410k) | 510k (260k–1.00M) | Appendix C |
| **Qwen (Alibaba)** | 62k (29k–109k) | 110k (50k–200k) | 160k (70k–290k) | 250k (110k–470k) | |
| **Hunyuan (Tencent)** | 35k (14k–69k) | 80k (30k–170k) | 100k (40k–200k) | 170k (60k–350k) | |
| **Zhipu** | 13k (8k–21k) | 44k (23k–91k) | 16k (10k–26k) | 56k (29k–115k) | |
| **MiniMax** | 7.4k (4.8k–11.9k) | 38k (24k–58k) | 9.2k (6.0k–14.8k) | 58k (37k–88k) | |
| **DeepSeek** | 15k (6k–24k) | 35k (20k–64k) | 30k (12k–48k) | 53k (31k–96k) | |
| **Moonshot** | 5.8k (2.5k–12.7k) | 33k (16k–65k) | 10k (4k–22k) | 54k (27k–106k) | |
| **Top five US companies, average** | 490k (390k–610k) | 1.37M (1.03M–1.76M) | 580k (470k–720k) | 1.38M (1.04M–1.78M) | Appendix D |
| **Top five Chinese companies, average** | 52k (32k–79k) | 130k (80k–220k) | 110k (70k–170k) | 220k (140k–360k) | Appendix C |
| **US ÷ China (top-five averages)** | 9.5× (5.9×–15.7×) | 10× (6×–18×) | 5.2× (3.3×–8.6×) | 6.2× (3.6×–10.5×) | |
| **Growth in 2026, top five US (end-2026 ÷ end-2025)** | | 2.8× (2.3×–3.3×) | | 2.4× (2.0×–2.8×) | Appendix D |
| **Growth in 2026, top five Chinese (end-2026 ÷ end-2025)** | | 2.5× (2.1×–3.3×) | | 1.98× (1.68×–2.51×) | Appendix C |

Compute access by AI team, medians with 80% intervals. Compute in B300 equivalents (B300e: 8-bit compute (FP8, or INT8 for chips without FP8) relative to one NVIDIA B300); bandwidth in bandwidth B300e (memory bandwidth relative to one NVIDIA B300). Top five = the five largest US and the five largest Chinese companies in each year and unit. Source names the appendix section that holds each number.

# Figure 12: The US compute lead is far larger in production than in installed capacity and use

Data for Figure 12.

End of 2026. Produced in: the country where the chips were produced (chips produced outside China, including Chinese-designed chips produced outside China, count as US + allies); installed in: the data center location; used by: the home country of the user. Shares of the world total as the figure prints them; amounts are medians with 80% intervals in parentheses where the model has them (production has no ranges). 'Other' = every country except the US and China. B300 equivalents (B300e): 8-bit compute (FP8, or INT8 for chips without FP8) relative to one NVIDIA B300.

| Layer | US | Other | China | US ÷ China | Source |
| --- | --- | --- | --- | --- | --- |
| **Share of world AI compute** | | | | | |
| **Produced in** | 99% | – | 1.4% | | Appendix A, Table A36; Appendix B |
| **Installed in** | 75% | 18% | 6.9% | | Appendix A, installed compute by region |
| **Used by** | 81% | 9.4% | 9.9% | | Appendix E |
| **Compute (8-bit), B300e** | | | | | |
| **Produced in** | 21M | – | 300k | 73× | Appendix A, Table A36; Appendix B |
| **Installed in** | 16M (11M–21M) | 3.8M | 1.5M (1.0M–2.1M) | 11× (7×–17×) | Appendix A, installed compute by region |
| **Used by** | 17M (12M–22M) | 2.0M | 2.1M (1.4M–2.9M) | 8.1× (5.2×–12.1×) | Appendix E |

## Every band of the Sankey, point values (2 significant figures). Who uses each location's compute: our estimates by region, fitted to the totals shown.

| From | To | Compute (8-bit), B300e | Source |
| --- | --- | --- | --- |
| **produced in China** | installed in China | 300k | Appendix A, China by pathway |
| **produced in US + allies** | installed in China | 1.2M | Appendix A, China by pathway |
| **produced in US + allies** | installed in Other | 3.8M | Appendix A, installed compute by region |
| **produced in US + allies** | installed in US | 16M | Appendix A, installed compute by region |
| **installed in China** | used by China | 1.5M | Appendix E, region by region |
| **installed in China** | used by Other | 9.3k | Appendix E, region by region |
| **installed in Other** | used by China | 570k | Appendix E, region by region |
| **installed in Other** | used by Other | 1.7M | Appendix E, region by region |
| **installed in Other** | used by US | 1.5M | Appendix E, region by region |
| **installed in US** | used by China | 79k | Appendix E, region by region |
| **installed in US** | used by Other | 250k | Appendix E, region by region |
| **installed in US** | used by US | 16M | Appendix E, region by region |

# Figure 13: Comprehensive controls would widen every US lead over China by 2030; with no new controls the leads level off or narrow

Data for Figure 13.

| Year | Estimate | No new controls | Targeted controls | Comprehensive controls |
| --- | --- | --- | --- | --- |
| **Production: compute made in the US and allies ÷ made in China** | | | | |
| **2023** | – | – | – | – |
| **2024** | 240× | – | – | – |
| **2025** | 150× | – | – | – |
| **2026** | 73× | – | – | – |
| **2027** | – | 50× (35–73×) | 53× (38–77×) | 76× (53–113×) |
| **2028** | – | 46× (30–73×) | 55× (36–86×) | 130× (90–200×) |

| Year | Estimate | No new controls | Targeted controls | Comprehensive controls |
| --- | --- | --- | --- | --- |
| **2029** | – | 32× (19–55×) | 50× (29–87×) | 210× (110–350×) |
| **2030** | – | 17× (9–31×) | 39× (20–76×) | 260× (80–550×) |
| **Installed capacity: compute installed in the US ÷ installed in China** | | | | |
| **2023** | 3.9× (2.0–6.4×) | – | – | – |
| **2024** | 5.9× (3.2–9.3×) | – | – | – |
| **2025** | 7.5× (4.3–11.5×) | – | – | – |
| **2026** | 11× (7–17×) | – | – | – |
| **2027** | – | 12.5× (9.1–16.7×) | 14× (10–19×) | 19× (14–25×) |
| **2028** | – | 13× (9–18×) | 16× (12–23×) | 33× (25–45×) |
| **2029** | – | 10.4× (6.9–15.3×) | 16× (10–23×) | 54× (38–76×) |
| **2030** | – | 6.8× (4.2–10.9×) | 13× (8–21×) | 73× (38–115×) |
| **Use: compute used by US companies ÷ compute used by Chinese companies** | | | | |
| **2023** | 3.5× (1.9–5.8×) | – | – | – |
| **2024** | 5.2× (2.9–8.3×) | – | – | – |
| **2025** | 5.8× (3.6–8.8×) | – | – | – |
| **2026** | 8.1× (5.2–12.1×) | – | – | – |
| **2027** | – | 9.5× (7.2–12.4×) | 12.0× (9.1–15.6×) | 17× (13–22×) |
| **2028** | – | 9.9× (7.4–13.1×) | 15× (11–20×) | 32× (24–42×) |
| **2029** | – | 8.6× (6.1–11.9×) | 15× (10–21×) | 52× (38–71×) |
| **2030** | – | 6.2× (4.1–9.2×) | 13× (8–20×) | 71× (39–109×) |

US compute as a multiple of China’s at each year-end, medians with 80% intervals. Estimates for 2023–2026 (production: no interval); 2027–2030: the scenario model in Appendix G (Tables G1 to G3).

## Figure 14: Pathways A and B: Logic dies made in China

Data for Figure 14.

Lines are medians and start from our end-2026 estimate; shaded bands are 80% intervals.

| Year | No new controls | Targeted controls | Comprehensive controls | HBM controls alone (options 4 and 5) |
| --- | --- | --- | --- | --- |
| **8-bit B300e: processing performance** | | | | |
| **End-2026** | 300k (190–420k) | 300k (190–420k) | 300k (190–420k) | 300k (190–420k) |
| **End-2027** | 1.13M (780k–1.50M) | 1.09M (750k–1.44M) | 760k (510k–1.05M) | 1.13M (780k–1.50M) |
| **End-2028** | 2.7M (1.6–3.9M) | 2.3M (1.4–3.4M) | 980k (630k–1.41M) | 2.7M (1.6–3.9M) |
| **End-2029** | 7.2M (4.0–11.0M) | 4.7M (2.5–7.5M) | 1.1M (600k–1.9M) | 7.2M (4.0–11.0M) |
| **End-2030** | 22M (11–37M) | 10M (4–18M) | 1.6M (600k–4.7M) | 22M (11–37M) |
| **Memory-bandwidth B300e: the main limit on inference** | | | | |
| **End-2026** | 530k (330–740k) | 530k (330–740k) | 530k (330–740k) | 530k (330–740k) |
| **End-2027** | 2.1M (1.4–2.8M) | 1.7M (1.1–2.3M) | 1.3M (800k–1.8M) | 1.6M (1.1–2.2M) |
| **End-2028** | 5.0M (3.2–6.9M) | 3.3M (2.2–4.6M) | 1.6M (1.0–2.3M) | 3.5M (2.3–4.7M) |
| **End-2029** | 12M (7–17M) | 6.3M (3.9–9.2M) | 1.8M (1.1–2.9M) | 8.3M (5.3–11.8M) |
| **End-2030** | 29M (17–43M) | 12M (6–19M) | 2.3M (1.1–5.5M) | 23M (13–35M) |

Pathways A and B: China’s compute at each year-end under each scenario, medians with 80% intervals. Source: the scenario model in Appendix G (Tables G1 to G3).

## Figure 15: Pathway C: Foreign foundry for logic and memory

Data for Figure 15.

Lines are medians and start from our end-2026 estimate; shaded bands are 80% intervals.

| Year | No new controls | Targeted controls | Comprehensive controls |
| --- | --- | --- | --- |
| **8-bit B300e: processing performance** | | | |
| **End-2026** | 330k (210–460k) | 330k (210–460k) | 330k (210–460k) |
| **End-2027** | 420k (240–580k) | 410k (230–570k) | 400k (220–570k) |
| **End-2028** | 470k (270–650k) | 430k (250–600k) | 410k (230–580k) |
| **End-2029** | 520k (300–770k) | 450k (260–630k) | 420k (230–580k) |
| **End-2030** | 590k (330–950k) | 480k (270–660k) | 410k (230–580k) |
| **Memory-bandwidth B300e: the main limit on inference** | | | |
| **End-2026** | 560k (340–800k) | 560k (340–800k) | 560k (340–800k) |
| **End-2027** | 750k (420k–1.07M) | 730k (400k–1.04M) | 710k (390k–1.03M) |
| **End-2028** | 900k (400k–1.3M) | 780k (440k–1.11M) | 730k (410k–1.06M) |
| **End-2029** | 1.0M (500k–1.6M) | 830k (470k–1.18M) | 740k (410k–1.06M) |
| **End-2030** | 1.2M (600k–2.0M) | 900k (500k–1.3M) | 740k (410k–1.06M) |

Pathway C: China’s compute at each year-end under each scenario, medians with 80% intervals. Source: the scenario model in Appendix G (Tables G1 to G3).

## Figure 16: Pathway D: Legal US chip sales

Data for Figure 16.

Lines are medians and start from our end-2026 estimate; shaded bands are 80% intervals.

| Year | No new controls | Targeted controls | Comprehensive controls |
| --- | --- | --- | --- |
| **8-bit B300e: processing performance** | | | |
| **End-2026** | 280k (190–370k) | 280k (190–370k) | 280k (190–370k) |
| **End-2027** | 680k (480–980k) | 580k (380–880k) | 380k (270–500k) |
| **End-2028** | 1.3M (700k–2.2M) | 1.1M (600k–2.1M) | 410k (300–530k) |
| **End-2029** | 2.3M (1.1–4.5M) | 2.1M (900k–4.3M) | 420k (300–530k) |
| **End-2030** | 4.3M (1.8–9.0M) | 4.2M (1.6–8.8M) | 410k (300–530k) |
| **Memory-bandwidth B300e: the main limit on inference** | | | |
| **End-2026** | 1.16M (790k–1.46M) | 1.16M (790k–1.46M) | 1.16M (790k–1.46M) |
| **End-2027** | 1.8M (1.3–2.4M) | 1.6M (1.1–2.3M) | 1.3M (900k–1.8M) |
| **End-2028** | 2.7M (1.8–4.1M) | 2.4M (1.5–3.8M) | 1.4M (900k–1.8M) |
| **End-2029** | 4.2M (2.3–7.3M) | 3.9M (2.1–7.1M) | 1.4M (900k–1.8M) |
| **End-2030** | 7M (3–14M) | 7M (3–14M) | 1.4M (900k–1.8M) |

Pathway D: China’s compute at each year-end under each scenario, medians with 80% intervals. Source: the scenario model in Appendix G (Tables G1 to G3).

## Figure 17: Pathway E: Smuggling of US chips

Data for Figure 17.

Lines are medians and start from our end-2026 estimate; shaded bands are 80% intervals.

| Year | No new controls | Targeted controls | Comprehensive controls |
|---|---|---|---|
| **8-bit B300e: processing performance** | | | |
| **End-2026** | 550k (230k–1.06M) | 550k (230k–1.06M) | 550k (230k–1.06M) |
| **End-2027** | 1.2M (600k–1.9M) | 1.0M (500k–1.7M) | 800k (400k–1.5M) |
| **End-2028** | 2.5M (1.3–4.2M) | 1.7M (900k–2.9M) | 1.0M (500k–1.7M) |
| **End-2029** | 5.1M (2.6–8.7M) | 3.1M (1.4–5.3M) | 1.1M (600k–1.8M) |
| **End-2030** | 10M (4–17M) | 5.4M (2.3–9.8M) | 1.3M (700k–2.1M) |
| **Memory-bandwidth B300e: the main limit on inference** | | | |
| **End-2026** | 600k (200k–1.2M) | 600k (200k–1.2M) | 600k (200k–1.2M) |
| **End-2027** | 1.2M (600k–1.9M) | 1.0M (500k–1.7M) | 900k (400k–1.5M) |
| **End-2028** | 2.3M (1.2–3.9M) | 1.6M (800k–2.7M) | 1.0M (500k–1.7M) |
| **End-2029** | 4.6M (2.3–7.9M) | 2.8M (1.3–4.9M) | 1.1M (600k–1.9M) |
| **End-2030** | 8M (3–16M) | 4.8M (2.1–8.8M) | 1.3M (700k–2.1M) |

Pathway E: China’s compute at each year-end under each scenario, medians with 80% intervals. Source: the scenario model in Appendix G (Tables G1 to G3).

## Figure 18: Pathway F: Remote access of US chips

Data for Figure 18.

Lines are medians and start from our end-2026 estimate; shaded bands are 80% intervals.

| Year | No new controls | Targeted controls | Comprehensive controls |
|---|---|---|---|
| **8-bit B300e: processing performance** | | | |
| **End-2026** | 670k (340k–1.04M) | 670k (340k–1.04M) | 670k (340k–1.04M) |
| **End-2027** | 1.3M (700k–2.0M) | 780k (500k–1.15M) | 400k (240–630k) |
| **End-2028** | 2.7M (1.6–4.2M) | 1.2M (600k–1.9M) | 410k (240–670k) |
| **End-2029** | 4.9M (2.7–7.7M) | 1.7M (900k–3.0M) | 420k (230–750k) |
| **End-2030** | 7.8M (4.2–12.8M) | 2.6M (1.3–4.7M) | 450k (240–850k) |
| **Memory-bandwidth B300e: the main limit on inference** | | | |
| **End-2026** | 690k (360k–1.08M) | 690k (360k–1.08M) | 690k (360k–1.08M) |
| **End-2027** | 1.2M (700k–1.8M) | 760k (500k–1.11M) | 410k (250–630k) |
| **End-2028** | 2.4M (1.4–3.7M) | 1.1M (600k–1.7M) | 410k (250–670k) |
| **End-2029** | 4.1M (2.3–6.6M) | 1.6M (900k–2.7M) | 430k (240–740k) |
| **End-2030** | 6.5M (3.5–11.0M) | 2.2M (1.2–4.1M) | 460k (240–830k) |

Pathway F: China’s compute at each year-end under each scenario, medians with 80% intervals. Source: the scenario model in Appendix G (Tables G1 to G3).

# Appendix A: Detailed results and inputs (Tables A5 to A41)

From Appendix A: Installed compute capacity across ten regions.

The tables in this section give the full results and the main inputs behind them. Result tables show model medians with their 10th and 90th percentiles; input tables show our low, median or central, and high estimates. All compute is in B300e unless a table says bandwidth B300e or FP4 B300e.

## Installed AI compute by region

Tables A5, A6, and A7 end with three groups of regions: US allies, the United States and US allies together, and all other regions outside China. A group’s median is the sum of its regions’ scaled medians, 0.4–2.3% above the median of the group’s total across draws at end-2026. Its low and high are the 10th and 90th percentiles of the group’s total in the model, not sums of the regions’ lows and highs.

Tables A9–A10, A12–A13, and A15–A16 repeat Tables A8, A11, and A14 (end-2025, end-2024, and end-2023) in bandwidth B300e and FP4 B300e, as Tables A6 and A7 do for end-2026. Tables A18–A19 and A21–A22 repeat Tables A17 and A20 in the same two units, and Table A34 repeats Table A33 in FP4 B300e.

## Table A5: End-2026 installed AI compute by region (B300e and share of world)

| Region | B300e, low (p10) | B300e, median | B300e, high (p90) | Share, low (p10) | Share, median | Share, high (p90) |
| --- | --- | --- | --- | --- | --- | --- |
| **United States** | 11,000,000 | 16,000,000 | 21,000,000 | 67% | 75% | 80% |
| **China** | 1,000,000 | 1,500,000 | 2,100,000 | 4.6% | 6.9% | 10.5% |
| **Europe** | 500,000 | 1,200,000 | 2,000,000 | 2.9% | 5.5% | 8.9% |
| **Southeast Asia** | 500,000 | 900,000 | 1,500,000 | 2.7% | 4.3% | 6.6% |
| **Five Eyes (excluding US)** | 250,000 | 520,000 | 910,000 | 1.3% | 2.5% | 4.1% |
| **India** | 110,000 | 350,000 | 680,000 | 0.6% | 1.6% | 3.1% |
| **Middle East** | 100,000 | 340,000 | 660,000 | 0.5% | 1.6% | 3.0% |
| **Japan, Korea, and Taiwan** | 120,000 | 320,000 | 600,000 | 0.6% | 1.5% | 2.7% |
| **Latin America** | 40,000 | 140,000 | 300,000 | 0.2% | 0.7% | 1.4% |
| **Other** | 11,000 | 37,000 | 94,000 | 0.06% | 0.17% | 0.44% |
| **Total outside China** | 14,000,000 | 20,000,000 | 25,000,000 | 89% | 93% | 95% |
| **World total** | 15,000,000 | 21,000,000 | 27,000,000 | 100% | 100% | 100% |
| **US allies** | 1,100,000 | 2,000,000 | 3,200,000 | 6.2% | 9.5% | 14.1% |
| **United States and US allies** | 13,000,000 | 18,000,000 | 23,000,000 | 79.1% | 84.7% | 88.1% |
| **Other regions (Southeast Asia, India, Middle East, Latin America, Other)** | 1,000,000 | 1,800,000 | 2,900,000 | 5.8% | 8.4% | 12.5% |

## Table A6: End-2026 installed AI compute by region in bandwidth B300e (amount and share of world)

| Region | Bandwidth B300e, low (p10) | Bandwidth B300e, median | Bandwidth B300e, high (p90) | Share, low (p10) | Share, median | Share, high (p90) |
| --- | --- | --- | --- | --- | --- | --- |
| **United States** | 11,000,000 | 16,000,000 | 21,000,000 | 62% | 70% | 76% |
| **China** | 2,100,000 | 2,900,000 | 3,700,000 | 9% | 13% | 18% |
| **Europe** | 500,000 | 1,200,000 | 2,000,000 | 2.9% | 5.2% | 8.3% |
| **Southeast Asia** | 500,000 | 1,000,000 | 1,600,000 | 2.6% | 4.2% | 6.4% |
| **Five Eyes (excluding US)** | 260,000 | 530,000 | 920,000 | 1.3% | 2.4% | 3.8% |
| **India** | 120,000 | 350,000 | 670,000 | 0.6% | 1.5% | 2.8% |
| **Middle East** | 110,000 | 340,000 | 650,000 | 0.5% | 1.5% | 2.7% |
| **Japan, Korea, and Taiwan** | 130,000 | 330,000 | 610,000 | 0.7% | 1.4% | 2.6% |
| **Latin America** | 50,000 | 140,000 | 290,000 | 0.2% | 0.6% | 1.2% |
| **Other** | 11,000 | 36,000 | 91,000 | 0.06% | 0.16% | 0.39% |
| **Total outside China** | 14,000,000 | 20,000,000 | 26,000,000 | 82% | 87% | 91% |
| **World total** | 17,000,000 | 23,000,000 | 29,000,000 | 100% | 100% | 100% |
| **US allies** | 1,200,000 | 2,000,000 | 3,300,000 | 6.0% | 9.0% | 13.3% |
| **United States and US allies** | 12,000,000 | 18,000,000 | 24,000,000 | 73% | 79% | 84% |
| **Other regions (Southeast Asia, India, Middle East, Latin America, Other)** | 1,100,000 | 1,800,000 | 2,900,000 | 5.6% | 8.0% | 11.8% |

## Table A7: End-2026 installed AI compute by region in FP4 B300e (amount and share of world)

| Region | FP4 B300e, low (p10) | FP4 B300e, median | FP4 B300e, high (p90) | Share, low (p10) | Share, median | Share, high (p90) |
| --- | --- | --- | --- | --- | --- | --- |
| **United States** | 7,200,000 | 10,100,000 | 12,900,000 | 68% | 77% | 82% |
| **China** | 450,000 | 670,000 | 990,000 | 3.3% | 5.1% | 8.2% |
| **Europe** | 300,000 | 700,000 | 1,300,000 | 2.9% | 5.6% | 9.2% |
| **Southeast Asia** | 300,000 | 550,000 | 910,000 | 2.6% | 4.2% | 6.5% |
| **Five Eyes (excluding US)** | 150,000 | 330,000 | 580,000 | 1.3% | 2.5% | 4.2% |
| **India** | 70,000 | 220,000 | 440,000 | 0.6% | 1.7% | 3.2% |
| **Middle East** | 60,000 | 220,000 | 430,000 | 0.5% | 1.7% | 3.1% |
| **Japan, Korea, and Taiwan** | 60,000 | 190,000 | 380,000 | 0.6% | 1.5% | 2.7% |
| **Latin America** | 30,000 | 90,000 | 200,000 | 0.2% | 0.7% | 1.4% |
| **Other** | 7,000 | 24,000 | 63,000 | 0.06% | 0.18% | 0.47% |
| **Total outside China** | 9,200,000 | 12,500,000 | 15,800,000 | 92% | 95% | 97% |
| **World total** | 9,900,000 | 13,200,000 | 16,500,000 | 100% | 100% | 100% |
| **US allies** | 700,000 | 1,300,000 | 2,100,000 | 6.2% | 9.5% | 14.5% |
| **United States and US allies** | 8,300,000 | 11,400,000 | 14,400,000 | 81% | 86% | 90% |
| **Other regions (Southeast Asia, India, Middle East, Latin America, Other)** | 600,000 | 1,100,000 | 1,800,000 | 5.7% | 8.4% | 12.6% |

## Table A8: End-2025 installed AI compute by region (B300e and share of world)

| Region | B300e, low (p10) | B300e, median | B300e, high (p90) | Share, low (p10) | Share, median | Share, high (p90) |
|---|---|---|---|---|---|---|
| **United States** | 3,500,000 | 5,100,000 | 6,600,000 | 61% | 71% | 77% |
| **China** | 490,000 | 700,000 | 980,000 | 6.4% | 9.7% | 15.0% |
| **Europe** | 180,000 | 420,000 | 740,000 | 2.8% | 5.9% | 9.7% |
| **Southeast Asia** | 230,000 | 430,000 | 710,000 | 3.7% | 6.0% | 9.3% |
| **Five Eyes (excluding US)** | 90,000 | 200,000 | 350,000 | 1.4% | 2.8% | 4.5% |
| **India** | 30,000 | 100,000 | 190,000 | 0.5% | 1.3% | 2.4% |
| **Middle East** | 30,000 | 70,000 | 140,000 | 0.5% | 1.0% | 1.7% |
| **Japan, Korea, and Taiwan** | 40,000 | 120,000 | 240,000 | 0.6% | 1.7% | 3.1% |
| **Latin America** | 10,000 | 39,000 | 96,000 | 0.2% | 0.5% | 1.3% |
| **Other** | 1,000 | 8,000 | 23,000 | 0.03% | 0.11% | 0.30% |
| **Total outside China** | 4,700,000 | 6,500,000 | 8,400,000 | 85% | 90% | 94% |
| **World total** | 5,400,000 | 7,200,000 | 9,100,000 | 100% | 100% | 100% |
| **United States and US allies** | – | – | – | 74.4% | 81.4% | 85.6% |

## Table A9: End-2025 installed AI compute by region in bandwidth B300e (amount and share of world)

| Region | Bandwidth B300e, low (p10) | Bandwidth B300e, median | Bandwidth B300e, high (p90) | Share, low (p10) | Share, median | Share, high (p90) |
|---|---|---|---|---|---|---|
| **United States** | 4,100,000 | 6,000,000 | 8,000,000 | 54% | 64% | 71% |
| **China** | 1,200,000 | 1,700,000 | 2,200,000 | 12% | 18% | 26% |
| **Europe** | 220,000 | 500,000 | 880,000 | 2.6% | 5.3% | 8.8% |
| **Southeast Asia** | 280,000 | 510,000 | 860,000 | 3.3% | 5.5% | 8.5% |
| **Five Eyes (excluding US)** | 110,000 | 230,000 | 410,000 | 1.3% | 2.5% | 4.1% |
| **India** | 40,000 | 110,000 | 220,000 | 0.5% | 1.2% | 2.2% |
| **Middle East** | 30,000 | 90,000 | 170,000 | 0.4% | 0.9% | 1.6% |
| **Japan, Korea, and Taiwan** | 50,000 | 150,000 | 290,000 | 0.6% | 1.6% | 2.9% |
| **Latin America** | 12,000 | 44,000 | 108,000 | 0.1% | 0.5% | 1.1% |
| **Other** | 2,000 | 9,000 | 26,000 | 0.03% | 0.10% | 0.26% |
| **Total outside China** | 5,400,000 | 7,700,000 | 10,100,000 | 74% | 82% | 88% |
| **World total** | 7,100,000 | 9,400,000 | 11,800,000 | 100% | 100% | 100% |
| **US allies** | 400,000 | 900,000 | 1,500,000 | 5.9% | 9.4% | 14.1% |
| **United States and US allies** | 4,800,000 | 6,900,000 | 9,100,000 | 66% | 74% | 80% |
| **Other regions (Southeast Asia, India, Middle East, Latin America, Other)** | 450,000 | 770,000 | 1,250,000 | 5.5% | 8.2% | 12.3% |

## Table A10: End-2025 installed AI compute by region in FP4 B300e (amount and share of world)

| Region | FP4 B300e, low (p10) | FP4 B300e, median | FP4 B300e, high (p90) | Share, low (p10) | Share, median | Share, high (p90) |
| --- | --- | --- | --- | --- | --- | --- |
| **United States** | 1,900,000 | 2,800,000 | 3,600,000 | 63% | 73% | 79% |
| **China** | 190,000 | 280,000 | 420,000 | 4.7% | 7.4% | 11.8% |
| **Europe** | 90,000 | 230,000 | 420,000 | 2.7% | 6.1% | 10.4% |
| **Southeast Asia** | 120,000 | 230,000 | 380,000 | 3.6% | 5.9% | 9.4% |
| **Five Eyes (excluding US)** | 50,000 | 110,000 | 200,000 | 1.4% | 2.9% | 4.8% |
| **India** | 10,000 | 50,000 | 110,000 | 0.4% | 1.3% | 2.5% |
| **Middle East** | 14,000 | 35,000 | 69,000 | 0.4% | 0.9% | 1.7% |
| **Japan, Korea, and Taiwan** | 10,000 | 60,000 | 130,000 | 0.5% | 1.6% | 3.1% |
| **Latin America** | 5,000 | 22,000 | 58,000 | 0.1% | 0.6% | 1.5% |
| **Other** | 900 | 4,300 | 13,100 | 0.03% | 0.11% | 0.34% |
| **Total outside China** | 2,500,000 | 3,500,000 | 4,500,000 | 88% | 93% | 95% |
| **World total** | 2,800,000 | 3,800,000 | 4,800,000 | 100% | 100% | 100% |
| **US allies** | 220,000 | 400,000 | 660,000 | 6% | 11% | 16% |
| **United States and US allies** | 2,300,000 | 3,200,000 | 4,100,000 | 77% | 84% | 88% |
| **Other regions (Southeast Asia, India, Middle East, Latin America, Other)** | 200,000 | 340,000 | 560,000 | 6.0% | 8.9% | 13.6% |

## Table A11: End-2024 installed AI compute by region (B300e and share of world)

| Region | B300e, low (p10) | B300e, median | B300e, high (p90) | Share, low (p10) | Share, median | Share, high (p90) |
| --- | --- | --- | --- | --- | --- | --- |
| **United States** | 900,000 | 1,500,000 | 2,000,000 | 54% | 69% | 77% |
| **China** | 170,000 | 260,000 | 370,000 | 8% | 12% | 19% |
| **Europe** | 30,000 | 100,000 | 210,000 | 2.0% | 4.9% | 9.3% |
| **Southeast Asia** | 60,000 | 140,000 | 270,000 | 3.5% | 6.7% | 11.9% |
| **Five Eyes (excluding US)** | 17,000 | 48,000 | 100,000 | 0.9% | 2.2% | 4.5% |
| **India** | 8,000 | 29,000 | 61,000 | 0.4% | 1.3% | 2.7% |
| **Middle East** | 10,000 | 30,000 | 60,000 | 0.5% | 1.4% | 2.7% |
| **Japan, Korea, and Taiwan** | 12,000 | 47,000 | 103,000 | 0.6% | 2.2% | 4.6% |
| **Latin America** | 1,000 | 5,000 | 12,000 | 0.08% | 0.25% | 0.54% |
| **Other** | 300 | 1,500 | 4,000 | 0.02% | 0.07% | 0.18% |
| **Total outside China** | 1,300,000 | 1,900,000 | 2,500,000 | 81% | 88% | 92% |
| **World total** | 1,600,000 | 2,100,000 | 2,700,000 | 100% | 100% | 100% |
| **United States and US allies** | – | – | – | 68.2% | 78.3% | 84.0% |

## Table A12: End-2024 installed AI compute by region in bandwidth B300e (amount and share of world)

| Region | Bandwidth B300e, low (p10) | Bandwidth B300e, median | Bandwidth B300e, high (p90) | Share, low (p10) | Share, median | Share, high (p90) |
|---|---|---|---|---|---|---|
| **United States** | 1,300,000 | 2,100,000 | 2,800,000 | 49% | 63% | 72% |
| **China** | 440,000 | 650,000 | 840,000 | 13% | 19% | 28% |
| **Europe** | 50,000 | 150,000 | 310,000 | 1.9% | 4.6% | 8.7% |
| **Southeast Asia** | 90,000 | 200,000 | 380,000 | 3.2% | 6.1% | 10.7% |
| **Five Eyes (excluding US)** | 20,000 | 70,000 | 150,000 | 0.8% | 2.1% | 4.1% |
| **India** | 12,000 | 42,000 | 88,000 | 0.4% | 1.3% | 2.5% |
| **Middle East** | 15,000 | 44,000 | 87,000 | 0.5% | 1.3% | 2.5% |
| **Japan, Korea, and Taiwan** | 10,000 | 70,000 | 150,000 | 0.6% | 2.0% | 4.2% |
| **Latin America** | 2,000 | 8,000 | 18,000 | 0.07% | 0.24% | 0.51% |
| **Other** | 500 | 2,300 | 5,800 | 0.02% | 0.07% | 0.17% |
| **Total outside China** | 1,800,000 | 2,700,000 | 3,600,000 | 72% | 81% | 87% |
| **World total** | 2,500,000 | 3,300,000 | 4,200,000 | 100% | 100% | 100% |
| **US allies** | 140,000 | 290,000 | 540,000 | 4.8% | 8.7% | 15.2% |
| **United States and US allies** | 1,600,000 | 2,400,000 | 3,200,000 | 61% | 72% | 79% |
| **Other regions (Southeast Asia, India, Middle East, Latin America, Other)** | 150,000 | 300,000 | 540,000 | 5.2% | 8.9% | 15.3% |

## Table A13: End-2024 installed AI compute by region in FP4 B300e (amount and share of world)

| Region | FP4 B300e, low (p10) | FP4 B300e, median | FP4 B300e, high (p90) | Share, low (p10) | Share, median | Share, high (p90) |
|---|---|---|---|---|---|---|
| **United States** | 330,000 | 520,000 | 680,000 | 54% | 69% | 77% |
| **China** | 60,000 | 88,000 | 129,000 | 8% | 12% | 19% |
| **Europe** | 13,000 | 36,000 | 73,000 | 2.0% | 4.8% | 9.3% |
| **Southeast Asia** | 23,000 | 50,000 | 94,000 | 3.5% | 6.7% | 12.0% |
| **Five Eyes (excluding US)** | 5,000 | 17,000 | 35,000 | 0.9% | 2.2% | 4.5% |
| **India** | 2,000 | 10,000 | 22,000 | 0.4% | 1.3% | 2.7% |
| **Middle East** | 3,000 | 10,000 | 21,000 | 0.5% | 1.4% | 2.7% |
| **Japan, Korea, and Taiwan** | 4,000 | 17,000 | 37,000 | 0.6% | 2.2% | 4.7% |
| **Latin America** | 500 | 1,800 | 4,100 | 0.07% | 0.24% | 0.53% |
| **Other** | 100 | 500 | 1,400 | 0.02% | 0.07% | 0.18% |
| **Total outside China** | 460,000 | 660,000 | 850,000 | 81% | 88% | 92% |
| **World total** | 560,000 | 750,000 | 940,000 | 100% | 100% | 100% |
| **US allies** | 34,000 | 69,000 | 129,000 | 5.0% | 9.2% | 16.4% |
| **United States and US allies** | 400,000 | 590,000 | 760,000 | 68% | 78% | 84% |
| **Other regions (Southeast Asia, India, Middle East, Latin America, Other)** | 38,000 | 73,000 | 132,000 | 5.6% | 9.8% | 16.8% |

## Table A14: End-2023 installed AI compute by region (B300e and share of world)

| Region | B300e, low (p10) | B300e, median | B300e, high (p90) | Share, low (p10) | Share, median | Share, high (p90) |
|---|---|---|---|---|---|---|
| **United States** | 180,000 | 310,000 | 420,000 | 45% | 63% | 74% |
| **China** | 55,000 | 80,000 | 110,000 | 11% | 16% | 25% |
| **Europe** | 7,000 | 35,000 | 80,000 | 1.6% | 7.1% | 15.7% |
| **Southeast Asia** | 7,000 | 22,000 | 45,000 | 1.6% | 4.6% | 8.8% |
| **Five Eyes (excluding US)** | 2,000 | 13,000 | 34,000 | 0.6% | 2.7% | 6.6% |
| **India** | 500 | 8,000 | 20,000 | 0.1% | 1.7% | 4.0% |
| **Middle East** | 1,000 | 9,000 | 21,000 | 0.4% | 1.8% | 4.1% |
| **Japan, Korea, and Taiwan** | 1,000 | 9,000 | 22,000 | 0.2% | 1.9% | 4.3% |
| **Latin America** | 100 | 2,100 | 5,900 | 0.04% | 0.43% | 1.16% |
| **Other** | 10 | 500 | 1,600 | <0.01% | 0.10% | 0.30% |
| **Total outside China** | 280,000 | 410,000 | 540,000 | 75% | 84% | 89% |
| **World total** | 360,000 | 490,000 | 620,000 | 100% | 100% | 100% |
| **United States and US allies** | – | – | – | 63.7% | 75.2% | 82.2% |

## Table A15: End-2023 installed AI compute by region in bandwidth B300e (amount and share of world)

| Region | Bandwidth B300e, low (p10) | Bandwidth B300e, median | Bandwidth B300e, high (p90) | Share, low (p10) | Share, median | Share, high (p90) |
|---|---|---|---|---|---|---|
| **United States** | 300,000 | 510,000 | 680,000 | 46% | 65% | 75% |
| **China** | 79,000 | 115,000 | 161,000 | 9% | 15% | 23% |
| **Europe** | 10,000 | 60,000 | 130,000 | 1.6% | 7.2% | 16.0% |
| **Southeast Asia** | 12,000 | 37,000 | 73,000 | 1.7% | 4.7% | 8.9% |
| **Five Eyes (excluding US)** | 4,000 | 22,000 | 55,000 | 0.6% | 2.8% | 6.7% |
| **India** | 900 | 13,000 | 33,000 | 0.1% | 1.7% | 4.0% |
| **Middle East** | 3,000 | 14,000 | 34,000 | 0.4% | 1.8% | 4.2% |
| **Japan, Korea, and Taiwan** | 1,000 | 15,000 | 36,000 | 0.2% | 2.0% | 4.4% |
| **Latin America** | 300 | 3,400 | 9,500 | 0.04% | 0.43% | 1.18% |
| **Other** | 20 | 800 | 2,500 | <0.01% | 0.11% | 0.31% |
| **Total outside China** | 460,000 | 670,000 | 870,000 | 77% | 85% | 91% |
| **World total** | 590,000 | 780,000 | 990,000 | 100% | 100% | 100% |
| **US allies** | 30,000 | 90,000 | 200,000 | 5% | 12% | 24% |
| **United States and US allies** | 400,000 | 600,000 | 790,000 | 65% | 77% | 83% |
| **Other regions (Southeast Asia, India, Middle East, Latin America, Other)** | 30,000 | 70,000 | 140,000 | 4.2% | 8.7% | 16.1% |

## Table A16: End-2023 installed AI compute by region in FP4 B300e (amount and share of world)

| Region | FP4 B300e, low (p10) | FP4 B300e, median | FP4 B300e, high (p90) | Share, low (p10) | Share, median | Share, high (p90) |
|---|---|---|---|---|---|---|
| **United States** | 60,000 | 102,000 | 138,000 | 44% | 63% | 74% |
| **China** | 18,000 | 27,000 | 39,000 | 11% | 17% | 26% |
| **Europe** | 2,000 | 11,000 | 27,000 | 1.5% | 7.1% | 15.6% |
| **Southeast Asia** | 2,000 | 7,000 | 15,000 | 1.6% | 4.5% | 8.7% |
| **Five Eyes (excluding US)** | 800 | 4,400 | 11,000 | 0.6% | 2.7% | 6.6% |
| **India** | 100 | 2,700 | 6,600 | 0.1% | 1.6% | 3.9% |
| **Middle East** | 600 | 2,900 | 6,900 | 0.4% | 1.8% | 4.1% |
| **Japan, Korea, and Taiwan** | 300 | 3,100 | 7,300 | 0.2% | 1.9% | 4.3% |
| **Latin America** | 60 | 700 | 2,000 | 0.04% | 0.42% | 1.15% |
| **Other** | 5 | 170 | 500 | <0.01% | 0.10% | 0.30% |
| **Total outside China** | 90,000 | 140,000 | 180,000 | 74% | 83% | 89% |
| **World total** | 120,000 | 160,000 | 210,000 | 100% | 100% | 100% |
| **US allies** | 7,000 | 19,000 | 40,000 | 5% | 12% | 23% |
| **United States and US allies** | 80,000 | 120,000 | 160,000 | 63% | 75% | 82% |
| **Other regions (Southeast Asia, India, Middle East, Latin America, Other)** | 6,000 | 14,000 | 27,000 | 4.1% | 8.5% | 15.7% |

## Table A17: Share of world compute by region, end-2023 to end-2026 (medians)

| Region | End-2023 | End-2024 | End-2025 | End-2026 |
|---|---|---|---|---|
| **United States** | 63% | 69% | 71% | 75% |
| **China** | 16.3% | 11.9% | 9.7% | 6.9% |
| **Europe** | 7.1% | 4.9% | 5.9% | 5.5% |
| **Southeast Asia** | 4.6% | 6.7% | 6.0% | 4.3% |
| **Five Eyes (excluding US)** | 2.7% | 2.2% | 2.8% | 2.5% |
| **India** | 1.7% | 1.3% | 1.3% | 1.6% |
| **Middle East** | 1.8% | 1.4% | 1.0% | 1.6% |
| **Japan, Korea, and Taiwan** | 1.9% | 2.2% | 1.7% | 1.5% |
| **Latin America** | 0.4% | 0.2% | 0.5% | 0.7% |
| **Other** | 0.10% | 0.07% | 0.11% | 0.17% |
| **World total** | 100% | 100% | 100% | 100% |

## Table A18: Share of world compute by region, end-2023 to end-2026, in bandwidth B300e (medians)

| Region | End-2023 | End-2024 | End-2025 | End-2026 |
|---|---|---|---|---|
| **United States** | 65% | 63% | 64% | 70% |
| **China** | 15% | 19% | 18% | 13% |
| **Europe** | 7.2% | 4.6% | 5.3% | 5.2% |
| **Southeast Asia** | 4.7% | 6.1% | 5.5% | 4.2% |
| **Five Eyes (excluding US)** | 2.8% | 2.1% | 2.5% | 2.4% |
| **India** | 1.7% | 1.3% | 1.2% | 1.5% |
| **Middle East** | 1.8% | 1.3% | 0.9% | 1.5% |
| **Japan, Korea, and Taiwan** | 2.0% | 2.0% | 1.6% | 1.4% |
| **Latin America** | 0.43% | 0.24% | 0.5% | 0.6% |
| **Other** | 0.11% | 0.07% | 0.10% | 0.16% |
| **World total** | 100% | 100% | 100% | 100% |

## Table A19: Share of world compute by region, end-2023 to end-2026, in FP4 B300e (medians)

| Region | End-2023 | End-2024 | End-2025 | End-2026 |
|---|---|---|---|---|
| **United States** | 63% | 69% | 73% | 77% |
| **China** | 17% | 12% | 7.4% | 5.1% |
| **Europe** | 7.1% | 4.8% | 6.1% | 5.6% |
| **Southeast Asia** | 4.5% | 6.7% | 5.9% | 4.2% |
| **Five Eyes (excluding US)** | 2.7% | 2.2% | 2.9% | 2.5% |
| **India** | 1.6% | 1.3% | 1.3% | 1.7% |
| **Middle East** | 1.8% | 1.4% | 0.9% | 1.7% |
| **Japan, Korea, and Taiwan** | 1.9% | 2.2% | 1.6% | 1.5% |
| **Latin America** | 0.42% | 0.24% | 0.6% | 0.7% |
| **Other** | 0.10% | 0.07% | 0.11% | 0.18% |
| **World total** | 100% | 100% | 100% | 100% |

## Table A20: Installed AI compute by region, end-2023 to end-2026 (B300e, medians)

| Region | End-2023 | End-2024 | End-2025 | End-2026 |
|---|---|---|---|---|
| **United States** | 310,000 | 1,500,000 | 5,100,000 | 16,000,000 |
| **China** | 80,000 | 260,000 | 700,000 | 1,500,000 |
| **Europe** | 35,000 | 100,000 | 420,000 | 1,200,000 |
| **Southeast Asia** | 22,000 | 140,000 | 430,000 | 900,000 |
| **Five Eyes (excluding US)** | 13,000 | 48,000 | 200,000 | 520,000 |
| **India** | 8,000 | 29,000 | 100,000 | 350,000 |
| **Middle East** | 9,000 | 30,000 | 70,000 | 340,000 |
| **Japan, Korea, and Taiwan** | 9,000 | 47,000 | 120,000 | 320,000 |
| **Latin America** | 2,100 | 5,000 | 39,000 | 140,000 |
| **Other** | 500 | 1,500 | 8,000 | 37,000 |
| **Total outside China** | 410,000 | 1,900,000 | 6,500,000 | 20,000,000 |
| **World total** | 490,000 | 2,100,000 | 7,200,000 | 21,000,000 |

### Table A21: Installed AI compute by region, end-2023 to end-2026 (bandwidth B300e, medians)

| Region | End-2023 | End-2024 | End-2025 | End-2026 |
| --- | --- | --- | --- | --- |
| **United States** | 510,000 | 2,100,000 | 6,000,000 | 16,000,000 |
| **China** | 115,000 | 650,000 | 1,700,000 | 2,900,000 |
| **Europe** | 60,000 | 150,000 | 500,000 | 1,200,000 |
| **Southeast Asia** | 37,000 | 200,000 | 510,000 | 1,000,000 |
| **Five Eyes (excluding US)** | 22,000 | 70,000 | 230,000 | 530,000 |
| **India** | 13,000 | 42,000 | 110,000 | 350,000 |
| **Middle East** | 14,000 | 44,000 | 90,000 | 340,000 |
| **Japan, Korea, and Taiwan** | 15,000 | 70,000 | 150,000 | 330,000 |
| **Latin America** | 3,400 | 8,000 | 44,000 | 140,000 |
| **Other** | 800 | 2,300 | 9,000 | 36,000 |
| **Total outside China** | 670,000 | 2,700,000 | 7,700,000 | 20,000,000 |
| **World total** | 780,000 | 3,300,000 | 9,400,000 | 23,000,000 |

### Table A22: Installed AI compute by region, end-2023 to end-2026 (FP4 B300e, medians)

| Region | End-2023 | End-2024 | End-2025 | End-2026 |
| --- | --- | --- | --- | --- |
| **United States** | 102,000 | 520,000 | 2,800,000 | 10,100,000 |
| **China** | 27,000 | 88,000 | 280,000 | 670,000 |
| **Europe** | 11,000 | 36,000 | 230,000 | 700,000 |
| **Southeast Asia** | 7,000 | 50,000 | 230,000 | 550,000 |
| **Five Eyes (excluding US)** | 4,400 | 17,000 | 110,000 | 330,000 |
| **India** | 2,700 | 10,000 | 50,000 | 220,000 |
| **Middle East** | 2,900 | 10,000 | 35,000 | 220,000 |
| **Japan, Korea, and Taiwan** | 3,100 | 17,000 | 60,000 | 190,000 |
| **Latin America** | 700 | 1,800 | 22,000 | 90,000 |
| **Other** | 170 | 500 | 4,300 | 24,000 |
| **Total outside China** | 140,000 | 660,000 | 3,500,000 | 12,500,000 |
| **World total** | 160,000 | 750,000 | 3,800,000 | 13,200,000 |

### China’s installed AI compute by source

Table A23 gives China’s installed compute at each year-end in B300e, Table A24 gives it in bandwidth B300e, and Table A25 gives the compute added during each year. We calculate what was added sample by sample, as the year-end amount minus the amount a year earlier, so the medians in Table A25 differ from differences between the medians in Tables A23 and A24, most for small or skewed parts such as smuggled chips in 2023, because the year-end medians are scaled (see the Monte Carlo section). Our model does not split Chinese-designed chips made in China by where their memory was made; Appendix B, on China’s memory access, gives that split.

## Table A23: China’s installed AI compute by source at each year-end (B300e and share of China’s total)

| Year | Source | B300e, low (p10) | B300e, median | B300e, high (p90) | Share, low (p10) | Share, median | Share, high (p90) |
|---|---|---|---|---|---|---|---|
| **2026** | Chinese-designed, made in China | 190,000 | 300,000 | 420,000 | 13% | 20% | 29% |
| **2026** | Chinese-designed, made abroad | 210,000 | 330,000 | 460,000 | 14% | 23% | 32% |
| **2026** | Legal Western chips | 190,000 | 280,000 | 370,000 | 12% | 19% | 28% |
| **2026** | Smuggled chips | 230,000 | 550,000 | 1,060,000 | 20% | 38% | 55% |
| **2026** | Total | 1,000,000 | 1,500,000 | 2,100,000 | 100% | 100% | 100% |
| **2025** | Chinese-designed, made in China | 10,000 | 60,000 | 140,000 | 2% | 8% | 20% |
| **2025** | Chinese-designed, made abroad | 90,000 | 190,000 | 270,000 | 13% | 27% | 40% |
| **2025** | Legal Western chips | 120,000 | 180,000 | 240,000 | 16% | 26% | 36% |
| **2025** | Smuggled chips | 110,000 | 280,000 | 550,000 | 21% | 39% | 58% |
| **2025** | Total | 490,000 | 700,000 | 980,000 | 100% | 100% | 100% |
| **2024** | Chinese-designed, made in China | 2,000 | 12,000 | 32,000 | 1% | 5% | 13% |
| **2024** | Chinese-designed, made abroad | 29,000 | 55,000 | 76,000 | 11% | 21% | 32% |
| **2024** | Legal Western chips | 74,000 | 107,000 | 141,000 | 27% | 42% | 57% |
| **2024** | Smuggled chips | 20,000 | 80,000 | 190,000 | 12% | 32% | 53% |
| **2024** | Total | 170,000 | 260,000 | 370,000 | 100% | 100% | 100% |
| **2023** | Chinese-designed, made in China | <1 | 1,900 | 5,900 | <1% | 2% | 8% |
| **2023** | Chinese-designed, made abroad | 7,000 | 13,000 | 18,000 | 9% | 16% | 24% |
| **2023** | Legal Western chips | 34,000 | 44,000 | 60,000 | 41% | 56% | 74% |
| **2023** | Smuggled chips | 3,000 | 21,000 | 46,000 | 5% | 26% | 45% |
| **2023** | Total | 55,000 | 80,000 | 110,000 | 100% | 100% | 100% |

## Table A24: China’s installed AI compute by source at each year-end in bandwidth B300e (amount and share of China’s total)

| Year | Source | Bandwidth B300e, low (p10) | Bandwidth B300e, median | Bandwidth B300e, high (p90) | Share, low (p10) | Share, median | Share, high (p90) |
| --- | --- | --- | --- | --- | --- | --- | --- |
| **2026** | Chinese-designed, made in China | 320,000 | 530,000 | 770,000 | 12% | 19% | 26% |
| **2026** | Chinese-designed, made abroad | 340,000 | 560,000 | 800,000 | 13% | 19% | 27% |
| **2026** | Legal Western chips | 790,000 | 1,160,000 | 1,460,000 | 29% | 41% | 52% |
| **2026** | Smuggled chips | 200,000 | 600,000 | 1,200,000 | 10% | 21% | 36% |
| **2026** | Total | 2,100,000 | 2,900,000 | 3,700,000 | 100% | 100% | 100% |
| **2025** | Chinese-designed, made in China | 20,000 | 90,000 | 230,000 | 2% | 6% | 14% |
| **2025** | Chinese-designed, made abroad | 140,000 | 300,000 | 440,000 | 9% | 18% | 27% |
| **2025** | Legal Western chips | 620,000 | 970,000 | 1,210,000 | 42% | 57% | 68% |
| **2025** | Smuggled chips | 130,000 | 330,000 | 670,000 | 9% | 19% | 35% |
| **2025** | Total | 1,200,000 | 1,700,000 | 2,200,000 | 100% | 100% | 100% |
| **2024** | Chinese-designed, made in China | 3,000 | 19,000 | 52,000 | 1% | 3% | 8% |
| **2024** | Chinese-designed, made abroad | 40,000 | 90,000 | 130,000 | 7% | 13% | 22% |
| **2024** | Legal Western chips | 260,000 | 430,000 | 550,000 | 48% | 67% | 78% |
| **2024** | Smuggled chips | 30,000 | 110,000 | 270,000 | 6% | 17% | 35% |
| **2024** | Total | 440,000 | 650,000 | 840,000 | 100% | 100% | 100% |
| **2023** | Chinese-designed, made in China | <1 | 3,000 | 9,500 | <1% | 3% | 9% |
| **2023** | Chinese-designed, made abroad | 11,000 | 21,000 | 30,000 | 9% | 18% | 28% |
| **2023** | Legal Western chips | 45,000 | 58,000 | 79,000 | 36% | 51% | 70% |
| **2023** | Smuggled chips | 5,000 | 33,000 | 73,000 | 6% | 28% | 48% |
| **2023** | Total | 79,000 | 115,000 | 161,000 | 100% | 100% | 100% |

## Table A25: AI compute added in China during each year, by source (B300e and bandwidth B300e)

| Year | Source | B300e added, low (p10) | B300e added, median | B300e added, high (p90) | Bandwidth B300e added, low (p10) | Bandwidth B300e added, median | Bandwidth B300e added, high (p90) |
|---|---|---|---|---|---|---|---|
| **2026** | Chinese-designed, made in China | 140,000 | 220,000 | 340,000 | 240,000 | 400,000 | 640,000 |
| **2026** | Chinese-designed, made abroad | 70,000 | 140,000 | 240,000 | 120,000 | 250,000 | 430,000 |
| **2026** | Legal Western chips | 50,000 | 90,000 | 160,000 | 100,000 | 180,000 | 330,000 |
| **2026** | Smuggled chips | 110,000 | 240,000 | 510,000 | 120,000 | 250,000 | 520,000 |
| **2026** | Total | 540,000 | 730,000 | 1,040,000 | 850,000 | 1,140,000 | 1,580,000 |
| **2025** | Chinese-designed, made in China | 14,000 | 37,000 | 105,000 | 20,000 | 60,000 | 180,000 |
| **2025** | Chinese-designed, made abroad | 60,000 | 120,000 | 190,000 | 90,000 | 200,000 | 320,000 |
| **2025** | Legal Western chips | 46,000 | 67,000 | 94,000 | 360,000 | 520,000 | 670,000 |
| **2025** | Smuggled chips | 80,000 | 170,000 | 360,000 | 90,000 | 190,000 | 410,000 |
| **2025** | Total | 310,000 | 420,000 | 620,000 | 780,000 | 1,010,000 | 1,300,000 |
| **2024** | Chinese-designed, made in China | 2,000 | 8,000 | 26,000 | 3,000 | 13,000 | 42,000 |
| **2024** | Chinese-designed, made abroad | 22,000 | 39,000 | 58,000 | 34,000 | 62,000 | 98,000 |
| **2024** | Legal Western chips | 40,000 | 60,000 | 81,000 | 210,000 | 360,000 | 470,000 |
| **2024** | Smuggled chips | 21,000 | 49,000 | 142,000 | 20,000 | 60,000 | 190,000 |
| **2024** | Total | 120,000 | 170,000 | 260,000 | 360,000 | 520,000 | 680,000 |
| **2023** | Chinese-designed, made in China | <1 | 1,000 | 5,900 | <1 | 1,600 | 9,500 |
| **2023** | Chinese-designed, made abroad | 7,000 | 12,000 | 18,000 | 11,000 | 19,000 | 30,000 |
| **2023** | Legal Western chips | 34,000 | 41,000 | 60,000 | 45,000 | 54,000 | 79,000 |
| **2023** | Smuggled chips | 3,000 | 15,000 | 46,000 | 5,000 | 24,000 | 73,000 |
| **2023** | Total | 55,000 | 74,000 | 110,000 | 79,000 | 107,000 | 161,000 |

## Inputs for China

In Table A26, the Total rows for 2025 and 2026 give the model 10th and 90th percentiles of the year’s total as low and high, as do the 2025 and 2026 rows for all smuggled chips in Table A27; every other low and high is an input.

### Table A26: Inputs: legal Western chip sales to China by year (chips and B300e)

| Sales year | Chip family | Chips, low (p10) | Chips, central | Chips, high (p90) | B300e, low (p10) | B300e, central | B300e, high (p90) |
|---|---|---|---|---|---|---|---|
| **Q4 2022** | A800 | 22,800 | 28,132 | 34,500 | 2,840 | 3,510 | 4,300 |
| **2023** | A800 | 75,700 | 93,289 | 140,000 | 9,450 | 11,640 | 17,470 |
| **2023** | H800 | 97,600 | 115,430 | 170,000 | 38,600 | 45,700 | 67,300 |
| **2023** | Total | – | – | – | 48,100 | 57,300 | 84,800 |
| **2024** | H20 | 600,000 | 958,411 | 1,180,000 | 35,500 | 56,700 | 69,800 |
| **2024** | MI308X | 10,000 | 57,000 | 81,000 | 910 | 5,300 | 8,640 |
| **2024** | Total | – | – | – | 36,400 | 62,000 | 78,400 |
| **2025** | H20 | 390,000 | 478,607 | 587,000 | 23,100 | 28,300 | 34,700 |
| **2025** | MI308X | 47,100 | 88,783 | 110,300 | 4,120 | 8,260 | 12,360 |
| **2025** | RTX GPUs | 20,000 | 150,000 | 500,000 | 1,460 | 12,400 | 46,600 |
| **2025** | Total | – | – | – | 34,000 | 49,000 | 86,000 |
| **2026** | H200 | 40,000 | 80,000 | 150,000 | 15,800 | 31,700 | 59,400 |
| **2026** | RTX GPUs | 660,000 | 1,145,500 | 1,890,000 | 48,300 | 94,500 | 176,000 |
| **2026** | Total | – | – | – | 70,000 | 126,200 | 220,000 |

### Table A27: Inputs: Western chips smuggled into China per year (B300e)

| Year | Chips | Low (p10) | Central | High (p90) |
|---|---|---|---|---|
| **2023** | All smuggled chips | 5,000 | 23,000 | 70,000 |
| **2024** | All smuggled chips | 30,000 | 63,000 | 180,000 |
| **2025** | All smuggled chips | 100,000 | 203,100 | 440,000 |
| **2025** | Data center chips | 92,000 | 190,000 | 410,000 |
| **2025** | RTX 5090s | 1,900 | 13,100 | 53,000 |
| **2026** | All smuggled chips | 110,000 | 220,000 | 530,000 |
| **2026** | Data center chips | 70,000 | 180,000 | 450,000 |
| **2026** | RTX 5090s | 13,000 | 40,000 | 120,000 |

### Table A28: Inputs: Chinese-designed chip sales and the share made abroad (B300e)

| Year of sale | Huawei and Cambricon (TrendForce, rounded to 100) | All Chinese designers, central (× 1.35; range 1.15–1.70) | Share made abroad, low (p10) | Share made abroad, median | Share made abroad, high (p90) | Made abroad, central | Made in China, central |
|---|---|---|---|---|---|---|---|
| **2022** | 8,300 | 11,205 | 70% | 99% | 100% | 11,093 | 112 |
| **2023** | 11,300 | 15,255 | 55% | 92% | 100% | 14,035 | 1,220 |
| **2024** | 50,500 | 68,175 | 50% | 85% | 95% | 57,949 | 10,226 |
| **2025** | 165,900 | 223,965 | 40% | 79% | 90% | 176,932 | 47,033 |
| **2026** | 330,400 | 446,040 | 5% | 31% | 55% | 138,272 | 307,768 |

## Inputs for the regions outside China

Data center capacity added (MW) and its AI share are inputs; the last two columns give the modeled AI capacity added (GW) that results, with its 10th and 90th percentiles. For the Middle East in 2026 we estimate AI capacity directly, so that row has no AI share.

### Table A29: 2026 inputs: capacity added outside China, AI share, and AI capacity

| Region | MW added, low (p10) | MW added, median | MW added, high (p90) | AI share, low (p10) | AI share, median | AI share, high (p90) | AI GW added, median | AI GW added, p10–p90 |
| --- | --- | --- | --- | --- | --- | --- | --- | --- |
| **United States** | 10,000 | 18,000 | 21,600 | 55% | 85% | 90% | 12.9 | 7.3–17.7 |
| **Europe** | 1,070 | 1,590 | 2,500 | 20% | 53% | 80% | 0.82 | 0.32–1.41 |
| **Southeast Asia** | 800 | 1,300 | 1,900 | 25% | 40% | 60% | 0.51 | 0.28–0.84 |
| **Five Eyes (excluding US)** | 460 | 770 | 1,050 | 20% | 48% | 85% | 0.35 | 0.14–0.64 |
| **India** | 170 | 690 | 1,000 | 20% | 57% | 70% | 0.27 | 0.05–0.55 |
| **Middle East** | 170 | 570 | 1,200 | – | – | – | 0.33 | 0.06–0.55 |
| **Japan, Korea, and Taiwan** | 320 | 540 | 850 | 6% | 40% | 80% | 0.21 | 0.03–0.44 |
| **Latin America** | 210 | 410 | 620 | 6% | 27% | 60% | 0.11 | 0.02–0.24 |
| **Other** | 80 | 170 | 340 | 5% | 13% | 50% | 0.03 | <0.01–0.09 |
| **Total outside China** | 13,280 | 24,040 | 31,060 | – | 75% | – | 15.5 | 9.9–20.5 |

### Table A30: 2025 inputs: capacity added outside China, AI share, and AI capacity

| Region | MW added, low (p10) | MW added, median | MW added, high (p90) | AI share, low (p10) | AI share, median | AI share, high (p90) | AI GW added, median | AI GW added, p10–p90 |
| --- | --- | --- | --- | --- | --- | --- | --- | --- |
| **United States** | 6,500 | 10,000 | 12,000 | 50% | 79% | 90% | 7.0 | 4.2–9.5 |
| **Europe** | 940 | 1,290 | 2,100 | 15% | 42% | 70% | 0.57 | 0.20–1.00 |
| **Southeast Asia** | 640 | 850 | 1,490 | 40% | 50% | 75% | 0.49 | 0.31–0.80 |
| **Five Eyes (excluding US)** | 340 | 570 | 810 | 25% | 49% | 75% | 0.27 | 0.12–0.45 |
| **India** | 260 | 540 | 750 | 3% | 26% | 44% | 0.12 | 0.01–0.24 |
| **Middle East** | 150 | 350 | 500 | 8% | 20% | 45% | 0.07 | 0.02–0.15 |
| **Japan, Korea, and Taiwan** | 250 | 480 | 600 | 3% | 27% | 65% | 0.12 | 0.01–0.28 |
| **Latin America** | 200 | 480 | 720 | 3% | 12% | 35% | 0.06 | 0.01–0.16 |
| **Other** | 80 | 150 | 240 | 1% | 5% | 25% | 0.01 | <0.01–0.04 |
| **Total outside China** | 9,360 | 14,710 | 19,210 | – | 65% | – | 8.7 | 6.0–11.4 |

## Table A31: 2024 inputs: capacity added outside China, AI share, and AI capacity

| Region | MW added, low (p10) | MW added, median | MW added, high (p90) | AI share, low (p10) | AI share, median | AI share, high (p90) | AI GW added, median | AI GW added, p10–p90 |
|---|---|---|---|---|---|---|---|---|
| **United States** | 2,500 | 6,700 | 9,600 | 40% | 60% | 80% | 3.6 | 1.4–6.0 |
| **Europe** | 680 | 850 | 1,180 | 7% | 18% | 44% | 0.17 | 0.06–0.38 |
| **Southeast Asia** | 360 | 710 | 840 | 40% | 52% | 70% | 0.34 | 0.19–0.49 |
| **Five Eyes (excluding US)** | 270 | 420 | 590 | 7% | 20% | 45% | 0.09 | 0.02–0.19 |
| **India** | 170 | 370 | 460 | 2% | 19% | 32% | 0.06 | <0.01–0.12 |
| **Middle East** | 200 | 260 | 380 | 4% | 23% | 36% | 0.06 | 0.01–0.10 |
| **Japan, Korea, and Taiwan** | 260 | 340 | 430 | 3% | 29% | 65% | 0.10 | 0.01–0.22 |
| **Latin America** | 100 | 190 | 300 | 0.5% | 4% | 10% | 0.01 | <0.01–0.02 |
| **Other** | 50 | 100 | 160 | 0.1% | 2% | 8% | <0.01 | <0.01–0.01 |
| **Total outside China** | 4,590 | 9,940 | 13,940 | – | 49% | – | 4.4 | 2.3–6.9 |

## Table A32: 2023 inputs: capacity added outside China, AI share, and AI capacity

| Region | MW added, low (p10) | MW added, median | MW added, high (p90) | AI share, low (p10) | AI share, median | AI share, high (p90) | AI GW added, median | AI GW added, p10–p90 |
|---|---|---|---|---|---|---|---|---|
| **United States** | 2,400 | 4,600 | 6,800 | 13% | 25% | 45% | 1.12 | 0.48–2.10 |
| **Europe** | 650 | 1,000 | 1,500 | 3% | 11% | 25% | 0.12 | 0.03–0.25 |
| **Southeast Asia** | 250 | 360 | 430 | 10.0% | 23% | 35% | 0.08 | 0.03–0.13 |
| **Five Eyes (excluding US)** | 240 | 430 | 620 | 3% | 10% | 25% | 0.04 | 0.01–0.11 |
| **India** | 120 | 290 | 400 | 1% | 12% | 21% | 0.03 | <0.01–0.06 |
| **Middle East** | 140 | 210 | 300 | 4% | 13% | 30% | 0.03 | <0.01–0.07 |
| **Japan, Korea, and Taiwan** | 290 | 380 | 650 | 1% | 8% | 15% | 0.03 | <0.01–0.07 |
| **Latin America** | 100 | 150 | 230 | 0.5% | 4% | 12% | 0.01 | <0.01–0.02 |
| **Other** | 40 | 80 | 130 | 0.1% | 2% | 6% | <0.01 | <0.01–0.01 |
| **Total outside China** | 4,230 | 7,500 | 11,060 | – | 20% | – | 1.45 | 0.83–2.48 |

## United States, US allies, and China

US allies are Europe, Five Eyes (excluding US), and Japan, Korea, and Taiwan (see Definition of US allies). We calculate the multiples sample by sample, so they differ slightly from the ratio of the two medians.

In Table A33, Other is the Middle East, India, Latin America, and the Other region. The last column of Table A35 gives the production multiple (median only): chips sold to date by designers headquartered in the United States, divided by those of designers headquartered in China. It counts 65% of each year’s sales in that year and the rest the next, like installed capacity; counting all sales in the year they are made gives the values in Table A40.

## Table A33: Share of world compute by group of regions at each year-end, in B300e and bandwidth B300e

| Year | Group | B300e share, low (p10) | B300e share, median | B300e share, high (p90) | Bandwidth B300e share, low (p10) | Bandwidth B300e share, median | Bandwidth B300e share, high (p90) |
|---|---|---|---|---|---|---|---|
| **2023** | United States | 45% | 63% | 74% | 46% | 65% | 75% |
| **2023** | US allies | 5% | 12% | 23% | 5% | 12% | 24% |
| **2023** | United States and US allies | 63.7% | 75.2% | 82.2% | 65% | 77% | 83% |
| **2023** | China | 11% | 16% | 25% | 9% | 15% | 23% |
| **2023** | Southeast Asia | 1.6% | 4.6% | 8.8% | 1.7% | 4.7% | 8.9% |
| **2023** | Other | 1.6% | 4.0% | 8.1% | 1.7% | 4.0% | 8.3% |
| **2024** | United States | 54% | 69% | 77% | 49% | 63% | 72% |
| **2024** | US allies | 5.1% | 9.3% | 16.4% | 4.8% | 8.7% | 15.2% |
| **2024** | United States and US allies | 68.2% | 78.3% | 84.0% | 61% | 72% | 79% |
| **2024** | China | 8% | 12% | 19% | 13% | 19% | 28% |
| **2024** | Southeast Asia | 3.5% | 6.7% | 11.9% | 3.2% | 6.1% | 10.7% |
| **2024** | Other | 1.6% | 3.1% | 5.5% | 1.5% | 2.9% | 5.1% |
| **2025** | United States | 61% | 71% | 77% | 54% | 64% | 71% |
| **2025** | US allies | 6% | 10% | 15% | 5.9% | 9.4% | 14.1% |
| **2025** | United States and US allies | 74.4% | 81.4% | 85.6% | 66% | 74% | 80% |
| **2025** | China | 6.4% | 9.7% | 15.0% | 12% | 18% | 26% |
| **2025** | Southeast Asia | 3.7% | 6.0% | 9.3% | 3.3% | 5.5% | 8.5% |
| **2025** | Other | 1.8% | 3.0% | 4.8% | 1.7% | 2.7% | 4.4% |
| **2026** | United States | 67% | 75% | 80% | 62% | 70% | 76% |
| **2026** | US allies | 6.2% | 9.5% | 14.1% | 6.0% | 9.0% | 13.3% |
| **2026** | United States and US allies | 79.1% | 84.7% | 88.1% | 73% | 79% | 84% |
| **2026** | China | 4.6% | 6.9% | 10.5% | 9% | 13% | 18% |
| **2026** | Southeast Asia | 2.7% | 4.3% | 6.6% | 2.6% | 4.2% | 6.4% |
| **2026** | Other | 2.4% | 4.1% | 6.6% | 2.3% | 3.8% | 6.0% |

## Table A34: Share of world compute by group of regions at each year-end, in FP4 B300e

| Year | Group | FP4 B300e share, low (p10) | FP4 B300e share, median | FP4 B300e share, high (p90) |
|---|---|---|---|---|
| **2023** | United States | 44% | 63% | 74% |
| **2023** | US allies | 5% | 12% | 23% |
| **2023** | United States and US allies | 63% | 75% | 82% |
| **2023** | China | 11% | 17% | 26% |
| **2023** | Southeast Asia | 1.6% | 4.5% | 8.7% |
| **2023** | Other | 1.6% | 3.9% | 8.1% |
| **2024** | United States | 54% | 69% | 77% |
| **2024** | US allies | 5.0% | 9.2% | 16.4% |
| **2024** | United States and US allies | 68% | 78% | 84% |
| **2024** | China | 8% | 12% | 19% |
| **2024** | Southeast Asia | 3.5% | 6.7% | 12.0% |
| **2024** | Other | 1.6% | 3.1% | 5.5% |
| **2025** | United States | 63% | 73% | 79% |

| Year | Group | FP4 B300e share, low (p10) | FP4 B300e share, median | FP4 B300e share, high (p90) |
|---|---|---|---|---|
| **2025** | US allies | 6% | 11% | 16% |
| **2025** | United States and US allies | 77% | 84% | 88% |
| **2025** | China | 4.7% | 7.4% | 11.8% |
| **2025** | Southeast Asia | 3.6% | 5.9% | 9.4% |
| **2025** | Other | 1.7% | 3.0% | 5.0% |
| **2026** | United States | 68% | 77% | 82% |
| **2026** | US allies | 6.2% | 9.5% | 14.5% |
| **2026** | United States and US allies | 81% | 86% | 90% |
| **2026** | China | 3.3% | 5.1% | 8.2% |
| **2026** | Southeast Asia | 2.6% | 4.2% | 6.5% |
| **2026** | Other | 2.5% | 4.2% | 6.9% |

## Table A35: US AI compute as a multiple of China’s: compute installed in each country, and chips produced to date by designer headquarters

| Year-end | United States ÷ China, median | Range (p10–p90) | United States and US allies ÷ China, median | Range (p10–p90) | Production: chips sold to date, 65% of a year’s sales counted in that year, US designers ÷ Chinese designers, median |
|---|---|---|---|---|---|
| **End-2022** | – | – | – | – | 22 |
| **End-2023** | 3.9 | 2.0–6.4 | 4.8 | 2.6–7.5 | 30 |
| **End-2024** | 5.9 | 3.2–9.3 | 6.8 | 3.8–10.5 | 31 |
| **End-2025** | 7.5 | 4.3–11.5 | 9 | 5–13 | 29 |
| **End-2026** | 11 | 7–17 | 13 | 8–19 | 33 |

Table A36 counts the production lead three ways:

1. By designer (all US-designed divided by all Chinese-designed chips, Pathways A–C)
2. By country of logic production (all US and allied production divided by China-made logic, Pathways A+B; Pathway C is counted as part of US and allies since logic is produced in Taiwan and Korea). We leave out 2023 where China had virtually no production.
3. By country of production, but counting strictly, excluding Chinese chips that used Chinese logic but foreign memory (pathway B) — so this comes down to US & allied production divided by pathway A. Since memory is what limits pathway A, we use Appendix B’s estimates of China’s memory production.

## Table A36: US AI chip production as a multiple of China’s at each year-end, counted three ways

| Year-end | By designer, B300e | By country of production, B300e | Vs. chips made entirely in China, B300e | By designer, bandwidth B300e | By country of manufacture, bandwidth B300e | Vs. chips made entirely in China, bandwidth B300e |
|---|---|---|---|---|---|---|
| **End-2023** | 30 | – | – | 31 | – | – |
| **End-2024** | 31 | 240 | – | 31 | 230 | – |
| **End-2025** | 29 | 150 | – | 24 | 120 | – |
| **End-2026** | 33 | 73 | 610 | 21 | 44 | 410 |

Memory is counted in production year. Made-in-China values here are simulation medians, so they differ slightly from the central values in Table A28.

## Table A37: Annual sales of China-made AI chips by memory source (pathways A and B), 2023 to 2026 (B300e and bandwidth B300e)

| Sales year | Pathway | B300e, low (p10) | B300e, median | B300e, high (p90) | Bandwidth B300e, low (p10) | Bandwidth B300e, median | Bandwidth B300e, high (p90) |
|---|---|---|---|---|---|---|---|
| **2026** | Made in China (A + B) | 170,000 | 305,000 | 480,000 | 310,000 | 557,000 | 920,000 |
| **2026** | A: Chinese logic, Chinese memory | 35,000 | 49,000 | 64,000 | 53,000 | 76,000 | 112,000 |
| **2026** | B: Chinese logic, imported memory | 120,000 | 256,000 | 430,000 | 230,000 | 481,000 | 840,000 |
| **2025** | Made in China (A + B) | 20,000 | 51,500 | 142,000 | 30,000 | 83,300 | 240,000 |
| **2025** | A: Chinese logic, Chinese memory | 1,100 | 1,900 | 3,300 | 2,200 | 3,600 | 5,900 |
| **2025** | B: Chinese logic, imported memory | 19,000 | 49,600 | 139,000 | 20,000 | 79,700 | 230,000 |
| **2024** | Made in China (A + B) | 3,000 | 11,200 | 36,000 | 5,000 | 18,100 | 59,000 |
| **2024** | A: Chinese logic, Chinese memory | 60 | 220 | 590 | 70 | 270 | 740 |
| **2024** | B: Chinese logic, imported memory | 3,000 | 11,000 | 36,000 | 4,000 | 17,800 | 58,000 |
| **2023** | Made in China (A + B) | <1 | 1,380 | 7,200 | <1 | 2,240 | 11,600 |
| **2023** | A: Chinese logic, Chinese memory | <1 | 28 | 117 | <1 | 34 | 146 |
| **2023** | B: Chinese logic, imported memory | <1 | 1,350 | 7,100 | <1 | 2,210 | 11,500 |

## AI chips by designer headquarters

Table A38 gives annual AI chip sales at central values. US-designed chips are TrendForce’s shipment totals without Huawei and Cambricon; Chinese-designed chips are the total for all Chinese designers in Table A28, with bandwidth B300e at 1.375 times their B300e for Huawei and Cambricon and 2.25 times for the other designers (1.58 and 2.58 for 2026). 2026 and 2027 are forecasts, and 2027 is TrendForce’s forecast under current export controls, which our end-2026 estimates do not use. For 2027, we convert B300e to bandwidth B300e with the chip-level ratings in Appendix G (Table G5), which reflect the 2027 chip mix. Table A40 adds these sales up from 2022 to each year-end: the chips sold to date, with no installation lag. Table A41 gives the chips our model counts as installed by each year-end, which start with 35% of 2022 sales and count 65% of each year’s sales by year-end (see the section on installation lag). There, Chinese-designed chips are the two Chinese-designed rows of Table A23, and we count all other chips as US-designed.

### Table A38: AI chip sales by designer headquarters, 2022 to 2027 (B300e and bandwidth B300e, central values)

| Year of sale | US designers, B300e | Chinese designers, B300e | US ÷ China | US designers, bandwidth B300e | Chinese designers, bandwidth B300e | US ÷ China, bandwidth B300e |
| --- | --- | --- | --- | --- | --- | --- |
| **2022** | 250,000 | 11,000 | 23 | 460,000 | 18,000 | 26 |
| **2023** | 590,000 | 15,000 | 39 | 930,000 | 24,000 | 38 |
| **2024** | 2,200,000 | 68,000 | 32 | 3,300,000 | 110,000 | 30 |
| **2025** | 6,300,000 | 220,000 | 28 | 7,100,000 | 360,000 | 20 |
| **2026 (forecast)** | 17,000,000 | 450,000 | 39 | 15,000,000 | 820,000 | 19 |
| **2027 (forecast)** | 47,000,000 | 1,100,000 | 42 | 36,000,000 | 2,200,000 | 16 |

Table A39 gives legal sales of US-designed chips to China, including legal RTX GPUs, as a share of the same year’s world AI chip sales in Table A38, at central values.

### Table A39: Legal AI chip sales to China as a share of world AI chip sales, 2023 to 2026 (B300e and bandwidth B300e, central values)

| Year of sale | Legal sales to China, B300e | World sales, B300e | Share | Legal sales to China, bandwidth B300e | World sales, bandwidth B300e | Share, bandwidth B300e |
| --- | --- | --- | --- | --- | --- | --- |
| **2023** | 57,300 | 610,000 | 9.4% | 72,100 | 950,000 | 7.6% |
| **2024** | 62,000 | 2,200,000 | 2.8% | 517,000 | 3,400,000 | 15% |
| **2025** | 49,000 | 6,600,000 | 0.7% | 348,000 | 7,400,000 | 4.7% |
| **2026 (forecast)** | 126,000 | 18,000,000 | 0.7% | 248,000 | 16,000,000 | 1.5% |

### Table A40: AI chips sold to date by designer headquarters at each year-end, all sales counted in the year they are made (B300e, share of world and multiple)

| Year-end | US designers, B300e | Chinese designers, B300e, median | Range (p10–p90) | Chinese share of world, median | Range (p10–p90) | US ÷ China, median |
| --- | --- | --- | --- | --- | --- | --- |
| **End-2022** | 250,000 | 11,300 | 8,000–15,500 | 4.3% | 2.9–6.5% | 22 |
| **End-2023** | 850,000 | 27,000 | 19,000–37,000 | 3.1% | 2.1–4.7% | 32 |
| **End-2024** | 3,000,000 | 95,000 | 68,000–131,000 | 3.1% | 2.1–4.7% | 31 |
| **End-2025** | 9,300,000 | 320,000 | 230,000–440,000 | 3.3% | 2.2–5.1% | 29 |
| **End-2026** | 27,000,000 | 770,000 | 550,000–1,060,000 | 2.8% | 1.9–4.3% | 34 |

### Table A41: AI chips installed to date by designer headquarters at each year-end (B300e and share of world)

| Year-end | US designers, B300e | Share of world | Chinese designers, B300e, median | Range (p10–p90) | Share of world, median | Range (p10–p90) |
| --- | --- | --- | --- | --- | --- | --- |
| **End-2023** | 470,000 | 97.0% | 15,000 | 10,000–20,000 | 3.0% | 1.9–4.4% |
| **End-2024** | 2,100,000 | 96.9% | 67,000 | 45,000–88,000 | 3.1% | 2.0–4.6% |
| **End-2025** | 7,000,000 | 96.6% | 250,000 | 160,000–330,000 | 3.4% | 2.2–5.0% |
| **End-2026** | 20,000,000 | 97.0% | 630,000 | 430,000–830,000 | 3.0% | 1.9–4.4% |

# Appendix C: Compute by chip type at end-2026, by company

From Appendix C: Chinese companies’ compute access.

The tables below split each company’s compute at end-2026 by chip type, in B300e and, where we estimate it, in number of chips. Each one is a copy of the last table on the company’s tab of the Appendix C spreadsheet, where the earlier tables show how we estimated each row and a second table gives the same split for end-2025.

## Table C3: ByteDance, compute by chip type at end-2026

| Chip type | B300 equivalents (B300e), median (range) | Bandwidth B300 equivalents | FP4 B300 equivalents | Number of chips |
|---|---|---|---|---|
| **NVIDIA A100s, A800s, and older GPUs** | 14k (8k–19k) | 30k (16k–39k) | 4.8k (2.7k–6.4k) | 120k (65k–150k) A100 equivalents |
| **NVIDIA H800** | 11k (2k–17k) | 11k (2k–18k) | 3.5k (800–5.5k) | 27k (6.2k–41k) |
| **NVIDIA H20 and AMD MI308** | 18k (6k–31k) | 150k (50k–260k) | 6k (2k–11k) | 290k (110k–490k) |
| **NVIDIA H200 (licensed)** | 5.5k (3.1k–9.9k) | 8.3k (4.7k–15.0k) | 1.8k (1.0k–3.3k) | 14k (8k–25k) |
| **Huawei and Cambricon chips** | 100k (30k–180k) | 140k (50k–270k) | 35k (13k–64k) | – |
| **Smuggled NVIDIA chips** | 50k (0–190k) | 60k (0–200k) | 30k (0–105k) | – |
| **Legal NVIDIA RTX GPUs** | 14k (1k–36k) | 24k (1k–61k) | 9k (0–24k) | – |
| **Rented from providers in China** | 13k (0–40k) | 21k (0–61k) | 6k (0–18k) | – |
| **Owned abroad** | 13k (4k–44k) | 60k (20k–210k) | 4.2k (1.4k–14.4k) | – |
| **Rented abroad** | 400k (170k–940k) | 430k (180k–1.01M) | 240k (100k–570k) | – |
| **Total** | **640k (400k–1.23M)** | **930k (580k–1.78M)** | **340k (210k–660k)** | – |

## Table C4: Alibaba, compute by chip type at end-2026

| Chip type | B300 equivalents (B300e), median (range) | Bandwidth B300 equivalents | FP4 B300 equivalents | Number of chips |
|---|---|---|---|---|
| **NVIDIA A100s, A800s, and older GPUs** | 10k (5k–15k) | 20k (10k–30k) | 3.3k (1.6k–4.8k) | 79k (41k–110k) A100 equivalents |
| **NVIDIA H800** | 8k (2k–16k) | 8k (2k–17k) | 2.5k (700–5.3k) | 19k (6.0k–39k) |
| **NVIDIA H20 and AMD MI308** | 16k (8k–26k) | 130k (60k–220k) | 5.4k (2.7k–8.6k) | 260k (130k–410k) |
| **NVIDIA H100 / H200 class, in China** | 32k (6k–82k) | 35k (6k–90k) | 11k (2k–28k) | 81k (16k–200k) |
| **NVIDIA H100 / H200 class, abroad** | 29k (8k–63k) | 30k (8k–66k) | 10k (2k–21k) | 72k (21k–160k) |
| **NVIDIA Blackwell (B200 / B300)** | 70k (10k–160k) | 70k (10k–170k) | 50k (10k–120k) | 76k (20k–170k) |
| **T-Head Zhenwu (810E and M890)** | 28k (9k–60k) | 180k (60k–380k) | 12k (4k–25k) | 500k (240k–640k) |
| **Huawei and Cambricon chips** | 31k (8k–56k) | 46k (12k–83k) | 11k (2k–20k) | – |
| **Legal NVIDIA RTX GPUs** | 7k (0–19k) | 12k (1k–32k) | 5k (0–13k) | – |
| **Rented from providers in mainland China** | 9k (1k–36k) | 14k (1k–55k) | 4k (0–16k) | – |
| **Total** | 240k (150k–410k) | **550k (350k–940k)** | **120k (70k–200k)** | – |

## Table C5: Tencent, compute by chip type at end-2026

| Chip type | B300 equivalents (B300e), median (range) | Bandwidth B300 equivalents | FP4 B300 equivalents | Number of chips |
| --- | --- | --- | --- | --- |
| **NVIDIA A100s, A800s, and older GPUs** | 10k (5k–15k) | 20k (10k–30k) | 3.2k (1.6k–4.8k) | 77k (40k–120k) A100 equivalents |
| **NVIDIA H800** | 12k (4k–21k) | 13k (4k–22k) | 4.1k (1.5k–7.0k) | 31k (12k–52k) |
| **NVIDIA H20 and AMD MI308** | 25k (12k–38k) | 210k (100k–310k) | 8k (4k–13k) | 400k (200k–600k) |
| **NVIDIA H200** | 5.6k (3.2k–10.2k) | 8k (4k–16k) | 1.9k (1.0k–3.4k) | 14k (8.1k–26k) |
| **Huawei and Cambricon chips** | 43k (15k–91k) | 60k (20k–140k) | 15k (5k–33k) | – |
| **Smuggled NVIDIA chips** | 50k (0–190k) | 60k (0–200k) | 30k (0–105k) | – |
| **Legal NVIDIA RTX GPUs** | 7k (0–19k) | 12k (0–31k) | 5k (0–13k) | – |
| **Enflame (i20 / S60)** | 26k (10k–36k) | 22k (9k–30k) | 8.8k (3.6k–11.9k) | 270k (110k–370k) |
| **Rented from providers in China** | 21k (4k–95k) | 32k (6k–146k) | 9k (1k–42k) | – |
| **Rented abroad: Datasection and unreported rentals** | 10k (0–22k) | 11k (0–26k) | 5k (0–12k) | – |
| **Total** | 210k (130k–400k) | **450k (280k–840k)** | **91k (57k–172k)** | – |

## Table C6: DeepSeek, compute by chip type at end-2026

| Chip type | B300 equivalents (B300e), median (range) | Bandwidth B300 equivalents | FP4 B300 equivalents | Number of chips |
| --- | --- | --- | --- | --- |
| **NVIDIA H800** | 3.7k (1.3k–5.1k) | 4.0k (1.4k–5.4k) | 1.2k (400–1.7k) | 9.5k (3.4k–13k) |
| **NVIDIA H20 and AMD MI308** | 1.7k (200–2.4k) | 14k (2k–20k) | 550 (90–780) | 28k (4.7k–39k) H20 equivalents |
| **NVIDIA A100 (from its parent, High-Flyer)** | 1.2k | 2.5k | 420 | 10k |
| **Smuggled NVIDIA chips bought before 2026** | 2.6k (200–4.7k) | 2.8k (200–5.0k) | 900 (0–1.6k) | – |
| **Huawei and Cambricon chips installed before 2026** | 2.3k (500–6.8k) | 3.1k (600–9.4k) | 800 (100–2.3k) | – |
| **Smuggled NVIDIA chips bought in China in 2026** | 4.3k (1.5k–9.4k) | 4.6k (1.6k–10.1k) | 3.5k (1.2k–7.6k) | 4.8k (1.7k–10k) B200 equivalents |
| **Huawei Ascend 950DT** | 500 (0–2.5k) | 1.7k (100–8.1k) | 340 (30–1.7k) | 3.4k (340–16k) |
| **Smuggled NVIDIA Blackwells leased from data center companies** | 19k (6k–45k) | 20k (6k–48k) | 14k (4k–33k) | 21k (6.9k–50k) |
| **Total** | 35k (20k–64k) | **53k (31k–96k)** | **22k (12k–39k)** | – |

## Table C7: Moonshot, compute by chip type at end-2026

| Chip type | B300 equivalents (B300e), median (range) | Bandwidth B300 equivalents | FP4 B300 equivalents | Number of chips |
| --- | --- | --- | --- | --- |
| **NVIDIA H800 / H100 / H200 class, in China or abroad (possibly including smuggled H100s)** | 24k (11k–47k) | 29k (13k–57k) | 8k (3k–16k) | 61k (28k–120k) |
| **NVIDIA H20** | 2.1k (500–5.9k) | 18k (4k–50k) | 700 (100–2.0k) | 36k (8.7k–100k) |
| **NVIDIA Blackwell (B200 / B300), abroad or in China** | 7k (1k–19k) | 7k (1k–20k) | 6k (1k–16k) | 7.3k (1.4k–21k) |
| **Total** | 33k (16k–65k) | **54k (27k–106k)** | **14k (7k–28k)** | – |

## Table C8: Zhipu (Z.ai), compute by chip type at end-2026

| Chip type | B300 equivalents (B300e), median (range) | Bandwidth B300 equivalents | FP4 B300 equivalents | Number of chips |
| --- | --- | --- | --- | --- |
| **NVIDIA H800 / H100 class, rented in China (possibly including smuggled H100s)** | 9k (3k–21k) | 10k (3k–22k) | 3.2k (1.1k–6.8k) | 24k (8.4k–51k) |
| **Chinese chips** | 31k (10k–73k) | 42k (14k–97k) | 10k (3k–25k) | 210k (73k–480k) Ascend 910B equivalents |
| **NVIDIA Blackwell (B200 / B300), rented abroad or in China** | 2.5k (0–11.0k) | 2.6k (0–11.3k) | 2.1k (0–9.2k) | 2.8k (100–12k) |
| **Servers Zhipu owns or leases, mostly NVIDIA A800-class** | 900 (300–1.6k) | 1.7k (800–3.1k) | 280 (130–510) | 6.8k (3.2k–12k) A800 equivalents |
| **Total** | 44k (23k–91k) | **56k (29k–115k)** | **16k (8k–33k)** | – |

## Table C9: MiniMax, compute by chip type at end-2026

| Chip type | B300 equivalents (B300e), median (range) | Bandwidth B300 equivalents | FP4 B300 equivalents | Number of chips |
| --- | --- | --- | --- | --- |
| **NVIDIA H800 / H100 / H200 class** | 22k (11k–34k) | 26k (13k–40k) | 7.3k (3.7k–11.2k) | 55k (29k–85k) |
| **NVIDIA H20** | 1.8k (200–4.3k) | 15k (1k–36k) | 600 (0–1.5k) | 30k (3.9k–72k) |
| **Chinese chips** | 5k (0–14k) | 6k (0–19k) | 1.5k (0–4.6k) | 30k (0–91k) Ascend 910B equivalents |
| **Servers MiniMax owns, mostly Huawei Ascend** | 1.8k (1.0k–3.1k) | 2.4k (1.3k–4.1k) | 600 (330–1.1k) | 6.0k (3.3k–10k) Ascend 910C equivalents |
| **NVIDIA Blackwell (B200 / B300), rented abroad or in China** | 8k (2k–19k) | 9k (2k–21k) | 6k (1k–14k) | 8.9k (2.3k–21k) |
| **Total** | 38k (24k–58k) | **58k (37k–88k)** | **16k (10k–24k)** | – |

Source: Appendix C spreadsheet, last table on each company tab, read December 2, 2026. Ranges are 80% intervals. Bandwidth and FP4 B300e, read December 2, 2026, are each row’s B300e times that chip type’s factor (tab with other chip metrics, Tables 1 and 2); rows that mix chip types use the mix’s average factor. Medians are rounded to add to total.

# Appendix G: Tables G1 to G3, results by scenario and year-end

From Appendix G: 2027–2030 US-China projections across three export control scenarios.

**Table G1 to Table G3 give the results for each case at every year-end.** Each cell shows the median and the 80% interval on three measures: 8-bit B300e, FP4 B300e, and memory-bandwidth (MemBW) B300e.[144]

## Table G1: No new controls. China's compute by pathway, US compute, and the US advantage at each year-end (B300e; median, with 80% interval)

| No new controls | | End-2026 | End-2027 | End-2028 | End-2029 | End-2030 |
|---|---|---|---|---|---|---|
| **A. Domestic chipmaking of logic and memory** | 8-bit | **34k** (25–44k) | **310k** (200–450k) | **1.2M** (500k–2.0M) | **4.8M** (2.2–8.0M) | **19M** (9–33M) |
| | FP4 | **12.1k** (8.8–15.7k) | **270k** (160–420k) | **1.2M** (400k–2.2M) | **5.5M** (2.3–9.7M) | **23M** (10–41M) |
| | MemBW | **53k** (38–78k) | **400k** (270–570k) | **1.5M** (800k–2.3M) | **5.7M** (3.1–8.6M) | **19M** (10–31M) |
| **B. Memory imports with logic made in China** | 8-bit | **270k** (150–390k) | **820k** (530k–1.13M) | **1.5M** (800k–2.2M) | **2.4M** (1.2–3.8M) | **3.6M** (1.6–6.2M) |
| | FP4 | **90k** (50–140k) | **360k** (220–500k) | **800k** (400k–1.2M) | **1.6M** (700k–2.8M) | **3.1M** (1.2–5.9M) |
| | MemBW | **480k** (260–720k) | **1.7M** (1.0–2.4M) | **3.5M** (1.9–5.2M) | **5.8M** (2.8–9.5M) | **9M** (3–17M) |
| **A + B. Chips made in China** | 8-bit | **300k** (190–420k) | **1.13M** (780k–1.50M) | **2.7M** (1.6–3.9M) | **7.2M** (4.0–11.0M) | **22M** (11–37M) |
| | FP4 | **110k** (60–150k) | **630k** (410–860k) | **2.0M** (1.0–3.1M) | **7.1M** (3.6–11.7M) | **26M** (13–45M) |
| | MemBW | **530k** (330–740k) | **2.1M** (1.4–2.8M) | **5.0M** (3.2–6.9M) | **12M** (7–17M) | **29M** (17–43M) |
| **C. Foreign foundry for logic and memory** | 8-bit | **330k** (210–460k) | **420k** (240–580k) | **470k** (270–650k) | **520k** (300–770k) | **590k** (330–950k) |
| | FP4 | **120k** (70–170k) | **160k** (90–240k) | **190k** (100–280k) | **220k** (120–350k) | **250k** (130–460k) |
| | MemBW | **560k** (340–800k) | **750k** (420k–1.07M) | **900k** (400k–1.3M) | **1.0M** (500k–1.6M) | **1.2M** (600k–2.0M) |
| **D. Legal US chip sales** | 8-bit | **280k** (190–370k) | **680k** (480–980k) | **1.3M** (700k–2.2M) | **2.3M** (1.1–4.5M) | **4.3M** (1.8–9.0M) |
| | FP4 | **119k** (83–158k) | **310k** (220–460k) | **680k** (380k–1.21M) | **1.4M** (600k–2.8M) | **2.7M** (1.0–5.8M) |
| | MemBW | **1.16M** (790k–1.46M) | **1.8M** (1.3–2.4M) | **2.7M** (1.8–4.1M) | **4.2M** (2.3–7.3M) | **7M** (3–14M) |
| **E. Smuggling of US chips** | 8-bit | **550k** (230k–1.06M) | **1.2M** (600k–1.9M) | **2.5M** (1.3–4.2M) | **5.1M** (2.6–8.7M) | **10M** (4–17M) |
| | FP4 | **330k** (130–630k) | **800k** (400k–1.3M) | **1.8M** (900k–3.0M) | **3.6M** (1.7–6.4M) | **7M** (3–13M) |
| | MemBW | **600k** (200k–1.2M) | **1.2M** (600k–1.9M) | **2.3M** (1.2–3.9M) | **4.6M** (2.3–7.9M) | **8M** (3–16M) |
| **F. Remote access of US chips** | 8-bit | **670k** (340k–1.04M) | **1.3M** (700k–2.0M) | **2.7M** (1.6–4.2M) | **4.9M** (2.7–7.7M) | **7.8M** (4.2–12.8M) |
| | FP4 | **410k** (210–650k) | **900k** (500k–1.4M) | **1.9M** (1.0–3.1M) | **3.4M** (1.8–5.7M) | **5.5M** (2.9–9.5M) |
| | MemBW | **690k** (360k–1.08M) | **1.2M** (700k–1.8M) | **2.4M** (1.4–3.7M) | **4.1M** (2.3–6.6M) | **6.5M** (3.5–11.0M) |

[144] By end-2030, the US FP4 advantages are 30–45% smaller than the FP8 ones with no new controls. Most chips added after 2026 on either side, including NVIDIA's Rubin and Huawei's Ascend 950 and 960, have 2× the dense FP4 FLOP/s vs. dense FP8 FLOP/s. For the B300, it is 3×. At 2×, chips count as about two-thirds of an FP4 B300e per 8-bit B300e. Huawei's roadmap gives the Ascend 970 and 980 about four times their 8-bit rate in FP4 (1.30 FP4 B300e per 8-bit B300e), which we apply to half of the chips with HBM made in China in 2029 and to all of them in 2030. The Chinese versions without HBM, which rise from 40% of the chips made in China in 2028 to 80% in 2030 with no new controls, count as 1.16 in 2027, because most of them are Ascend 960PRs, which have twice the 960DT's FP4 performance, and as 1.30 from 2028. In memory bandwidth the advantages are 35–40% smaller, because Chinese chips with HBM carry about three and a half times as much memory bandwidth per 8-bit B300e as Rubin-class chips do (Table G5).

| No new controls | | End-2026 | End-2027 | End-2028 | End-2029 | End-2030 |
| --- | --- | --- | --- | --- | --- | --- |
| **Installed in China (A–E)** | 8-bit | **1.5M** (1.0–2.1M) | **3.4M** (2.6–4.3M) | **7.0M** (5.2–9.3M) | **15M** (10–22M) | **37M** (24–56M) |
| | FP4 | **670k** (470–980k) | **1.9M** (1.4–2.5M) | **4.6M** (3.2–6.5M) | **12M** (8–19M) | **36M** (22–57M) |
| | MemBW | **2.9M** (2.1–3.7M) | **5.8M** (4.7–7.1M) | **10.9M** (8.4–13.8M) | **21M** (15–29M) | **46M** (32–64M) |
| **All six pathways (A–F)** | 8-bit | **2.1M** (1.4–2.9M) | **4.7M** (3.8–5.9M) | **9.7M** (7.6–12.5M) | **20M** (15–27M) | **45M** (31–64M) |
| | FP4 | **1.1M** (700k–1.6M) | **2.8M** (2.1–3.6M) | **6.5M** (4.9–8.7M) | **16M** (11–23M) | **41M** (27–63M) |
| | MemBW | **3.5M** (2.6–4.5M) | **7.0M** (5.8–8.5M) | **13.2M** (10.6–16.5M) | **25M** (19–34M) | **52M** (38–72M) |
| **Top five Chinese AI developers' average use** | 8-bit | **130k** (70–220k) | **290k** (180–460k) | **780k** (530k–1.16M) | **1.9M** (1.1–2.9M) | **4.8M** (2.4–7.8M) |
| | FP4 | **64k** (37–109k) | **160k** (100–270k) | **500k** (330–770k) | **1.4M** (800k–2.3M) | **4.2M** (2.1–7.3M) |
| | MemBW | **220k** (140–360k) | **430k** (280–680k) | **1.07M** (740k–1.56M) | **2.4M** (1.4–3.7M) | **5.6M** (2.9–8.8M) |
| **US: installed compute** | 8-bit | **16M** (11–21M) | **42M** (35–50M) | **88M** (73–102M) | **155M** (126–189M) | **250M** (190–330M) |
| | FP4 | **10.0M** (7.1–12.9M) | **27M** (22–32M) | **56M** (46–67M) | **99M** (79–124M) | **160M** (120–220M) |
| | MemBW | **16M** (11–21M) | **37M** (30–44M) | **71M** (59–84M) | **123M** (98–153M) | **190M** (140–260M) |
| **US: compute use** | 8-bit | **17M** (12–22M) | **45M** (37–53M) | **97M** (82–112M) | **172M** (141–208M) | **280M** (210–370M) |
| | FP4 | **10.8M** (7.9–13.8M) | **29M** (24–34M) | **62M** (52–73M) | **110M** (88–137M) | **180M** (130–240M) |
| | MemBW | **17M** (12–23M) | **39M** (31–46M) | **78M** (64–91M) | **134M** (107–167M) | **210M** (150–290M) |
| **US advantage, production** | 8-bit | **73×** (44–115×) | **50×** (35–73×) | **46×** (30–73×) | **32×** (19–55×) | **17×** (9–31×) |
| | FP4 | **120×** (80–200×) | **57×** (39–88×) | **42×** (24–73×) | **21×** (11–39×) | **9×** (5–18×) |
| | MemBW | **44×** (27–70×) | **24×** (17–35×) | **20×** (14–32×) | **16×** (10–25×) | **10×** (6–17×) |
| **US advantage, installed capacity** | 8-bit | **11×** (7–17×) | **12.5×** (9.1–16.7×) | **13×** (9–18×) | **10.4×** (6.9–15.3×) | **6.8×** (4.2–10.9×) |
| | FP4 | **15×** (9–23×) | **14×** (10–20×) | **12×** (8–18×) | **8.2×** (5.1–12.9×) | **4.5×** (2.6–7.7×) |
| | MemBW | **5.6×** (3.6–8.3×) | **6.3×** (4.7–8.3×) | **6.6×** (4.8–9.0×) | **5.8×** (3.9–8.4×) | **4.3×** (2.7–6.7×) |
| **US advantage, use** | 8-bit | **8.1×** (5.2–12.1×) | **9.5×** (7.2–12.4×) | **9.9×** (7.4–13.1×) | **8.6×** (6.1–11.9×) | **6.2×** (4.1–9.2×) |
| | FP4 | **10×** (6–16×) | **10.4×** (7.7–13.9×) | **9.5×** (6.8–13.1×) | **7.0×** (4.7–10.2×) | **4.3×** (2.6–6.8×) |
| | MemBW | **4.9×** (3.3–7.0×) | **5.5×** (4.2–7.1×) | **5.9×** (4.4–7.7×) | **5.3×** (3.7–7.4×) | **4.1×** (2.7–6.1×) |

## Table G2: Targeted controls. China's compute by pathway, US compute, and the US advantage at each year-end (B300e; median, with 80% interval)

| Targeted controls | | End-2026 | End-2027 | End-2028 | End-2029 | End-2030 |
| --- | --- | --- | --- | --- | --- | --- |
| **A. Domestic chipmaking of logic and memory** | 8-bit | **34k** (25–44k) | **530k** (320–770k) | **1.6M** (800k–2.5M) | **3.8M** (1.8–6.4M) | **9M** (3–17M) |
| | FP4 | **12.1k** (8.8–15.7k) | **540k** (290–810k) | **1.7M** (800k–2.8M) | **4.3M** (1.9–7.6M) | **11M** (4–20M) |
| | MemBW | **53k** (38–78k) | **590k** (380–820k) | **1.7M** (1.0–2.6M) | **4.2M** (2.2–6.6M) | **9M** (4–16M) |
| **B. Memory imports with logic made in China** | 8-bit | **270k** (150–390k) | **560k** (340–780k) | **750k** (450k–1.09M) | **900k** (500k–1.5M) | **1.2M** (600k–2.1M) |
| | FP4 | **90k** (50–140k) | **230k** (140–320k) | **340k** (190–520k) | **510k** (250–890k) | **800k** (300k–1.7M) |
| | MemBW | **480k** (260–720k) | **1.1M** (600k–1.6M) | **1.6M** (900k–2.4M) | **2.1M** (1.0–3.4M) | **2.8M** (1.3–5.1M) |
| **A + B. Chips made in China** | 8-bit | **300k** (190–420k) | **1.09M** (750k–1.44M) | **2.3M** (1.4–3.4M) | **4.7M** (2.5–7.5M) | **10M** (4–18M) |
| | FP4 | **110k** (60–150k) | **760k** (470k–1.07M) | **2.0M** (1.0–3.2M) | **4.9M** (2.3–8.3M) | **12M** (5–21M) |
| | MemBW | **530k** (330–740k) | **1.7M** (1.1–2.3M) | **3.3M** (2.2–4.6M) | **6.3M** (3.9–9.2M) | **12M** (6–19M) |
| **C. Foreign foundry for logic and memory** | 8-bit | **330k** (210–460k) | **410k** (230–570k) | **430k** (250–600k) | **450k** (260–630k) | **480k** (270–660k) |
| | FP4 | **120k** (70–170k) | **160k** (80–230k) | **170k** (90–250k) | **180k** (100–260k) | **190k** (110–290k) |
| | MemBW | **560k** (340–800k) | **730k** (400k–1.04M) | **780k** (440k–1.11M) | **830k** (470k–1.18M) | **900k** (500k–1.3M) |
| **D. Legal US chip sales** | 8-bit | **280k** (190–370k) | **580k** (380–880k) | **1.1M** (600k–2.1M) | **2.1M** (900k–4.3M) | **4.2M** (1.6–8.8M) |
| | FP4 | **119k** (83–158k) | **280k** (180–450k) | **630k** (310k–1.20M) | **1.3M** (500k–2.7M) | **2.6M** (1.0–5.7M) |
| | MemBW | **1.16M** (790k–1.46M) | **1.6M** (1.1–2.3M) | **2.4M** (1.5–3.8M) | **3.9M** (2.1–7.1M) | **7M** (3–14M) |

| Targeted controls | | End-2026 | End-2027 | End-2028 | End-2029 | End-2030 |
|---|---|---|---|---|---|---|
| **E. Smuggling of US chips** | 8-bit | **550k** (230k–1.06M) | **1.0M** (500k–1.7M) | **1.7M** (900k–2.9M) | **3.1M** (1.4–5.3M) | **5.4M** (2.3–9.8M) |
| | FP4 | **330k** (130–630k) | **650k** (330k–1.07M) | **1.2M** (600k–2.0M) | **2.1M** (900k–3.9M) | **3.8M** (1.6–7.2M) |
| | MemBW | **600k** (200k–1.2M) | **1.0M** (500k–1.7M) | **1.6M** (800k–2.7M) | **2.8M** (1.3–4.9M) | **4.8M** (2.1–8.8M) |
| **F. Remote access of US chips** | 8-bit | **670k** (340k–1.04M) | **780k** (500k–1.15M) | **1.2M** (600k–1.9M) | **1.7M** (900k–3.0M) | **2.6M** (1.3–4.7M) |
| | FP4 | **410k** (210–650k) | **490k** (310–750k) | **770k** (430k–1.29M) | **1.2M** (600k–2.2M) | **1.8M** (800k–3.4M) |
| | MemBW | **690k** (360k–1.08M) | **760k** (500k–1.11M) | **1.1M** (600k–1.7M) | **1.6M** (900k–2.7M) | **2.2M** (1.2–4.1M) |
| **Installed in China (A–E)** | 8-bit | **1.5M** (1.0–2.1M) | **3.1M** (2.4–3.9M) | **5.6M** (4.1–7.5M) | **10.4M** (7.2–14.9M) | **20M** (13–31M) |
| | FP4 | **670k** (470–980k) | **1.9M** (1.3–2.5M) | **4.0M** (2.7–5.6M) | **8.5M** (5.5–12.9M) | **18M** (11–30M) |
| | MemBW | **2.9M** (2.1–3.7M) | **5.0M** (4.1–6.2M) | **8.2M** (6.4–10.5M) | **14M** (10–19M) | **25M** (17–37M) |
| **All six pathways (A–F)** | 8-bit | **2.1M** (1.4–2.9M) | **3.8M** (3.1–4.8M) | **6.8M** (5.2–8.8M) | **12.1M** (8.9–17.0M) | **23M** (15–34M) |
| | FP4 | **1.1M** (700k–1.6M) | **2.4M** (1.8–3.0M) | **4.8M** (3.5–6.5M) | **9.7M** (6.6–14.3M) | **20M** (12–32M) |
| | MemBW | **3.5M** (2.6–4.5M) | **5.8M** (4.8–7.0M) | **9.3M** (7.5–11.7M) | **15M** (11–21M) | **27M** (19–39M) |
| **Top five Chinese AI developers' average use** | 8-bit | **130k** (70–220k) | **230k** (150–380k) | **540k** (370–820k) | **1.1M** (600k–1.8M) | **2.4M** (1.2–4.1M) |
| | FP4 | **64k** (37–109k) | **140k** (80–230k) | **370k** (240–570k) | **900k** (400k–1.5M) | **2.0M** (1.0–3.7M) |
| | MemBW | **220k** (140–360k) | **360k** (230–560k) | **750k** (520k–1.10M) | **1.5M** (800k–2.3M) | **2.9M** (1.5–4.7M) |
| **US: installed compute** | 8-bit | **16M** (11–21M) | **44M** (36–51M) | **92M** (77–105M) | **162M** (134–196M) | **260M** (200–340M) |
| | FP4 | **10.0M** (7.1–12.9M) | **28M** (23–33M) | **59M** (49–69M) | **104M** (84–129M) | **170M** (120–230M) |
| | MemBW | **16M** (11–21M) | **38M** (31–44M) | **74M** (62–87M) | **128M** (103–159M) | **200M** (150–270M) |
| **US: compute use** | 8-bit | **17M** (12–22M) | **46M** (39–54M) | **101M** (86–115M) | **180M** (150–215M) | **290M** (220–380M) |
| | FP4 | **10.8M** (7.9–13.8M) | **30M** (25–35M) | **64M** (54–75M) | **115M** (93–142M) | **190M** (140–250M) |
| | MemBW | **17M** (12–23M) | **40M** (32–47M) | **81M** (68–94M) | **141M** (113–174M) | **220M** (170–300M) |
| **US advantage, production** | 8-bit | **73×** (44–115×) | **53×** (38–77×) | **55×** (36–86×) | **50×** (29–87×) | **39×** (20–76×) |
| | FP4 | **120×** (80–200×) | **49×** (33–78×) | **41×** (24–73×) | **32×** (17–62×) | **22×** (11–46×) |
| | MemBW | **44×** (27–70×) | **30×** (22–44×) | **31×** (21–46×) | **29×** (18–47×) | **25×** (14–44×) |
| **US advantage, installed capacity** | 8-bit | **11×** (7–17×) | **14×** (10–19×) | **16×** (12–23×) | **16×** (10–23×) | **13×** (8–21×) |
| | FP4 | **15×** (9–23×) | **15×** (11–21×) | **15×** (10–22×) | **12×** (8–20×) | **9×** (5–16×) |
| | MemBW | **5.6×** (3.6–8.3×) | **7.5×** (5.6–9.7×) | **9.1×** (6.7–12.1×) | **9.3×** (6.3–13.4×) | **8.4×** (5.2–13.0×) |
| **US advantage, use** | 8-bit | **8.1×** (5.2–12.1×) | **12.0×** (9.1–15.6×) | **15×** (11–20×) | **15×** (10–21×) | **13×** (8–20×) |
| | FP4 | **10×** (6–16×) | **12.6×** (9.4–16.8×) | **13×** (10–19×) | **12×** (8–18×) | **9×** (6–15×) |
| | MemBW | **4.9×** (3.3–7.0×) | **6.8×** (5.2–8.8×) | **8.7×** (6.5–11.4×) | **9.1×** (6.3–12.8×) | **8.4×** (5.3–12.7×) |

## Table G3: Comprehensive controls. China's compute by pathway, US compute, and the US advantage at each year-end (B300e; median, with 80% interval)

| Comprehensive controls | | End-2026 | End-2027 | End-2028 | End-2029 | End-2030 |
|---|---|---|---|---|---|---|
| **A. Domestic chipmaking of logic and memory** | 8-bit | **34k** (25–44k) | **260k** (100–450k) | **400k** (130–730k) | **500k** (100k–1.3M) | **1.0M** (100k–3.9M) |
| | FP4 | **12.1k** (8.8–15.7k) | **240k** (60–460k) | **390k** (100–760k) | **500k** (100k–1.4M) | **1.0M** (100k–4.8M) |
| | MemBW | **53k** (38–78k) | **310k** (150–500k) | **460k** (190–800k) | **600k** (200k–1.4M) | **1.1M** (200k–3.9M) |
| **B. Memory imports with logic made in China** | 8-bit | **270k** (150–390k) | **500k** (310–710k) | **580k** (350–830k) | **600k** (360–860k) | **630k** (370–930k) |
| | FP4 | **90k** (50–140k) | **200k** (120–280k) | **240k** (140–350k) | **250k** (150–390k) | **280k** (150–480k) |
| | MemBW | **480k** (260–720k) | **1.0M** (500k–1.4M) | **1.1M** (700k–1.7M) | **1.2M** (700k–1.8M) | **1.3M** (700k–2.0M) |
| **A + B. Chips made in China** | 8-bit | **300k** (190–420k) | **760k** (510k–1.05M) | **980k** (630k–1.41M) | **1.1M** (600k–1.9M) | **1.6M** (600k–4.7M) |
| | FP4 | **110k** (60–150k) | **440k** (250–670k) | **620k** (320k–1.03M) | **800k** (300k–1.7M) | **1.3M** (300k–5.2M) |
| | MemBW | **530k** (330–740k) | **1.3M** (800k–1.8M) | **1.6M** (1.0–2.3M) | **1.8M** (1.1–2.9M) | **2.3M** (1.1–5.5M) |
| **HBM controls alone (options 4 and 5)** | 8-bit | **300k** (190–420k) | **1.13M** (780k–1.50M) | **2.7M** (1.6–3.9M) | **7.2M** (4.0–11.0M) | **22M** (11–37M) |
| | MemBW | **530k** (330–740k) | **1.6M** (1.1–2.2M) | **3.5M** (2.3–4.7M) | **8.3M** (5.3–11.8M) | **23M** (13–35M) |
| **C. Foreign foundry for logic and memory** | 8-bit | **330k** (210–460k) | **400k** (220–570k) | **410k** (230–580k) | **420k** (230–580k) | **410k** (230–580k) |
| | FP4 | **120k** (70–170k) | **150k** (80–230k) | **160k** (80–240k) | **160k** (80–240k) | **160k** (80–240k) |
| | MemBW | **560k** (340–800k) | **710k** (390k–1.03M) | **730k** (410k–1.06M) | **740k** (410k–1.06M) | **740k** (410k–1.06M) |
| **D. Legal US chip sales** | 8-bit | **280k** (190–370k) | **380k** (270–500k) | **410k** (300–530k) | **420k** (300–530k) | **410k** (300–530k) |
| | FP4 | **119k** (83–158k) | **160k** (110–210k) | **170k** (120–220k) | **170k** (120–220k) | **170k** (120–220k) |
| | MemBW | **1.16M** (790k–1.46M) | **1.3M** (900k–1.8M) | **1.4M** (900k–1.8M) | **1.4M** (900k–1.8M) | **1.4M** (900k–1.8M) |
| **E. Smuggling of US chips** | 8-bit | **550k** (230k–1.06M) | **800k** (400k–1.5M) | **1.0M** (500k–1.7M) | **1.1M** (600k–1.8M) | **1.3M** (700k–2.1M) |
| | FP4 | **330k** (130–630k) | **540k** (260–910k) | **660k** (350k–1.07M) | **760k** (410k–1.21M) | **900k** (400k–1.4M) |
| | MemBW | **600k** (200k–1.2M) | **900k** (400k–1.5M) | **1.0M** (500k–1.7M) | **1.1M** (600k–1.9M) | **1.3M** (700k–2.1M) |
| **F. Remote access of US chips** | 8-bit | **670k** (340k–1.04M) | **400k** (240–630k) | **410k** (240–670k) | **420k** (230–750k) | **450k** (240–850k) |
| | FP4 | **410k** (210–650k) | **250k** (150–400k) | **250k** (140–420k) | **260k** (140–470k) | **270k** (140–550k) |
| | MemBW | **690k** (360k–1.08M) | **410k** (250–630k) | **410k** (250–670k) | **430k** (240–740k) | **460k** (240–830k) |
| **Installed in China (A–E)** | 8-bit | **1.5M** (1.0–2.1M) | **2.4M** (1.8–3.1M) | **2.8M** (2.1–3.6M) | **3.1M** (2.3–4.2M) | **3.7M** (2.5–6.9M) |
| | FP4 | **670k** (470–980k) | **1.28M** (930k–1.73M) | **1.6M** (1.1–2.2M) | **1.9M** (1.2–2.9M) | **2.5M** (1.4–6.5M) |
| | MemBW | **2.9M** (2.1–3.7M) | **4.2M** (3.3–5.2M) | **4.7M** (3.8–5.8M) | **5.1M** (4.0–6.4M) | **5.8M** (4.2–9.0M) |
| **All six pathways (A–F)** | 8-bit | **2.1M** (1.4–2.9M) | **2.8M** (2.2–3.5M) | **3.2M** (2.5–4.1M) | **3.5M** (2.7–4.7M) | **4.2M** (2.9–7.4M) |
| | FP4 | **1.1M** (700k–1.6M) | **1.53M** (1.17–2.01M) | **1.9M** (1.4–2.5M) | **2.1M** (1.5–3.2M) | **2.7M** (1.6–6.8M) |
| | MemBW | **3.5M** (2.6–4.5M) | **4.6M** (3.7–5.6M) | **5.1M** (4.2–6.3M) | **5.5M** (4.4–6.9M) | **6.2M** (4.7–9.5M) |
| **Top five Chinese AI developers' average use** | 8-bit | **130k** (70–220k) | **170k** (100–280k) | **260k** (170–380k) | **330k** (200–510k) | **460k** (230–860k) |
| | FP4 | **64k** (37–109k) | **90k** (56–148k) | **140k** (90–220k) | **190k** (110–330k) | **290k** (130–730k) |
| | MemBW | **220k** (140–360k) | **280k** (180–450k) | **410k** (290–600k) | **520k** (320–770k) | **680k** (360k–1.14M) |
| **US: installed compute** | 8-bit | **16M** (11–21M) | **44M** (37–52M) | **93M** (79–107M) | **167M** (138–200M) | **270M** (210–350M) |
| | FP4 | **10.0M** (7.1–12.9M) | **28M** (23–33M) | **60M** (50–70M) | **107M** (86–132M) | **170M** (130–230M) |
| | MemBW | **16M** (11–21M) | **38M** (31–45M) | **76M** (63–88M) | **131M** (106–162M) | **210M** (160–280M) |
| **US: compute use** | 8-bit | **17M** (12–22M) | **47M** (39–55M) | **103M** (88–117M) | **185M** (155–221M) | **300M** (230–390M) |
| | FP4 | **10.8M** (7.9–13.8M) | **30M** (25–35M) | **66M** (56–77M) | **119M** (96–146M) | **190M** (140–260M) |
| | MemBW | **17M** (12–23M) | **40M** (33–48M) | **83M** (70–97M) | **146M** (118–179M) | **230M** (170–310M) |

| Comprehensive controls | | End-2026 | End-2027 | End-2028 | End-2029 | End-2030 |
|---|---|---|---|---|---|---|
| **US advantage, production** | 8-bit | **73×** (44–115×) | **76×** (53–113×) | **130×** (90–200×) | **210×** (110–350×) | **260×** (80–550×) |
| | FP4 | **120×** (80–200×) | **86×** (53–146×) | **130×** (80–250×) | **200×** (80–430×) | **220×** (40–680×) |
| | MemBW | **44×** (27–70×) | **40×** (28–59×) | **64×** (44–95×) | **100×** (60–160×) | **130×** (50–250×) |
| **US advantage, installed capacity** | 8-bit | **11×** (7–17×) | **19×** (14–25×) | **33×** (25–45×) | **54×** (38–76×) | **73×** (38–115×) |
| | FP4 | **15×** (9–23×) | **22×** (15–31×) | **37×** (26–54×) | **58×** (35–89×) | **70×** (30–130×) |
| | MemBW | **5.6×** (3.6–8.3×) | **9.1×** (6.9–11.9×) | **16×** (12–21×) | **26×** (19–36×) | **36×** (22–55×) |
| **US advantage, use** | 8-bit | **8.1×** (5.2–12.1×) | **17×** (13–22×) | **32×** (24–42×) | **52×** (38–71×) | **71×** (39–109×) |
| | FP4 | **10×** (6–16×) | **20×** (14–27×) | **35×** (25–49×) | **55×** (35–82×) | **70×** (30–120×) |
| | MemBW | **4.9×** (3.3–7.0×) | **8.8×** (6.7–11.4×) | **16×** (12–21×) | **26×** (19–36×) | **37×** (23–55×) |

# Appendix G: Table G4, model inputs by year

From Appendix G: 2027–2030 US-China projections across three export control scenarios.

## Table G4: Model inputs by year (median, with 80% interval)

| Input | 2027 | 2028 | 2029 | 2030 |
|---|---|---|---|---|
| **US. US-designed chips sold worldwide, before losses to Pathways B and C (B300e)** | 47M (42–52M) | 76M (66–89M) | 108M (87–147M) | 150M (100–240M) |
| **Share of the compute added outside China that the US installs** | 82% (70–87%) | 76% (63–84%) | 76% (62–85%) | 76% (61–86%) |
| **Share of the compute installed outside China that US companies use (all scenarios)** | 86% (79–90%) | 86% (77–91%) | 86% (75–91%) | 86% (73–92%) |
| **A and B. Chips from Chinese fabs, no new controls (B300e sold)** | 1.1M (600k–1.6M) | 1.6M (800k–3.0M) | 5.4M (2.8–9.9M) | 19M (9–37M) |
| **Targeted: output kept with no new DUVi tools** | 100% | 93% (80–100%) | 80% (60–95%) | 65% (45–90%) |
| **Targeted: output kept with no servicing of DUVi tools** | 95% (85–100%) | 85% (60–95%) | 65% (40–90%) | 50% (30–70%) |
| **Comprehensive: output kept as advanced fabs wind down** | 50% (30–67%) | 0% (0–10%) | 0% (0–15%) | 0% (0–20%) |
| **Share of that output without HBM** | 25% (18–38%) | 40% (0–67%) | 63% (27–82%) | 80% (57–91%) |
| **HBM made in China, no new controls (12-high-equivalent stacks)** | 2.5M (1.3–4.6M) | 9M (4–15M) | 19M (10–32M) | 30M (17–51M) |
| **B. Imported HBM, no new controls (12-hi-equivalent stacks)** | 15M (7–26M) | 14M (6–30M) | 14M (4–34M) | 14M (4–36M) |
| **Targeted: share of the imported HBM stopped** | 60% (40–75%) | 80% (60–92%) | 80% (60–92%) | 80% (60–92%) |
| **Comprehensive: share of the imported HBM stopped** | 71% (55–85%) | 95% (90–99%) | 95% (90–99%) | 95% (90–99%) |
| **B300e of chips per stack of HBM** | 0.057 (0.048–0.070) | 0.053 (0.045–0.065) | 0.080 (0.060–0.095) | 0.110 (0.085–0.130) |
| **C. Chips from foreign foundries, no new controls (B300e sold)** | 25k (11–80k) | 28k (9–120k) | 34k (9–180k) | 42k (9–220k) |
| **Targeted** | 17k (5–50k) | 13k (3–40k) | 14k (3–48k) | 16k (3–55k) |
| **Comprehensive** | 10k (3–37k) | 2.0k (300–10.0k) | 0 | 0 |
| **D. Legal sales, no new controls (B300e sold)** | 480k (320–970k) | 480k (160k–1.44M) | 1.0M (300k–2.9M) | 1.9M (600k–5.8M) |
| **Targeted** | 320k (160–810k) | 480k (160k–1.44M) | 1.0M (300k–2.9M) | 1.9M (600k–5.8M) |
| **Comprehensive** | 85k (65–105k) | 0 | 0 | 0 |
| **E. Smuggling, no new controls (share of US-designed chips sold)** | 1.4% (0.6–3.0%) | 1.9% (0.9–4.0%) | 2.4% (1.1–5.1%) | 2.9% (1.3–6.2%) |
| **Targeted (share of US-designed chips sold)** | 0.9% (0.4–1.9%) | 0.9% (0.3–2.2%) | 1.2% (0.4–2.8%) | 1.4% (0.5–3.4%) |
| **Comprehensive (B300e sold)** | 220k (100–480k) | 90k (40–200k) | 120k (50–260k) | 150k (70–340k) |
| **F. Remote access, no new controls: share of the compute added outside China that Chinese companies want to rent** | 3.0% (1.9–4.5%) | 3.0% (1.9–4.5%) | 3.0% (1.9–4.5%) | 3.0% (1.9–4.5%) |
| **Share of the remote access they want that they obtain** | 80% (55–95%) | 80% (55–95%) | 80% (55–95%) | 80% (55–95%) |
| **Remote access obtained (B300e rented at year-end)** | 1.3M (700k–2.0M) | 2.7M (1.6–4.2M) | 4.9M (2.7–7.7M) | 7.8M (4.2–12.8M) |
| **Targeted: recommender systems that keep the exception, as a share of the remote access they want** | 20% (10–30%) | 20% (10–30%) | 20% (10–30%) | 20% (10–30%) |
| **Targeted: other work claimed as recommender use, as a share of the recommender systems' compute** | 25% (10–60%) | 25% (10–60%) | 25% (10–60%) | 25% (10–60%) |
| **Targeted (B300e rented at year-end)** | 780k (500k–1.15M) | 1.2M (600k–1.9M) | 1.7M (900k–3.0M) | 2.6M (1.3–4.7M) |

| Input | 2027 | 2028 | 2029 | 2030 |
|---|---|---|---|---|
| **Comprehensive (B300e rented at year-end)** | 400k (240–630k) | 410k (240–670k) | 420k (230–750k) | 450k (240–850k) |
| **Top five Chinese AI developers' share of the compute Chinese companies can use (all scenarios)** | 30% (21–46%) | 39% (30–55%) | 49% (30–63%) | 58% (30–72%) |

# Authors

Konstantin F. Pilz is a Research Fellow at the Center for Technology & Statecraft. Saif M. Khan is the Director of the Center for Technology & Statecraft.

# Acknowledgements

We would like to thank Hewson Duffy and Mary Clare McMahon for many rounds of reviews and edits. We would further like to thank Georgia Adamson, Nicholas Brown, Tim Fist, Joseph Fridman, Erich Grunewald, Lennart Heim, Isabel Juniewicz, Amelia Michael, James Sanders, and Josh You for helpful feedback and discussions. We used Anthropic’s Claude and OpenAI’s GPT models in various stages of research, including finding sources, scoping estimates, writing code for our Monte Carlo simulations, and editing the paper. The authors are solely responsible for all mistakes.

# Endnotes